\documentclass[11pt]{article}
\pdfoutput=1
\usepackage{jcapmod}
\usepackage{shorthand}
\usepackage[scaled]{helvet}
\usepackage[toc,page]{appendix}
\usepackage{mathtools}
\usepackage{booktabs}
\usepackage[english]{babel}
\usepackage{amsmath,amssymb,amsbsy,amstext, amsthm, simplewick, amsfonts}
\usepackage{hyperref}
\usepackage{graphicx}
\usepackage[small]{caption}
\usepackage{siunitx}
\usepackage{upgreek}
\usepackage{framed}
\usepackage{wrapfig}
\usepackage{multirow}
\usepackage{bbm}
\usepackage[svgnames,dvipsnames,x11names]{xcolor}
\usepackage[utf8]{inputenc}
\usepackage{selinput}
\usepackage{bm}
\usepackage{float}
\usepackage{geometry}
\usepackage{yfonts}
\usepackage{caption}
\usepackage{subcaption}
\usepackage{sidecap}
\usepackage{longtable}
\usepackage{anyfontsize}
\usepackage{dsfont}
\usepackage{tikz}
\usepackage{relsize}
\usepackage{shuffle}
\usetikzlibrary{matrix}
\usepackage{bigstrut}
\usepackage{fnpct}
\usetikzlibrary{arrows.meta}
\usetikzlibrary{decorations.pathreplacing,calligraphy}
\usepackage{tensor}
\usepackage{mleftright}
\usepackage[most]{tcolorbox}
\usepackage{fancybox}

\usepackage{booktabs}
\usepackage{tabularx}
\usepackage{array}
\usepackage{threeparttable}
\usepackage{pdflscape}

\newcolumntype{Y}{>{\raggedright\arraybackslash}X}
\newcolumntype{C}[1]{>{\centering\arraybackslash}p{#1}}

\usetikzlibrary{decorations.markings, decorations.pathmorphing, decorations.pathreplacing, decorations.shapes}

\usepackage{xcolor}
\usepackage{xparse}
\definecolor{mplBlue}{rgb}{0,0,1}   
\definecolor{mplRed}{rgb}{1,0,0}    
\definecolor{mplGreen}{rgb}{0,0.5,0}   

\usepackage{fontawesome5}

\makeatletter
\newcommand{\github}[1]{%
   \href{#1}{\faGithub}%
}
\makeatother

\NewDocumentCommand{\colornucleus}{omme{_^}}{%
  \begingroup\colorlet{currcolor}{.}%
  \IfValueTF{#1}
   {\textcolor[#1]{#2}}
   {\textcolor{#2}}
    {%
     #3
     \IfValueT{#4}{_{\textcolor{currcolor}{#4}}}
     \IfValueT{#5}{^{\textcolor{currcolor}{#5}}}
    }%
  \endgroup
}

\usepackage{array}
\newcolumntype{L}[1]{>{\raggedright\let\newline\\\arraybackslash\hspace{0pt}}m{#1}}
\newcolumntype{C}[1]{>{\centering\let\newline\\\arraybackslash\hspace{0pt}}m{#1}}
\newcolumntype{R}[1]{>{\raggedleft\let\newline\\\arraybackslash\hspace{0pt}}m{#1}}

\usepackage[framemethod=default]{mdframed}
\newmdenv[skipabove=7pt,
skipbelow=7pt,
rightline=true,
leftline=true,
topline=true,
bottomline=true,
backgroundcolor=gray!10,
linecolor=black,
innerleftmargin=5pt,
innerrightmargin=5pt,
innertopmargin=5pt,
innerbottommargin=5pt,
leftmargin=0cm,
rightmargin=0cm,
linewidth=1pt]{eBox}
\newmdenv[skipabove=7pt,
skipbelow=7pt,
rightline=true,
leftline=true,
topline=true,
bottomline=true,
backgroundcolor=gray!15,
linecolor=gray,
innerleftmargin=5pt,
innerrightmargin=5pt,
innertopmargin=5pt,
innerbottommargin=5pt,
leftmargin=0cm,
rightmargin=0cm,
linewidth=0.75pt]{eBox3}

\usepackage{tcolorbox}

\newtcolorbox{ebox4}[1][]{
    enhanced jigsaw,
    breakable,
    width=\linewidth,
    colback=white,
    colframe=black,
    boxrule=0.5pt,
    sharp corners,
    boxsep=1mm,
    left=2mm,
    right=2mm,
    top=2mm,
    bottom=2mm,
    before skip=0pt,
    after skip=0pt,
    before upper={
        \raggedright
        \setlength{\columnwidth}{\linewidth}
        \setlength{\intextsep}{0pt}
        \setlength{\abovedisplayskip}{0pt}
        \setlength{\abovedisplayshortskip}{0pt}
    },
    #1
}

\usepackage{paracol}
\columnratio{0.48}
\tcbuselibrary{skins,breakable}

\definecolor{Red}{RGB}{214, 39, 40}
\definecolor{Blue}{RGB} {31, 119, 180}
\definecolor{Orange}{RGB}{255, 153, 51}
\definecolor{Purple}{RGB}{178, 102, 255}
\definecolor{Green}{RGB}{44, 160, 44}
\definecolor{regal}{RGB}{90,0,120}
\definecolor{darkblue}{rgb}{0.15,0.35,0.55}
\definecolor{reddish}{rgb}{0.65, 0.2, 0.2}
\definecolor{darkgreen}{RGB}{50,150,0}
\definecolor{greyish}{rgb}{.90,.90,.90}
\definecolor{greyish2}{rgb}{.96,.96,.96}
\definecolor{greyish3}{rgb}{.37,.37,.37}
\definecolor{darkblue2}{rgb}{0.3,0.4,0.9}
\definecolor{Blue3}{RGB}{31, 119, 180}

\definecolor{blue3}{RGB}{31, 119, 180}
\definecolor{red3}{RGB}{	214, 39, 40}
\definecolor{orange3}{RGB}{255, 127, 14}
\definecolor{green3}{RGB}{44, 160, 44}
\definecolor{repBlue}{RGB}{31, 119, 180}
\definecolor{repRed}{RGB}{	214, 39, 40}
\definecolor{repGreen}{RGB}{44, 160, 44}

\newcommand\diff{\mathrm{d}}

\newcommand{\xsp}{x_{\mathrm{sp}}}
\newcommand{\ysp}{y_{\mathrm{sp}}}

\newcommand{\Tsp}{T_{\mathrm{sp}}}
\newcommand{\largeD}{large-\hspace{-0.1em}$D$ }

\newcommand{\Gam}{\Gamma}
\newcommand{\Dstat}{\Delta_{\mathrm{st}}}

\newcommand{\sphere}{\mathrm{d}\Omega_{D-2}^{2}}
\newcommand{\dd}{\mathrm{d}}
\newcommand{\floor}[1]{\left\lfloor #1 \right\rfloor}
\newcommand{\ceiling}[1]{\left\lceil #1 \right\rceil}
\newcommand{\hw}[1]{\mathcal{W}_{\xi}\!\left[#1\right]}
\newcommand{\csstag}[1]{\tag{$\mathrm{#1}_{\mathrm{CSS}}$}}

\definecolor{vio}{RGB}{19, 130, 164}
\definecolor{vioo}{RGB}{89, 2, 155}
\newcommand{\Comment}[1]{{}}
\usepackage{empheq}

\usepackage[linktocpage=true]{hyperref}
\hypersetup{
colorlinks=true,
citecolor=darkblue,
linkcolor=reddish,
urlcolor=darkblue,
pdfauthor={},
pdftitle={},
pdfsubject={}
}

\usepackage{colortbl}
\definecolor{lightgreen}{cmyk}{0.2, 0, 0.2, 0.2}
\definecolor{lightgray2}{cmyk}{0.1,0.1,0,0.1}
\definecolor{Red2}{RGB}{214, 39, 40}
\definecolor{Blue2}{RGB} {31, 119, 180}
\definecolor{Orange2}{RGB}{255, 127, 14}
\definecolor{Green2}{RGB}{44, 160, 44}

\makeatletter
\newlength{\apb@width}
\newcommand{\autoparbox}[2][c]{\settowidth{\apb@width}{#2}\parbox[#1]{\apb@width}{#2}}

\makeatother


\def\beq{\begin{equation}}
\def\eeq{\end{equation}}
\def\be{\begin{equation}}
\def\ee{\end{equation}}

\newcommand\ve{\varepsilon}

\DeclarePairedDelimiter\abs{\lvert}{\rvert}

\allowdisplaybreaks[1]
\newcommand\sqmatrix[2][c]{%
  \fixTABwidth{T}%
  \setbox0=\hbox{$\tabbedCenterstack{#2}$}%
  \setstackgap{L}{\dimexpr\maxTAB@width+\tabbed@gap}%
  \tabbedCenterstack[#1]{#2}%
}

\usetikzlibrary{shapes.misc}

\tikzset{cross/.style={cross out, draw=black, minimum size=2*(#1-\pgflinewidth), inner sep=0pt, outer sep=0pt},
cross/.default={1pt}}

\usetikzlibrary{calc}

\tcbset{
	mybox/.style={
		colframe=black,
		colback=white,
		boxrule=0.5pt,
		arc=3pt,
		width=\textwidth-25pt,
		boxsep=8pt,
		left=10pt, right=5pt, top=-10pt, bottom=5pt
	}
}

\begin{document}


\newgeometry{top=2cm, bottom=2cm, left=2cm, right=2cm}

\begin{titlepage}
\setcounter{page}{1} \baselineskip=15.5pt 
\thispagestyle{empty}

\begin{center}
{\fontsize{18}{18} \bf A Guide to the Critical Collapse of a Perfect Fluid}
\end{center}

\vskip 30pt
\begin{center}
\noindent
{\fontsize{12}{18}\selectfont 
Craig R. Clark and Guilherme L. Pimentel}
\end{center}

\begin{center}
\vskip 8pt
\textit{Scuola Normale Superiore and INFN, Piazza dei Cavalieri 7, 56126, Pisa, Italy}
\end{center}

\vspace{0.4cm}
\begin{center}{\bf Abstract}\end{center}
\noindent A spherically symmetric cloud of a perfect fluid provides a very simple, tractable example of the ``critical collapse" phenomenon: the appearance of universal scaling laws at the threshold between dispersion and black hole formation. This universal behaviour is seen numerically to be ``controlled" by a naked singularity spacetime which exhibits continuous self-similarity, meaning that generic initial data near the threshold region has an evolution that mimics pieces of the naked singularity spacetime. Such a spacetime is finely tuned in-between dispersive and black hole solutions. We review this setup for a fluid with equation of state \(p=w\rho\), with \(0<w<1\), connecting earlier studies of self-similar fluid collapse to the modern picture of critical gravitational collapse. We formulate the self-similar Einstein–Euler equations in \(D\) spacetime dimensions as a dynamical system and analyse the boundary conditions at the regular centre and the sonic point. We highlight the distinction between regular and analytic sonic crossings, as requiring analyticity supplies an additional selection condition on solutions originating from a regular centre. We implement this condition through a numerical shooting construction and follow the critical branch over \(4\leq D\leq6\), examining its sonic crossing, asymptotic geometry, and maximum compactness as functions of \(w\) and \(D\). The numerical results suggest scalings of the various physical quantities at large \(D\). In particular, the nonanalytic sonic mode becomes exponentially small at large \(D\), suggesting that imposing analyticity requires information beyond a perturbative expansion in \(1/D\). 
\vskip 10pt
This paper provides the foundation for the analytic construction of the critical spacetime and its perturbation spectrum at large \(D\), which we present in follow-up papers.

\vskip 15 pt


\end{titlepage}
\restoregeometry

\newpage
\setcounter{tocdepth}{2}
\setcounter{page}{2}

\linespread{0.75}
\tableofcontents
\linespread{1.}

This is the first in a series of papers on the critical gravitational collapse of a perfect fluid. The main goal of these papers is to establish techniques that allow us to construct the critical spacetime and analytically compute the scaling exponents associated with critical collapse, thereby giving insight into the origin of universality. In order to give an overview of the results, we briefly summarise the contents of each paper:

\vskip 15pt

In the first paper, ``A Guide to the Critical Collapse of a Perfect Fluid", we review the previous literature connecting astrophysical studies of collapse with the modern picture of critical black hole formation, and set up the Einstein-Euler equations in an arbitrary number of spacetime dimensions. An important role is played by the spacetime that separates dispersion from black hole formation, which contains a naked singularity. This spacetime displays continuous self-similarity, which considerably simplifies and constrains the possible solutions of the equations of motion. We then analyse the conditions for analytic passage through a sonic point. By building numerical solutions in various dimensions, we suggest scalings of the physical quantities of interest with the number of spacetime dimensions $D$, serving as a starting point for the next papers.

\vskip 15pt
In the second paper, ``To Infinity and Beyond: The Perfect Fluid Critical Spacetime", we analytically construct the critical self-similar spacetime from the Einstein-Euler equations in an expansion in $1/D$. An essential part of the construction is to detect, and ultimately forbid, the presence of a Stokes jump that signals an exponentially small nonanalytic contribution at the sonic point. Requiring this jump to vanish selects the central density and restricts the possible spacetimes to be in a discrete family, one of which is the naked singularity that controls critical collapse. This selection condition is extracted from large-order perturbative coefficients, and so we review the necessary asymptotic and resurgence techniques as needed. Interestingly, the collapsing core is well-approximated at leading order by a piece of a crunching FLRW cosmology, relating the local geometry near the naked singularity to that of a big crunch. 

\vskip 15pt

In the third paper, ``Gravitational Collapse, Criticality and Universality In Infinite Dimensions", we study small perturbations of the critical spacetime at leading order in $1/D$. The same sonic analyticity condition that selected the central density in the second paper now selects the allowed Lyapunov exponents. Within the smooth, spherically symmetric sector, we show that all but two perturbations are decaying, and hence irrelevant. One of the growing perturbations is a gauge mode and thus unphysical; the other growing perturbation is physical. This supports the codimension-one interpretation of the critical spacetime and provides a perturbative explanation of the universality in the critical collapse of a perfect fluid. Moreover, the physical growing mode gives a ``mean-field-like'' length-scaling exponent of $1/2$, independent of the equation of state of the fluid at leading order.
\vskip 15pt
\newpage

\section{Introduction}\label{sec:1}

The formation of collapsed structures is one of the most important dynamical consequences of gravity. Near the threshold between dispersion and black hole formation, there is an enormous body of evidence that gravity displays universal behaviour. Many features of the near-critical evolution and its scaling laws do not retain memory of the specific details of the initial conditions, depending only on the matter model and the number of spacetime dimensions \cite{Gundlach:2025yje}. Understanding this universality has been an effort largely driven by numerical studies and mathematical proofs. However, our physical understanding of this universality has not yet reached the same level achieved in the theory of phase transitions. In this paper we give an overview of an idealised setup that can exhibit critical collapse: the spherically symmetric collapse of a perfect fluid. Since the work of Evans and Coleman \cite{Evans:1994pj}, following up on Choptuik \cite{Choptuik:1992jv}\footnote{The original Choptuik setup displays discrete self-similarity, which makes its analysis more complicated. Hence we focus on the case of the perfect fluid. Moreover the perfect fluid has an additional freedom in its equation of state parameter $w$, allowing for a wider exploration of criticality.}, critical phenomena have been observed and studied in detail for this system.

An important observation of Evans and Coleman is that evolutions of generic initial data near the threshold of black hole formation develop a region that approaches a {\it continuously self-similar} (CSS) spacetime. In variables that are adapted to the self-similarity, the exactly critical solution appears as a ``fixed point"\footnote{Fixed point in the sense of scaling transformations. Of course, reaching the solution requires fine tuning like in second order phase transitions.}, with the corresponding spacetime culminating in a central naked singularity. Imposing CSS and the appropriate regularity and analyticity conditions is not sufficient to uniquely identify this fixed point. These conditions select a discrete family of CSS solutions, within which the critical Evans--Coleman, or General Relativistic Hunter (a), solution must be distinguished by its perturbation spectrum. It is the only solution for which, in spherical symmetry, all but one of its physical perturbation modes decay \cite{Koike:1995jm}. The decaying modes draw near-critical evolutions towards the fixed point, causing the solution to ``forget'' the details of its initial data, while the single growing mode controls the universal scaling laws. The universal near-critical behaviour is therefore controlled by this fixed point and its perturbations.

In this paper, we establish the formulation and boundary conditions needed for a systematic analytic treatment of perfect fluid critical collapse, providing a guide for the details that will largely be assumed in the follow-up papers. We review the earlier literature and formulate the self-similar Einstein--Euler equations in arbitrary spacetime dimension as an autonomous dynamical system. Our analysis centres on the sonic point, where regularity alone need not ensure analyticity. We derive the local behaviour of the solutions and describe a numerical shooting construction that implements the analytic crossing condition. Applying this construction, we follow the critical branch as the equation of state and the number of dimensions vary, tracking changes in its sonic crossing, asymptotic geometry, and compactness. 

The main novelty of this paper is a proposed set of scalings for the reduced system {\it in the limit of large spacetime dimensions}, motivated by a combination of the local analysis and numerical trends. We will use this \largeD expansion in the follow-up papers to construct the critical spacetime and its perturbations analytically. An essential observation is that, under these proposed scalings, the nonanalytic sonic contribution becomes exponentially small in $D$, and is therefore invisible to ordinary perturbation theory in $1/D$. Imposing analyticity consequently requires information beyond all algebraic orders in this expansion.

\vskip 10 pt \noindent
{\bf Outline} The paper is organised as follows.
In Section \ref{sec:2}, we review earlier work on self-similar fluid collapse and its connection to critical phenomena in gravity.
Section \ref{sec:3} presents the Einstein--Euler equations in $D$ spacetime dimensions, their self-similar reduction, and the boundary conditions at a regular centre.
In Section \ref{sec:4}, we analyse the local structure of the sonic point and distinguish regular from analytic crossings.
Section \ref{sec:5} describes the numerical construction of the critical solution and its dependence on the equation of state and the number of dimensions.
Section~\ref{sec:6} discusses the implications of these results for a \largeD expansion.
The appendices are structured as follows: Appendix~\ref{app:PowerLaw} presents exact solutions of the equations of motion. Albeit incompatible with the boundary conditions for critical collapse, these spacetimes describe asymptotic regions of the critical solution. Appendix \ref{app:SonicPointDetails} gives additional details on the sonic point. Appendix \ref{app:GRHA} provides numerical data and additional plots for the General Relativistic Hunter (a) (GRHA) solution, and Appendix \ref{app:GRHB} examines the General Relativistic Hunter (b) (GRHB) solution and the numerical evidence for its termination as we vary the equation of state of the fluid.
\vskip 4 pt
\noindent {\bf Notation} We set $c\equiv1$ and choose gravitational units such that the gravitational coupling constant 
\begin{equation}
    \kappa_{D}\equiv \frac{8\pi G_{D}}{c^{4}}=1\,,
\end{equation}
where $G_{D}$ is Newton's constant in $D$ spacetime dimensions. The metric signature is mostly positive, with Greek indices $\mu,\nu,\ldots=0,\ldots,D-1$ used to denote spacetime components, while hatted indices $\hat{\mu},\hat{\nu},\ldots$ denote
components in an orthonormal frame. Latin indices $i,j,\ldots$ are used to label components of finite-dimensional vectors or collections of variables.

\newpage
\section{Previous Results}\label{sec:2}

Gravitational collapse has been a central problem in gravitational physics and relativistic astrophysics for nearly a century due to its ubiquity in nature. It governs the formation of structure over an enormous range of scales, from stars and galaxies to neutron stars and black holes. Our goal in this section is to provide an overview of the literature, describing the convergence of various lines of research into the modern picture of critical collapse, with an emphasis on the case of the perfect fluid.
\vskip 10 pt
The modern relativistic theory of black hole formation through collapse began in 1939, when Oppenheimer and Snyder \cite{Oppenheimer:1939ue} demonstrated, in an idealised model of pressureless homogeneous dust, that collapse can continue through the Schwarzschild radius and reach a curvature singularity within finite proper time. Over the following decades, several developments broadened this picture beyond their idealised example by clarifying the causal character of the Schwarzschild event horizon, developing a general framework for relativistic spherical hydrodynamics and carrying out the first numerical simulations of collapse \cite{Finkelstein:1958zz,Misner:1964je,Penrose:1964wq,May:1966zz}. The most important of these for the current discussion was Penrose's 1965 singularity theorem \cite{Penrose:1964wq}, which showed that once a closed trapped surface forms under suitable causal and energy conditions, future null-geodesic incompleteness follows. Thus, once a trapped surface had formed, the resulting breakdown of the classical description could no longer be dismissed as a consequence of the exact homogeneity and spherical symmetry of the Oppenheimer--Snyder model. Instead, it now followed from much broader conditions, making it a robust prediction of classical general relativity.

If the singular region is enclosed by a black hole event horizon, then the breakdown of the classical theory remains hidden from observers in the exterior of the black hole. The singularity theorem alone, however, did not imply that an event horizon must form. This issue became a major focus of subsequent research into gravitational collapse, taking the concrete dynamical form: could a singularity formed during the \textit{generic} collapse of nonsingular initial data ever be visible to distant observers at future null infinity \cite{Penrose:1969pc}? The conjecture that such visibility is excluded for generic collapse is now known as \textit{weak} cosmic censorship, while the related \textit{strong} cosmic censorship concerns whether the maximal globally hyperbolic development is inextendible and hence whether the gravitational evolution remains deterministic \cite{1979grec.conf..581P,Wald:1997wa}.

It is against this backdrop that Choptuik's numerical work in 1993 \cite{Choptuik:1992jv} revealed a qualitatively new route to naked singularity formation. He evolved several one-parameter families of smooth, asymptotically flat, spherically symmetric initial data for a massless scalar field and fine-tuned each family to the threshold separating black hole formation from dispersion. The limiting, exactly critical spacetime at this threshold terminates in a naked singularity. However, the initial data, whose evolutions approach it, form a codimension-one set and so its formation does not constitute a generic counterexample to cosmic censorship. The principal significance of Choptuik's results instead lay in the remarkable properties displayed by near-critical evolutions. Across different families of initial data, these evolutions approached the same discretely self-similar solution, demonstrating \textit{universality}. Additionally, for supercritical data tuned just above the threshold, the black hole mass obeyed a scaling law with a universal critical exponent. Understanding these properties and determining how general they are initiated the field that is now known as \textit{critical collapse}. Of particular relevance to our discussion was Evans and Coleman's discovery a year later, in 1994, of analogous critical behaviour in the collapse of a radiation fluid, but this time with continuous self-similarity \cite{Evans:1994pj}. Subsequent work extended this result to other values for the equation of state parameter, and showed that both the critical solution and the critical exponent depend on the equation of state parameter \cite{Maison:1995cc,Neilsen:1998qc}. Universality here therefore means universality across different families of initial data for a fixed equation of state.

A second line of research, older than critical collapse but also later brought into contact with cosmic censorship, developed the use of self-similarity both as a method for reducing the collapse equations to a simpler form and as a description of scale-free asymptotic regimes of collapse. This programme began with Newtonian gravity in 1969, when Larson's numerical calculations indicated that isothermal protostellar collapse approached a self-similar form \cite{Larson:1969mx}. Independently, Penston imposed a self-similar ansatz and solved the resulting reduced equations numerically, producing what is now known as the Larson--Penston solution \cite{Penston:1969yy}. Hunter subsequently found an infinite discrete family of self-similar solutions of the Newtonian Euler--Poisson system that are now labelled Hunter (a), Hunter (b) and so on \cite{1977ApJ...218..834H}. The relativistic extension of these results came later, when Ori and Piran constructed a family of regular self-similar collapse solutions of the relativistic Einstein--Euler system, including what is now called the general-relativistic Larson--Penston solution (GRLP) \cite{Ori:1987hg,Ori:1989ps}. They showed that, for sufficiently soft equations of state, the GRLP solution forms a naked singularity, bringing the self-similar programme into direct contact with cosmic censorship even before the discovery of critical collapse.

The Evans--Coleman critical solution mentioned before was, in fact, a member of the wider family of relativistic self-similar solutions studied numerically by Ori and Piran, but the correspondence between the Newtonian, relativistic and critical collapse literatures was not made immediately explicit. Harada and Maeda made this relationship explicit in two papers published in 2001 \cite{Harada:2001nh,Maeda:2001jh}. Together, these papers identified the Evans--Coleman critical solution as the general-relativistic counterpart of the Hunter (a) solution, now denoted GRHA, and thereby connected it with the discrete regular family studied by Ori and Piran. It has also been suggested that the higher Hunter solutions may act as higher-codimension critical solutions, or multicritical fixed points, whose dynamical realisation would require the fine-tuning of multiple parameters \cite{Koike:1999eg, Harada:2001nh}. However, the existence, stability and possible dynamical role of this Hunter hierarchy remain much less understood.

Because these research programmes developed independently and with different motivations, the same spacetimes can appear under different names in different parts of the literature. The aim of this section is consequently two-fold. First, we will give a brief historical overview of these two research programmes and their eventual convergence, both to clarify the nomenclature and to provide a guide to the relevant literature. This is not intended to be an exhaustive review of either subject individually, but comprehensive accounts can be found in the reviews by Gundlach, Hilditch and Mart\'{\i}n-Garc\'{\i}a for critical collapse \cite{Gundlach:2025yje}, and by Carr and Coley for self-similarity in general relativity \cite{Carr:1998at} and an earlier review of the topic \cite{Harada:2003wd}. Second, we will give a detailed overview of the current state of understanding of perfect fluid critical collapse, including the dependence of the critical solutions on the equation of state and their stability under linear perturbations. This will make clear both what is already known and what our series of papers aims to address within this problem and the wider issue of critical collapse.

\subsection{Self-Similar Collapse Before Critical Phenomena}
\label{sec:2.1}

Before getting into the details of the development of the subject, let us begin by discussing what continuous self-similarity is. In General Relativity, continuous self-similarity (CSS) is most naturally formulated as a geometric symmetry of the spacetime itself. A spacetime is continuously self-similar if it admits a proper homothetic vector field $\xi$ satisfying \cite{Cahill:1970ew}
\begin{equation}
    (\mathcal{L}_{\xi}g)_{\mu\nu}=2g_{\mu\nu}\,.
    \label{eqn:homometric}
\end{equation}
The numerical coefficient on the right-hand side fixes the normalisation of the HVF, $\xi$, and the sign is chosen to fix the orientation of the HVF so that it points towards the direction of increasing length scale. A homothety can be thought of as the spacetime analogue of a global dilation and generates a one-parameter subgroup of conformal transformations for which the conformal factor is constant over the spacetime. 

\begin{figure}[H]
	\centering
	\includegraphics{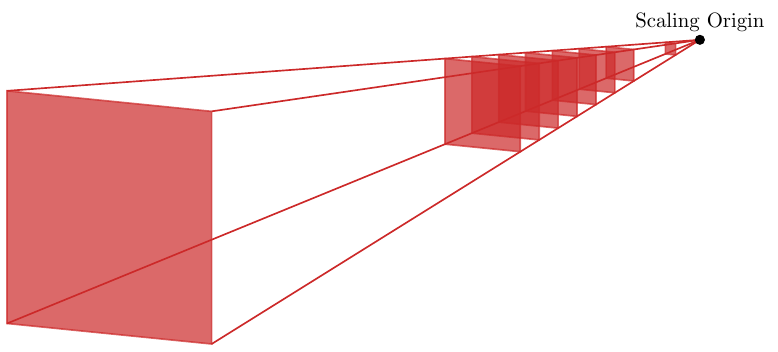}
	\caption{A sketch of a continuously self-similar spacetime. It ``looks the same", but rescaled, when the coordinates are rescaled by any amount (reproduced from \cite{Clark:2025tqi}).}
	\label{fig:magsqcss}
\end{figure}

Let $\Phi_{\zeta}$ be the one-parameter family of diffeomorphisms given by flowing through a parameter interval $\zeta$ along $\xi$. The infinitesimal homothety condition \eqref{eqn:homometric} is then equivalent to the finite transformation
\begin{equation}
    \Phi_{\zeta}^{*}g=e^{2\zeta}g\,,
\end{equation}
where $\Phi_{\zeta}^{*}$ denotes the pullback induced by the diffeomorphism. Hence, once the geometry is mapped along the homothetic flow and pulled back again to the original point, the metric differs only by the overall scale factor $e^{2\zeta}$. All metric lengths are therefore rescaled by $e^{\zeta}$, while the dimensionless geometry is preserved. This is the precise sense in which we describe the spacetime as ``looking the same'' at all scales in the schematic illustration of this scaling flow in Figure \ref{fig:magsqcss}.

This symmetry may be visualised, as in Figure \ref{fig:magsqcss}, as a magnification about a scaling origin. However, the existence of a regular fixed point is not part of the general definition of a homothety. In the collapse setting, the formal scaling origin may, and often does, coincide with the singular accumulation event and therefore does not necessarily belong to the regular spacetime manifold.

There are two strong motivations for studying solutions with this symmetry. First, from a practical point of view, CSS greatly simplifies the problem of gravitational collapse. In spherical symmetry, the field equations form a system of partial differential equations (PDEs) in one temporal and one radial coordinate. Under CSS, points lying on the same homothetic orbit are related by an overall change of scale. Dimensionless fields are therefore constant along each orbit and depend only on a single scale-invariant similarity coordinate. This consequently reduces the original system of PDEs to a system of ordinary differential equations (ODEs).

The second motivation is physical and follows from the very general phenomenon of \textit{intermediate asymptotics}, systematically developed by Barenblatt and Zel'dovich in 1972 \cite{BarenblattZeldovich1972}. Across a wide range of physical systems, including hydrodynamics, heat conduction and reaction-diffusion, solutions evolved from non-self-similar initial and boundary data can enter regimes in which they lose sensitivity to that data. If, in these cases, there is no relevant dynamical scale, this intermediate asymptotic regime may be described by a self-similar profile. \footnote{Here, \textit{intermediate} does not necessarily imply temporary. The self-similar regime can persist asymptotically to an infinite time, or only for a finite time. Whether a particular self-similar solution is approached, or persists, is a dynamical question and depends on the stability of the self-similar manifold. This will be important for the discussion of critical collapse later on.}

This naturally raises the corresponding question about the dynamics in gravity too. The conjecture that, under ``suitable physical circumstances'', spherically symmetric solutions of the Einstein--matter equations naturally evolve towards a self-similar form is known as the \textit{similarity hypothesis} \cite{Carr:2005uf}. In the collapse regimes considered here, as the dynamics approach a finite-time singularity, the density and curvature grow without bound, while the corresponding local length scale shrinks towards zero. If the field equations and matter model are scale-free (or if any intrinsic scales become dynamically negligible in this regime), then the ratio between this shrinking local scale and any fixed scale inherited from the initial data tends to zero. The dynamics within the shrinking region may therefore lose sensitivity to these fixed scales and approach a scale-invariant limiting profile. Self-similar solutions are consequently natural candidates for the asymptotic profiles of gravitational collapse, in precisely the sense of a Barenblatt--Zel'dovich intermediate asymptotic state. 

An early numerical indication that gravitational collapse could lose sensitivity to some properties of its initial data and approach a self-similar form was provided by Larson in 1969, while studying the approximately isothermal phase of protostellar collapse \cite{Larson:1969mx}. By varying the initial conditions and total cloud mass, Larson found the same qualitative pattern of central collapse across the different calculations. More specifically, as the central density increased, the rescaled density and velocity distributions within the shrinking central region approached the same limiting self-similar profiles. From this observation, he made this interpretation explicit by also imposing a self-similar ansatz on the isothermal Euler--Poisson equations and numerically integrating the ODEs to find this profile. Independently, also in 1969, Penston constructed the same solution \cite{Penston:1969yy}.

This solution, now known as the Larson--Penston solution, corresponds to the dynamical collapse of an ideal isothermal cloud. As the collapse proceeds, an approximately uniform-density central core grows steadily denser and smaller. This core is surrounded by an envelope with an inverse-square density profile whose matter is falling inwards at a finite supersonic speed. In the idealised isothermal model, this process continues until the core radius shrinks to zero size and the central density diverges, producing a central singularity. In realistic star formation, the isothermal approximation breaks down before the singularity is reached, but the Larson--Penston solution still provides an asymptotic description of the initial collapse and the initial conditions for the subsequent core formation and accretion phases.

Following the work of Larson and Penston, the next major advance in the Newtonian study of self-similar collapse was made by Hunter in 1977 \cite{1977ApJ...218..834H} \footnote{Earlier in 1977, Shu had  constructed the expansion-wave, or ``inside-out'' collapse solution, beginning from a singular isothermal sphere in hydrostatic equilibrium \cite{Shu1977}. Although extremely influential in its own right within star formation, it does not play a direct role in the later critical collapse story discussed here. Nevertheless, it supplied some of the sonic point terminology used by Hunter, and is the limiting solution approached by the Hunter tower.}. Working once again with the self-similar isothermal Euler--Poisson equations, Hunter imposed boundary conditions such that the fluid approached rest in the far past and the density remained regular at the centre. This left one dimensionless parameter, denoted $Q_{0}$, which fixes the scaled central density. As these solutions are integrated away from the centre, they encounter a sonic point where the velocity of the similarity surfaces relative to the fluid equals the speed of sound (the relativistic analogue will be discussed in detail in Section \ref{sec:4}). The reduced ODEs are singular there, and requiring the solution to pass analytically through the sonic point restricts the possible values of $Q_{0}$ to a discrete set. Thus, $Q_{0}$ acts as a shooting parameter. 

In this way, Hunter was able to reproduce the Larson--Penston solution for one value of $Q_{0}$, but also found an infinite, discrete set of other allowed values giving rise to a tower of solutions that are now labelled Hunter (a), Hunter (b) and so on. Each member of this family can be characterised by the number of zero crossings in its  dimensionless radial fluid velocity profile. Hunter (a) describes a solution in which a comoving shell initially contracts and then turns around and expands, remaining outwards-moving at the instant the central singularity forms. Hunter (b) describes a solution in which the shell contracts, expands and then contracts again, remaining inward-moving at the instant the singularity forms. Each subsequent member contains one additional turnaround. Alternatively, on a fixed time slice, the same structure would appear as alternating radial regions of infall and outflow. 

Hunter also evolved the full Euler--Poisson PDEs from several different initial conditions. Although his calculations showed no strong convergence to any one exact self-similar solution, he found that the Larson--Penston solution provided the best description of the innermost flow near core formation. Interestingly, Hunter concluded by calling for the stability of the self-similar solutions to be investigated, but the first stability analyses were not carried out until much later \cite{1997ApJ...484..238H,Maeda:2001jh}. Had this programme been pursued across the family he constructed, it would have singled out Hunter (a) as possessing precisely one growing mode, thereby providing a clear Newtonian precursor of critical collapse well before Choptuik's computations.

Later, in 1985, Whitworth and Summers revisited this problem, organising and classifying the known results of Larson, Penston, Shu and Hunter, where total analyticity was demanded, while extending them to a much wider class of regular ${\mathcal C}^n$ solutions \cite{Whitworth1985}. By desingularising the similarity equations through a reparameterisation of the independent variable, the set of sonic points was represented by a set of equilibrium points, allowing its local phase space structure to be classified. This led to the crucial observation that the sonic points could either act as a \textit{node} or a \textit{saddle}. At a node, a continuous family of trajectories can pass through the sonic point, whereas at a saddle only the two eigensolutions do. Consequently, they found continuous intervals of the scaled central density parameter for which regular-centre trajectories reach a nodal sonic point \footnote{Not every trajectory of the desingularised system represents an acceptable physical solution. Whitworth and Summers explicitly excluded any trajectories that intersect the singular surface away from the ``sonic line'' because they turn around when projected back onto the original similarity coordinate and consequently produce double-valued solutions.}. 

Each of these acceptable subsonic trajectories can then be joined continuously to any member of the admissible fan of supersonic trajectories that extends from the sonic point to an acceptable exterior asymptote. Therefore, requiring \textit{regularity}, in the weaker sense of continuous, finite and single-valued fields, rather than \textit{analyticity}, permits the continuous two-parameter families of admissible solutions that they referred to as ``bands''. Analytic passage through the sonic point is a stronger condition that selects isolated trajectories passing along the eigendirections of the relevant sonic point. The previously known solutions of Larson, Penston and Hunter were analytic and sat at the apices of the bands. This supplied the principal Newtonian classification and phase space framework against which the relativistic analogues could be understood.

Self-similarity had already been placed on a systematic relativistic footing by Cahill and Taub in 1971, using the geometric formulation introduced at the beginning of this subsection and applying it to characterise spherically symmetric perfect fluid solutions \cite{Cahill:1970ew}. With this relativistic framework established and the Newtonian solution space now systematically classified by Whitworth and Summers, Ori and Piran turned to the corresponding relativistic collapse problem with an equation of state $p=w \rho$ \cite{Ori:1987hg,Ori:1989ps}. Taking the small sound-speed limit $w=c_{s}^{2}$ while holding appropriately rescaled similarity and fluid variables fixed, they showed that the black hole type relativistic solutions reduce to the Newtonian isothermal solutions. This allowed them to compare the solution branches found at finite $w$ with the known Newtonian solutions by tracing their behaviour as $w\to0$.

Ori and Piran numerically explored the relativistic solution space for equations of state extending up to $w\simeq0.4$. They found that the subsonic solution space had the same qualitative structure as the Newtonian problem. Requiring regularity at the centre and at the sonic point permitted continuous families of solutions to pass through nodal sonic points, while requiring analyticity at the sonic point selected a discrete subset. This discrete set included, for $w\lesssim0.036$, a zero-oscillation pure collapse branch that tends towards the Larson--Penston solution as $w\to0$, now known as the General Relativistic Larson--Penston (GRLP) solution, and oscillatory branches that were later interpreted as members of the relativistic Hunter family. 

However, although the subsonic band structure was qualitatively similar, the relativistic system also admitted global behaviours that had no Newtonian analogue. For $w\gtrsim0.25$, Ori and Piran found that some of the analytic solutions in the second band became what they referred to as ``explosion solutions''. These solutions were later identified with the Class A asymptotically Minkowski solutions \cite{Carr_2000}.

They also studied the causal character and visibility of the central singularity. By studying outgoing radial null geodesics, Ori and Piran showed that for $0<w\lesssim0.0105$, the central singularity of the GRLP solution is naked. They also found naked-singularity solutions in the second band for every $w$ considered. This brought the self-similar perfect fluid programme into direct contact with cosmic censorship even before the discovery of critical collapse. More broadly, this was one of several papers that used CSS as a tractable setting in which to test the cosmic censorship conjecture, including self-similar Vaidya null dust, Tolman--Bondi dust and the Roberts massless scalar solution \cite{Kuroda1984,Waugh:1988ud,Roberts:1989sk}. 

In 1993, Foglizzo and Henriksen reformulated the problem as a nonlinear autonomous system and extended Ori and Piran's analysis by studying globally analytic, regular-centre solutions over a larger range of $w$ \cite{Foglizzo1993}\footnote{Here, ``globally analytic'' means that they required a chosen continuation beyond the Cauchy horizon emanating from the naked singularity to also remain analytic at any later sonic points. This is stronger than the conditions normally used to construct or identify a critical solution, for which no continuation beyond the Cauchy horizon is required.}. The full details of these relativistic solutions for the perfect fluid and their interpretations will be discussed in more detail in Section \ref{sec:2.3}.

Hence, by the early 1990s, a substantial theory of self-similar gravitational collapse already existed, including the regular-centre transonic perfect fluid solutions. What remained was to understand the stability of these solutions and which of these special CSS solutions, if any, were selected dynamically by generic or finely tuned collapse. The discovery of critical collapse supplied the framework in which that interpretation emerged, although the full connection was not recognised immediately in the literature.

\subsection{Critical Collapse}
\label{sec:2.2}

During the 1980s, motivated by questions concerning the global outcome of gravitational collapse and the issue of cosmic censorship, Christodoulou began a systematic study of the spherically symmetric, massless Einstein--scalar field system \cite{Christodoulou:1986zr}. This was an ideal toy model for gravitational collapse as it was the simplest possible system that did not completely trivialise the dynamics. Spherical symmetry eliminated the gravitational wave degrees of freedom while the scalar field provided a genuinely dynamical matter source capable of undergoing gravitational collapse even without a mass or self-coupling. Christodoulou formulated a characteristic initial-value problem in which regular, asymptotically flat initial data are prescribed on an outgoing null hypersurface. He then proved that sufficiently ``weak'', or small, initial data admit a globally regular future continuation in which the scalar field disperses to infinity. Alongside the complementary $3+1$ Cauchy framework provided by the Arnowitt--Deser--Misner (ADM) formalism \cite{Arnowitt:1962hi}, this formulation provided the foundations needed to investigate numerically what occurs when the initial data are no longer sufficiently weak.

In 1987, Goldwirth and Piran presented the first published numerical study of this large initial data problem \cite{Goldwirth:1987nu}\footnote{In his unpublished 1986 thesis \cite{Choptuik:1986thesis}, Choptuik independently found the same division between weak field dispersion and strong field black hole formation. His code used a Cauchy formulation based on the $3+1$ ADM decomposition, with initial data specified on a spacelike hypersurface, whereas Goldwirth and Piran used Christodoulou's characteristic formulation, with data specified on an outgoing null hypersurface. Choptuik, Goldwirth and Piran subsequently compared the two independent numerical codes using matched initial data and found clear evidence that they both converged to the same spacetimes \cite{Choptuik1992ADC}.}. They first evolved a Gaussian scalar field profile while varying its amplitude and then examined special families of initial data suggested to them by Christodoulou as possible candidates for naked-singularity formation. In agreement with Christodoulou's weak data result, sufficiently small amplitude configurations dispersed to infinity, leaving behind a regular spacetime approaching Minkowski space. However, sufficiently strong initial data underwent gravitational collapse and formed black holes. They therefore found no evidence for a violation of cosmic censorship within the families of initial data that they examined.

Goldwirth and Piran were primarily interested in whether particular initial data could produce a naked singularity, and although their survey of Gaussian initial data identified the approximate transition between dispersion and black hole formation, they did not investigate the threshold itself as a possible source of naked-singularity formation. The conceptual shift in Choptuik's 1993 study was to make this threshold itself the object of systematic numerical investigation \cite{Choptuik:1992jv}. His motivating question may therefore be expressed as
\begin{center}
    \textit{If sufficiently small amplitude initial data disperse, and sufficiently large amplitude initial data form a black hole, what occurs at the threshold between these two outcomes?}
\end{center}

To answer this question, Choptuik returned to the Cauchy evolution code and adaptive-mesh refinement methods developed in his earlier work and applied them specifically to investigate the black hole threshold. He considered different one-parameter families of spherically symmetric scalar field profiles, with the one parameter $p$ controlling the strength of the initial data. Although $p$ may be chosen to be the amplitude of a Gaussian as the most intuitive example, Choptuik also varied other parameters for several qualitatively different families of initial profiles. Beginning with two known values of $p$ for which the respective outcomes were dispersion and black hole formation, he used a bisection search to determine the critical value $p_{*}$ separating these two outcomes. Near $p_{*}$, he found three remarkable properties:
\begin{itemize}
    \item \textbf{Enhanced Symmetry} --- The near-critical evolution developed an additional approximate symmetry that had not been imposed on the initial data or evolution equations. In scale-adapted coordinates, dimensionless matter and geometric variables ``echoed'' and repeated after a fixed logarithmic period $\Delta\simeq3.44$. The critical solution was therefore discretely self-similar (DSS), with each echo reproducing the preceding one on a spacetime scale smaller by a universal factor $e^{-\Delta}.$
    \item \textbf{Scaling Law} --- For supercritical data, tuned to just above the threshold, the mass of the newly formed black hole obeyed a power-law scaling relation. Writing $\gamma$ as the corresponding length-scaling exponent, the $D$-dimensional generalisation of this relation is
    \begin{equation}
        M_{\textbf{BH}} \simeq C_{\mathcal{F}}\abs{p-p_{*}}^{(D-3)\gamma}\,,
        \label{eqn:massscaling}
    \end{equation}
    where $C_{\mathcal{F}}$ depends on the family of initial data. In $D=4$, Choptuik found $\gamma\simeq0.37$ for the Einstein--scalar system.
    
    For subcritical data, tuned to just below the threshold, a corresponding scaling law was later found for the maximum Ricci scalar curvature reached before the scalar field disperses \cite{Garfinkle:1998va}
    \begin{equation}
        \max\abs{\mathcal{R}}\propto \abs{p-p_{*}}^{-2\gamma}\,.
    \end{equation}
    For a DSS critical solution, a small universal periodic fine structure is further superposed on these scaling laws \cite{Gundlach:1996eg,Hod:1996az}, with its periodicity determined by the echoing period $\Delta$.
    \item \textbf{Universality} --- After an appropriate shift of the family-dependent overall scale and echoing phase, each of the one-parameter families studied approached the same near-critical spacetime. The critical value $p_{*}$ and the normalisation $C_{\mathcal{F}}$ changed between families, but the critical solution, echoing period $\Delta$ and critical exponent $\gamma$ did not.
\end{itemize}

The mass scaling law implies that black holes of an arbitrarily small mass can be produced by tuning $p$ sufficiently close to $p_{*}$ from above. For exactly critical data, $p=p_{*}$, the sequence of DSS echoes accumulates at finite central proper time while the curvature diverges and the resulting singularity is not enclosed by a horizon. The limiting critical spacetime therefore contains a naked curvature singularity. Reiterer and Trubowitz later gave a computer-assisted proof of the existence of a DSS solution that they identified with Choptuik's solution \cite{Reiterer:2012hnr}, but importantly, their construction does not establish the complete global solution, or its stability.

However, Choptuik's solution should not be considered a counterexample to formulations of the Weak Cosmic Censorship Conjecture that require generic initial data, because reaching this particular spacetime requires the fine-tuning of exactly one parameter. What is striking, however, is how mild this failure of genericity is. One might have expected naked singularity formation to require the simultaneous adjustment of many independent features of the initial data, but instead, within spherical symmetry, it requires only a \textit{single} condition to be imposed.

The emergence of the same intermediate spacetime from very different initial profiles is an example of Barenblatt--Zel'dovich intermediate asymptotics \cite{BarenblattZeldovich1972}. The initial data determine whether the evolution ultimately disperses or forms a black hole, but most of their detailed structure is lost during the intermediate near-critical phase. Choptuik's discovery placed the earlier studies of self-similar collapse and naked singularity formation in a new dynamical setting. Self-similar solutions could now arise as universal intermediate states selected by dynamical evolution, rather than appearing as isolated special solutions. This unexpected appearance of universality, scaling and self-similarity in the nonlinear Einstein equations initiated the field now known as \textit{critical gravitational collapse}. 

The origin of this phenomenon can be most naturally understood through the dynamical systems description of gravitational collapse \cite{Gundlach:2002sx,Gundlach:2007gc}. The phase space is the infinite-dimensional space of asymptotically flat initial data satisfying the constraint equations, after identifying physically equivalent data related by gauge transformations. Each point in the phase space represents the intrinsic and extrinsic geometry and the matter variables on a spacelike hypersurface. The Einstein field equations then generate a flow through this space.

In the simplest collapse problems considered here, the relevant initial data can be separated within phase space into two basins of attraction corresponding to collections of distinct endstates. One contains the data that disperse, while the other contains the data that form a black hole. Their common boundary is the black hole threshold, or \textit{critical manifold}, which is generically a codimension-one hypersurface in phase space. 

In scale-invariant variables, a CSS critical solution may be represented by a fixed point of the flow within the critical manifold, whereas an exact DSS critical solution is conjectured to be represented by a limit cycle whose period corresponds to the echoing period $\Delta$. A near-critical trajectory is consequently drawn towards the critical solution by its decaying modes, before eventually being kicked away along the single growing mode towards either dispersion or black hole formation. The closer the initial data lies to the threshold, the longer the evolution remains close to the critical solution and hence the longer it exhibits approximate self-similarity.

\begin{figure}[H]
    \centering
    \begin{subfigure}[t]{0.48\linewidth}
        \centering
        \includegraphics[width=\linewidth]{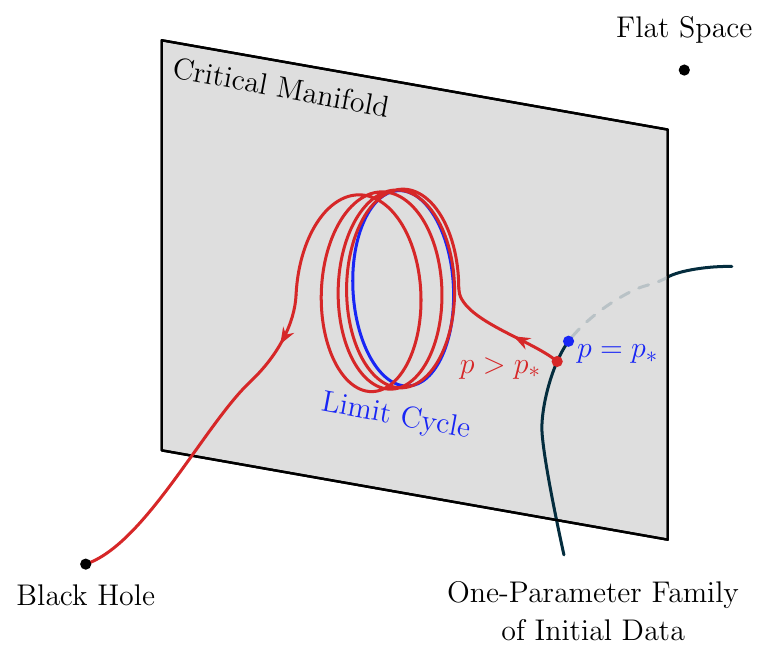}
        \caption{A schematic supercritical trajectory near a DSS critical solution, represented as a limit cycle within the critical manifold. The periodicity of the limit cycle corresponds to the echoing period $\Delta$.}
        \label{fig:PhaseSpaceDSS}
    \end{subfigure}
    \hfill
    \begin{subfigure}[t]{0.48\linewidth}
        \centering
        \includegraphics[width=\linewidth]{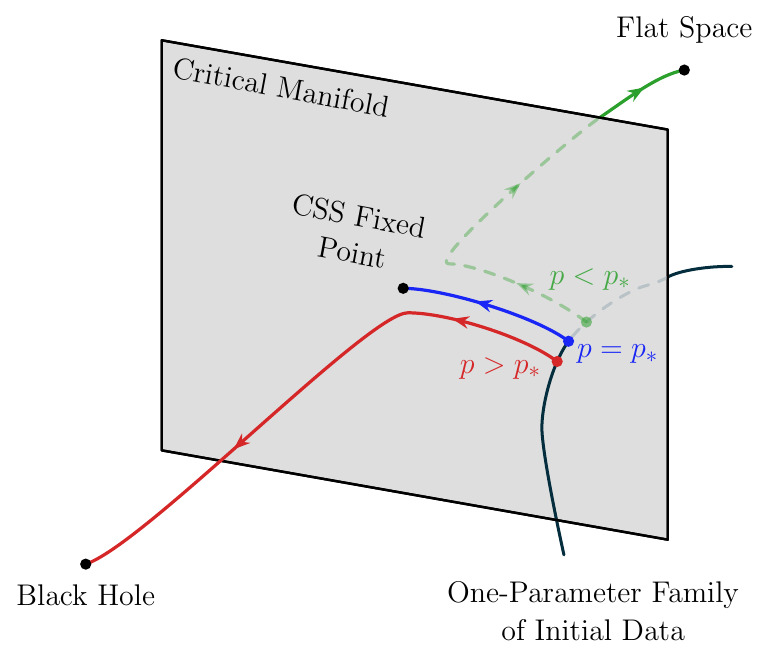}
        \caption{Schematic subcritical, critical and supercritical trajectories near a CSS critical solution, represented as a fixed point within the critical manifold.}
        \label{fig:PhaseSpaceCSS}
    \end{subfigure}
    \caption{Cartoon phase space diagrams illustrating the dynamical systems interpretation of the CSS and DSS critical solutions. In each case, the critical manifold is codimension-one, and a one-parameter family that crosses the black hole threshold intersects the manifold at its family-dependent critical value.}
    \label{fig:PhaseSpaceDiagrams}
\end{figure}

This picture suggests two complementary strategies for investigating critical collapse. The first is the dynamical approach pioneered by Choptuik, in which one-parameter families of initial data are evolved using the full PDE system and fine-tuned to the black hole threshold. The second, first applied to perfect fluid critical collapse by Koike, Hara and Adachi \cite{Koike:1995jm}, is to impose self-similarity from the outset, construct the resulting solution and calculate its self-similarity-breaking linear perturbation spectrum. If the solution that is found has only one physical growing mode, its stable manifold is locally codimension one, making it a candidate critical solution.

For a CSS solution, this second approach is particularly attractive because, as discussed in the previous subsection, the self-similar symmetry reduces the field equations from PDEs to ODEs. However, imposing self-similarity alone does not identify the dynamically selected critical solution, since there may be several CSS solutions to the reduced equations that have different numbers of growing modes. Furthermore, there is no general principle that determines in advance whether the relevant critical solution will be CSS or DSS.

With the phase space picture shown in Figure \ref{fig:PhaseSpaceDiagrams}, together with the renormalisation group interpretation developed by Koike, Hara and Adachi \cite{Koike:1995jm,Hara:1996mc}, the three properties described above may be understood as follows: \footnote{The problem naturally invites analogies with second-order phase transitions in statistical mechanics and so the presence of renormalisation group language is not surprising. However, it is important to stress that no conformal field theory description of critical gravitational collapse exists and although there is scaling symmetry, there is no evidence that the solution is invariant under the full conformal group.} 

\begin{itemize}
    \item \textbf{Enhanced Symmetry} --- The CSS fixed point or DSS limit cycle possesses exact self-similarity. Near-critical evolutions are attracted towards it along its decaying directions and therefore, the closer the initial data lie to criticality, the more accurately, and for longer, the solution will exhibit this symmetry.
    \item \textbf{Scaling Law} --- Let $\tau$ denote the logarithmic \textit{scaling coordinate}, chosen such that increasing $\tau$ corresponds to approaching the self-similar accumulation event, and let $x$ denote the dimensionless \textit{similarity coordinate}. Defining
    \begin{equation}
        L(\tau)=t_{0}e^{-\tau}\,,
    \end{equation}
    where $t_{0}$ is an arbitrary reference length, a CSS metric can be expressed in scale-adapted coordinates as
    \begin{equation}
        \diff{s}^{2}=L^{2}(\tau)\tilde{g}_{\mu\nu}(x)\diff{y}^{\mu}\diff{y}^{\nu}\,.
    \end{equation}
    Hence $L(\tau)$ is the physical length scale.

    Now, let us collectively denote the dimensionless matter and geometric variables by $Z$ and let $k>0$ be the Lyapunov exponent of the single physical growing mode. Close to a CSS critical solution, the leading perturbation has the form
    \begin{equation}
        Z(\tau,x) = Z_{*}(x)+ (p-p_{*})e^{k\tau}Z_{k}(x)+\cdots\,,
    \end{equation}
    where $Z_{*}$ is the critical solution. If the deviation from criticality, $\delta p=p-p_{*}$, is small, then the perturbation becomes $\mathcal{O}(1)$, indicating departure from the critical solution at the scale time $\tau_{*}$ satisfying
    \begin{equation}
        \abs{p-p_{*}}e^{k\tau_{*}}\sim1\,.
    \end{equation}
    The physical length scale at departure is consequently
    \begin{equation}
        L_{*}=t_{0}e^{-\tau_{*}}\propto \abs{p-p_{*}}^{\frac{1}{k}}\,.
    \end{equation}
    Since the critical solution is scale-free, $L_{*}$ is the only dynamically generated length scale within the universal near-critical region. Any other macroscopic scales present in the initial data can only affect the family-dependent proportionality constant ignored above.

    Any black hole formed after this departure from the critical solution must therefore have a characteristic radius proportional to $L_{*}$. The black hole mass in $D$ dimensions consequently takes the form
    \begin{equation}
        M_{\text{BH}}\propto L_{*}^{D-3}\propto\abs{p-p_{*}}^{\frac{D-3}{k}}\,,
    \end{equation}
    which upon comparison with \eqref{eqn:massscaling} gives
    \begin{equation}
        k=\frac{1}{\gamma}\,.
        \label{eqn:LyapunovCritical}
    \end{equation}
    
    The same argument can be applied to the DSS critical solution, using its growing Floquet mode and taking care of the additional periodic fine structure mentioned previously.
    \item \textbf{Universality} ---  Within a given universality class, the same critical attractor draws in near-threshold evolutions from many different families of initial data, explaining why the intermediate spacetime is family-independent. The existence of only one growing mode makes the stable manifold of the critical solution codimension one and so tuning a single parameter, $p$, is sufficient to suppress this mode. Because the Lyapunov exponent $k$ is a property of the critical solution rather than a property of any particular family of initial data, the relation that $\gamma=1/k$ explains why the critical exponent is universal.
\end{itemize}

After Choptuik's discovery, analogous threshold behaviour was soon identified for a wide variety of other matter models within spherical symmetry, including perfect fluids, Yang--Mills fields, nonlinear sigma models, massive scalar and vector fields, collisionless matter and spinor fields \cite{Gundlach:2025yje,Evans:1994pj,Choptuik:1996yg,
Hamade:1995jx,Husa:2000kr,Brady:1997fj,Garfinkle:2003jf,
Ventrella:2003fu}. These studies crucially demonstrated that there is not a single universal critical solution shared by all forms of matter. Within a fixed matter model, with fixed coupling parameters, broad families of sufficiently fine-tuned initial data can approach the same critical solution and exhibit the same critical exponents. However, changing the matter model, or a dimensionless parameter such as the perfect fluid equation of state parameter, can change the critical solution, its critical exponents and even whether the self-similarity is continuous or discrete.

The terminology Type I and Type II was introduced by Choptuik, Chmaj and Bizo\'n in analogy with first and second order phase transitions in statistical mechanics \cite{Choptuik:1996yg}. Type I collapse has a finite black hole mass gap and is governed by a static or periodic intermediate attractor with a characteristic scale. The quantity that exhibits universal critical scaling in this case is the lifetime of the intermediate state. Type II collapse on the other hand sees the black hole mass turn on continuously from zero, while the critical solution is scale-free and self-similar. Since the perfect fluid critical phenomena considered in this paper are of Type II, this will remain the focus of the discussion here. Further extensions, including collapse beyond spherical symmetry are reviewed in detail in \cite{Gundlach:2025yje}.

Of particular importance for this paper is the work of Evans and Coleman, who evolved the spherically symmetric Einstein--Euler equations for a radiation fluid with $w=1/3$ and fine-tuned one-parameter families of initial data to the black hole threshold \cite{Evans:1994pj}. They once again found a universal intermediate attractor and mass scaling law, but in this case the critical solution was continuously rather than discretely self-similar. 

Koike, Hara and Adachi then showed that by assuming CSS from the outset, the Evans--Coleman solution could be reconstructed and its linear perturbation spectrum calculated \cite{Koike:1995jm}. They found precisely one physical growing mode within the smooth, spherically symmetric perturbation sector, thereby explaining both its codimension-one character and its critical exponent through \eqref{eqn:LyapunovCritical}. Maison then extended this CSS construction to other values of the equation of state parameter and demonstrated that the critical solution and its critical exponent depend on $w$ \cite{Maison:1995cc}. Direct PDE evolutions later confirmed these observations \cite{Neilsen:1998qc}. 

The comparison of this critical solution with the wider classification of self-similar perfect fluid solutions would later identify the Evans--Coleman solution with the general relativistic Hunter (a) solution (GRHA) \cite{Carr:1999xs,Harada:2001nh}. The specific details of what is now understood about this solution, how it sits within a wider family of CSS solutions and how its properties change as $w$ is varied will be discussed in detail in the following subsection.

\subsection{The CSS Perfect Fluid Solutions in Four Dimensions}
\label{sec:2.3}

This subsection first gives a brief overview of the analytic CSS perfect-fluid solutions in $D=4$ that are relevant to gravitational collapse and the terminology required to understand them, before examining each branch in detail. Carr and Coley gave a complete classification of the spherically symmetric CSS solutions that are physical and shock-free with $0\leq w\leq1$ \cite{Carr:1999rv,Carr_2000}. They identified three exact power-law solutions, corresponding to equilibrium points of the dynamical system: the flat FLRW, static and Kantowski--Sachs (KS) solutions. Their explicit forms and properties are collected in Appendix \ref{app:PowerLaw} for reference, but the KS is generally unphysical for the positive $w$ range considered here. The more general CSS solutions are then represented by orbits that connect these equilibrium points or approach the asymptotic boundaries of the state space.

The full state space contains many solutions that are not relevant to regular collapse or critical phenomena, and we therefore only retain a small subset of them. In particular, we exclude the regular but nonanalytic members of the continuous sonic point ``bands'' discussed in Section \ref{sec:2.1}. The nontrivial solutions considered in this subsection consequently satisfy two conditions:
\begin{itemize}
    \item They possess a regular centre on every pre-singularity time slice, with the areal radius vanishing there and the density remaining finite, admitting a regular expansion;
    \item The remaining shooting parameter is tuned so that the solution crosses the sonic point analytically.
\end{itemize}
The flat FLRW solution also satisfies these conditions, but is discussed separately in Appendix \ref{app:PowerLaw}. Of course, being a homogeneous solution it is not relevant on its own to describe black hole collapse. 

The relativistic branches are named by matching them with their Newtonian counterparts as $w\to0$: Larson--Penston, Hunter (a), Hunter (b) and so forth. As $w$ is increased away from this limit, however, their global asymptotic and causal properties, as well as the nature of their sonic point crossings, may change. A convenient label for each branch is therefore the oscillation number $N_{\text{osc}}$, defined as the number of zeroes of the dimensionless radial-velocity profile away from the regular centre on a constant-time slice. Each such zero separates collapsing and expanding regions of the fluid. This extends the oscillation count convention used to classify the Newtonian solutions \cite{Whitworth1985}. Although it provides a natural label for the relativistic branches, the higher oscillatory families have not been followed systematically over $w$, so the invariance of this count along every branch has not been fully established.

The second index appearing in Table \ref{tab:Analyticsols}, $N_{\text{grow}}$, refers to perturbations that break CSS. As discussed in Section \ref{sec:2.2}, a linear perturbation may be decomposed schematically as
\begin{equation}
    \delta Z(\tau,x)= \delta_{p} e^{k \tau}Z_{k}(x)\,,
\end{equation}
where $\tau\to \infty$ as the singularity is approached. A mode with $\text{Re}(k)>0$ grows relative to the CSS background. After pure gauge modes are removed, $N_{\text{grow}}$ therefore counts the physical growing modes that are smooth, spherically symmetric and satisfy the required regularity conditions at the centre and sonic point. A solution with no such modes, such as GRLP at the small values of $w$ for which it has been studied, acts as a spherical attractor. A solution with one growing mode, such as GRHA, has a codimension-one stable manifold and can act as a Type II critical solution \textit{if} it sits at the threshold of black hole formation. More generally, within this perturbative sector, approaching a solution with $N_{\text{grow}}=n$ would require the fine-tuning of $n$ independent parameters. Kink and nonspherical modes are not included in this count, but will be discussed briefly in the following subsection.

The nontrivial branches that have been constructed or identified in the literature are summarised in Table \ref{tab:Analyticsols}.

\begin{table}[H]
    \centering
    \small
    \setlength{\tabcolsep}{5pt}
    \renewcommand{\arraystretch}{1.15}
    \begin{threeparttable}
        \caption{The nontrivial CSS perfect fluid solutions that are regular at the centre and analytic at the sonic point. The reported construction ranges are summarised below \cite{Ori:1989ps,Foglizzo1993,Koike:1995jm,Maison:1995cc,Koike:1999eg,Harada:2001nh,Neilsen:1998qc,Brady:2002iz}. Here, $N_{\text{osc}}$ counts the zeroes of the radial velocity profile on a constant time slice, while $N_{\text{grow}}$ counts the physical smooth, spherically symmetric growing perturbation modes. Gauge, kink and nonspherical modes are not included and will be discussed in the next subsection.}
        \label{tab:Analyticsols}
        \begin{tabularx}{\linewidth}{
            @{}
            >{\raggedright\arraybackslash}p{0.18\linewidth}
            C{0.17\linewidth}
            C{0.09\linewidth}
            C{0.10\linewidth}
            Y
            @{}
            }
            \toprule
            \textbf{Solution} & \textbf{Reported} $\boldsymbol{w}$ & $\boldsymbol{N}_{\text{\textbf{osc}}}$ & $\boldsymbol{N}_{\text{\textbf{grow}}}$ & \textbf{Dynamical Role}\\
            \midrule
            \textbf{GRLP} (Ori--Piran) & $0<w<1/3$ & 0 & 0\tnote{a} & Small-$w$ generic spherical attractor. Locally naked for $w\lesssim0.0105$.\\
            \addlinespace[0.5em]
            \textbf{GRHA} (Evans--Coleman) & $0<w\leq1$ & 1 & 1 & Codimension-one Type II critical solution.\\
            \addlinespace[0.5em]
            \textbf{GRHB} & $0<w\leq0.03$\tnote{b} & 2 & 2\tnote{b} & Candidate codimension-two critical solution \tnote{c}\\
            \addlinespace[0.5em]
            \textbf{Higher Hunter Candidates} & $w=1/3$ \tnote{d} & $3,5,7$ \tnote{d} & ---\tnote{d} & Possible higher-codimension fixed points.\\
            \bottomrule
        \end{tabularx}
        \begin{tablenotes}[flushleft]
            \footnotesize
            \item[a] The absence of smooth spherical growing modes for GRLP has only been verified numerically at selected small values of $w$, extending to $w=0.03$ \cite{Harada:2001nh}.
            \item[b]
            GRHB was explicitly constructed and found to possess two smooth spherical growing modes for $w=0.001,0.008,0.01$ and $w=0.03$ in \cite{Harada:2001nh}. Foglizzo and Henriksen constructed a discrete family of globally analytic oscillatory functions with a naked singularity at $w=9/16$ \cite{Foglizzo1993}. However, they did not compute its perturbation spectrum or systematically report how its global properties changed with $w$. Consequently, $w=9/16$ should not be interpreted as an upper limit to the GRHB branch, and $N_{\text{grow}}$ has only been explicitly verified at small $w$.
            \item[c]
            No full PDE evolution has yet recovered GRHB by fine-tuning two independent parameters in the initial data.
            \item[d]
            At $w=1/3$, Koike, Hara and Adachi reported candidates with 3, 5 and 7 radial velocity zeroes, which would correspond to GRHC, GRHE and GRHG respectively \cite{Koike:1999eg}. They did not obtain the even-zero branches such as GRHB, and their perturbation analysis was stated to be incomplete. The complete higher tower and its growing-mode counts therefore remain unestablished. 
        \end{tablenotes}
    \end{threeparttable}
\end{table}

Before discussing each of the individual branches, it is useful to first define some of the canonical terminology used in the literature. We begin with the global asymptotic classification introduced by Carr and collaborators:
\begin{itemize}
    \item \textbf{Asymptotically Quasi-Static}: At large values of the similarity coordinate, the solution approaches the behaviour of the exact static solution, in the sense that the density scales with the inverse square of the areal radius. However, the dimensionless radial velocity approaches a finite, nonzero value, so the fluid is not actually \textit{static}. The term ``quasi-static'' therefore refers to the asymptotic density scaling rather than the dynamics of the spacetime.
    \item \textbf{Asymptotically Minkowski, Class A}: For $w>1/5$, the geometry approaches Minkowski spacetime as the areal radius diverges at a finite value of the similarity coordinate, with the density tending to zero. 
    \item \textbf{Asymptotically Minkowski, Class B}: Also for $w>1/5$, the geometry approaches Minkowski spacetime as the areal radius and similarity coordinate both tend to infinity, with the density tending to zero. 
\end{itemize}
Note that neither Minkowski class is asymptotically flat in the usual global sense. The terminology is used only to indicate that the geometry approaches Minkowski spacetime along a particular similarity coordinate limit.

There is also some terminology used to describe how the solution crosses the sonic point. These definitions are developed more fully in Section \ref{sec:4}, but the essential distinction is as follows:
\begin{itemize}
    \item $\boldsymbol{(\pm)}$ \textbf{Branch}: At a regular sonic point, the formally singular CSS equations admit two possible analytic values for the first-derivative data. These are denoted the $(+)$ and $(-)$ branches according to the two algebraic roots of the sonic point regularity condition. In the dynamical systems formulation, these roots correspond to the two eigendirections $\vec{v}_{\scriptscriptstyle{+}}$ and $\vec{v}_{\scriptscriptstyle{-}}$. The explicit sign convention adopted here is given in Section \ref{sec:4}.
    \item \textbf{Primary vs. Secondary Direction}: At a nondegenerate nodal sonic point, there are the two eigenvalues $\lambda_{\scriptscriptstyle{-}}<\lambda_{\scriptscriptstyle{+}}<0$ associated with the eigendirections $\vec{v}_{\scriptscriptstyle{-}}$ and $\vec{v}_{\scriptscriptstyle{+}}$ respectively. The primary direction is the $\vec{v}_{\scriptscriptstyle{+}}$ eigendirection associated with the less negative eigenvalue $\lambda_{\scriptscriptstyle{+}}$, whereas the secondary direction is the $\vec{v}_{\scriptscriptstyle{-}}$ eigendirection associated with the more negative eigenvalue $\lambda_{\scriptscriptstyle{-}}$. A one-parameter family of at least $C^{1}$-smooth, but generally nonanalytic, solutions cross along the primary direction, together with a single analytic solution that passes exactly along $\vec{v}_{\scriptscriptstyle{+}}$. The secondary direction instead admits only a single, isolated analytic crossing along $\vec{v}_{\scriptscriptstyle{-}}$. At a degenerate node, the two eigenvalues and eigendirections coincide. At a saddle, one isolated analytic solution crosses along each of the $(+)$ and $(-)$ eigendirections, but these directions are not referred to as primary or secondary \cite{Harada:2001hk}.
\end{itemize}

A change between primary, secondary, degenerate-node and saddle behaviour does not by itself signal a discontinuity in the corresponding analytic solution branch as $w$ is varied. For the analytic branches considered below, the analytic solution can deform continuously with $w$ even when the classifications change. These distinctions nevertheless matter both numerically and perturbatively. In particular, since a primary nodal direction admits a surrounding one-parameter family of nonanalytic crossings, it can be difficult to isolate the analytic member by numerical shooting. 

Finally, the physical interpretations given below should not be understood as descriptions of complete isolated collapse spacetimes. Exact self-similarity imposes a special large-scale structure that need not be present in physical collapse and, in the asymptotically quasi-static case produces an unbounded total mass when extended to arbitrarily large radius. The CSS solutions presented below should therefore be understood in the Barenblatt--Zel'dovich sense. They provide local intermediate asymptotic descriptions of the central region, whose self-similar behaviour must eventually give way to a non-self-similar exterior.

\subsubsection*{GRLP}

The GRLP solution, sometimes also known as the Ori--Piran solution \cite{Ori:1989ps}, has been confirmed in a preliminary numerical survey over the range $0<w<1/3$ \cite{Harada:2003jg}, although this upper limit marks the boundary of that survey rather than a proven endpoint of the branch.

Over this reported range, the causal properties and the nature of its sonic point crossing are as summarised in Table \ref{tab:GRLPtrans}. In Carr's classification, the exact GRLP solution has an asymptotically quasi-static outer profile \cite{Carr_2000,Carr:2002me}.

\begin{table}[H]
    \centering
    \small\setlength{\tabcolsep}{5pt}
    \renewcommand{\arraystretch}{1.2}
    \caption{Changes in the causal and sonic point properties of the GRLP solution as the equation of state parameter $w$ is varied. All transition values are numerically determined \cite{Ori:1989ps,Harada:2001hk,Harada:2003jg}.}
    \label{tab:GRLPtrans}
    \begin{tabularx}{\linewidth}{
        @{}
        >{\raggedright\arraybackslash}p{0.24\linewidth}
        Y
        >{\raggedright\arraybackslash}p{0.29\linewidth}
        @{}
        }
        \toprule
        \textbf{Range of} $\boldsymbol{w}$ & \textbf{Sonic Point Crossing} & \textbf{Central Singularity}\\
        \midrule
        $0<w\lesssim0.0105$ & Node, Secondary ($-$) Direction & Locally Naked\\
        \addlinespace[0.5em]
        $0.0105\lesssim w \lesssim 0.036$ & Node, Secondary ($-$) Direction & Spacelike\\
        \addlinespace[0.5em]
        $w\simeq0.036$ & Degenerate Node & Spacelike\\
        \addlinespace[0.5em]
        $0.036\lesssim w <1/3$ & Node, Primary ($+$) Direction & Spacelike\\
        \bottomrule
    \end{tabularx}
\end{table}

\begin{figure}
    \centering
    \begin{subfigure}[t]{0.48\linewidth}
        \centering
        \includegraphics[width=\linewidth]{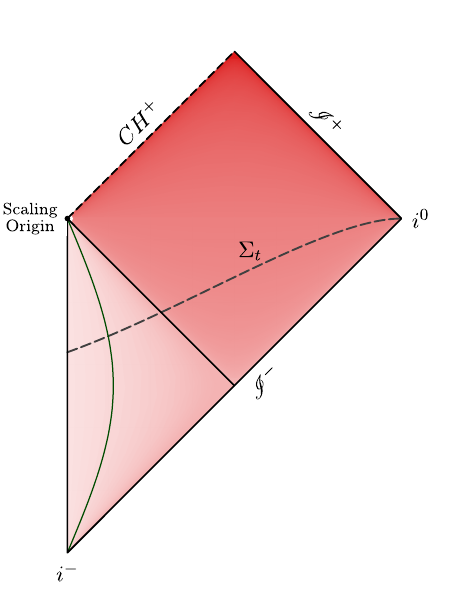}
        \caption{A conformal diagram of the GRLP spacetime for $0<w\lesssim0.0105$, where a naked singularity forms.}
        \label{fig:GRLPNaked}
    \end{subfigure}
    \hfill
    \begin{subfigure}[t]{0.48\linewidth}
        \centering
        \includegraphics[width=\linewidth]{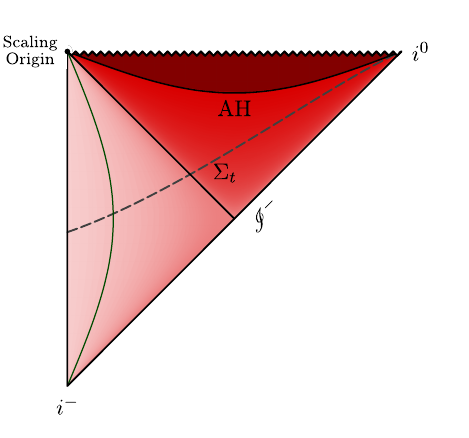}
        \caption{A conformal diagram of the GRLP spacetime for $w\gtrsim0.0105$, for which the singularity is entirely spacelike and censored.}
        \label{fig:GRLPSpacelike}
    \end{subfigure}
    \caption{Conformal diagrams for the exact GRLP spacetime. Red denotes collapsing regions, with increasing opacity indicating a faster rate of collapse. The dark region between the apparent horizon (AH) and the singularity is trapped. The green timelike curve denotes the sonic surface, and $\Sigma_{t}$ is a representative spacelike surface. }
    \label{fig:GRLPConformal}
\end{figure}

Physically, the GRLP solution is the relativistic analogue of the Larson--Penston implosion and describes coherent, radially inhomogeneous collapse with density decreasing outwards from the centre for small $w$. On every pre-singularity time-slice, all fluid shells are contracting and the collapse is radially inhomogeneous. As the singularity is approached, the central density grows as the inverse square of the remaining central proper time. At the point of singularity formation, two distinct causal structures can occur, depending on the equation of state parameter. These are illustrated in Figure \ref{fig:GRLPConformal}.

If $0<w\lesssim 0.0105$, then outgoing radial null geodesics emerge from the first central singularity, meaning that it is locally naked \cite{Ori:1989ps}. The first of these rays generates a Cauchy horizon, beyond which the original initial data do not determine the spacetime uniquely. However, if the solution beyond this is required to be CSS and analytic then a definite continuation is selected. This continuation contains a trapped region bounded by an apparent horizon and terminates in a massive spacelike singularity \cite{Carr:2002me,Guo:2021cst}. This formal post-singularity continuation is the relativistic analogue of the accreting core picture associated with the Newtonian solution.

If $w\gtrsim0.0105$, however, then there are no future-directed outgoing radial null geodesics emerging from the central singularity. In this case, the singular boundary is entirely spacelike and lies to the future of a trapped region bounded by an apparent horizon. In the exact CSS solution, successively more distant fluid shells all reach zero areal radius, such that the Misner--Sharp mass along the singularity grows without bound. Its causal structure is therefore that of an inhomogeneous big crunch-like future boundary. Unlike the FLRW crunch, however, the inhomogeneity means that the singularity is not reached simultaneously by all comoving shells. 

These naked singularities for sufficiently soft equations of state are of particular interest for the cosmic censorship conjecture because numerical analysis of the CSS-breaking modes found no physical growing analytic spherically symmetric modes at the sampled values up to $w=0.03$, and PDE evolutions of spherical data found that the central regions approached GRLP without fine-tuning \cite{Harada:2001nh,Snajdr:2005pr}. These results hence provide evidence that naked singularity formation is generic within the smooth, spherically symmetric sector for sufficiently soft equations of state. The GRLP solution is therefore interpreted as an attractor, not a codimension-one critical solution at the threshold of black hole formation.

Recently, several aspects of this picture have been placed on a rigorous footing. Guo, Had\v{z}i\'c and Jang first proved the existence of the Newtonian Larson--Penston solution in 2021 \cite{Guo:2021LP}. They subsequently constructed real-analytic GRLP solutions for sufficiently small $w>0$ \cite{Guo:2021cst}, and proved that an outgoing null geodesic from the naked singularity reaches infinity by demonstrating that the self-similar interior may be joined to an asymptotically flat Einstein--Euler exterior. More recently, Guo, Had\v{z}i\'c, Jang and Schrecker proved the nonlinear stability of the Newtonian Larson--Penston solution under radially symmetric perturbations \cite{Guo:2025}. The corresponding stability problem for the relativistic GRLP solution remains an open problem.

\subsubsection*{GRHA}

The GRHA solution, also known as the Evans--Coleman critical solution, has been studied throughout the range $0<w<1$, with the stiff-fluid endpoint $w=1$ requiring separate treatment. The properties of the branch vary significantly over this range and are summarised in Table \ref{tab:GRHAtrans}. Despite these changes, the GRHA solution can always be identified by the presence of exactly one zero in the dimensionless radial-velocity profile away from the regular centre. 

\begin{table}
    \centering
    \small
    \caption{Changes in the properties of the GRHA solution as the equation of state parameter $w$ is varied. The transition values are numerically determined \cite{Carr:1999xs,Carr:1999rv,Neilsen:1998qc,Harada:2001hk}. Here, subsonic and supersonic refer to the location of the collapse--expansion boundary relative to the sonic point.}
    \label{tab:GRHAtrans}
    \renewcommand{\arraystretch}{1.2}
    \begin{tabularx}{\linewidth}{
        @{}
        >{\raggedright\arraybackslash}p{0.18\linewidth}
        Y
        >{\raggedright\arraybackslash}p{0.25\linewidth}
        >{\raggedright\arraybackslash}p{0.25\linewidth}
        @{}
        }
        \toprule
        \textbf{Range of} $\boldsymbol{w}$ & \textbf{Global Behaviour} & \textbf{Sonic Point Crossing} & \textbf{Collapse--Expansion Boundary Location} \\
        \midrule
        $0<w\lesssim0.28$ & Asymptotically Quasi-Static & Saddle ($-$) & Subsonic \\
        \addlinespace[0.5em]
        $w\simeq 0.28$ & Asymptotically Minkowski, Class B & Saddle, ($-$) Direction & Subsonic \\
        \addlinespace[0.5em]
        $0.28\lesssim w\lesssim 0.41$ & Asymptotically Minkowski, Class A & Saddle, ($-$) Direction & Subsonic \\
        \addlinespace[0.5em]
        $0.41\lesssim w\lesssim 0.61$ & Asymptotically Minkowski, Class A & Node, Secondary ($-$) Direction & Subsonic \\
        \addlinespace[0.5em]
        $w\simeq0.61$ & Asymptotically Minkowski, Class A & Node, Secondary ($-$) Direction & At the Sonic Point \\
        \addlinespace[0.5em]
        $0.61\lesssim w\lesssim 0.89$ & Asymptotically Minkowski, Class A & Node, Secondary ($-$) Direction & Supersonic \\
        \addlinespace[0.5em]
        $w \simeq 0.8896244$ & Asymptotically Minkowski, Class A & Degenerate Node & Supersonic \\
        \addlinespace[0.5em]
        $0.89\lesssim w<1$ & Asymptotically Minkowski, Class A & Node, Primary ($+$) Direction & Supersonic \\
        \bottomrule
    \end{tabularx}
    \vspace{2pt}
    \parbox{\linewidth}{\footnotesize }
\end{table}

Physically, the GRHA solution describes an inhomogeneous relativistic perfect fluid flow consisting of a collapsing central core surrounded by an expanding exterior.  Its radial profile on a fixed pre-singularity time-slice may be described as follows. Moving outwards in areal radius from the centre, the magnitude of the inward velocity initially increases, before decreasing to zero at the collapse--expansion boundary, where the fluid is instantaneously at rest. Beyond this surface, the fluid moves outwards. 

Between the most rapidly infalling part of the core and the expanding exterior lies a turnaround region in which the outward pressure-gradient force decelerates and reverses the infalling matter. This region can be described as a strong inward-moving rarefaction wave that balances the collapse \cite{Evans:1994pj}. Self-similarity ties its location to the contracting similarity scale, so its areal radius decreases as the singularity is approached. Consequently, the collapsing core occupies progressively smaller scales in both radius and mass while retaining the same dimensionless profile, whereas the matter outside the turnaround region joins the expanding flow. This collapse--expansion pattern repeats on arbitrarily small scales and culminates in a central naked curvature singularity.

\begin{figure}
    \centering
    \includegraphics[width=0.48\linewidth]{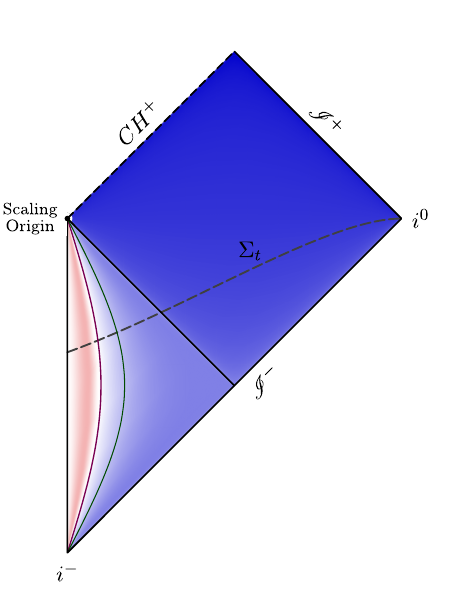}
    \caption{Conformal diagram for the exact GRHA spacetime of asymptotically Minkowski Class A. Red denotes regions of collapse, while blue denotes regions of expansion. Increasing opacity indicates a larger magnitude of radial velocity. The green timelike curve denotes the sonic horizon, corresponding to the past sound cone of the central singularity. The purple curve indicates where the fluid shells are instantaneously at rest.}
    \label{fig:GRHAexplodeconf}
\end{figure}

As Table \ref{tab:GRHAtrans} shows, several properties of the solution depend on the equation of state parameter $w$. Two observations might appear to offer a simple physical explanation for these changes. First, the sound speed increases according to $c_{s}^{2}=w$. Second, at a fixed central proper time, the dimensionless density along the central fluid worldline before singularity formation decreases along the GRHA branch as $w$ increases.

Together, these observations make a more strongly dispersive exterior qualitatively plausible, since pressure gradients can redirect the infalling matter more effectively. They are therefore consistent with the transition from the asymptotically quasi-static behaviour to asymptotically Minkowski at $w\simeq0.28$. They do not, however, provide a quantitative derivation of this value. Pressure contributes to the gravitational field as well as resisting compression, and the propagation of the rarefaction wave depends on the complete fluid velocity and metric profiles, not only the sound speed. The transition values in Table \ref{tab:GRHAtrans} are therefore properties of the complete nonlinear boundary value problem rather than the consequence of a simple competition between pressure and gravity.

The remaining transitions concern the local structure of the solution. At $w\simeq0.41$, the sonic point crossing changes from a saddle to a node along the secondary direction. At $w\simeq0.61$, the position of the collapse--expansion boundary relative to the sonic horizon transitions from being on the subsonic side to the supersonic side. Finally, at $w\simeq0.8896244$, the sonic point becomes a degenerate node, after which the analytic crossing follows the primary rather than the secondary direction \cite{Carr:1999rv,Neilsen:1998qc,Harada:2001hk}. Despite all of these transitions, numerical constructions indicate that the GRHA profile varies continuously with $w$ throughout the range $0<w<1$.

The collapse--expansion structure provides a useful intuition for why GRHA lies at the threshold of black hole formation. As the self-similar scale contracts, the inward-moving rarefaction wave remains tied to this scale, redirecting part of the collapsing matter into the expanding exterior while allowing an ever-smaller central region to continue collapsing without becoming trapped. A growing perturbation disturbs this balance between inward collapse and outward expansion. Heuristically, one sign of the perturbation may be pictured as causing the rarefaction wave to act too early or too strongly, halting the central collapse and allowing the matter to disperse. With the opposite sign, it acts too late or too weakly, allowing a trapped surface and subsequently a black hole to form. Fine-tuning to the threshold ensures that the self-similar balance is maintained. 

What is highly nontrivial is that, despite the seemingly delicate nature of this balance, calculations of the smooth spherically symmetric perturbation spectrum find only one physical growing mode \cite{Koike:1995jm,Maison:1995cc}. Its dynamical role is independently supported by direct evolutions of the Einstein--Euler PDEs \cite{Evans:1994pj,Neilsen:1998qc}, which approach GRHA after tuning one parameter in the spherical initial data. The GRHA solution is therefore a codimension-one intermediate attractor on the threshold between black hole formation and dispersal, and hence the Type II \textit{critical} solution of the system.

The limiting case $w=1$, corresponding to a stiff fluid, deserves a separate discussion for two reasons. First, the usual sonic point analysis degenerates because the sound speed equals the speed of light, causing the sound and null cones to coincide. Nevertheless, direct PDE evolutions recover a CSS stiff fluid critical solution whose central profile is the smooth continuation of the lower GRHA branch \cite{Neilsen:1998qc, Brady:2002iz}. Second, in spherical symmetry, a physical irrotational stiff fluid is locally equivalent to a massless scalar field wherever the scalar field gradient is timelike. This initially presents a puzzle: if the two matter models are equivalent, how can massless scalar field collapse possess a DSS critical solution while stiff fluid collapse possesses a CSS one?

This apparent discrepancy arises because the equivalence is only \textit{local}. In the scalar field representation of the stiff-fluid CSS solution, the formally associated fluid density becomes negative with a spacelike gradient at a finite value of the self-similar variable. The scalar field therefore no longer admits an interpretation as a \textit{physical} stiff fluid. If the scalar field continuation is retained, the resulting spacetime contains an apparent horizon and therefore does not lie at the threshold of black hole formation \cite{Christodoulou:1994hg, Brady:2002iz}. 

On the other hand, in stiff fluid evolutions, the unphysical exterior is instead modified so that the density remains non-negative. This modification affects the exterior of the central self-similar region and prevents the apparent horizon present in the scalar field continuation from forming, thereby allowing the same physical CSS interior to appear at the black hole threshold \cite{Brady:2002iz}. The two systems can therefore possess different critical solutions despite being locally equivalent.

Since we will later generalise this system to an arbitrary number of dimensions, it is important to note that the GRHA solution has also been numerically constructed from the CSS equations in $D=5,6$ and $7$, together with its dominant spherical perturbation eigenvalue and associated critical exponent, over the range $0.01\leq w\leq0.25$ \cite{Alvarez-Gaume:2008emf}. These calculations demonstrate that a regular CSS branch naturally identified as the higher dimensional continuation of GRHA persists beyond four dimensions. However, they do not provide a complete higher-dimensional classification of how its properties change with both $D$ and $w$.

\subsubsection*{GRHB and Beyond}

The higher general relativistic Hunter solutions have been studied much less systematically than GRHA. It is therefore not currently possible to construct a comparable table to Table \ref{tab:GRHAtrans} describing how their sonic point properties, global asymptotics and causal structures vary with $w$.

The clearest evidence for other members of the Hunter tower is for GRHB. Harada and Maeda explicitly constructed this solution at the four values $w=\{0.001,0.008,0.01,0.03\}$, identifying it by the presence of two zeroes in the dimensionless radial-velocity profile \cite{Harada:2001nh}. These constructions establish that GRHB exists at small $w$, as expected from the Newtonian limit, but do not demonstrate that it forms a single branch that can be continued smoothly through the entire interval $0<w<1$. 

There is broader evidence for the existence of higher members of the tower. Foglizzo and Henriksen extended the construction of globally analytic naked singularity solutions to values as large as $w=9/16$ \cite{Foglizzo1993}, for a number of different velocity profiles. At $w=1/3$, Koike, Hara and Adachi reported candidate solutions with three, five and seven velocity zeroes, corresponding in the present nomenclature to GRHC, GRHE and GRHG respectively \cite{Koike:1999eg}. These results support the existence of a larger oscillatory family, but neither trace individual members continuously in $w$, nor establish a complete sequence of the relativistic Hunter branches.

\begin{figure}[H]
    \centering
    \includegraphics[width=0.48\linewidth]{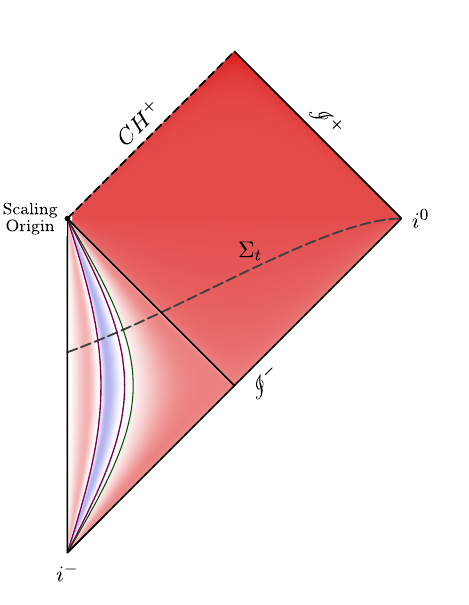}
    \caption{Conformal diagram for the quasi-static GRHB spacetime. Red denotes regions of collapse, while blue denotes regions of expansion. Increasing opacity indicates a higher rate of collapse/expansion. The green timelike curve indicates the sonic horizon, corresponding to the past sound cone of the central singularity. The purple curves indicate the manifolds where the fluid is instantaneously at rest.}
    \label{fig:GRHBconf}
\end{figure}

The physical interpretation of these solutions can be inferred from the number of zeroes in the radial-velocity profile. GRHB, for example, describes an inhomogeneous relativistic perfect fluid flow consisting of a collapsing central core, surrounded by an expanding intermediate region and then by a collapsing exterior. Self-similarity forces this alternating collapse--expansion structure to recur on arbitrarily small scales as the accumulation event is approached, culminating in a central curvature singularity. In the small-$w$ GRHB spacetime presented in Figure \ref{fig:GRHBconf}, this singularity is naked. The proposed higher Hunter solutions have the same qualitative interpretation, with each additional zero of the radial-velocity profile introducing another collapse--expansion boundary.

The behaviour of GRHA naturally raises the question of whether increasing $w$ affects the odd and even oscillation Hunter branches differently. Since the flow is collapsing near the regular centre, solutions with an odd number of radial-velocity zeroes, such as GRHA and GRHC, have an expanding exterior, whereas those with an even number, such as GRHB and GRHD, have a collapsing exterior. The tendency of the GRHA solution to become increasingly dispersive as $w$ increases might therefore suggest that the odd branches are more readily continued to large $w$ than the even branches. This is only a heuristic argument; a systematic construction of these solutions across a range of $w$ is needed to provide a definitive answer to this question. In Appendix \ref{app:GRHB} we construct the GRHB solutions for a range of small $w$ and provide some evidence that indeed the branch stops before $w=1$.

Although their global properties remain poorly understood, these solutions are interesting because they could act as higher-codimension intermediate attractors. For GRHB, the smooth spherically symmetric perturbation analysis at $w=0.001,0.008,0.01$ and $w=0.03$ found two physical growing modes \cite{Harada:2001nh}. GRHB is therefore a candidate codimension-two intermediate attractor. However, convergence to this solution in a full PDE evolution after independently fine-tuning two parameters in the initial data has not yet been demonstrated.

Given the increasing number of collapse--expansion boundaries, it is tempting to picture these increasingly intricate profiles as progressively more delicate balances between collapse and pressure-driven expansion. In the Newtonian theory, the spherically symmetric CSS-breaking perturbations support precisely such a hierarchy \cite{Maeda:2001jh}, with the number of physical growing modes matching the number of zeroes of the radial fluid velocity. It is consequently conjectured that the higher relativistic Hunter solutions also possess progressively more growing modes and hence act as intermediate attractors of higher codimension. However, this correspondence has not been established beyond GRHB.

\subsection{Stability Beyond the Smooth Spherical Sector}

Throughout this section, we have been careful to always say that the number of relevant CSS-breaking perturbation modes is given within the assumption that the perturbations are \textit{smooth} and \textit{spherically symmetric}. Relaxing either of these restrictions introduces additional instabilities that depend on the equation of state parameter. These do not alter the construction of the CSS branches themselves, but they do qualify their interpretation as attractors or critical solutions within a larger space of initial data. The following qualifications are included for completeness, but throughout the rest of this and the follow-up papers, unless otherwise stated, we restrict our attention to smooth, spherically symmetric perturbations. \\

\subsubsection*{Non-Spherical Perturbations}

Gundlach studied the linear stability of the spherical GRHA critical solution against infinitesimal nonspherical perturbations \cite{Gundlach:1999cw}. He decomposed these perturbations into spherical harmonics labelled by $l$ and $m$, and into axial and polar parity sectors. After removing gauge modes, and restricting to smooth perturbations to exclude the weak modes coming from non-smooth behaviour at the light cone or sound cone, he found that the physical mode spectrum depends on the equation of state parameter:
\begin{itemize}
    \item For $0<w<1/9$, there is one additional growing, threefold degenerate eigenmode in the axial $l=1$ sector. No other nonspherical growing modes were found. Over this range, GRHA therefore has one spherical and three nonspherical growing directions, and hence is not a generic codimension-one threshold attractor in the full nonspherical phase space.
    \item For $1/9<w\lesssim0.49$, all physical nonspherical modes decay. Therefore, GRHA retains only its single spherical growing mode and remains a codimension-one critical solution against sufficiently small nonspherical perturbations.
    \item For $w\gtrsim 0.49$, a fivefold degenerate polar $l=2$ mode becomes unstable, so GRHA again ceases to be a generic codimension-one threshold attractor. Evidence was also found for a growing axial $l=2$ mode over $0.58\lesssim w\lesssim0.87$, but the numerical evidence for this mode was less conclusive. Gundlach explicitly states that further growing nonspherical modes over this range cannot be ruled out.
\end{itemize}

The axial $l=1$ mode is particularly simple. Its gauge-invariant fluid velocity perturbation evolves autonomously according to a first-order transport equation along the background fluid flow. There is also no independent radiative gravitational degree of freedom in the axial dipole sector, and so the associated metric perturbation follows simply by quadrature. The mode equation can therefore be solved analytically by the method of characteristics. 

Furthermore, although the radial eigenfunctions of these perturbations depend on the full, numerically constructed background, their Lyapunov exponents depend only on particular leading coefficients in its regular expansion at the centre. Although the full central expansion depends on the shooting parameter, the coefficients entering the axial eigenvalue computation are fixed entirely by regularity and CSS independently of that parameter. The $l=1$ axial mode consequently has the Lyapunov exponent
\begin{equation}
    k_{1}=\frac{1-9w}{3(1+w)}\,.
\end{equation}
Its independence of the shooting parameter crucially means that this result applies to \textit{any} regular-centre CSS perfect fluid solution, rather than only to GRHA. In particular, this means that GRLP is also unstable to infinitesimal rotational perturbations throughout the small-$w$ range for which it was found to be a spherical attractor. Its proposed genericity, including the generic formation of its naked singularity for $w\lesssim0.0105$, must consequently be understood as a statement restricted to spherical symmetry.

When $1/9<w\lesssim0.49$, the axial $l=1$ mode decays and does not supply an additional instability. Nevertheless, Gundlach argued that this mode would still control the angular momentum of a slightly rotating near-critical black hole. Let $\gamma$ represent the length scaling exponent and let $p$ parametrise a one-parameter family of initial data crossing the black hole threshold at $p=p_{*}$. Along a family with fixed, sufficiently small rotation, Gundlach predicted the spin of the black hole to obey a scaling law
\begin{equation}
    J_{\text{BH}}\propto\abs{p-p_{*}}^{\mu}\,, \qquad \mu=(2-k_{1})\gamma\,.
\end{equation}

Gundlach and Baumgarte later extended this infinitesimal rotation result to two-parameter families of rotating initial data, parametrised by an overall strength $p$ and a rotational amplitude $q$. They then tested the resulting scaling laws using fully relativistic axisymmetric PDE evolutions. They found that the rotation provides an effective centrifugal barrier to collapse, so that a larger value of $p$ is required to reach the black hole threshold as $\abs{q}$ increases. The critical value therefore becomes a function of the rotation, $p_{*}(q)>p_{*}(0)$. Hence whereas the threshold is a single point in the one-parameter family of initial data, it forms a curve in the two-dimensional $(p,q)$ parameter space. After accounting for this displacement of the threshold, their simulations of a radiation fluid with $w=1/3$ verified both the mass and angular momentum scaling laws \cite{Baumgarte:2016xjw,Gundlach:2016jzm}. Remarkably, the two-parameter model remained qualitatively accurate even for configurations with moderately rotating initial data.

For softer equations of state, however, with $0<w<1/9$, the story is different as the axial mode itself now also grows meaning that GRHA will no longer be the asymptotic prediction after fine-tuning one-parameter families. The competition between the spherical and rotational growing modes is expected to produce non-trivial universal scaling functions, like thermodynamic critical points with two relevant variables \cite{Gundlach:2017tqq}. However, in practice, the axial mode grows so slowly compared to the spherical one that it is extremely difficult to see deviations from the spherical scaling laws without more fine-tuning than they were able to achieve. 


\subsubsection*{The Kink Instability}

The kink instability concerns a class of perturbations that lies outside the space of smooth CSS-breaking perturbations considered so far. In this case, a weak discontinuity is introduced at the sonic surface, such that the density and other fluid variables remain continuous, but the radial density gradient has different one-sided limits across it. The initial perturbation added to the smooth background therefore contains a ``corner'', or \textit{kink}, in the density profile. One then asks whether this initially finite gradient discontinuity is damped or amplified by the subsequent evolution.

Crucially, the kink should not be regarded as a perturbation that has been shown to develop from the smooth CSS-breaking perturbations considered above. In ordinary shock formation from smooth initial data, initially finite gradients steepen until they become unbounded, at which point the classical solution breaks down. The evolution may then be continued as an admissible weak solution in which the fluid variables themselves have finite jumps across a shock surface that satisfy the appropriate conservation and entropy conditions. The kink problem instead \textit{begins} with a loss of $C^{1}$ regularity already present in the initial perturbation. Consequently, although the unbounded growth of this kink may signal the onset of shock formation, the mechanism is physically distinct from shock formation out of smooth data. Neither the spontaneous generation of the initial kink, nor the construction of the subsequent discontinuous shock solution is provided by the kink analyses discussed here \footnote{In fact, within the Newtonian system, Wang and Wu explicitly emphasise that weak discontinuities do not arise spontaneously \cite{Wang:2005pna}. They must be seeded by a non-smooth feature of the initial or boundary data.}.

This type of perturbation was first investigated for the Newtonian self-similar isothermal  collapse by Ori and Piran \cite{Ori:1988}, and later generalised to the relativistic perfect fluid by Harada \cite{Harada:2001hk}. Ori and Piran found that the fate of the kink depends on the local manner in which the background solution crosses the sonic point. For collapsing solutions, a nodal crossing along the primary direction is kink-unstable, whereas a crossing along the secondary direction is kink-stable. Harada obtained the same qualitative criterion in general relativity and additionally found that a degenerate node is nonlinearly kink-unstable, while a transonic saddle crossing is stable. Applied to the solutions that we have discussed in Section \ref{sec:2.3}, this means that the GRLP becomes kink-unstable when its sonic point crossing changes at $w\simeq0.036$, while GRHA becomes kink-unstable at the transition when $w\simeq0.89$.

Harada compared this predicted instability with numerical PDE evolutions that appeared to contradict it, since they continued to recover GRHA as the codimension-one critical solution at values of $w$ above this transition \cite{Neilsen:1998qc}. For the kink instability to affect an evolution beginning from smooth continuum data, however, a kink component must first be seeded, and Harada did not identify how this would occur. Instead, he gave several reasons why an already-present kink component might remain unobserved. Later reviews therefore noted that there is not necessarily a conflict. The kink belongs to a non-smooth perturbation class and does not appear to influence collapse evolutions beginning from smooth initial data \cite{Gundlach:2007gc,Gundlach:2025yje}. 

The physical significance of this instability must consequently be stated with care, as it depends on the class of admissible perturbations. If one allows continuous, piecewise-smooth perturbations containing a density-gradient discontinuity at the sonic surface, then kink stability provides a genuine necessary condition for stability in that enlarged function space. However, if one restricts the allowed data to be at least $C^{1}$ smooth or analytic, then the kink mode is not an admissible perturbation, and its growth does not by itself establish instability within that restricted space. For this reason, the kink mode is not included in the mode count in Table \ref{tab:Analyticsols}. Nevertheless, the result demonstrates that these solutions can be sensitive to arbitrarily small departures from differentiability and may be unstable in weaker function spaces than those usually used in smooth critical collapse problems.

\vspace{1em}
All of our considerations were about the classical theory; of course, quantum effects can also affect the picture of critical collapse. As we are focused on the classical case we do not comment on this further. For the interested reader, some references in this direction are \cite{Strominger:1993tt,Peleg:1996ce,Ayal:1997ab,Brady:1998fh,Kreienbuehl:2011rv,Benitez:2020szx,Benitez:2021zjs,Berczi:2021hdh,Zahn:2025tnh,Tomasevic:2025clf,Tomasevic:2025kqy,Wu:2026twk}.
\vspace{1em}

Having reviewed both the known CSS branches and the perturbations, we can now identify a clear gap in the
literature. Although the GRHA critical solution has been studied extensively, its complete global profile and smooth, spherically symmetric perturbation spectrum are known only through numerical integration. In particular, no controlled analytic expansion is currently available for studying their dependence on $w$ and $D$. This limitation is especially important in higher dimensions, where the behaviour of the solution remains poorly understood. Previous higher-dimensional investigations have constructed the solution and calculated its critical exponent numerically only for a small number of dimensions and over a restricted range of $w$ \cite{Alvarez-Gaume:2008emf}. They therefore establish that the critical solution persists beyond four dimensions, but do not provide a systematic analytic account of how its profile, sonic point crossing and shooting parameter change with $D$.

The remainder of this paper begins to address both aspects of this problem, concentrating on the dimensional dependence of the background critical solution. We first formulate the CSS Einstein--Euler system and its regular-centre boundary conditions in $D$ dimensions, before analysing explicitly the local structure of the sonic point and the associated conditions for analytic crossing. We then use numerical shooting to construct the GRHA critical solution as both $w$ and $D$ are varied. As $D$ is increased, however, this numerical construction becomes progressively more difficult, limiting the information that can be extracted by shooting alone. To supplement it, we also developed an alternative method based on a systematic expansion about the regular centre which allows the shooting parameter to be determined semi-analytically, without first obtaining the complete CSS solution by numerical integration of the ODEs. This alternative method (which works in any dimension) goes beyond the scope of this series of papers; we will describe it elsewhere. We focus instead on using (the inverse of) large-$D$ as an expansion parameter.

This setup and these results supply the analytic guidance and numerical evidence needed for the subsequent papers in this series, in which the large-$D$ limit is used as a controlled perturbative expansion. There, asymptotic methods are used to construct the critical solution analytically and to study its CSS-breaking perturbations, allowing the critical exponent to be determined within the same expansion. This programme therefore aims to provide the first controlled analytic expansion of the GRHA critical solution and its critical exponent.

\newpage
\section{Setup}\label{sec:3}

In this section, we derive the differential equations governing CSS solutions of the Einstein-Euler system in $D$ spacetime dimensions. Several equivalent formulations of this system appear in the literature, but we follow the notation and reduction of \cite{Alvarez-Gaume:2008emf} closely, as its comoving formulation allows the conservation equations to be integrated explicitly, while the subsequent change of variables yields an autonomous system suitable for phase-space analysis and systematic analytic treatment. This formulation belongs to the standard comoving approach to self-similar perfect-fluid spacetimes \cite{Carr_2000}.

After deriving the reduced system, we impose the boundary conditions appropriate to a regular spherical centre and fix the residual gauge freedom. This identifies a one-parameter family of locally regular CSS solutions, from which the globally admissible solutions can then be selected.

Finally, we give a geometric interpretation for the reduced variables, relating them to the motion of the fluid and the compactness of the spacetime. We then sketch the causal structure of the four-dimensional GRHA spacetime.

\subsection{Spherically Symmetric Perfect-Fluid Equations} \label{sec:3.1}

In this subsection, we describe the geometric and matter setup in more detail and write the corresponding field equations. We consider a spherically symmetric spacetime in $D$ dimensions with the diagonal metric ansatz
\begin{equation}
    \dd{s^{2}} = -\alpha(t,r)^{2}\,\dd{t^{2}} + a(t,r)^{2}\,\dd{r^{2}} + R(t,r)^{2}\,\dd{\Omega_{D-2}^{2}}\, .
\end{equation}
Here $\alpha$ is the lapse function, $a$ is the radial metric function, $R$ is the areal radius, and $\dd{\Omega_{D-2}^{2}}$ is the line element on the unit $(D-2)$-sphere. 

Coupled to this geometry is a perfect fluid with stress-energy tensor 
\begin{equation}
    T_{\mu\nu}= \left(\rho(t,r)+p(t,r)\right)u_{\mu} u_{\nu}+ p(t,r)g_{\mu\nu}\,,
\end{equation}
where $\rho$ and $p$ are the fluid energy density and pressure, respectively, and $u^{\mu}$ is the future-directed unit timelike fluid velocity, satisfying
\begin{equation}
    g_{\mu\nu}u^{\mu}u^{\nu}=-1\,.
\end{equation}

We choose coordinates that are comoving with the fluid \footnote{Comoving coordinates make the matter fluid shells explicit and substantially simplify the conservation equations. Other formulations have complementary advantages \cite{Carr_2000}, but we find the comoving reduction to be particularly convenient for the treatment in this series of papers.}. This corresponds to requiring the radial coordinate to be constant along each fluid worldline
\begin{equation}
    u^{\mu}\partial_{\mu}r=0 \implies u^{r}=0\,.
\end{equation}
Consequently, $r$ acts as a Lagrangian label for the fluid shells. With our choice of metric, spherical symmetry, and the normalisation of the velocity, this implies 
\begin{equation}
    u^{\mu} = \left(\frac{1}{\alpha},0,\ldots,0\right)^{T}\,.
\end{equation}

The diagonal comoving gauge does not fix the coordinates completely. There are still the residual transformations
\begin{equation}
    t \mapsto \bar{t}(t)\,, \qquad r \mapsto \bar{r}(r)\,,
    \label{eqn:residgauge1}
\end{equation}
which correspond to a reparametrisation of the time coordinate and a relabelling of the comoving fluid shells respectively. We will later see this residual freedom reappear as integration constants in the CSS-reduced conservation equations.

The Einstein field equations do not determine the relation between the two matter variables $\rho$ and $p$. A constitutive relation, or equation of state, is therefore required to close the system.

Since we will be imposing continuous self-similarity on the spacetime, consistency of the Einstein equations requires the matter variables to also transform in a compatible way under the same homothety. For a homothetic perfect fluid obeying a barotropic equation of state of the form $p=p(\rho)$, the equation of state must be linear \cite{Cahill:1970ew}
\begin{equation}
    p = w \rho\,,
\end{equation}
where $w$ is a constant equation of state parameter. Throughout this paper, we assume
\begin{equation}
    0<w<1\,.
\end{equation}
Together with $\rho\geq0$, this range ensures that the standard null, weak, dominant and strong energy conditions are all satisfied. The limiting cases, $w=0$ and $w=1$, corresponding respectively to pressureless dust and a stiff fluid, are excluded from the present analysis, except when they are considered explicitly as limiting cases. This also ensures that there is always a positive, subluminal adiabatic sound speed
\begin{equation}
    c_{s}^{2}=\frac{\dd{p}}{\dd{\rho}}=w\,,
    \label{eqn:soundspeed}
\end{equation}
which will be at the centre of much of the analysis in this system.

With this setup, the Einstein field equations 
\begin{equation}
    G_{\mu\nu}=T_{\mu\nu}\,,
\end{equation}
may be evaluated most conveniently in the orthonormal frame adapted to the comoving coordinates, whose temporal and radial coframe one-forms are
\begin{equation}
    e^{\hat{0}}=\alpha \dd{t}\,, \qquad e^{\hat{1}}=a \dd{r}\,.
\end{equation}
In this frame, the fluid components required below are simply
\begin{equation}
    T_{\hat{0}\hat{0}}=\rho\,, \qquad T_{\hat{1}\hat{1}}=p\,, \qquad T_{\hat{0}\hat{1}}=0\,.
\end{equation}
The $\hat{0}\hat{0}$, $\hat{1}\hat{1}$, and $\hat{0}\hat{1}$ components of the field equations are
\begin{equation}
    \begin{aligned}
        \frac{D-2}{a\,R}\left(-\partial_{r}\left(\frac{\partial_{r}R}{a}\right)+\frac{(\partial_{t}a)(\partial_{t}R)}{\alpha^{2}}\right)+\frac{(D-2)(D-3)}{2R^{2}}\left(1+\left(\frac{\partial_{t}R}{\alpha}\right)^{2}-\left(\frac{\partial_{r}R}{a}\right)^{2}\right) &= \rho\\
        -\frac{D-2}{\alpha\,R}\left(\partial_{t}\left(\frac{\partial_{t}R}{\alpha}\right)-\frac{(\partial_{r}\alpha)(\partial_{r}R)}{a^{2}}\right)-\frac{(D-2)(D-3)}{2R^{2}}\left(1+\left(\frac{\partial_{t}R}{\alpha}\right)^{2}-\left(\frac{\partial_{r}R}{a}\right)^{2}\right) &= p\\
        -\frac{D-2}{a\,R}\left(\partial_{r}\left(\frac{\partial_{t}R}{\alpha}\right)-\frac{(\partial_{t}a)(\partial_{r}R)}{\alpha a}\right)&=0
    \end{aligned}
    \label{eqn:EFEs1}
\end{equation}

Rather than writing the single (but complicated) independent angular Einstein equation explicitly, we instead supplement these equations with the two nontrivial projections of the stress-energy conservation 
\begin{equation}
    \nabla_{\mu}T^{\mu\nu}=0\,.
\end{equation}
In the diagonal comoving gauge, these are simply
\begin{equation}
    \begin{aligned}
        \frac{\partial_{t}a}{a} &= -\frac{\partial_{t}\rho}{\rho+p} -(D-2) \frac{\partial_{t}R}{R} \\
        \frac{\partial_{r}\alpha}{\alpha} &= -\frac{\partial_{r}p}{\rho+p}\,.  
    \end{aligned}
    \label{eqn:conservationeqns}
\end{equation}
Together with the equation of state and equations
\eqref{eqn:EFEs1}, they form a closed, but redundant, representation of the Einstein--Euler system \footnote{Although six relations are displayed for the five functions $\alpha$, $a$, $R$, $\rho$, and $p$, only five are actually independent due to the Bianchi identities.}.

However, the equations can be written in a neater and more physically transparent manner by noticing that the combination 
\begin{equation}
    1+\left(\frac{\partial_{t}R}{\alpha}\right)^{2}-\left(\frac{\partial_{r}R}{a}\right)^{2}
\end{equation}
repeatedly appears in the field equations \eqref{eqn:EFEs1}. This motivates the introduction of the generalised Misner--Sharp mass $m(t,r)$, defined by 
\begin{equation}
    1-\frac{2m}{R^{D-3}}=g^{\mu\nu}\partial_{\mu}R\partial_{\nu}R\,,
\end{equation}
which, for the metric considered here, is equivalently
\begin{equation}
    2m = R^{D-3}\left[1+\left(\frac{\partial_{t} R}{\alpha}\right)^{2}-\left(\frac{\partial_{r} R}{a}\right)^{2}\right]\,.
\end{equation}
This quantity provides a quasi-local measure of the gravitating energy enclosed by a sphere of areal radius $R(t,r)$. It is proportional to the standard generalised Misner--Sharp quasi-local energy, which in our units is
\begin{equation}
    E_{\text{MS}}=(D-2)\Omega_{D-2} m\,,
    \label{eqn:quasilocalen}
\end{equation}
where $\Omega_{D-2}$ is the area of the unit $(D-2)$-sphere. In four spacetime dimensions, $E_{\text{MS}}$ agrees with the Hawking mass when evaluated in spherical symmetry.

Using the following linear combinations of the orthonormal-frame Einstein field equations
\begin{equation}
    \begin{aligned}
         G_{\hat{0}\hat{0}}-\frac{a(\partial_{t}R)}{\alpha(\partial_{r}R)}G_{\hat{0}\hat{1}} &= T_{\hat{0}\hat{0}}-\frac{a(\partial_{t}R)}{\alpha(\partial_{r}R)}T_{\hat{0}\hat{1}}\\
          G_{\hat{1}\hat{1}}-\frac{\alpha(\partial_{r}R)}{a(\partial_{t}R)}G_{\hat{0}\hat{1}} &= T_{\hat{1}\hat{1}}-\frac{\alpha(\partial_{r}R)}{a(\partial_{t}R)}T_{\hat{0}\hat{1}}\,,
    \end{aligned}
\end{equation}
and recognising total derivatives yields the following set of equations
\begin{align}
    2m &= R^{\frac{1-\ve}{\ve}}\left[1+\left(\frac{\partial_{t} R}{\alpha}\right)^{2}-\left(\frac{\partial_{r} R}{a}\right)^{2}\right] \tag{\text{I}}\label{eqn:mass-definition}\\
    \partial_{r} m &= \ve \rho\,(\partial_{r} R)R^{\frac{1}{\ve}} \tag{\text{II}}\label{eqn:mass-radial}\\
    \partial_{t} m &= -\ve p\,(\partial_{t} R)R^{\frac{1}{\ve}} \tag{\text{III}}\label{eqn:mass-temporal}\\
    \ve\frac{\partial_{t} a}{a} &= -\ve\frac{\partial_{t}\rho}{\rho+p}-\frac{\partial_{t} R}{R} \tag{\text{IV}}\label{eqn:conservation-temporal}\\
    \frac{\partial_{r}\alpha}{\alpha} &= -\frac{\partial_{r} p}{\rho+p} \,,\tag{\text{V}}\label{eqn:conservation-radial}
\end{align}
where for convenience we have defined 
\begin{equation}
    \ve \equiv \frac{1}{D-2}\,.
\end{equation}
The first equation, \eqref{eqn:mass-definition}, is simply the definition of the mass function, equations \eqref{eqn:mass-radial} and \eqref{eqn:mass-temporal} follow from the linear combinations of the EFEs above and \eqref{eqn:conservation-temporal} and \eqref{eqn:conservation-radial} are the fluid conservation equations.

In this form, the physical content of each equation is particularly transparent. Equation \eqref{eqn:mass-radial} determines how the enclosed mass varies between neighbouring comoving shells. Wherever $\partial_{r}R\neq0$, $m$ may be locally regarded as a function of $R$ at fixed $t$, giving
\begin{equation}
    \left.\frac{\partial m}{\partial R}\right\rvert_{t} =\frac{\partial_{r}m}{\partial_{r}R}=\ve\rho R^{\frac{1}{\ve}}\,.
\end{equation}
Since $\rho\geq0$, $\ve>0$ and $R\geq0$, the enclosed mass is a non-decreasing function of increasing areal radius, $\partial_{R}m\geq0$.

Equation \eqref{eqn:mass-temporal} is the relativistic pressure--work relation. During expansion, when $\partial_{t}R>0$, the positive pressure decreases the mass contained within a comoving shell, whereas during collapse, when $\partial_{t}R<0$, compression increases it.

Equation \eqref{eqn:conservation-temporal} describes energy conservation along the fluid flow, while \eqref{eqn:conservation-radial} is the radial Euler equation that relates the pressure gradient to the fluid acceleration.

Finally, the first equation, \eqref{eqn:mass-definition} determines the compactness of the spacetime and the trapping structure. In spherical symmetry, a marginally trapped surface occurs when the gradient of the areal radius $R$ becomes null
\begin{equation}
    g^{\mu\nu}\partial_{\mu}R\partial_{\nu}R=0 \quad \Longleftrightarrow \quad 2m = R^{\frac{1-\ve}{\ve}}\,.
\end{equation}

\subsection{Continuous Self-Similarity} \label{sec:3.2}

Recall the discussion of continuous self-similarity from the previous section. We will use it to find the scalings of the various quantities of interest along the scaling direction. In more detail, let $X$ denote a tensor field with a fixed tensor type and index placement. We say that $X$ inherits the homothety with homothetic weight $\hw{X}$ if \footnote{Note that indices have been suppressed in this equation for clarity as the tensors on both sides are the same type. However, the weight of a given tensor \textit{depends} on the index placement.}
\begin{equation}
    \left(\mathcal{L}_{\xi}X\right) =\hw{X} X\,.
    \label{eqn:homogen}
\end{equation}
This homothetic weight is a constant associated with the specific tensor, including its particular index placement. For scalar quantities, it can be inferred directly from the length dimension. For tensors, however, raising or lowering an index changes the weight because the metric itself carries a weight of 2. The relevant homothetic weights for this problem are \footnote{Strictly speaking, the lapse $\alpha$ and radial metric function $a$ are coordinate coefficient functions rather than invariant scalar fields as this scaling weight below suggests. However, after gauge fixing to the homothetic coordinates that we use below, these functions will naturally be independent of the scaling coordinate. Accordingly, we assign both of these functions zero scaling weight with the understanding that these assignments are valid in this particular gauge.}
\begin{equation}
    \begin{aligned}
      \hw{g_{\mu\nu}} &= +2,        & \hw{\rho} &= -2,\\
      \hw{g^{\mu\nu}} &= -2,        & \hw{p} &= -2,\\
      \hw{G_{\mu\nu}} &= 0,         & \hw{m} &= D-3,\\
      \hw{T_{\mu\nu}} &= 0,         & \hw{R} &= +1,\\
      \hw{u_{\mu}} &= +1,           & \hw{\alpha} &= 0,\\
      \hw{u^{\mu}} &= -1,           & \hw{a} &= 0.
    \end{aligned}
    \label{eqn:scalingweights}
\end{equation}

After spherical symmetry has been imposed, the HVF contains components only in the $t$ and $r$ directions,
\begin{equation}
    \xi=\xi^{t}(t,r)\frac{\partial}{\partial t}+\xi^{r}(t,r)\frac{\partial}{\partial r}\,.
\end{equation}
Compatibility of the homothety with the comoving fluid flow and the metric implies
\begin{equation}
    \xi^{t}=\xi^{t}(t)\,,\qquad \xi^{r}=\xi^{r}(r)\,.
\end{equation}
We may then use the remaining gauge transformations \eqref{eqn:residgauge1} to adapt the coordinates directly to the homothety. Explicitly this corresponds to taking
\begin{equation}
    \bar{t}\propto \exp\left(\int^{t}\frac{1}{\xi^{t}(\hat{t})}\dd{\hat{t}}\right)\,,\qquad \bar{r}\propto \exp\left(\int^{r}\frac{1}{\xi^{r}(\hat{r})}\dd{\hat{r}}\right)\,.
\end{equation}
With this gauge choice, the homothetic vector takes the canonical form
\begin{equation}
    \xi = \bar{t}\frac{\partial}{\partial \bar{t}}+\bar{r}\frac{\partial}{\partial \bar{r}}\,.
\end{equation}
Note that this still has not fully fixed the gauge. The canonical form of $\xi$ is preserved by the constant rescalings
\begin{equation}
    \bar{t}\mapsto \frac{1}{c_{\alpha}} \bar{t}\,,\qquad \bar{r}\mapsto \frac{1}{c_{a}} \bar{r}\,,
    \label{eqn:residgauge2}
\end{equation}
that would simply rescale the metric functions 
\begin{equation}
    \alpha \mapsto c_{\alpha} \alpha \,, \qquad a\mapsto c_{a} a\,.
\end{equation}
We will see this freedom appear explicitly in the integrated conservation equations shortly.

We now introduce two new coordinates that are adapted to the invariant and scaling directions of the homothetic flow, respectively:
\begin{equation}
    x \equiv \log\left(\frac{\bar{r}}{-\bar{t}}\right)\,,\qquad \tau\equiv -\log\left(\frac{-\bar{t}}{\bar{t}_{0}}\right)\,,
\end{equation}
where $\bar{t}_{0}>0$ is an arbitrary reference scale introduced to make the logarithm dimensionless. The minus sign inside the logarithm is chosen to ensure that the variable is real inside the collapsing region, $\bar{t}<0$. These new coordinates are adapted to the homothety because
\begin{equation}
    \mathcal{L}_{\xi}x=0\,,\qquad \mathcal{L}_{\xi}\tau=-1
\end{equation}
and
\begin{equation}
    \xi = -\frac{\partial}{\partial \tau}\,.
    \label{eqn:homoell}
\end{equation}
Therefore, the similarity coordinate $x$ is constant along the integral curves of $\xi$ and labels each of the different scaling rays, whereas $\tau$ parametrises displacement along each curve in the direction of decreasing length scale. In particular, the small-scale limit $\bar t\to0^{-}$ corresponds to $\tau\to+\infty$. 

Any scalar field of zero homothetic weight that inherits the homothety satisfies
\begin{equation}
    \mathcal{L}_{\xi}X = -\partial_{\tau} X=0\,.
\end{equation}
Consequently, it is independent of $\tau$, and is a function only of the similarity coordinate $x$. More generally, the explicit scaling dependence of a scalar field $X$ of homothetic weight $\hw{X}$ may be factored out by writing
\begin{equation}
    X(\bar{t},\bar{r}) =\bar{r}^{\hw{X}}\widetilde{X}(x)\,,
\end{equation}
where $\widetilde{X}$ is a dimensionless function independent of the scaling coordinate $\tau$. 

In particular, we introduce the following dimensionless CSS functions:
\begin{equation}
    \begin{aligned}
        \rho = \bar{r}^{-2}\eta(x)\,, &\qquad  m = \bar{r}^{D-3} M(x),\qquad  R = \bar{r}S(x)\,,\\
        &\,\,\,\,\,\alpha=\alpha(x)\,, \qquad a=a(x)\,,
    \end{aligned}
    \label{eqn:CSSvardefs}
\end{equation}
where with the equation of state, the pressure is identified simply by
\begin{equation}
    p(\bar{t},\bar{r}) = w \bar{r}^{-2}\eta(x)\,.
\end{equation}

Substituting these expressions into \eqref{eqn:mass-definition}--\eqref{eqn:conservation-radial} and changing coordinates, the original partial differential system reduces to the following system of equations only in $x$
\begin{align}
  2M  &= S^{\frac{1-\ve}{\ve}}\left(1 + \frac{e^{2x}}{\alpha^{2}}(S')^{2} - \frac{1}{a^{2}}(S+S')^{2}  \right), \csstag{I} \label{eqn:css-constraint1} \\
  \ve M' &= \frac{w}{1+w}\left(\ve^{2} S^{\frac{1+\ve}{\ve}}\eta-(1-\ve)M\right), \csstag{II}\label{eqn:css-massvar} \\
  \ve^{2} S' &= \frac{1}{(1+w)S^{1/\ve}\eta}\left((1-\ve)M - \ve^{2} S^{\frac{1+\ve}{\ve}}\eta\right), \csstag{III} \label{eqn:css-radialvar} \\
  \frac{a'}{a} &= -\frac{1}{\ve}\frac{S'}{S} -\frac{1}{1+w}\frac{\eta'}{\eta},\csstag{IV}\label{eqn:css-conservationtemp} \\
  \frac{\alpha'}{\alpha} &= \frac{w}{1+w}\frac{2\eta-\eta'}{\eta}\,, \csstag{V} \label{eqn:css-conservationrad}
\end{align}
where the prime denotes differentiation with respect to $x$.

This is the mechanism by which CSS reduces a system of partial differential equations to a system of ordinary differential equations. Once the dimensionless scalar fields are known as functions of $x$ on any hypersurface of constant $\tau$, their values are fixed on every other such hypersurface. The original dimensionful fields may then be reconstructed using their prescribed homothetic weights. The continuously self-similar problem therefore reduces to a one-dimensional problem in the similarity coordinate $x$.

The equations above are not yet in the most convenient form for analysing the system. In the next subsection, we introduce a new set of variables and derive the autonomous dynamical system that will be used throughout the remainder of this paper.

\subsection{Reduction to an Autonomous Dynamical System}\label{sec:3.3}

In this subsection, we follow the direct algebraic route from these CSS equations to an autonomous dynamical system. The geometric interpretation of the resulting variables and the structure of the spacetime will be discussed separately in subsection \ref{sec:3.5}.

The first step is to directly integrate the CSS conservation equations, equations \eqref{eqn:css-conservationtemp} and \eqref{eqn:css-conservationrad} giving
\begin{equation}
    \begin{aligned}
        a &= c_{a} S^{-\frac{1}{\ve}}\eta^{-\frac{1}{1+w}} \\
        \alpha &= c_{\alpha} e^{\frac{2 w x}{1+w}}
    \eta^{-\frac{w}{1+w}}\,.
    \end{aligned}
    \label{eqn:conservationint}
\end{equation}
We identify the integration constants $c_{\alpha}$ and $c_{a}$ as the constants associated with the residual gauge transformation \eqref{eqn:residgauge2}. They are therefore not physical parameters to be determined by boundary conditions and may instead be fixed by convenient gauge choices. We postpone this choice until discussing particular solutions.

Next, we recognise the common factor appearing in equations \eqref{eqn:css-massvar} and \eqref{eqn:css-radialvar} and define
\begin{equation}
  y \equiv \frac{1-\ve}{\ve^{2}}\,
      \frac{M}{S^{\frac{1+\ve}{\ve}}\eta}\,.
      \label{eqn:defy}
\end{equation}
The second variable that we introduce characterises the motion of the constant-$x$ similarity hypersurfaces relative to the comoving fluid. The proper-time and proper-length increments of a local comoving observer are
\begin{equation}
    \dd{\tau_{p}}= \alpha \dd{\bar{t}}\,,\qquad \dd{l}_{p}= a \dd{\bar{r}}\,.
    \label{eqn:propercoords}
\end{equation} 

Along a curve of constant $x$
\begin{equation}
    0=\dd{x}=\frac{\dd{\bar{r}}}{\bar{r}}-\frac{\dd{\bar{t}}}{\bar{t}}\,.
\end{equation}
Hence, the radial velocity of the constant-$x$ similarity surfaces as seen by a fluid observer is therefore
\begin{equation}
    \begin{aligned}
        V_{x} \equiv \left.\left(\frac{\diff{l_{p}}}{\diff{\tau_{p}}}\right)\right\rvert_{x=\text{const}} =\frac{a}{\alpha}\left.\left(\frac{\partial\bar{r}}{\partial\bar{t}}\right)\right\rvert_{x}= -\frac{a}{\alpha}e^{x}\,.
    \end{aligned}
    \label{eqn:Vxdef}
\end{equation}
When $V_{x}^{2}<1$, the constant-$x$ hypersurface is timelike and hence can be interpreted as the worldline of a self-similar observer. At $V_{x}^{2}=1$, the hypersurface is null, while for $V_{x}^{2}>1$, it is spacelike and therefore cannot correspond to a physical observer.

Using these two new variables, equations \eqref{eqn:css-constraint1}--\eqref{eqn:css-radialvar} become
\begin{align}
    (1+w)^{2}\frac{a^{2}}{S^{2}}\left(\frac{2M}{S^{\frac{1-\ve}{\ve}}}-1\right) &= V_x^{2}\left(y-1\right)^{2}-\left(y+w\right)^{2} \label{eqn:css-contraint2} \\
    \ve\frac{M'}{M} &= \frac{(1-\ve)w}{1+w}\left(\frac{1}{y}-1\right) \label{eqn:css-massvar2} \\
  \frac{S'}{S} &= \frac{y-1}{1+w}\,. \label{eqn:css-radvar2}
\end{align}
The first equation \eqref{eqn:css-contraint2} is an algebraic constraint equation, while the remaining two are dynamical. Hence, away from singular points, the constrained system has two local differential degrees of freedom. The possible existence of singular points, however, means that the usual local uniqueness theorems do not apply. Depending on the nature of these singular points and the regularity imposed through them, the admissible solutions may permit additional continuation parameters through them. This will be discussed in detail in Section \ref{sec:4}.

To obtain a closed, autonomous differential system, we differentiate the algebraic constraint and use the remaining equations to simplify the result. This gives us the logarithmic derivative of the self-similar density
\begin{equation}
  \ve\frac{\eta'}{\eta}= \frac{1}{w-V_x^{2}}\left(2w\ve+ V_{x}^{2}(y-1) -(1+w)^{2}\ve^{2} c_{a}^{2}S^{-\frac{2}{\ve}}\eta^{-\frac{1-w}{1+w}}\right)\,.
  \label{eqn:css-densvar}
\end{equation}
This differentiation introduces an additional formal degree of freedom, so the constraint must still be imposed at a value of $x$ to exclude the spurious solutions.

The remaining non-integer powers may be absorbed into the non-negative variable
\begin{equation}
    T(x)\equiv \frac{c_{a}}{c_{\alpha}}S^{-\frac{2}{\ve}}\eta^{-\frac{1-w}{1+w}}=\frac{c_{\alpha}}{c_{a}}e^{-2\frac{1-w}{1+w}x}V_{x}^{2}\eta^{\frac{1-w}{1+w}}\,,
\end{equation}
which will act as a stand-in for the density variable.

With these definitions, the set of differential equations \eqref{eqn:css-massvar2}, \eqref{eqn:css-radvar2} and \eqref{eqn:css-densvar} may be written entirely in terms of $\{y,T,V_{x}^{2}\}$ to find our final set of autonomous differential equations 
\begin{eBox3}
\begin{equation}
    \begin{aligned}
        \ve \frac{y'}{y} &= \frac{w(1-\ve)}{1+w}\left(\frac{1}{y}-1\right)-\frac{1+\ve}{1+w}(y-1)+\frac{N}{V_{x}^{2}-w}\\
        \ve \frac{T'}{T} &= -\frac{2}{1+w}(y-1)+\frac{1-w}{1+w}\frac{N}{V_{x}^{2}-w}\\
        \ve \frac{(V_{x}^{2})'}{V_{x}^{2}}&= \frac{2\ve(1-w)}{1+w}-\frac{2}{1+w}(y-1)+\frac{2(1-w)}{1+w}\frac{N}{V_{x}^{2}-w}\,,
    \end{aligned}
    \label{eqn:css-final}
\end{equation}
where the common numerator, $N$, is given by
\begin{equation}
    N \equiv 2w\ve +V_{x}^{2}(y-1)-(1+w)^{2}\ve^{2}c_{\alpha}c_{a}T\,.
\end{equation}
\end{eBox3}
These differential equations should be supplemented by the constraint equation that may be written most neatly using the eliminated variables $\eta$ and $S$ as
\begin{equation}
  \frac{1}{\eta(x)S^2} = \frac{2\ve^{2}}{1-\ve} y+\frac{(w+y)^2-V_{x}^{2}(y-1)^{2}}{(1+w)^{2}c_{\alpha}c_{a}T}\,.
\end{equation}
However, the left hand side can be expressed solely in terms of $T$, $V_{x}^{2}$ and $x$ as
\begin{equation}
    \left(\frac{c_{\alpha}}{c_{a}^{w}}\right)^{\frac{2}{1-w}}e^{-\frac{2(1+w-\ve(1-w))}{1+w}x} T^{\frac{2(\ve-w(1+\ve))}{1-w}} \left(V_{x}^{2}\right)^{\frac{1+w}{1-w}-\ve } = \frac{2\ve^{2}c_{\alpha}c_{a}}{1-\ve} y\,T+\frac{(w+y)^2-V_{x}^{2}(y-1)^{2}}{(1+w)^{2}}\,.
    \label{eqn:constraint2}
\end{equation}
Although this form depends explicitly on $x$ and is therefore not autonomous, it contains no dependence on eliminated variables. It must be imposed at one value of $x$ to remove the formal integration constant added by differentiating the original constraint. The autonomous differential equations then preserve the constraint on every interval over which the evolution remains regular. Consequently, the residual of the constraint provides a useful diagnostic of the accuracy of the numerical integration.

\subsection{Boundary Conditions and Gauge Fixing}\label{sec:3.4}

Having derived the autonomous system, we now specify the class of solutions to these differential equations that will be considered throughout the remainder of the paper (except in Appendix \ref{app:PowerLaw}, where we discuss the known closed-form solutions, some of which have different boundary conditions or more convenient gauge choices). At this stage, our aim is not to select a particular global solution, but to construct the most general one-parameter family of CSS solutions that describe spacetimes that are locally regular at the centre, corresponding to the asymptotic boundary $x\to-\infty$. Further restrictions on these solutions arise only when they are continued to larger $x$, most importantly when they encounter the sonic point.

We therefore begin by imposing the boundary condition that the spacetime is regular at the centre, $\bar{r}=0$, for every fixed $\bar{t}<0$. A regular centre satisfies
\begin{equation}
    R(\bar{t},0) = 0\,,
\end{equation}
while the density approaches a finite value
\begin{equation}
    \rho(\bar{t},\bar{r})\to\rho_{0}(\bar{t}) \qquad \text{as} \qquad \bar{r}\to0\,.
\end{equation}
With the comoving shell label $\bar{r}$ chosen to be regular at the centre, the areal radius $R$ may be used locally as a radial coordinate at fixed $\bar{t}$. The radial Misner--Sharp mass equation \eqref{eqn:mass-radial} then becomes
\begin{equation}
    \left.\frac{\partial m}{\partial R}\right\rvert_{\bar{t}}=\ve \rho R^{\frac{1}{\ve}}\,.
\end{equation}

Using $m(\bar{t},0)=0$ and expanding the density about the regular centre then gives
\begin{equation}
    \begin{aligned}
        m(\bar{t},R) &= \ve\int_{0}^{R}\rho\left(\bar{t}, \widetilde{R}\right)\widetilde{R}^{\frac{1}{\ve}}\diff{\widetilde{R}}\\
        & = \ve\int_{0}^{R}\left(\rho_{0}(\bar{t})+\cdots\right)\widetilde{R}^{\frac{1}{\ve}}\diff{\widetilde{R}}\\
        & = \frac{\ve^{2}}{1+\ve}\rho_{0}(\bar{t}) R^{\frac{1+\ve}{\ve}}+ \cdots\,.
    \end{aligned}
    \label{eqn:boundcon}
\end{equation}

We may now specialise this condition to the continuously self-similar solutions by substituting the definitions \eqref{eqn:CSSvardefs} and \eqref{eqn:defy} into \eqref{eqn:boundcon}. At leading order, this gives the regular-centre boundary condition
\begin{equation}
    \lim_{x\to-\infty}y(x) = \frac{1-\ve}{1+\ve}\,,
\end{equation}
where the limit $x\to-\infty$ corresponds to approaching $\bar{r}=0$ at fixed $\bar{t}<0$. This leading asymptotic behaviour at the regular centre is the same as that of the spatially flat FLRW solution discussed in Appendix \ref{app:PowerLaw}. Thus, all solutions considered here are locally FLRW-like in their leading radial behaviour near the centre, but differ at subleading orders as one moves away from it.

The local regular-centre expansion still contains one physical free parameter, and thus this boundary condition does not determine a unique CSS solution. Instead, it identifies a one-parameter family of candidate CSS solutions, within which the globally admissible solutions must be found. We parametrise this remaining degree of freedom by the dimensionless central density \footnote{For reference, the corresponding regular-centre parameter is denoted by $D_{0}$ in Ref. \cite{Ori:1989ps}, with $\eta_{0}=2D_{0}$, and by $D$ in Refs \cite{Harada:2001nh,Alvarez-Gaume:2008emf}, with $\eta_{0}=2D$. The latter $D$ should not be confused with our notation for the number of spacetime dimensions. In Hunter's Newtonian case \cite{1977ApJ...218..834H}, the equivalent parameter is labelled $Q_{0}$.}
\begin{equation}
    \eta_{0}\equiv\lim_{x\to-\infty}e^{-2x}\eta=\bar{t}^{2}\rho_{0}(\bar{t})\,.
\end{equation}
Continuous self-similarity therefore fixes the central density to scale as $\rho_{0}(\bar{t})\propto \bar{t}^{-2}$, while $\eta_{0}$ measures its time-independent dimensionless amplitude once the gauge is fully fixed.

We now fix the residual gauge freedom associated with the integration constants $c_{\alpha}$ and $c_{a}$. From the integrated conservation equation \eqref{eqn:conservationint}, the lapse function approaches a constant at the regular centre,
\begin{equation}
    \alpha \sim c_{\alpha}\eta_{0}^{-\frac{w}{1+w}} \qquad \text{as} \qquad x\to-\infty\,.
\end{equation}
We fix the remaining time reparametrisation by requiring that the lapse approaches unity on the central comoving worldline. This gives
\begin{equation}
    c_{\alpha}=\eta_{0}^{\frac{w}{1+w}}\,.
\end{equation}
With this gauge choice, the coordinate time $\bar{t}$ measures the proper time along the central comoving worldline.

The remaining freedom in the radial coordinate, corresponding to a relabelling of the comoving shells, is now fixed by choosing 
\begin{equation}
    c_{a}=\eta_{0}^{\frac{1}{1+w}}\,.
\end{equation}
This choice carries no additional physical content, but it is particularly convenient for the reduced equations and our formulation of the problem. 

First, it gives
\begin{equation}
    c_{\alpha}c_{a}=\eta_{0}\,,
\end{equation}
so that the parameter labelling the regular-centre family, $\eta_{0}$, appears linearly in the common numerator of the autonomous equations,
\begin{equation}
    N = 2w\ve +V_{x}^{2}(y-1)-(1+w)^{2}\ve^{2}\eta_{0}T\,.
    \label{eqn:numeratorfixed}
\end{equation}

Second, this same gauge choice removes the dependence on $\eta_{0}$ from the leading regular-centre behaviour of $V_{x}^{2}$ and $T$. As a result, every member of the regular-centre family has the same leading asymptotic behaviour, given by
\begin{equation}
    \begin{aligned}
        y(x) &\sim \frac{1-\ve}{1+\ve}\,,\\
        V_{x}^{2}(x) &\sim \left(\frac{1+w-\ve(1-w)}{(1+w)(1+\ve)}\right)^{\frac{2}{1+\ve}}e^{\frac{2x(1+w-\ve(1-w))}{(1+w)(1+\ve)}}\,, \qquad \text{as}\qquad x\to-\infty\\
        T(x) &\sim \left(\frac{1+w-\ve(1-w)}{(1+w)(1+\ve)}\right)^{\frac{2}{1+\ve}}e^{\frac{2x(1+w-\ve(1-w))}{(1+w)(1+\ve)}}\,,
    \end{aligned}
\end{equation}
The distinction between different members of the family first appears at subleading orders through explicit dependence on $\eta_{0}$.

For a fixed $\{w,\ve\}$, we are therefore left with a one-parameter family of constrained CSS trajectories labelled by $\eta_{0}$. Whether a particular member of this family admits a regular continuation throughout the whole physical region depends on what happens when the trajectory reaches
\begin{equation}
    V_{x}^{2}=w\,.
    \label{eqn:soniccondition}
\end{equation}
At this point, the autonomous equations \eqref{eqn:css-final} generically become singular unless the common numerator vanishes simultaneously. Hence, a necessary (but not sufficient) condition for the solution to remain regular at this point is
\begin{equation}
    V_{x}^{2}=w\,, \qquad N=0\,.
    \label{eqn:regularitycondition}
\end{equation}

The hypersurface $V_{x}^{2}=w$ has the physical interpretation of a sonic surface and is discussed in detail in Section \ref{sec:4}. There we will see that \eqref{eqn:regularitycondition} is only a necessary compatibility condition for a regular crossing. Depending on the type of sonic point, the regular continuation beyond this point need not be unique, and regularity does not in general imply analyticity.

Thus, regularity at the centre leaves a continuous one-parameter family labelled by $\eta_{0}$, while admissibility through the sonic point places additional restrictions on this family. The solutions of primary interest in this paper form the more restrictive class of analytic transsonic solutions. For these solutions, the requirement of analyticity supplies an additional global selection condition, with $\eta_{0}$ playing the role of a nonlinear eigenvalue of the boundary-value problem. The local origin of this selection is developed in Section \ref{sec:4}, while the corresponding numerical selection procedure is described in Section \ref{sec:5}. We will discuss how it occurs as a Stokes Condition in the \largeD limit in the second paper of this series.

\subsection{Geometric Interpretation and Causal Structure}\label{sec:3.5}

Before moving on to the detailed analysis of the sonic point and the construction of the solutions, it is useful to give a geometric interpretation of the reduced variables to give some intuition for the solutions that we find.

Among the three reduced variables, $y$ and $V_{x}^{2}$ are the most useful for directly understanding solutions to the system. $T$ on the other hand primarily serves as an auxiliary variable that closes the autonomous system. We have already seen that $V_{x}$ measures the signed radial motion of the constant-$x$ similarity hypersurfaces relative to the comoving fluid. Its magnitude is therefore closely related to the causal character of these hypersurfaces. The variable $y$, however, which was originally introduced as an algebraic convenience, actually measures the ratio between the mean energy density enclosed within a sphere of radius $R$ to the local fluid energy density.

To make this explicit, let us define the mean energy density with respect to the areal volume using \eqref{eqn:quasilocalen} as
\begin{equation}
    \bar{\rho} \equiv \frac{(D-1)E_{\text{MS}}}{\Omega_{D-2}R^{D-1}}=(D-1)(D-2)\frac{m}{R^{D-1}}\,.
\end{equation}
Now using the definition of $y$ and our self-similar variable definitions, we find that
\begin{equation}
    y=\frac{1-\ve}{1+\ve}\frac{\bar{\rho}}{\rho}\,.
\end{equation}

However, $y$ also characterises the radial motion of the fluid. To see this, let us define another velocity, $V_{R}$, defined as the radial velocity of the constant areal radius hypersurfaces $R(\bar{t},\bar{r})=\text{const}$ relative to the comoving fluid. Using the proper-time and proper-distance increments defined in \eqref{eqn:propercoords}, together with
\begin{equation}
    0 = \dd{R}=\partial_{\bar{t}}R \dd{\bar{t}}+ \partial_{\bar{r}}R \dd{\bar{r}}\,,
\end{equation}
along a constant-$R$ hypersurface, we obtain 
\begin{equation}
    V_{R}(\bar{t},\bar{r})\equiv \left.\left(\frac{\diff{l_{p}}}{\diff{\tau_{p}}}\right)\right\rvert_{R=\text{const}} =-\frac{a\partial_{\bar{t}}R}{\alpha\partial_{\bar{r}}R}\,.
\end{equation}
After imposing continuous self-similarity, this becomes
\begin{equation}
    V_{R}(x) = -V_{x}\frac{1-y}{w+y}\,.
    \label{eqn:css-VRdef}
\end{equation}

Since $V_{R}$ measures the motion of the constant areal radius hypersurfaces relative to the comoving fluid, its sign is opposite to the sign one would naturally associate with the motion of the fluid shells themselves. During collapse, the fluid moves towards smaller values of the areal radius and consequently, a hypersurface of fixed-$R$ will appear to move outwards with $V_{R}>0$ for a fluid observer. Conversely, during expansion, the fluid moves towards larger areal radii and so for a fluid observer, the fixed-$R$ hypersurfaces will be moving inwards with $V_{R}<0$.

The sign and zeroes of this velocity are directly related to the size of $y$ relative to 1:
\begin{itemize}
    \item if $y<1$, then $V_{R}>0$, corresponding to collapse of the comoving fluid shells;
    \item if $y=1$, then $V_{R}=0$, so the comoving shells have vanishing instantaneous areal velocity. If $y=1$ only at an isolated value of $x$, then this defines a turning hypersurface for the shells. If $y\equiv1$ for all $x$, then they remain at a fixed areal radius forever;
    \item if $y>1$, then $V_{R}<0$, corresponding to expansion of the comoving fluid shells.
\end{itemize}
This is why $y$ is such a useful diagnostic variable in this system. In addition to measuring the density contrast, it also determines whether the comoving fluid is locally collapsing or expanding.

It is also directly related to the compactness, defined as 
\begin{equation}
    \mathcal{C}\equiv \frac{2M}{S^{D-3}}\,,
\end{equation}
where $\mathcal{C}=1$ gives the apparent horizon condition, marking the boundary of a trapped region. To see its relation to the variable $y$, if we differentiate this variable we find
\begin{equation}
    \frac{\mathcal{C}'}{\mathcal{C}}=\frac{(D-3)(1-y)(w+y)}{(1+w)y}\,.
\end{equation}
Hence, where $y$ crosses from below to above unity, the compactness profile reaches a maximum exactly at the collapse--expansion turning hypersurface.

We now turn to the way in which $V_{x}^{2}$ encodes the causal character of the similarity hypersurfaces. Using the coordinates adapted to the homothety, the metric may be written as
\begin{equation}
    \dd{s}^{2}= e^{-2\tau}\bar{t}_{0}^{2}\alpha^{2}\left(-(1-V_{x}^{2})\dd{\tau}^{2}-2V_{x}^{2}\dd{\tau}\dd{x}+V_{x}^{2}\dd{x}^{2}+\frac{e^{2x}S^{2}}{\alpha^{2}}\dd{\Omega}_{D-2}^{2}\right)\,.
\end{equation}
For convenience let us define
\begin{equation}
    H(x) \equiv \int^{x}\frac{V_{x}^{2}(\hat{x})}{V_{x}^{2}(\hat{x})-1}\dd{\hat{x}}\,,
\end{equation}
and introduce the shifted scaling coordinate
\begin{equation}
    \tilde{\tau}\equiv \tau-H(x)
\end{equation}
so that we may diagonalise the metric 
\begin{equation}
    \dd{s}^{2}=e^{-2\left(\tilde{\tau}+\int^{x}\frac{V_{x}^{2}(\hat{x})}{V_{x}^{2}(\hat{x})-1}\dd{\hat{x}}\right)}\bar{t}_{0}^{2}\alpha^{2}\left(-(1-V_{x}^{2})\dd{\tilde{\tau}}^{2}+\frac{V_{x}^{2}}{1-V_{x}^{2}}\dd{x}^{2}+\frac{e^{2x}S^{2}}{\alpha^{2}}\dd{\Omega}_{D-2}^{2}\right)\,.
\end{equation}
From this form of the metric, we can read off the causal character of the constant-$x$ similarity hypersurfaces:
\begin{itemize}
    \item If $V_{x}^{2}<1$, then $x$ is spacelike and $\tilde{\tau}$ is timelike;
    \item If $V_{x}^{2}=1$, the constant-$x$ hypersurfaces are null;
    \item If $V_{x}^{2}>1$, $x$ is timelike and $\tilde{\tau}$ is spacelike.
\end{itemize}
The hypersurface where $V_{x}^{2}=1$ is therefore a null homothetic hypersurface, usually referred to as a \textit{similarity horizon}. Its physical interpretation depends on the particular solution. In some cases it may form, for example, a particle horizon, a Cauchy horizon or just a regular null hypersurface with no horizon interpretation beyond its homothetic character.

A second distinguished hypersurface occurs when $V_{x}^{2}=w$. At this point, the self-similar surfaces move at the same speed as the speed of sound through the fluid \eqref{eqn:soundspeed} and hence represent what is called a sound horizon. As noted in the previous subsection, this surface is \textit{especially} important in this problem to select globally admissible solutions and so it will be analysed in detail in Section \ref{sec:4}.

Finally, with this metric in hand, we can sketch the causal structure of the GRHA spacetime.

The diagonal coordinate transformation defining $\tilde{\tau}$ becomes singular at each similarity horizon. Consequently, each connected region with $V_{x}^{2}\neq1$ requires its own $(\tilde{\tau},x)$ chart. The global conformal diagram for any given CSS solution may therefore be obtained by joining these regions across their common null boundaries wherever the given spacetime admits the extension. These diagonal charts, however, are distinct from the original comoving coordinate patch, $\bar{t}<0$, which may contain more than one such region.

\begin{figure}[H]
    \centering
    \begin{subfigure}[t]{0.48\linewidth}
        \centering
        \includegraphics[width=\linewidth]{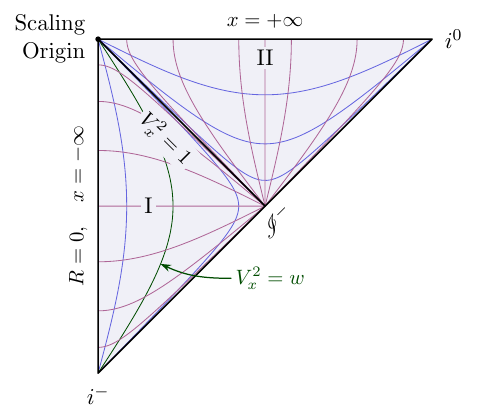}
        \caption{A conformal diagram of the structure of the GRHA quasi-static solutions.}
        \label{fig:GRHAqs}
    \end{subfigure}
    \hfill
    \begin{subfigure}[t]{0.48\linewidth}
        \centering
        \includegraphics[width=\linewidth]{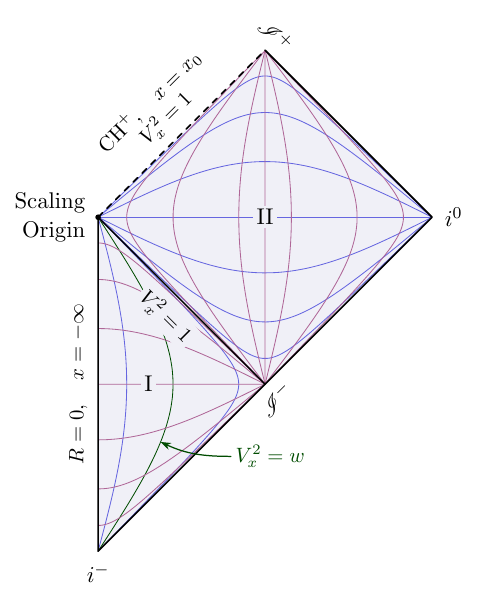}
        \caption{A conformal diagram of the GRHA asymptotically Minkowski solutions.}
        \label{fig:GRHAMink}
    \end{subfigure}
    \caption{Conformal diagrams for the four-dimensional GRHA spacetime. Lines in blue denote lines of constant $x$, while lines in purple denote lines of constant $\tilde{\tau}$. Region I in each diagram is the \textit{interior}, while Region II is the \textit{exterior}. The homothetic direction is timelike in the interior, and spacelike in the exterior.}
    \label{fig:conformalstrucGRHA}
\end{figure}

For the GRHA solution in $D=4$, there are two types of causal structure depending on whether the solution is asymptotically quasi-static or asymptotically Minkowski. We show the causal structure for each of these cases in Figure \ref{fig:conformalstrucGRHA}, with lines of constant $x$ and $\tilde{\tau}$ marked. For the quasi-static solution, the original $\bar{t}<0$ patch does not reach the Cauchy horizon. To reach it, the solution must be extended through the regular part of $\bar{t}=0$, using an additional coordinate patch.

The solution is of course only uniquely determined up to the Cauchy horizon. In the quasi-static case, the CSS extension beyond it encounters an irregular second sonic point where shocks become necessary to continue further. In the asymptotically Minkowski case, a wedge of Minkowski spacetime is a possible continuation, but fluid-filled CSS extensions are also possible.

\newpage
\section{The Sonic Point}\label{sec:4}

One of the key structures appearing in the differential equations is the factor 
\begin{equation}
    \frac{1}{V_{x}^{2}-w}\,.
\end{equation}
The vanishing of the denominator at $V_{x}^{2}=w$ marks a \textit{sonic surface}.\footnote{Although the terminology ``sonic point'' is often used in the literature, we reserve it for the specific point in the phase space $\{y,T,V_{x}^{2}\}$ through which a given solution passes. The condition $V_{x}^{2}=w$ instead defines a \textit{surface} in this phase space, hence our choice of nomenclature.} Physically, this condition is reached when the speed of the constant $x$ similarity hypersurfaces relative to the fluid equals the adiabatic speed of sound,
\begin{equation}
    c_{s}^{2}=\frac{\diff{p}}{\diff{\rho}}=w\,.
\end{equation}

The origin of this degeneracy is somewhat obscured by our use of comoving coordinates, in which fluid worldlines are fixed to curves of constant $r$. Consequently, the usual Eulerian picture of a fluid velocity crossing the sound speed is not apparent. Instead, the sonic condition appears through the motion of the self-similar hypersurfaces relative to the fluid.

To see this explicitly, consider radial sound waves in an orthonormal frame. In terms of the proper time $\tau_{p}$ and proper radial length $l$, the physical radial speed of a sound wave is 
\begin{equation}
    \frac{\diff{l}}{\diff{\tau_{p}}}=\frac{a}{\alpha}\frac{\diff{r}}{\diff{t}}=\pm \sqrt{w}\,.
\end{equation}
The radial acoustic characteristics therefore obey 
\begin{equation}
    \frac{\diff{r}}{\diff{t}}= \pm \frac{\alpha}{a}\sqrt{w}\,.
\end{equation}

These characteristics define a \textit{sound cone}. For $0<w<1$, the sound cone lies strictly within the light cone, whereas for $w=1$ they coincide and the stiff fluid propagates sound at the speed of light.

The CSS hypersurfaces are defined by 
\begin{equation}
    x=\log\left(\frac{r}{-t}\right)=\text{const}
\end{equation}
and so in the $(t,r)$ plane, curves of constant $x$ satisfy
\begin{equation}
    \frac{\diff{r}}{\diff{t}}=-e^{x}.
\end{equation}

The sonic condition is met when a constant $x$ hypersurface becomes tangent to the ingoing acoustic characteristic. Equating their slopes gives
\begin{equation}
    e^{x}=\frac{\alpha}{a}\sqrt{w}\,.
\end{equation}
Using the definition of $V_{x}^{2}$ in \eqref{eqn:Vxdef}, we find precisely the sonic condition $V_{x}^{2}=w$, which accounts for the singular factor appearing in the ODE system.

This characteristic structure naturally separates the spacetime into three regions according to the speed of the constant $x$ hypersurfaces relative to the acoustic characteristics:
\begin{itemize}
    \item[1)] \textbf{Subsonic Region}, $V_{x}^{2}<w$ -- The constant $x$ hypersurfaces move through the fluid more slowly than sound. The two acoustic characteristic families have opposite signs relative to these hypersurfaces, allowing acoustic signals to cross neighbouring similarity hypersurfaces in both directions. 
    \item[2)] \textbf{Sonic Surface}, $V_{x}^{2}=w$ -- The relative speed of the constant $x$ hypersurfaces relative to the fluid is exactly equal to the speed of sound. One family of acoustic characteristics becomes tangent to the constant $x$ hypersurfaces, so the corresponding mode can no longer transport information across it in the transverse direction. 
    \item[3)] \textbf{Supersonic Region}, $V_{x}^{2}>w$ -- The constant $x$ hypersurfaces move through the fluid more quickly than sound. Consequently, both acoustic characteristic families then have the same sign relative to them. Acoustic information can therefore cross neighbouring similarity hypersurfaces only towards increasing $x$. \footnote{Given this change in characteristic structure, the corresponding surface in the spacetime is often referred to as the \textit{sound horizon}. The analogy with black hole horizons here concerns sound characteristics rather than the null cone.}
\end{itemize}

It is important to distinguish the degeneracy of the reduced ODE system at the sonic surface from a physical or curvature singularity of the underlying PDE system. Provided that the fluid variables, metric, and chosen gauge remain regular, the sonic condition \eqref{eqn:soniccondition} does not by itself cause the full PDE system to lose hyperbolicity. The issue instead arises in the CSS reduction, which attempts to determine the solution by using $x$ as its \textit{only} independent variable. When a constant $x$ hypersurface becomes characteristic, the tangent acoustic mode can no longer transport information across that hypersurface in the transverse direction. By contrast, the PDE system retains both independent spacetime directions and does not necessarily become singular at this surface.

A regular continuation through the sonic surface therefore requires the solutions to satisfy an additional algebraic compatibility condition at the sonic point. This condition selects the phase space trajectories for which the potentially singular derivatives remain finite. Understanding this condition is therefore essential for constructing regular transsonic solutions (solutions that pass from a subsonic region to a supersonic region while remaining sufficiently smooth at the sonic point).

\subsection{Regularity and Desingularisation}\label{sec:4.1}

The previous discussion established that the reduced ODE system becomes degenerate at a sonic point $x=\xsp$, when
\begin{equation}
    V_{x}^{2}(\xsp)=w.
\end{equation}
A regular transsonic solution must satisfy an additional algebraic compatibility condition there. This condition removes the leading singularity by requiring the numerator associated with the singular factor to vanish at the sonic point, and is necessary for the first derivatives to remain finite. 

As we saw before \eqref{eqn:regularitycondition}, the regularity condition is that the numerator 
\begin{equation}
    N=2w\ve-(1+w)^{2}\ve^{2}\eta_{0}T+V_{x}^{2}(y-1)\,,
\end{equation}
vanishes at the sonic point
\begin{equation}
    N\big|_{x=\xsp}=0\,.
    \label{eqn:regularitycondtion2}
\end{equation}

Let
\begin{equation}
    y(\xsp) \equiv\ysp\,.
\end{equation}
The regularity condition determines the corresponding value of $T$ at the sonic point as
\begin{equation}
    T(\xsp)\equiv \Tsp = \frac{w}{(1+w)^{2}\ve^{2}\eta_{0}}\left(\ysp-(1-2\ve)\right)\,.
    \label{eqn:Tsp}
\end{equation}
Consequently, for fixed $(\eta_{0},w,\ve)$, the regular sonic points form a one-parameter line within the sonic surface. We refer to this set as the \textit{sonic line}. It consists of the points on the sonic surface at which the leading compatibility condition for a regular transsonic crossing is satisfied.

\begin{figure}[H]
	\centering
	\includegraphics[width=0.7\linewidth]{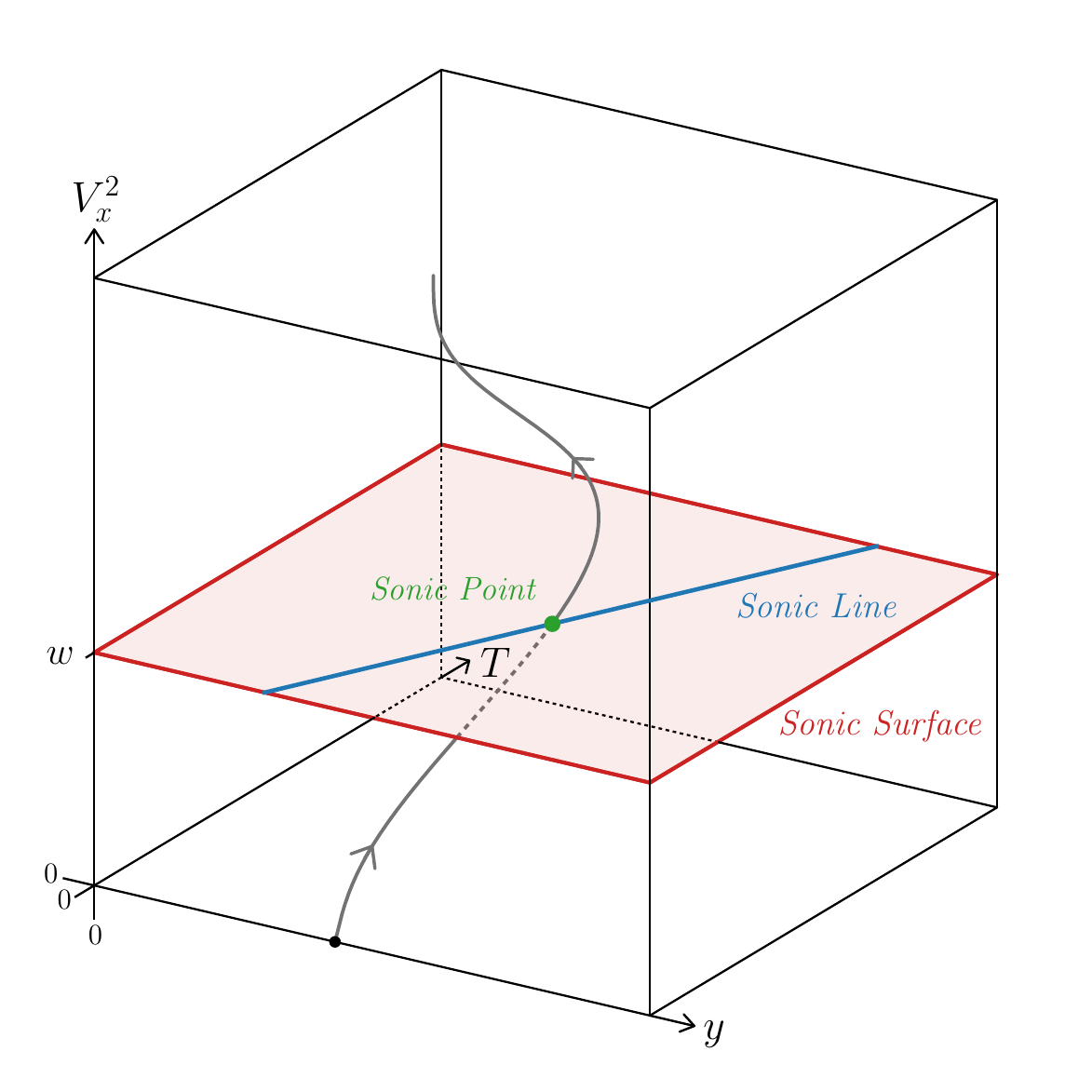}
	\caption{Schematic representation of the sonic surface $V_{x}^{2}=w$, the regular sonic line $N=0$, and the projection of a representative constrained transsonic trajectory onto the reduced phase space $\{y,T,V_{x}^{2}\}$.}
	\label{fig:PhaseSpace1}
\end{figure}

The sonic surface, sonic line, and a representative projected transsonic trajectory are illustrated in Figure \ref{fig:PhaseSpace1}. The autonomous flow must also satisfy the constraint \eqref{eqn:constraint2}, which depends explicitly on $x$. A physical solution therefore lies on a constraint hypersurface in the extended space $\{y,T,V_{x}^{2},x\}$. The example trajectory shown in Figure \ref{fig:PhaseSpace1} should accordingly be interpreted as the projection of the constrained trajectory in this extended space.

To find a transsonic solution, we need the finite limiting derivatives of a regular solution at the sonic point. There are two equivalent methods for extracting them. One may either apply L'H\^opital's rule directly to the formally singular equations or desingularise the system by introducing a new independent parameter. We adopt the second method; it is particularly useful as it also converts the regular sonic points into equilibria of an autonomous dynamical system. Linearising about these equilibria then allows the local flow and the possible crossing directions to be classified.

We introduce the desingularisation parameter, $\xi$, through
\begin{equation}
    \frac{\diff{x}}{{\diff{\xi}}}=w-V_{x}^{2}\,.
\end{equation}
This transformation maps the sonic point at a finite $x=\xsp$ to an asymptotic limit of the desingularised flow as $\abs{\xi}\to \infty$, with the relevant direction determined by the signs of the transverse eigenvalues. The subsonic and supersonic portions of a transsonic solution become separate desingularised orbits that asymptote to the same sonic equilibrium. 

In what follows, we will denote derivatives with respect to $\xi$ as dots. The desingularised differential equations are
\begin{equation}
    \begin{aligned}
        \ve \frac{\dot{y}}{y} &=\left(w-V_{x}^{2}\right)\left[\frac{w(1-\ve)}{1+w}\frac{1-y}{y}+\frac{1+\ve}{1+w}(1-y)\right]-N\\
        \ve \frac{\dot{T}}{T} &= \left(w-V_{x}^{2}\right)\frac{2}{1+w}(1-y)-\frac{1-w}{1+w}N\\
        \ve \frac{\dot{V_{x}^{2}}}{V_{x}^{2}} &= \left(w-V_{x}^{2}\right)\left[\frac{2(1+\ve(1-w))}{1+w}-\frac{2}{1+w}y\right]-\frac{2(1-w)}{1+w}N\\
        \dot{x} &= w-V_{x}^{2}\,.
    \end{aligned}
\end{equation}
At $N=0$ and $V_{x}^{2}=w$, the right hand side of each differential equation vanishes. Each regular sonic point is therefore an equilibrium point of the desingularised system.

\subsection{Linearisation and Local Classification}\label{sec:4.2}

To determine the local structure of the desingularised flow near a regular sonic equilibrium, we now linearise the system about a fixed point on the equilibrium manifold. 

We define the extended variable vector as
\begin{equation}
    \vec{u}\equiv\left(y,T,V_{x}^{2},x\right)^{T}\,,
    \label{eqn:desingvars}
\end{equation}
so that a particular sonic point equilibrium is
\begin{equation}
    \vec{u}_{\text{sp}} = \left(\ysp,\Tsp,w,\xsp\right)^{T}\,.
\end{equation}
We define the normalised perturbations as 
\begin{equation}
    \begin{aligned}
        y(\xi) &= \ysp + \delta y(\xi)\\
        T(\xi) &= \Tsp(1+\delta T(\xi))\\
        V_{x}^{2}(\xi) &= w(1+\delta V(\xi))\\
        x(\xi) &= \xsp +\delta x(\xi)\,,
    \end{aligned}
\end{equation}
and collect the perturbations through
\begin{equation}
    \delta\vec{q}(\xi) = \left(\delta y(\xi),\, \delta T(\xi),\, \delta V(\xi),\delta x(\xi)\right)^{T}\,,
\end{equation}
so that the linearised system takes the form
\begin{equation}
    \dot{\delta\vec{q}}=J_{\text{sp}} \delta\vec{q}\,,
\end{equation}
where $J_{\text{sp}}$ is the Jacobian of the desingularised vector field expressed in these normalised perturbation variables and evaluated at the sonic equilibrium,
\begin{equation}
    J_{\text{sp}}=\begin{pmatrix}
        -\frac{w}{\ve}\ysp & \frac{w}{\ve}\ysp(\ysp-(1-2\ve)) & \frac{w}{\ve}\frac{\ysp-1}{1+w}(\ysp\ve-w(\ysp-1+\ve)) & 0\\
        -\frac{1-w}{1+w}\frac{w}{\ve} & \frac{1-w}{1+w}\frac{w}{\ve}(\ysp-(1-2\ve)) & \frac{w}{\ve}(\ysp-1) & 0\\
        -\frac{2(1-w)}{1+w}\frac{w}{\ve} & \frac{2(1-w)}{1+w}\frac{w}{\ve}(\ysp-(1-2\ve)) & \frac{w}{\ve}\frac{2}{1+w}(w(\ysp-1+\ve)-\ve) & 0\\
        0 & 0 & -w & 0
    \end{pmatrix}\,.
\end{equation}
The eigenvalues and eigenvectors of this matrix determine the local structure of the desingularised flow in the neighbourhood of the sonic point equilibrium.

Two eigenvalues of the Jacobian, $J_{\text{sp}}$, vanish throughout the equilibrium manifold. These neutral modes arise because the regular sonic points form a continuous manifold of equilibria rather than a single isolated critical point. Before imposing the constraint, this manifold is two-dimensional in the extended phase space $\{y,T,V_{x}^{2},x\}$. The two neutral eigenvectors span the tangent space of this manifold at the chosen equilibrium. This equilibrium manifold is exactly the extension of the sonic line discussed previously to this enlarged phase space. 

The first neutral eigenvector is
\begin{equation}
    \vec{v}_{1}=(0,0,0,1)^{T}\,.
\end{equation}
This direction changes $\xsp$ while leaving $\{y,T,V_{x}^{2}\}$ unchanged. We expect this mode to be neutral due to the autonomy of the differential equations -- the local phase space structure does not depend explicitly on the position $\xsp$ assigned to the sonic point.

The second neutral eigenvector is 
\begin{equation}
    \vec{v}_{2}=(\ysp-(1-2\ve),1,0,0)^{T}\,.
\end{equation}
This direction is tangent to the sonic line. Along the sonic surface, $\delta V=0$, and linearising the regularity condition \eqref{eqn:regularitycondtion2} gives
\begin{equation}
    \delta y=\left(\ysp-(1-2\ve)\right)\delta T\,,
\end{equation}
which is precisely the relationship encoded by $ \vec{v}_{2}$. This mode therefore corresponds to a displacement from one regular sonic equilibrium to another neighbouring one along the sonic line.

These two neutral modes do not describe the transverse passage of a solution through the sonic surface, and so the possible crossing directions are determined by the remaining two eigenvalues,
\begin{equation}
    \lambda_{\pm}=-\frac{w}{\ve}\frac{1}{2(1+w)}\left(1+w \mp \sqrt{\Delta}\right)\,,
    \label{eqn:Eigenvalues}
\end{equation}
where
\begin{equation}
    \begin{aligned}
        \Delta \equiv a_{\scriptscriptstyle \Delta}(\ysp-1)^{2}+b_{\scriptscriptstyle\Delta}(\ysp-1)+c_{\scriptscriptstyle\Delta}\,,
    \end{aligned}
\end{equation}
and
\begin{equation}
    \begin{aligned}
        a_{\scriptscriptstyle \Delta} =8(1+w-(1-w)\ve)\,,&\quad b_{\scriptscriptstyle\Delta} = 8(w(1+w)+(1-w)^{2}\ve)\,,\\ c_{\scriptscriptstyle\Delta} = (1+w&-4(1-w)\ve)^{2}\,.
    \end{aligned}
\end{equation}
The corresponding eigenvectors, normalised to have unit $x$ component, are
\begin{equation}
    \vec{v}_{\pm} = \left(v_{\pm}^{(y)},v_{\pm}^{(T)},v_{\pm}^{(V)},1\right)^{T}
\end{equation}
where
\begin{equation}
    \begin{aligned}
        v_{\pm}^{(y)} & =\frac{4w(1-w)(1-\ve)+\ysp\left(1-10w+5w^{2}+4\ysp(2w-(1-w)\ve)\mp(1+w)\sqrt{\Delta}\right)}{4(1-w)(1+w)\ve}\\
        v_{\pm}^{(T)} &=\frac{1+w-4(\ysp-1)-4(1-w)\ve\mp\sqrt{\Delta}}{4(1+w)\ve}\\
        v_{\pm}^{(V)}&=\frac{1+w\mp\sqrt{\Delta}}{2(1+w)\ve}\,.
    \end{aligned}
    \label{eqn:eigenvectors}
\end{equation}

For distinct, nonzero transverse eigenvalues, the linearised flow near the equilibrium manifold of regular sonic points takes the form
\begin{equation}
    \delta\vec{q}(\xi)\sim a\, \vec{v}_{1}+b\, \vec{v}_{2}+ c_{\scriptscriptstyle -}\, \vec{v}_{\scriptscriptstyle -}e^{\lambda_{\scriptscriptstyle -}\xi}+ c_{\scriptscriptstyle +}\, \vec{v}_{\scriptscriptstyle +}e^{\lambda_{\scriptscriptstyle +}\xi}\,.
\end{equation}
For a fixed sonic equilibrium, the neutral displacements are set to zero, so that $a=b=0$.

For a fixed $D$ (equivalently fixed $\ve$) and fixed equation of state parameter, $w$, the local classification of the sonic point and its candidate crossing directions are entirely determined by $\ysp$. The coefficients $c_{\pm}$ describe a specific flow, while the global boundary conditions and constraint equation determine which of these trajectories are admissible.
\vspace{10pt}

We give a brief summary of these classifications below. The regularity statements below refer to the solutions as functions of $x$ and will be justified by the local expansions in Section \ref{sec:4.3}.\newpage

\noindent
\begin{paracol}{2}

\begin{ebox4}
    \vspace{1pt}
    \raggedright

    \setlength{\intextsep}{0pt}
    \setlength{\abovedisplayskip}{0pt}
    \setlength{\abovedisplayshortskip}{0pt}
	
	\begin{center}
	    \textbf{Saddle}
	\end{center}
    \begin{equation*}
        \begin{gathered}
            \Delta>(1+w)^2,\\
            \lambda_{\scriptscriptstyle-}
            <0<\lambda_{\scriptscriptstyle+},
            \qquad \lambda_\pm\in\mathbb{R}.
        \end{gathered}
    \end{equation*}
	
	\begin{itemize}
		\item One attracting and one repelling transverse eigendirection in the desingularised flow.
        \item Two isolated locally analytic crossings, one tangent to each eigendirection.
        \item For increasing $x$, the crossing tangent to $\vec{v}_{\scriptscriptstyle{-}}$ is subsonic to supersonic and the solution of interest.
		\item Approaching this sonic equilibrium as $\xi\to+\infty$ requires $c_{\scriptscriptstyle{+}}=0$ as otherwise the solution is driven away.
        \item At $\Delta=(1+w)^{2}$ normal hyperbolicity is lost and the nonlinear terms determine the behaviour.
	\end{itemize}

    \begin{figure}[H]
        \centering
        \includegraphics[width=\linewidth]{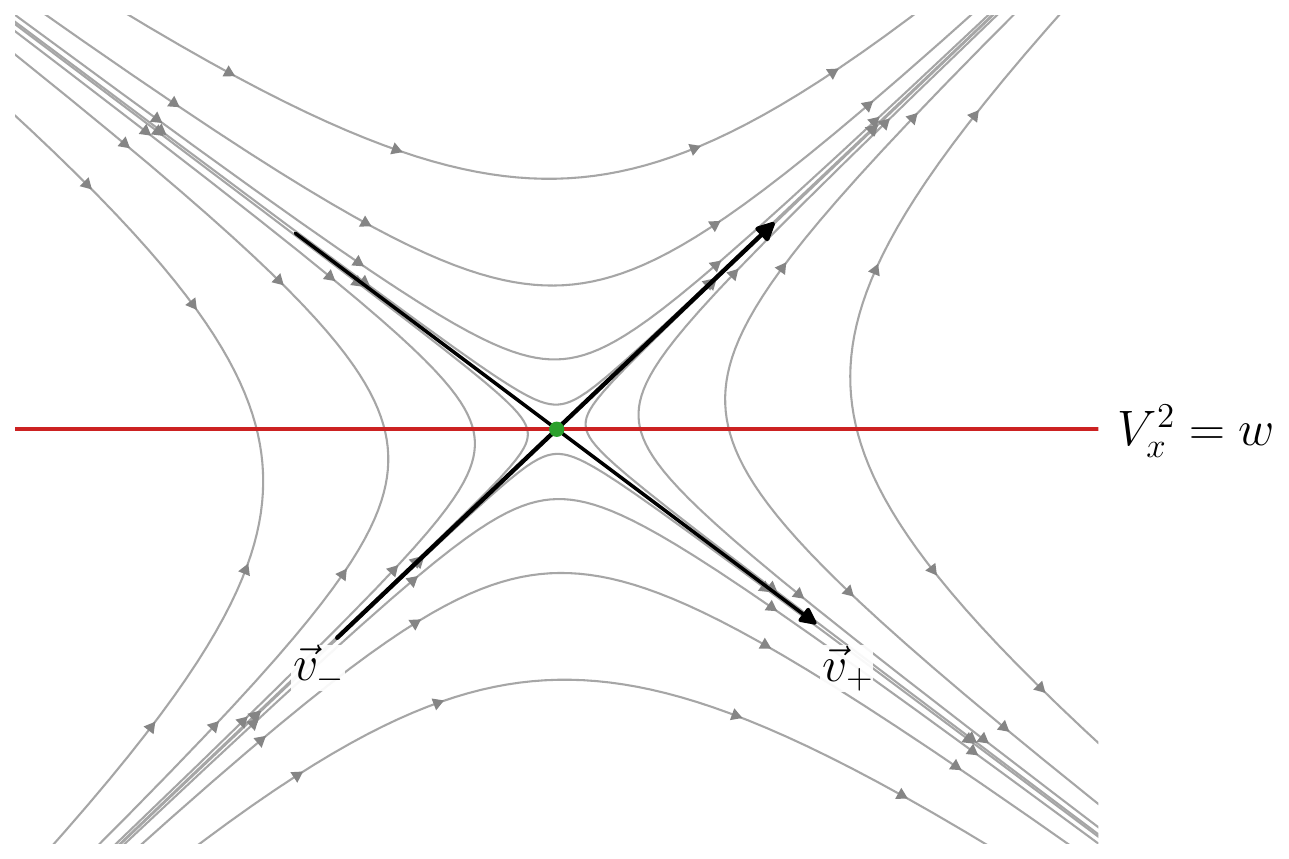}
        \label{fig:sonic-saddle}
    \end{figure}
\end{ebox4}

\switchcolumn

\begin{ebox4}
    
	\vspace{0pt}
    \raggedright

    \setlength{\intextsep}{0pt}
    \setlength{\abovedisplayskip}{0pt}
    \setlength{\abovedisplayshortskip}{0pt}

    \begin{center}
        \textbf{Nondegenerate Node}
    \end{center}
	\begin{equation*}
		\begin{gathered}
			0<\Delta<(1+w)^{2}\,,\\
			\lambda_{\scriptscriptstyle{-}}<\lambda_{\scriptscriptstyle{+}}<0\,,\qquad \lambda_{\pm}\in\mathbb{R}\,.
		\end{gathered}
	\end{equation*}
	
	\begin{itemize}
		\item Both eigendirections are attracting in the desingularised flow.
		\item In the nonresonant case, there are two locally analytic solutions, one tangent to each eigendirection.
        \item Primary direction, $\vec{v}_{\scriptscriptstyle{+}}$: The slowly decaying mode. A one-parameter family of regular solutions is permitted, with the analytic solution a particular member. Generic trajectories approach along this direction.
        \item Secondary direction, $\vec{v}_{\scriptscriptstyle{-}}$: One isolated analytic solution.
	\end{itemize}

    \begin{figure}[H]
        \centering
        \includegraphics[width=\linewidth]{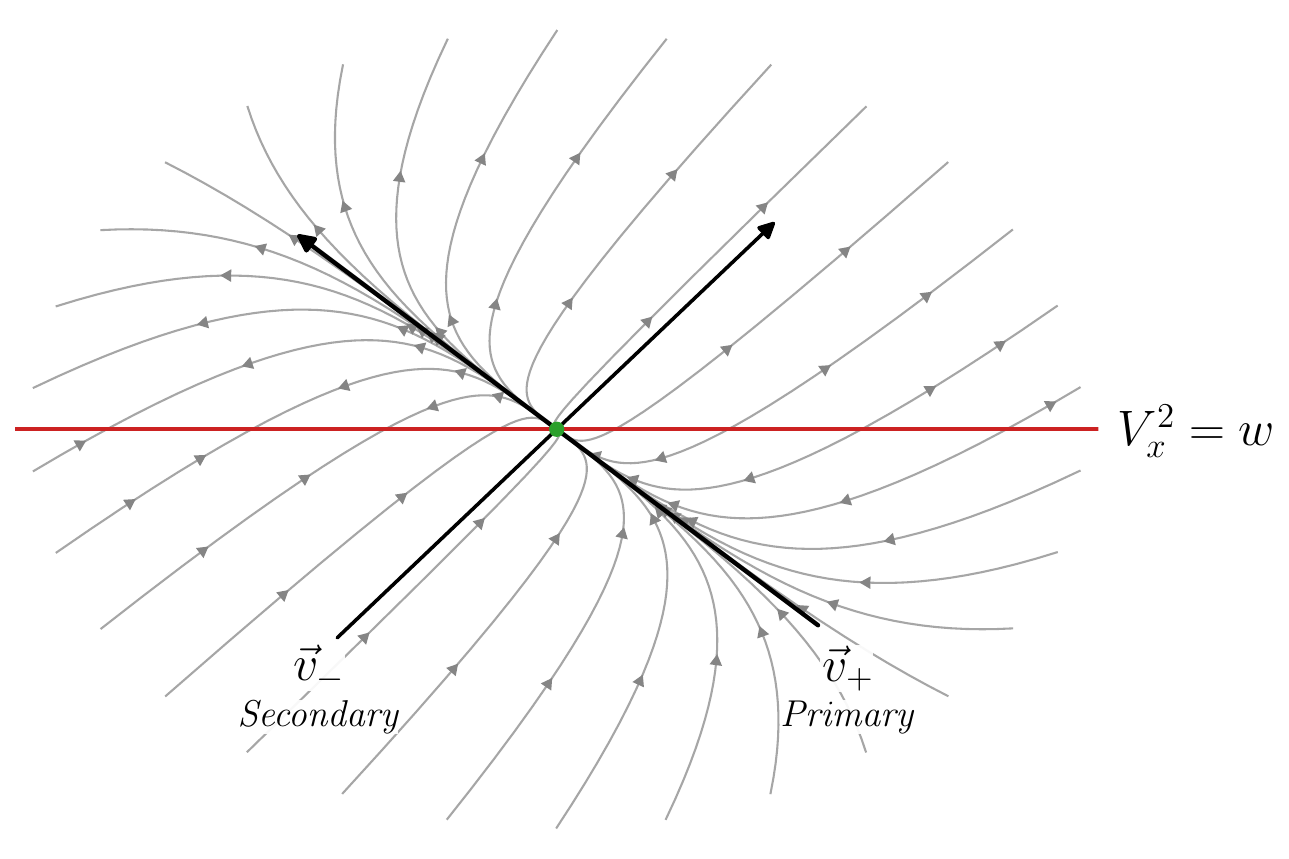}
        \label{fig:sonic-nondegennode}
    \end{figure}

    \vspace{5em}

    \end{ebox4}
\end{paracol}

\newpage

\noindent
\begin{paracol}{2}
\begin{ebox4}
	\vspace{0pt}
    \raggedright

    \setlength{\intextsep}{0pt}
    \setlength{\abovedisplayskip}{0pt}
    \setlength{\abovedisplayshortskip}{0pt}

    \begin{center}
        \textbf{Degenerate Node}
    \end{center}
	\begin{equation*}
		\begin{gathered}
			\Delta=0\,,\\
			\lambda_{\scriptscriptstyle{-}}=\lambda_{\scriptscriptstyle{+}}=-\frac{w}{2\ve}<0\,,\qquad \lambda_{\pm}\in\mathbb{R}\,.
		\end{gathered}
	\end{equation*}
	
	\begin{itemize}
		\item The two eigenvectors coalesce into one direction. The matrix $J_{\text{sp}}$ is no longer diagonalisable.
		\item A single locally analytic solution.
        \item A further one-parameter family of nonanalytic regular solutions that are generically $C^{1}$, but not $C^{2}$.
        \item For fixed $D$ and $w$, degenerate nodes are generically encountered only at isolated values of the shooting parameter $\eta_{0}$, if at all.
	\end{itemize}
    \begin{figure}[H]
        \centering
        \includegraphics[width=\linewidth]{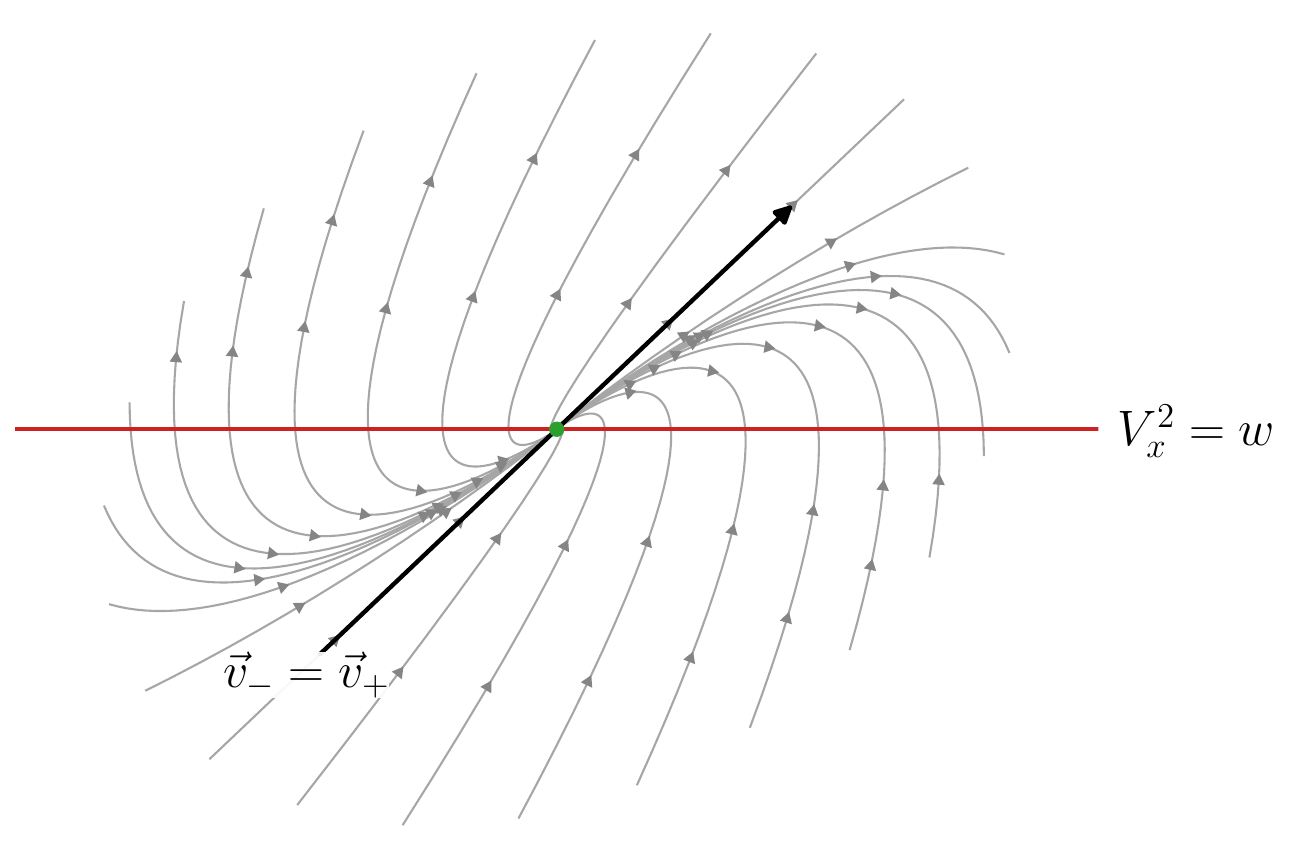}
        \label{fig:sonic-degennode}
    \end{figure}
    \vspace{1.1em}
\end{ebox4}
\switchcolumn
\begin{ebox4}
	\vspace{0pt}
    \raggedright

    \setlength{\intextsep}{0pt}
    \setlength{\abovedisplayskip}{0pt}
    \setlength{\abovedisplayshortskip}{0pt}

    \begin{center}
        \textbf{Focus}
    \end{center}
	\begin{equation*}
		\begin{gathered}
			\Delta<0\,,\\
			\lambda_{\scriptscriptstyle-}=\overline{\lambda_{\scriptscriptstyle+}} \in\mathbb{C}\setminus\mathbb{R}\,.
		\end{gathered}
	\end{equation*}
	
	\begin{itemize}
		\item The eigenvalues are complex conjugates, producing spiralling trajectories about the sonic equilibrium.
        \item There are no locally analytic or even regular physical solutions.
		\item $\dot{x}$ changes sign repeatedly, hence $x$ is not a monotonic parameter.
        \item $\{y,T,V_{x}^{2}\}$ are therefore not single valued functions of $x$ near the sonic point.
	\end{itemize}
    \begin{figure}[H]
        \centering
        \includegraphics[width=\linewidth]{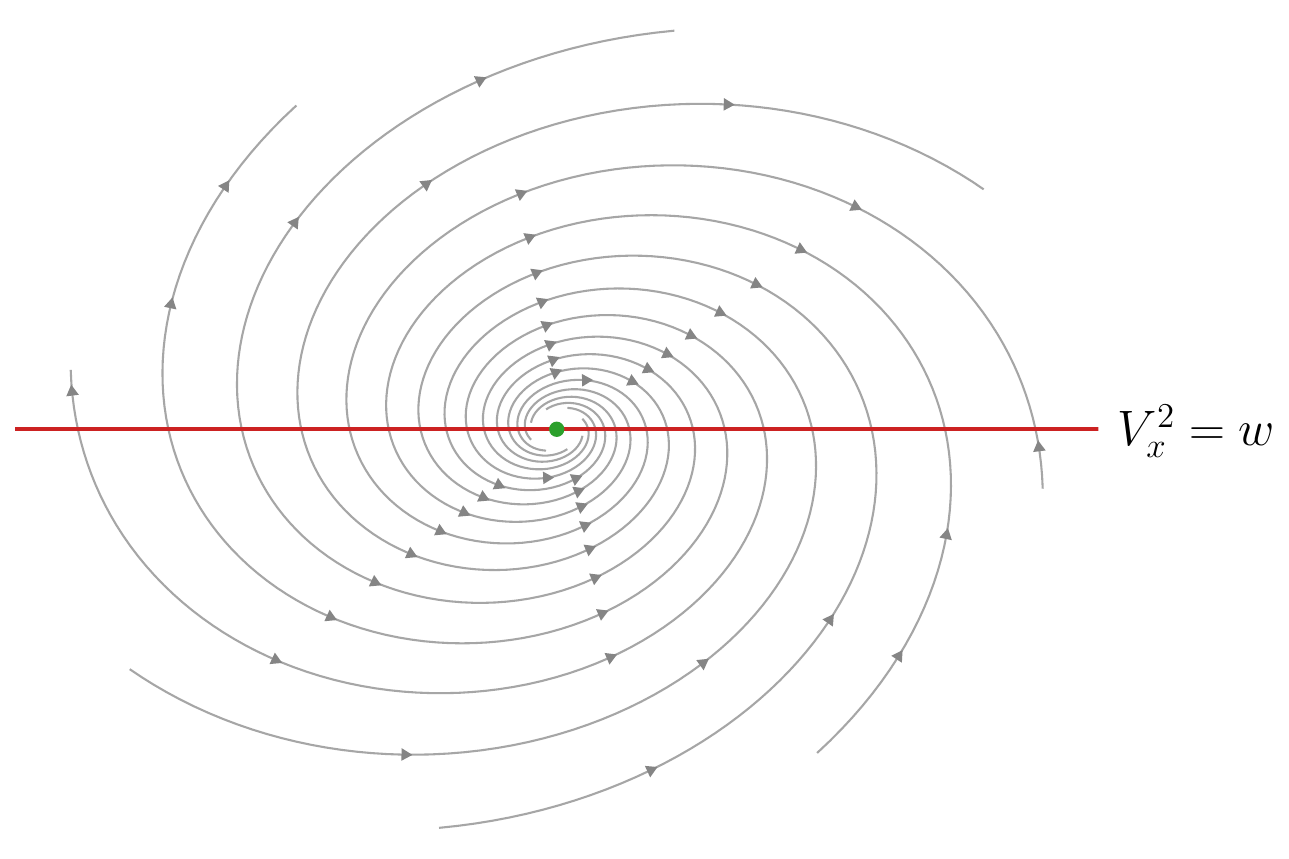}
        \label{fig:sonic-focus}
    \end{figure}
\end{ebox4}

\end{paracol}

\vspace{1em}

The dependence of the sonic point classification on the parameters in the problem can be visualised. Using the equalities given above, we can find the boundary values of $\ysp$ that separate each of the classifications. The explicit formulae are given in Appendix \ref{app:SonicPointDetails}, while Figure \ref{fig:sonicclassD4} shows the resulting classification for $D=4$. The dependence of this picture on the number of dimensions will be discussed in Section \ref{sec:6}.
\begin{figure}[H]
    \centering
    \includegraphics[width=1\linewidth]{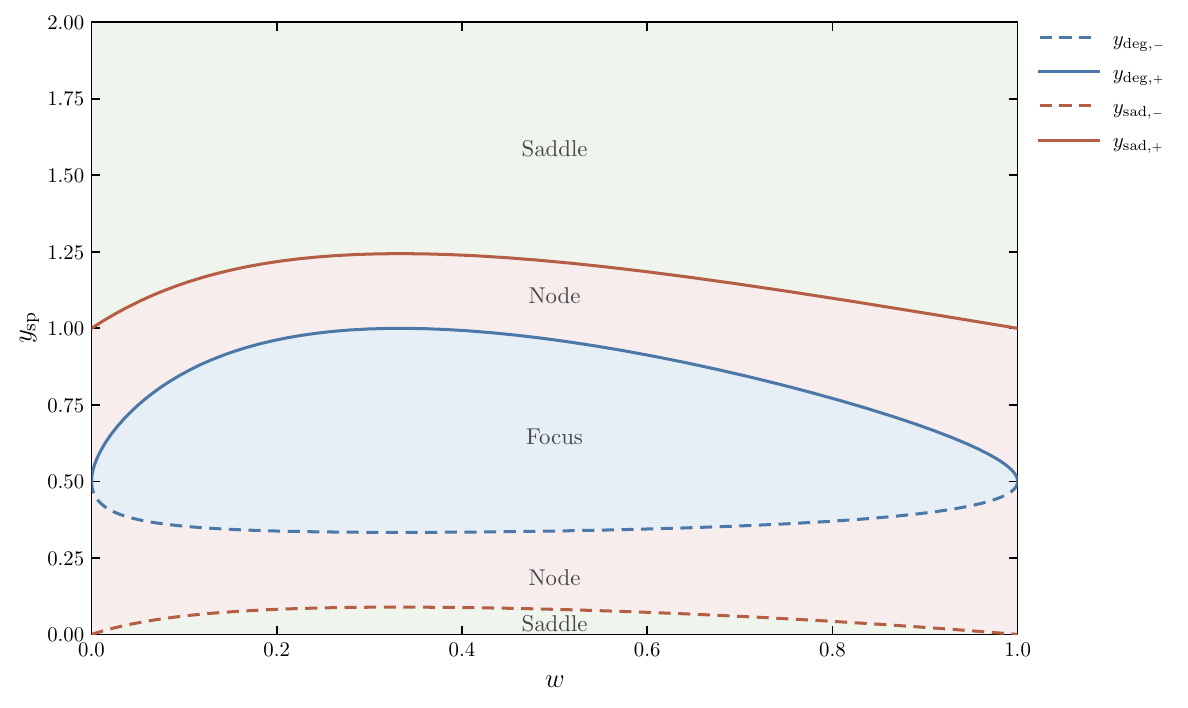}
    \caption{The local classification of the sonic equilibria in the $(w,\ysp)$ plane for $D=4$.}
    \label{fig:sonicclassD4}
\end{figure}

It is important to note that a change in the sonic point classification does not imply a change in the physical character of the critical GRHA solution. It does, however, have important consequences for the way in which we construct it, both numerically and analytically.

The reason is that we are interested in solutions that pass \textit{analytically} through the sonic point. The critical solution, and the other relativistic Hunter and Larson--Penston solutions, all satisfy this requirement. Although the analyticity requirement is the same for every admissible sonic point type, the relevant analytic crossing may be isolated, or belong to a continuous family of regular crossings that are generically nonanalytic \footnote{Allowing such nonanalytic crossings enlarges the space of similarity solutions as Whitworth and Summers \cite{Whitworth1985} demonstrated in the Newtonian case and as Ori and Piran discussed in the relativistic setting \cite{Ori:1989ps}.}. 

For a saddle crossing, or a crossing along the secondary direction of a node, regularity itself isolates the relevant analytic trajectory. Along the primary direction of a node, however, all members of the one-parameter family of regular trajectories have the same limiting tangent as the analytic one. Matching this tangent is therefore insufficient to distinguish the analytic solution from its nonanalytic neighbours.

The local classification consequently determines what information is needed to identify the analytic crossing. To make the connection to the shooting parameter $\eta_{0}$ precise, we now construct local Frobenius expansions in the original independent variable $x$.

\subsection{Frobenius Expansion and Analyticity}\label{sec:4.3}

Although the desingularised flow provides a useful geometric description of the behaviour near a sonic equilibrium, we need to translate the asymptotic behaviour of the desingularised trajectories into local expansions of the physical variables as functions of $x-\xsp$. This allows us to determine the finite limiting derivatives at the sonic point and, more importantly, to distinguish between the solutions that are merely regular and those that are analytic. For convenience, let us define
\begin{equation}
    \vec{\psi}\equiv \left(y,T,V_{x}^{2}\right)^{T}\,.
\end{equation}

Since the transverse eigenvectors have been normalised to have unit $x$ component, any analytic crossing tangent to one of the real, nondegenerate eigendirections must have the local Taylor form \footnote{At a degenerate node, the same Taylor expansion holds, but for the analytic trajectory tangent to the common eigendirection.}
\begin{equation}
    \vec{\psi}_{\text{an},\pm}(x) = \vec{\psi}_{\text{sp}}+\vec{d}_{\pm}(x-\xsp)+\mathcal{O}\left((x-\xsp)^{2}\right)\,,
    \label{eqn:TaylorSonic}
\end{equation}
where $\vec{\psi}_{\text{sp}}=(\ysp,\Tsp,w)^{T}$ and the physical tangent vectors are
\begin{equation}
    \vec{d}_{\pm}\equiv\begin{pmatrix}
        v_{\pm}^{(y)}\\
        \Tsp v_{\pm}^{(T)}\\
        w v_{\pm}^{(V)}
    \end{pmatrix}
    =\left.\frac{\diff{\vec{\psi}_{\text{an},\pm}}}{\diff{x}}\right|_{x=\xsp} 
    \label{eqn:limitinggradients}
\end{equation}
Matching one of these tangent vectors is necessary for a given solution to approach the corresponding regular eigendirection. However, as argued in the previous subsection, this is not always sufficient to establish \textit{analyticity}, because there can be an entire family of regular, but generally nonanalytic solutions, that share the same limiting tangent direction.

In this discussion, we will focus on a nondegenerate primary nodal crossing, where this distinction is essential. We take 
\begin{equation}
    p\equiv \frac{\lambda_{\scriptscriptstyle{-}}}{\lambda_{\scriptscriptstyle{+}}}>1\,,\qquad p\notin\mathbb{N}\,.
\end{equation}
A detailed derivation of the following result, along with a discussion of the secondary nodal, saddle and degenerate nodal cases is given in Appendix \ref{app:SonicPointDetails2}.

Writing $\vec{\psi}_{\text{an}}\equiv\vec{\psi}_{\text{an},\scriptscriptstyle{+}}$ for the analytic primary branch, the local Frobenius expansion takes the form
\begin{equation}
    \vec{\psi}(x)\sim \vec{\psi}_\text{an}(x)+
    \begin{cases}
        \sigma_{\scriptscriptstyle{\text{L}}}\,(x_{\text{sp}}-x)^{p}\,\,\vec{r}_{\text{sp}}+\cdots,
        & x<x_{\text{sp}}\,,\\
        \sigma_{\scriptscriptstyle{\text{R}}}\,( x-x_{\text{sp}})^{p}\,\,\vec{r}_{\text{sp}}+\cdots,
        & x>x_{\text{sp}}\,,
    \end{cases}
    \label{eqn:primarynodefrob}
\end{equation}
where the Frobenius vector fixes the relative amplitudes in the three variables and is normalised relative to the $y$-component
\begin{equation}
    \vec{r}_{\text{sp}}=\left(1,\frac{\Tsp(1-w)}{\ysp(1+w)},\frac{2w(1-w)}{\ysp(1+w)}\right)^{T}\,.
    \label{eqn:frobeniusvec}
\end{equation}
For a nonzero amplitude, each one-sided solution is $C^{\floor{p}}$ up to the sonic point, but not $C^{\ceiling{p}}$. Since $p>1$, all members of the family have finite first derivatives and are hence \textit{regular} in precisely this sense. 

Generically, this means that the amplitudes $\sigma_{\scriptscriptstyle{\text{L/R}}}$ label two one-parameter families of locally independent solutions tangent to the primary direction on each side of the nodal sonic point. Any solution that reaches the sonic point in this case has no unique real continuation beyond it if only regularity is required, and the full two-sided continuation is defined piecewise as in \eqref{eqn:primarynodefrob}.

This freedom survives the regularity conditions because the Frobenius contribution vanishes at the sonic point, together with its derivatives through to order $\floor{p}$. The amplitudes $\sigma_{\scriptscriptstyle{\text{L/R}}}$ are therefore not fixed by the compatibility condition $N=0$, nor the primary limiting gradients \eqref{eqn:limitinggradients}. However, analyticity supplies the stronger condition
\begin{equation}
    \sigma_{\scriptscriptstyle{\text{L}}} =\sigma_{\scriptscriptstyle{\text{R}}}=0\,.
\end{equation}

We can now relate this local freedom to the regular-centre shooting problem. In the phase space picture of Figure \ref{fig:PhaseSpace1}, changing $\eta_{0}$ selects a different trajectory emerging from the regular centre and hence changes the way that the sonic line is approached. For fixed $(w,\ve)$, each choice of $\eta_{0}$ determines a complete regular-centre trajectory. If this trajectory reaches a nodal sonic point along the primary direction, then it uniquely fixes both the limiting sonic data and the subleading approach to that point. Comparing it with the Frobenius form \eqref{eqn:primarynodefrob} therefore also completely determines the left nonanalytic amplitude $\sigma_{\scriptscriptstyle{\text{L}}}=\sigma_{\scriptscriptstyle{\text{L}}}(\eta_{0};w,\ve)$.

The requirement of analyticity through the sonic point therefore selects the values $\eta_{0}=\eta_{*}$ for which
\begin{equation}
    \sigma_{\scriptscriptstyle{\text{L}}}(\eta_{*};w,\ve)=0\,.
\end{equation}
For such a value, requiring $\sigma_{\scriptscriptstyle{\text{R}}}=0$ then fixes the unique analytic continuation on the supersonic side. Generically, this condition selects isolated values of $\eta_{0}$, giving a discrete set of regular-centre CSS solutions, of which the critical GRHA solution is one member. 

The shooting parameter must also be selected for a saddle or secondary nodal crossing. In those cases, however, regularity together with the selected limiting tangent already isolates the analytic local branch. There is no continuous family of regular nonanalytic crossings with the same tangent from which it must be distinguished. 

In the next section, we will see how this distinction is resolved numerically through a shooting procedure.

The crucial takeaway from this discussion is the following:
\begin{center}
    \textit{Within the regular-centre family, the shooting parameter $\eta_{0}$ fixes the left nonanalytic amplitude $\sigma_{\scriptscriptstyle{\text{L}}}=\sigma_{\scriptscriptstyle{\text{L}}}(\eta_{0};w,\ve)$. Tuning $\eta_{0}=\eta_{*}$ so that this amplitude vanishes selects the regular-centre trajectory that is analytic through the sonic point. Requiring the same analytic function to continue beyond the sonic point then fixes its unique supersonic continuation.}
\end{center}

\newpage
\section{The CSS Attractor}\label{sec:5}

In this section, we describe the numerical construction of analytic CSS spacetimes, focusing on the GRHA solution. The same construction can be applied to the GRHB solution; we discuss it in Appendix \ref{app:GRHB}.

First, we fix the dimension and equation of state, $(w,\ve)$. Imposing regularity at the centre $x\to-\infty$ determines the solution up to a free parameter $\eta_{0}$, as discussed in Section \ref{sec:3.4}. Our goal is to determine the values $\eta_*$ for which the solution crosses the sonic surface $V_x^2=w$ {\it analytically}, and then continues into the supersonic region. The local sonic point analysis of Section \ref{sec:4} provides the conditions that the analytic solution must satisfy. These joint requirements restrict the possible values of $\eta_0$, producing a discrete set of allowed $\eta_*$. 

We present the numerical construction in Section \ref{sec:5.1} and show the GRHA solution, its dependence on the equation of state and number of dimensions in Section \ref{sec:5.2}. 

\subsection{The Numerical Construction}\label{sec:5.1}

We now describe the algorithm for determining the allowed values of the ``shooting parameter" (or central density) $\eta_*$. For each trial value of $\eta_0$, we initialise the regular-centre expansion, as $x\to-\infty$, and integrate the desingularised equations outwards towards the sonic surface. The behaviour of this trajectory determines the type of sonic point encountered and allows us to estimate its limiting data. In other words, the sonic point value and the nature of its crossing are functions of $\eta_0$. 

The next step is to adjust $\eta_0$ until the regular-centre solution joins the desired analytic crossing. The strategy to identify this value depends on whether the sonic point is a saddle or a node. 

For a saddle crossing, the required trajectory is isolated and can be identified using forward integrations alone. Nearby trial values of $\eta_0$ produce two distinct forward outcomes, with the desired solution separating them. These outcomes bracket $\eta_*$, which we locate by bisection. An illustrative sketch is shown in Figure \ref{fig:SaddleTau}.

For a nodal crossing, we use an additional backward integration. This is particularly important along the primary nodal direction, where finite first derivatives do not guarantee analyticity. From the sonic data obtained with forward integration (meaning, initializing from the centre and reaching the sonic line), we construct the local Taylor expansion of the chosen analytic branch. We use this expansion to initialise a trajectory {\it on the subsonic side} of the sonic point and integrate it backwards towards the centre, as in Figure \ref{fig:ShootingTrajectories}. At $\eta_0=\eta_*$, this analytic trajectory coincides with the solution originating from the regular centre. Nearby trial values lead to two distinct backward outcomes, which again allow us to bracket $\eta_*$ and determine it by bisection.

Once $\eta_*$ and the analytic crossing branch have been selected, we use the same Taylor expansion to initialise the solution just beyond the sonic point and integrate forwards into the supersonic region. This analytic continuation is fixed by the selected crossing and requires no additional shooting parameter. 
\vskip 10pt
\noindent We now describe these steps in detail.

\subsubsection*{I. Subsonic Forward Integration}

For fixed $(w,\ve)$ and a trial value of $\eta_{0}$, initial data are generated from the regular-centre expansion. The leading terms of this expansion are
\begin{equation}
    \begin{aligned}
        S(x) &\sim \left(\frac{1+w-\ve(1-w)}{(1+w)(1+\ve)}\right)^{\frac{-\ve}{1+\ve}}e^{-\frac{2\ve x}{(1+w)(1+\ve)}}\\
        M(x) &\sim \frac{1+w}{1+w-\ve(1-w)}\ve^{2}\eta_{0}e^{\frac{2wx}{1+w}}\\
        \eta(x) &\sim \eta_{0}e^{2x}\\
        y(x) &\sim \frac{1-\ve}{1+\ve}\\
        V_{x}^{2}(x) &\sim \left(\frac{1+w-\ve(1-w)}{(1+w)(1+\ve)}\right)^{\frac{2}{1+\ve}}e^{\frac{2x(1+w-\ve(1-w))}{(1+w)(1+\ve)}}\\
        T(x) &\sim \left(\frac{1+w-\ve(1-w)}{(1+w)(1+\ve)}\right)^{\frac{2}{1+\ve}}e^{\frac{2x(1+w-\ve(1-w))}{(1+w)(1+\ve)}}
    \end{aligned}
    \label{eqn:asymptoticcentre}
\end{equation}
The initial value $x=x_{\scriptscriptstyle{\text{L}}}\ll0$ should be chosen such that any omitted terms in this expansion are below the desired accuracy. In practice, this condition can be checked by varying the position of $x_{\scriptscriptstyle{\text{L}}}$ and checking that the extracted $\eta_{*}$ remains unchanged.

This data is then evolved using the desingularised system introduced in Section \ref{sec:4} where $\xi$ was defined through
\begin{equation}
    \frac{\diff{x}}{\diff{\xi}}=w-V_{x}^{2}\,.
\end{equation}
Unlike the equations that are written directly with $x$ as the independent variable, the desingularised equations remain regular as $V_{x}^{2}\to w$. They can therefore be used to determine the limiting sonic point data
\begin{equation}
    \{S_{\text{sp}},M_{\text{sp}},\eta_{\text{sp}},y_{\text{sp}},T_{\text{sp}},\xsp\}\,,
\end{equation}
which in turn may be substituted into the eigenvalues \eqref{eqn:Eigenvalues} to determine whether the candidate sonic equilibrium is a saddle, node or focus.

At a nodal sonic point, both modes are attractive as $\xi\to\infty$. The limiting values may therefore be extracted simply from the asymptotic plateau of the desingularised integration. A focus is also attractive in desingularised time, but it is not an admissible transsonic solution because $x(\xi)$ changes direction repeatedly, causing the physical variables to become multivalued in $x$. Focus candidates are therefore rejected as they do not reach the regular sonic line.

\begin{figure}[H]
    \centering
    \includegraphics[width=0.8\linewidth]{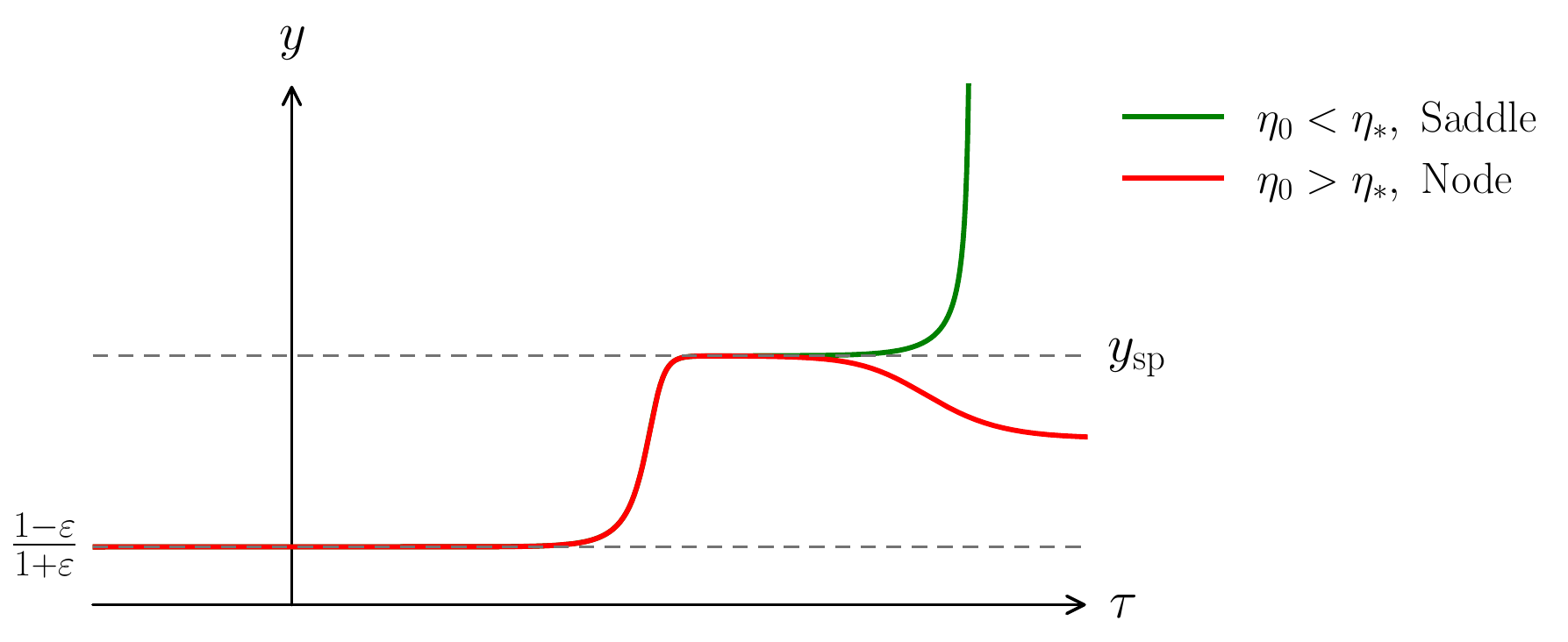}
    \caption{Forward integrations for two trial values of $\eta_{0}$ that bracket the analytic transsonic solution through a saddle sonic point. For $\eta_{0}<\eta_{*}$, the trajectory approaches the saddle along its stable $(-)$ direction, but is eventually expelled along the unstable $(+)$ direction to $y\to+\infty$. For $\eta_{0}>\eta_{*}$ the candidate sonic equilibrium is a node. The trajectory initially follows the secondary $(-)$ direction before the more slowly decaying primary $(+)$ mode dominates and carries it into a node. As $\eta_{0}$ approaches $\eta_{*}$ from either side, the trajectory remains near the common intermediate plateau for an increasingly long interval. The limiting saddle sonic point data can therefore be estimated from this plateau, as indicated in the figure.}
    \label{fig:SaddleTau}
\end{figure}

A saddle requires separate treatment because only one eigendirection is attractive. In the exact problem, with no numerical errors, the tuned regular-centre solution approaches the saddle along this stable direction, whereas nearby trial solutions eventually leave it along the unstable direction. However, numerical errors ensure that the saddle is never approached exactly and so its limiting data cannot be read off simply from the asymptotic value in $\xi$. Nevertheless, when $\eta_{0}$ is close to the value giving the analytic saddle crossing, a trial solution remains near the saddle for a long interval in $\xi$. As a regular saddle always makes $y$ diverge asymptotically, it is clear that the analytic solution lies on the boundary between a saddle and a node region. Candidate sonic point data may then be estimated from this intermediate plateau, as shown in Figure \ref{fig:SaddleTau}, and refined as the forward bracket is narrowed. 

\begin{figure}[H]
    \centering
    \includegraphics[width=0.5\linewidth]{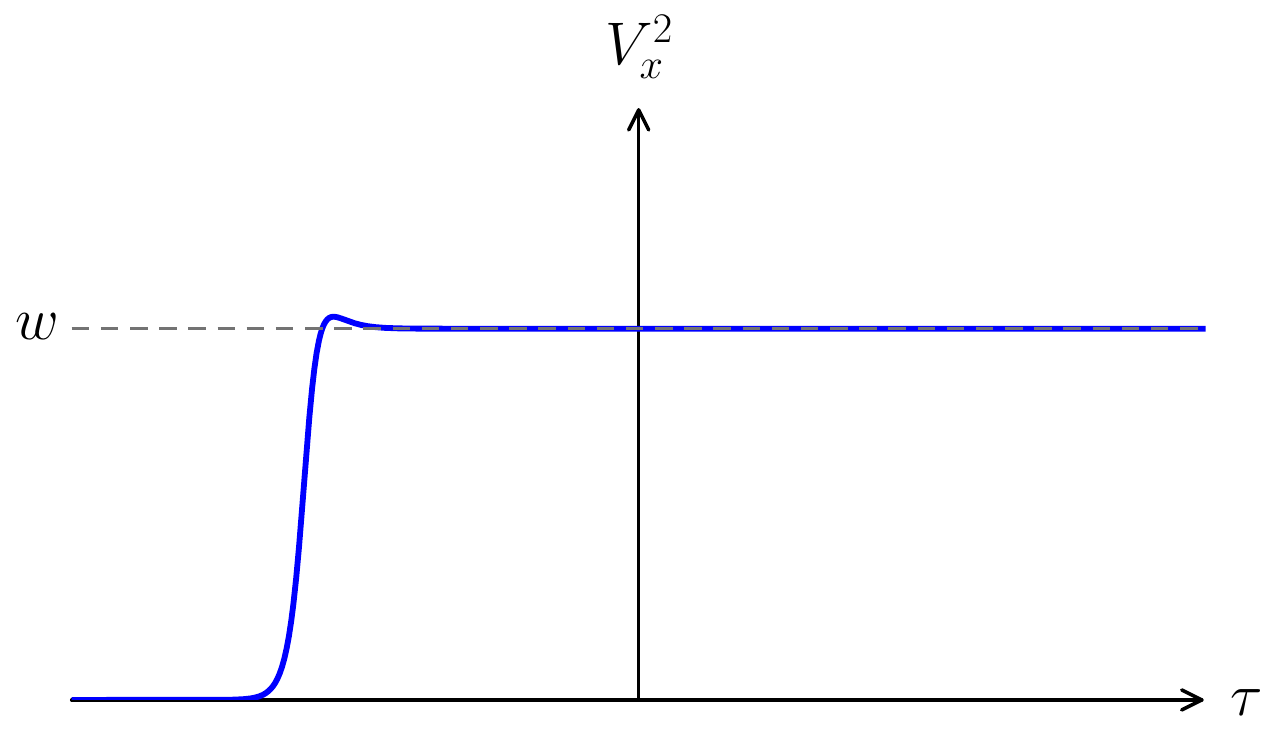}
    \caption{Example of an unphysical subsonic nodal trajectory, for which $V_{x}^{2}=w$ at a finite $\xi$ away from the regular sonic line. A physical nodal trajectory would have $V_x^2<w$ and asymptote to the speed of sound as $\xi\to\infty$.}
    \label{fig:UnphysicalNode}
\end{figure}

Finally, we make another comment on nodal sonic equilibria. They can sometimes lead to unphysical trajectories. For some trial values of $\eta_{0}$, the desingularised trajectory reaches $V_{x}^{2}=w$ away from the regular sonic line, continues into the supersonic region, and then approaches the candidate node from above. An example is shown in Figure \ref{fig:UnphysicalNode}. This trajectory is consequently multivalued as a function of $x$, and such a candidate is classified as unphysical for the same reason that a focal sonic point is.

After this first step, one has constructed a candidate regular solution, but does not yet establish analyticity as we cross the sonic point. In other words, this procedure determines the location and local geometry of the candidate sonic point for a given $\eta_{0}$ and $(w,\ve)$, but it does not by itself establish analyticity. As discussed in Section \ref{sec:4}, this requires the growing nonanalytic mode to be absent so that the regular-centre solution joins the analytic sonic trajectory. We now discuss how this requirement selects allowed values of $\eta_0$, which we denote by $\eta_*$.

\subsubsection*{II. Selection of $\boldsymbol{\eta_{0}}$} 

\noindent\textit{Nodal crossings.} We first describe the procedure for a nondegenerate primary node and use $y$ as the representative variable. The other variables contain the same Frobenius amplitude, $\sigma_{\scriptscriptstyle{\text{L}}}$, with fixed relative coefficients as shown in \eqref{eqn:PrimaryNodeFrob}.

\begin{figure}[H]
    \centering
    \includegraphics[width=0.8\linewidth]{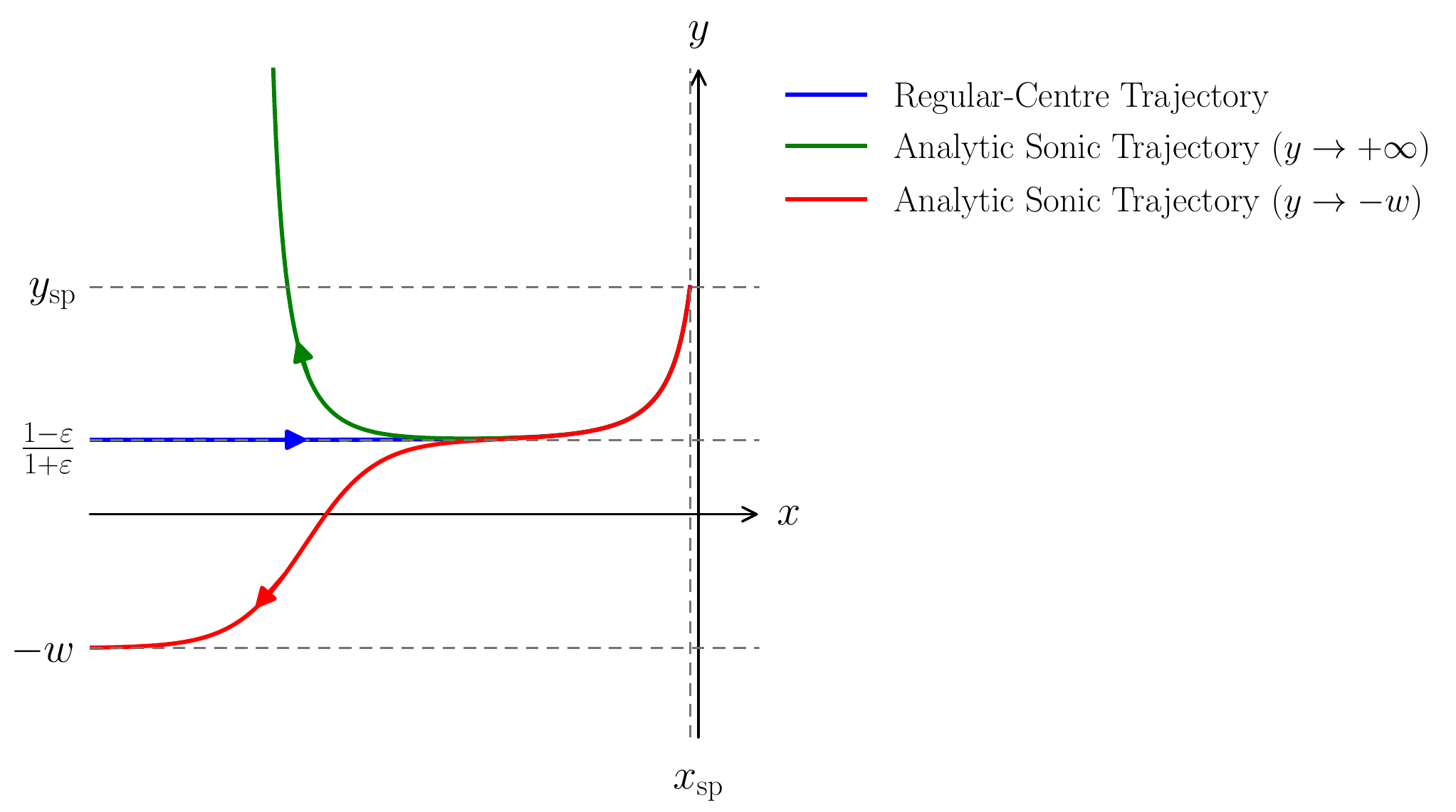}
    \caption{Schematic representation of the different possible backward trajectories. As $\eta_{0}$ approaches $\eta_{*}$, a nearby trajectory tracks the regular-centre trajectory for an increasingly long interval before entering one of the two asymptotic basins.}
    \label{fig:ShootingTrajectories}
\end{figure}

In principle, $\sigma_{\scriptscriptstyle{\text{L}}}$ could be obtained by fitting the forward solution to its Frobenius expansion. For a primary node, however, the nonanalytic contribution is subleading to the analytic one as the sonic point is approached. Extracting it would therefore require subtracting nearly equal quantities over an intermediate fitting window. We instead use backward shooting, which avoids the direct extraction of the small Frobenius contribution by using the sonic point data obtained from the forward integration to reconstruct the corresponding analytic trajectory through the sonic point. Rather than measuring its magnitude, the sign of $\sigma_{\scriptscriptstyle{\text{L}}}$ is inferred from the asymptotic basin reached by this backward-shot analytic trajectory. This converts the global matching condition into a binary classification problem that can be solved by bisection. This procedure is illustrated in Figure \ref{fig:ShootingTrajectories}. We now describe the steps in detail.

For a given trial $\eta_{0}$, we select an analytic sonic branch $(\pm)$ and use its Taylor expansion to generate initial data for the analytic trajectory immediately before the sonic point at
\begin{equation}
    x=\xsp-\delta\,,\qquad \delta>0\,.
    \label{eqn:localcoord}
\end{equation}
For $y$, this means
\begin{equation}
    y_{\pm}(\xsp-\delta)=\ysp-v_{\pm}^{(y)}\delta+\mathcal{O}\left(\delta^{2}\right)\,,
    \label{eqn:Taylorysonic}
\end{equation}
with the analogous expressions for the remaining variables given in \eqref{eqn:TaylorSonic}. This data is then evolved backwards, away from the sonic point and towards decreasing $x$.

To explain the global matching condition, let us first consider the idealised problem in which the sonic data and integration are exact, and the Taylor series is retained to all orders.

Let us denote the solution obtained by integrating forwards from the regular centre by $y_{\text{rc}}(x;\eta_{0})$. Its approach to a primary nodal sonic point was derived in Section \ref{sec:4.3}. Using the local coordinate $\delta$ defined in \eqref{eqn:localcoord}, the local expansion is
\begin{equation}
    y_{\text{rc}}(\delta;\eta_{0}) \sim y_{\text{an}}(\delta;\eta_{0})+\sigma_{\scriptscriptstyle{\text{L}}}(\eta_{0}) \delta^{p}+\cdots\,,
\end{equation}
where $y_{\text{an}}$ is the complete analytic Taylor series, $\sigma_{\scriptscriptstyle{\text{L}}}$ is the amplitude of the nonanalytic mode and $p>1$ is the Frobenius exponent. By contrast, the exact backward initial data lie on the analytic curve so that
\begin{equation}
    y_{\text{back}}(\delta;\eta_{0})= y_{\text{an}}(\delta;\eta_{0})\,.
\end{equation}
Hence the initial separation is given entirely by the nonanalytic sector
\begin{equation}
    y_{\text{rc}}(\delta;\eta_{0})-y_{\text{back}}(\delta;\eta_{0})=\sigma_{\scriptscriptstyle{\text{L}}}(\eta_{0})  \delta^{p}+\cdots\,.
    \label{eqn:forbackdif}
\end{equation}
so that the two trajectories coincide precisely when $\eta_{0}=\eta_{*}$ satisfies
\begin{equation}
    \sigma_{\scriptscriptstyle{\text{L}}}(\eta_{*})=0\,.
\end{equation}
This is the exact condition that the solution originating from the regular centre joins the analytic trajectory passing through the sonic point.

Assuming that this zero is simple, the nonanalytic amplitude may be expanded as
\begin{equation}
    \sigma_{\scriptscriptstyle{\text{L}}}(\eta_{0}) \sim A(\eta_{0}-\eta_{*})+ \mathcal{O}\left((\eta_{0}-\eta_{*})^{2}\right)\,, \qquad A\neq0\,.
\end{equation}
The sign of separation in \eqref{eqn:forbackdif} therefore changes as $\eta_{0}$ passes through $\eta_{*}$. At $\eta_{0}=\eta_{*}$, the backward-shot analytic trajectory coincides with the regular-centre trajectory and consequently returns to the centre under backward evolution. This centre-returning trajectory acts as a separatrix between two distinct backward asymptotic basins. Nearby shots with $\eta_{0}<\eta_{*}$ and $\eta_{0}>\eta_{*}$ lie on opposite sides of the separatrix and are carried into different asymptotic regimes. The two generic basin outcomes, together with the nongeneric separatrix outcome, can be identified as:
\begin{itemize}
    \item $y\to+\infty$;
    \item $y \to \frac{1-\ve}{1+\ve}$, corresponding to return to the regular centre;
    \item $y\to -w$, corresponding to the backward-attracting Kantowski--Sachs regime.
\end{itemize}
The first and third outcomes occur on opposite sides of the centre-returning separatrix. Which outcome corresponds to $\sigma_{\scriptscriptstyle{\text{L}}}>0$ can only be determined by numerical shooting, but this association is not required for the bisection procedure that we use.

To locate $\eta_{*}$ we consequently have a simple algorithm. The forward integration, sonic point extraction and backward shooting are repeated for different values of $\eta_{0}$ until two trial values, $\eta_{\text{a}}$ and $\eta_{\text{b}}$, produce two different non-central outcomes. Provided that the zero is simple and unique within the resulting interval, continuity implies that these two values bracket the analytic solution
\begin{equation}
    \eta_{\text{a}}<\eta_{*}<\eta_{\text{b}}\,.
\end{equation}
The bracket is then narrowed by bisection. At every bisection step, the complete forward extraction and backward classification are repeated at the midpoint. The endpoint of the bracket with the same backward outcome as the midpoint is then replaced, and the process continues until the desired relative bracket width is reached. 

This discussion so far has assumed exact arithmetic. In reality, however, finite-order Taylor truncation, errors in the extracted sonic point data, round-off and integration error prevent the backward initial data from lying exactly on the analytic sonic trajectory. These errors do not invalidate the method, but they modify its numerical realisation. By displacing the backward-shot trajectory relative to the exact centre-returning separatrix, they shift the observed basin transition value from the true value $\eta_{*}$ to a nearby numerical value $\eta_{*}^{\text{num}}$.

Let $\Delta \vec{u}$, where $\vec{u}$ is defined in \eqref{eqn:desingvars}, denote the total error in the initial data for the backward integration. Locally, this error can be decomposed into a component tangent to the selected analytic sonic trajectory and a component along the complementary Frobenius direction. The latter produces an effective excitation of the nonanalytic mode, whose amplitude we denote by $\delta\sigma_{\text{num}}$
\begin{equation}
    \Delta y_{\text{na}}= \delta\sigma_{\text{num}}\delta^{p}\,,
    \label{eqn:naerror}
\end{equation}
where $\Delta y_{\text{na}}$ is the nonanalytic displacement of the backward initial data from the exact analytic trajectory. The difference between the forward and backward trajectories is consequently modified to \footnote{In the exact problem, the forward and backward trajectories correspond to the same sonic point data and analytic branch, meaning that they also have identical Taylor sectors. Numerically, these sectors also agree, but only to within the working precision used. Any residual analytic mismatch becomes relevant once the physical Frobenius contribution has been reduced to the numerical error floor. In this problem, this effect is negligible.}
\begin{equation}
    y_{\text{rc}}(\delta;\eta_{0})-y_{\text{back}}(\delta;\eta_{0}) \sim \left(\sigma_{\scriptscriptstyle{\text{L}}}(\eta_{0})-\delta\sigma_{\text{num}}\right)\delta^{p}\,.
\end{equation}
The observed basin change consequently occurs when
\begin{equation}
    \sigma_{\scriptscriptstyle{\text{L}}}(\eta_{*}^{\text{num}})=\delta\sigma_{\text{num}}\,,
\end{equation}
rather than when $\sigma_{\scriptscriptstyle{\text{L}}}=0$. Expanding around the simple zero and assuming that $\delta\sigma_{\text{num}}$ is approximately constant across the final bracket gives
\begin{equation}
    \eta_{*}^{\text{num}}-\eta_{*}\simeq \frac{\delta\sigma_{\scriptscriptstyle{\text{num}}}}{A}\,,
\end{equation}
which quantifies the displacement of the numerically determined value from the exact one. Furthermore, if $\abs{A}$ is small, this makes the extraction of $\eta_{*}$ intrinsically ill-conditioned.

The final bisection width measures only the uncertainty in locating the transition of the \textit{numerical} problem. It does not determine the number of digits for which $\eta_{*}^{\text{num}}$ and the true value $\eta_{*}$ agree. This must be established by varying $\delta$, the Taylor order, the regular-centre starting point, the working precision and the integration tolerances. 

\vspace{1em}

\noindent {\it Comments on numerical precision.} This discussion of the numerical errors also identifies the truncation order of the sonic point Taylor expansion as a particularly important choice. Increasing the order reduces the truncation error, but, less obviously, the expansion must be carried to a \textit{minimum} order for the backward initialisation to converge to the analytic sonic trajectory as the starting point is moved towards the sonic point.

If the Taylor expansion is truncated after order $N$, then the error that is projected onto the nonanalytic sector is 
\begin{equation}
    \Delta y_{\text{na}} \sim \mathcal{O}\left(\delta^{N+1}\right)\,.
\end{equation}
Using \eqref{eqn:naerror}, the corresponding truncation-induced amplitude is
\begin{equation}
    \delta\sigma_{\text{tr}} \sim \mathcal{O}\left(\delta^{N+1-p}\right)\,.
\end{equation}
Consequently, the truncation order $N$ must be chosen such that 
\begin{equation}
    N>p-1
    \label{eqn:truncord}
\end{equation}
for the truncation-induced nonanalytic amplitude to decrease as $\delta\to0$. This implies that a linear expansion is sufficient when $1<p<2$, whereas a quadratic expansion is required when $2<p<3$. This exponent, $p$, becomes larger as the number of dimensions is increased making higher Taylor orders necessary.

\vspace{1em}

\noindent\textit{Secondary crossings.} The preceding construction extends to a secondary node crossing, but the local expansion must now be interpreted as a linearised variation about the secondary trajectory, with the perturbation being by the primary mode. For a sufficiently small primary-mode amplitude, the difference between the regular-centre and backwards-shot analytic trajectories takes the linearised form
\begin{equation}
    y_{\text{rc}}(\delta;\eta_{0})-y_{\text{back}}(\delta;\eta_{0})\sim \rho_{\scriptscriptstyle{\text{L}}}(\eta_{0})\delta^{\frac{1}{p}}+\cdots\,,
\end{equation}
where $0<1/p<1$. This expression is only valid while the perturbation remains small relative to the leading $\mathcal{O}(\delta)$ displacement along the secondary trajectory. For any nonzero value of $\rho_{\scriptscriptstyle{\text{L}}}$, this condition eventually fails as $\delta\to0$. The exact trajectory then approaches the sonic point along the primary direction. In order for the trajectory to not be pulled into the primary direction, a secondary analytic crossing therefore requires 
\begin{equation}
    \rho_{\scriptscriptstyle{\text{L}}}(\eta_{*})=0\,.
\end{equation}
Near a simple zero, trial values on opposite sides of $\eta_{*}$ again produce backward shots in the two different asymptotic basins. The same basin-bisection algorithm therefore applies without modification. 

The preceding numerical-error analysis also carries over after replacing $\sigma_{\scriptscriptstyle{\text{L}}}$ by $\rho_{\scriptscriptstyle{\text{L}}}$ and $p$ by $1/p$. In particular, since for a secondary node $0<1/p<1$, only the linear Taylor expansion is ever needed for the backward shooting to be well-defined. \footnote{An alternative forward-bisection procedure may be used to locate a secondary node solution. Whenever such a solution exists, it is observed to lie at the boundary, as $\eta_{0}$ is varied, between physical and unphysical nodal sonic points (see Figure \ref{fig:weta0plot}). The critical value $\eta_{*}$ may therefore also be located by bisecting these two forward outcomes, analogously to the saddle search.}

\vspace{1em}

\noindent\textit{Saddle crossings.} An analytic saddle crossing is easier to identify numerically because a binary selection condition can be constructed using only the forward integration. The only transonic saddle solution passing from a subsonic region to a supersonic region is the isolated analytic trajectory along the $(-)$ branch. As illustrated in Figure \ref{fig:SaddleTau}, only the exact solution with $\eta_{0}=\eta_{*}$ approaches the saddle, while nearby values produce a physical nodal passage on one side and a trajectory with $y\to+\infty$ on the other. Their boundary is the analytic saddle solution and can be located by the bisection of these two forward outcomes.

\subsubsection*{III. Supersonic Forward Integration}

After the shooting parameter has been determined, the forward subsonic integration is repeated at $\eta_{0}=\eta_{*}^{\text{num}}$ to obtain the final sonic point data. The same analytic branch used in the backward shooting is then initialised using \eqref{eqn:TaylorSonic} just beyond the sonic point at
\begin{equation}
    x=\xsp+\delta\,.
\end{equation}
In the exact problem, evolving this data towards increasing $x$ generates the analytic supersonic continuation. In the numerical problem, however, Taylor truncation, round-off and finite-precision errors once again produce a small complementary Frobenius component. 

The supersonic integration must therefore be repeated for several values of $\delta$, Taylor order and working precision to confirm convergence of the solution. Once this convergence is established, the global solution is classified from its supersonic behaviour as defined in Section \ref{sec:2.3} as
\begin{itemize}
    \item Asymptotically quasi-static: As $x\to+\infty$, $y\to1$;
    \item Asymptotically Minkowski, Class A: as $x\to x_{0}$, $y\to\infty$;
    \item Asymptotically Minkowski, Class B: as $x\to \infty$, $y\to y_B$ with $y_B>1$.
\end{itemize}

\medskip
\begin{eBox3}
\noindent\textbf{Summary of The Algorithm.} For convenience, the complete procedure for fixed $(w,\ve)$ is:

\begin{itemize}
    \item[1)] Choose a trial $\eta_{0}$, initialise the regular-centre expansion using \eqref{eqn:asymptoticcentre} at $x_{\scriptscriptstyle{\text{L}}}\ll0$, and integrate the desingularised system towards the sonic surface.
    \item[2)] Extract the candidate sonic data and determine the sonic point type from the eigenvalues \eqref{eqn:Eigenvalues}. Focal and non-monotonic nodal solutions should be rejected as unphysical.
    \item[3)] For a node, initialise the selected analytic branch at $\xsp-\delta$, integrate backwards and record whether $y\to+\infty$ or $y\to -w$. Repeat for different $\eta_{0}$ until opposite outcomes bracket the root. For a saddle, form the bracket directly from the physical nodal and $y\to+\infty$ forward outcomes.
    \item[4)] Bisect the bracket, repeating the complete forward extraction and the appropriate nodal or saddle classification at every midpoint, until the desired relative width is reached. Read off $\eta_{*}^{\text{num}}$ as the midpoint of the final bracket.
    \item[5)] Set $\eta_{0}=\eta_{*}^{\text{num}}$ and recompute the subsonic solution and sonic data.
    \item[6)] Initialise the same analytic branch on the supersonic side at $\xsp+\delta$ and integrate forward to build the supersonic solution.
\end{itemize}
\end{eBox3}

Once a solution has been found at one point in the $(w,\ve)$ plane, the same branch can be continued efficiently to nearby parameter values using the preceding value of $\eta_{*}^{\text{num}}$ as the centre of the next search interval. This allows the construction to be automated over a grid in parameter space. For example, one may fix $\ve$, begin at small $w$, and then continue the solution towards $w=1$, before repeating the procedure at neighbouring values of $\ve$.

The continuation must track changes in the sonic point geometry automatically, since these determine the appropriate bracketing method. At every new parameter value, a forward scan over $\eta_{0}$ supplies the candidate sonic point data, from which the eigenvalues \eqref{eqn:Eigenvalues} and physical admissibility of each candidate are determined. For example, the saddle-bracketing procedure is invoked when the scan identifies a saddle-type outcome adjacent to a physical nodal outcome as $\eta_{0}$ is varied (see Figure \ref{fig:weta0plot}). If the saddle region instead borders only unphysical nodal outcomes, no admissible saddle crossing is identified at that boundary, and the algorithm employs the nodal backward-shooting search instead.

A second change can occur within the nodal region when the solution passes from the secondary $(-)$ branch to the primary $(+)$ branch as $(w,\ve)$ is varied. The continuation algorithm first attempts to construct a bracket using the analytic branch selected at the preceding parameter value. If no valid bracket is found within the prescribed search interval, the alternative branch is tested. If this alternative branch returns a bracket and the solution converges, then the new branch is accepted.

These tests allow the code to select the appropriate shooting branch and bracketing procedure without manual intervention. We use this automated continuation to map the properties of the GRHA solution as the equation of state parameter $w$ and the number of dimensions $D$ are varied. The same approach may be used to search for the other analytic solutions, GRLP, GRHB (discussed in Appendix \ref{app:GRHB}) and so on.

\subsection{Results}\label{sec:5.2}

We first present the GRHA solutions in four dimensions, where they may be benchmarked against existing results in the literature, before examining how their properties change with the number of dimensions. Our numerical survey covers the parameter range
\begin{equation}
    10^{-4}\leq w\leq 0.99\,,\qquad 4\leq D\leq 6\,,
\end{equation}
although the convergence of the supersonic solution deteriorates noticeably as $D\to6$. There are two main numerical difficulties as the number of dimensions is increased. The first is the increasing Frobenius exponent $p$, which requires progressively higher-order sonic point data to initialise the backwards shooting and the supersonic continuation reliably. The second is the increasing sensitivity of the integration to the working precision and numerical tolerances, caused by the need to distinguish between increasingly nearby trajectories.

The purpose of this survey is to determine qualitative trends as the number of dimensions is increased, rather than to provide high-precision numerics. We therefore do not attach formal errors to the results, as an exhaustive convergence study has not been performed at every point in parameter space. As such, the transition values quoted below should be interpreted as only being accurate to the resolution of the numerical scan.

\subsubsection*{Four Dimensions}

Applying the construction of the preceding subsection reproduces the known $D=4$ GRHA branch \cite{Ori:1989ps}, allowing us to benchmark the numerics before continuing to higher dimensions.

\begin{figure}[H]
    \centering
    \begin{subfigure}[t]{0.48\textwidth}
        \includegraphics[width=\linewidth]{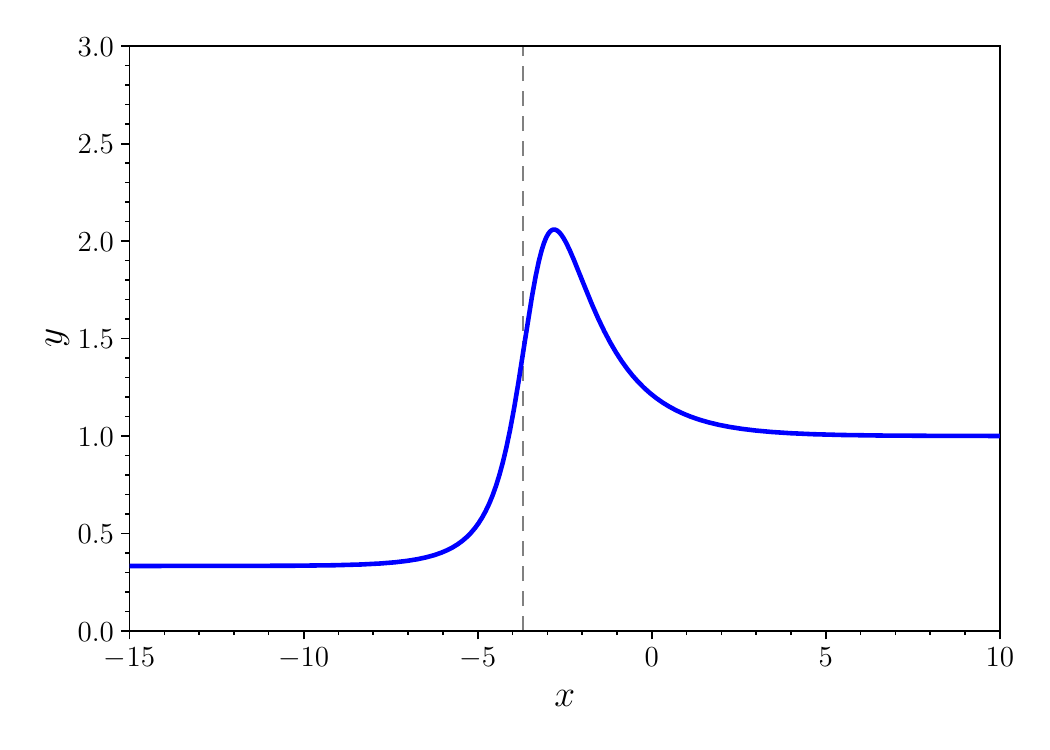}
    \end{subfigure}\hfill
    \begin{subfigure}[t]{0.48\textwidth}
        \includegraphics[width=\linewidth]{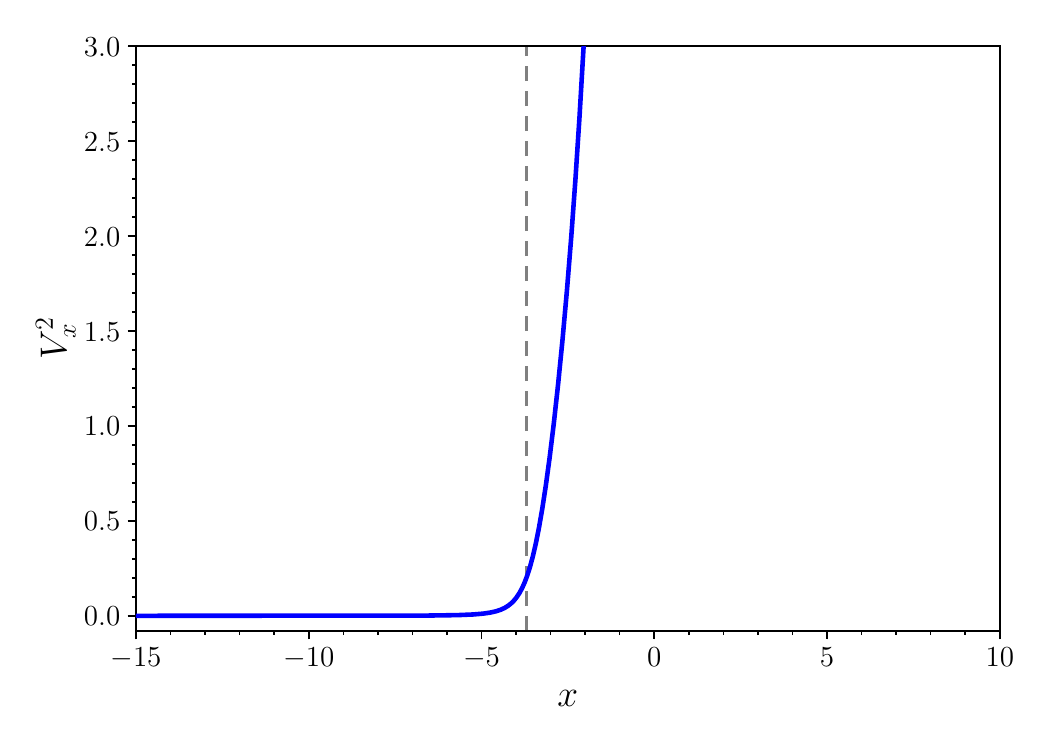}
    \end{subfigure}

    \medskip

    \begin{subfigure}[t]{0.48\textwidth}
        \includegraphics[width=\linewidth]{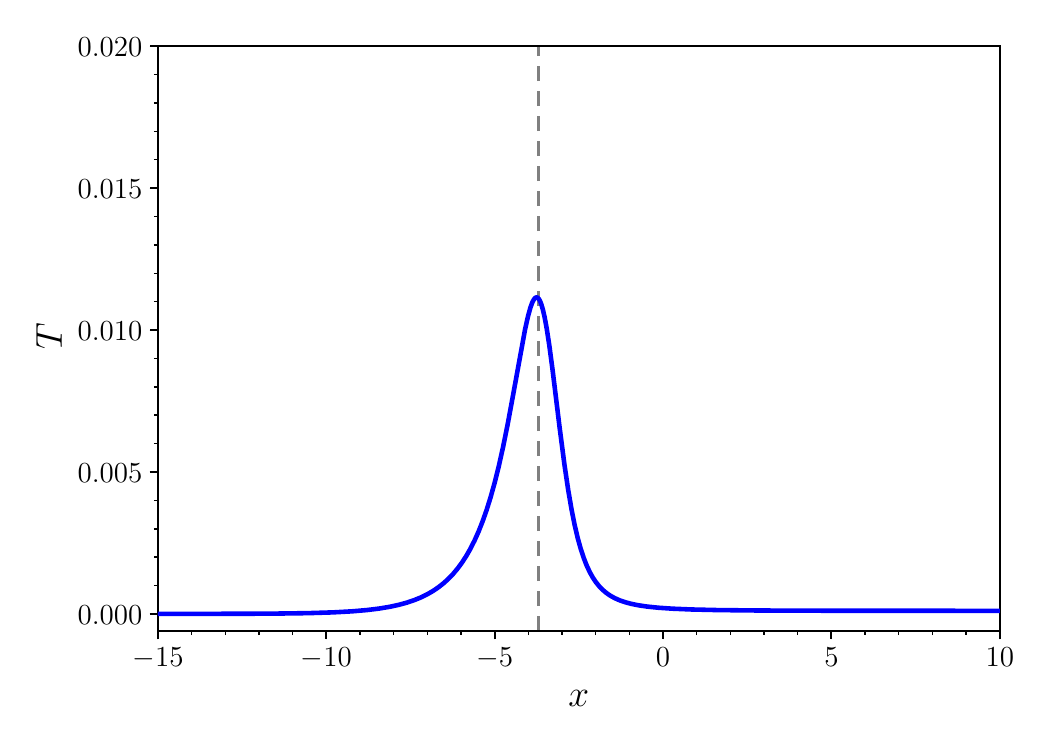}
    \end{subfigure}\hfill
    \begin{subfigure}[t]{0.48\textwidth}
        \includegraphics[width=\linewidth]{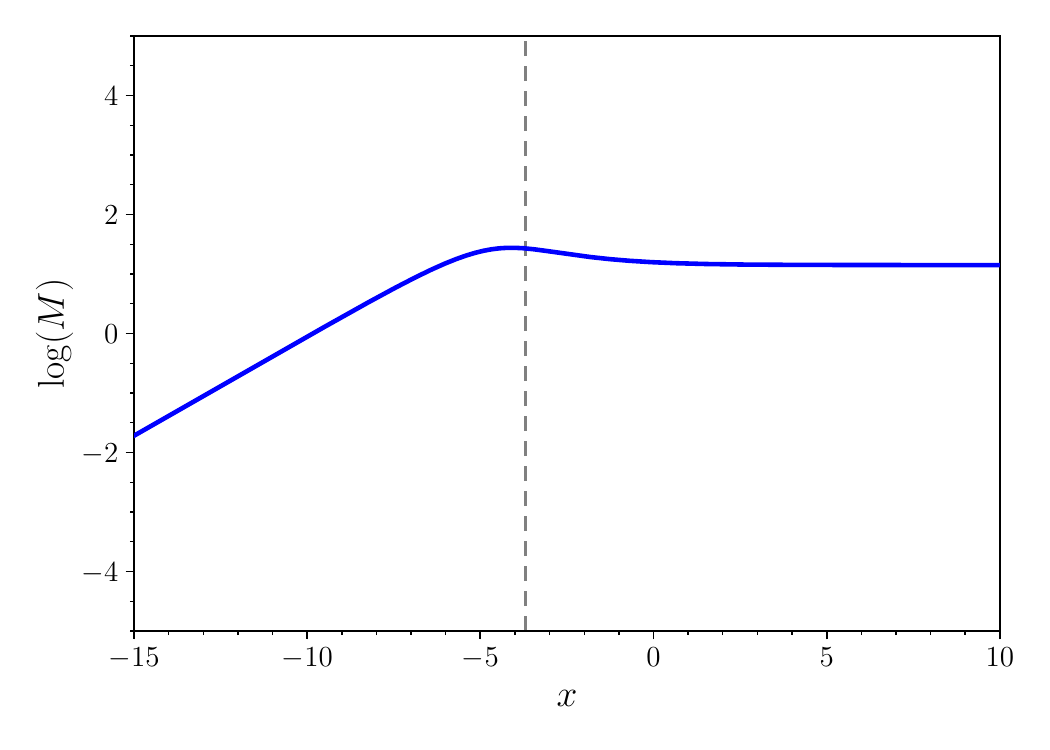}
    \end{subfigure}
    \caption{The $D=4$ GRHA solution for $w=0.2$, for which the future is asymptotically quasi-static. The vertical dashed line marks the sonic point. The solution approaches $y\to1$ at large $x$, while the radial velocity remains finite and outgoing.}
    \label{fig:GRHAqsplots}
\end{figure}

Two qualitatively different future asymptotics can occur along this branch, corresponding to asymptotically quasi-static solutions at small $w$ and asymptotically Minkowski at larger $w$. Representative profiles of these two behaviours are shown in Figures \ref{fig:GRHAqsplots} and \ref{fig:GRHAMinkPlots} respectively. Plots for the remaining variables may be found in Appendix \ref{app:GRHAPlots}.

\begin{figure}[H]
    \centering
    \begin{subfigure}[t]{0.48\textwidth}
        \includegraphics[width=\linewidth]{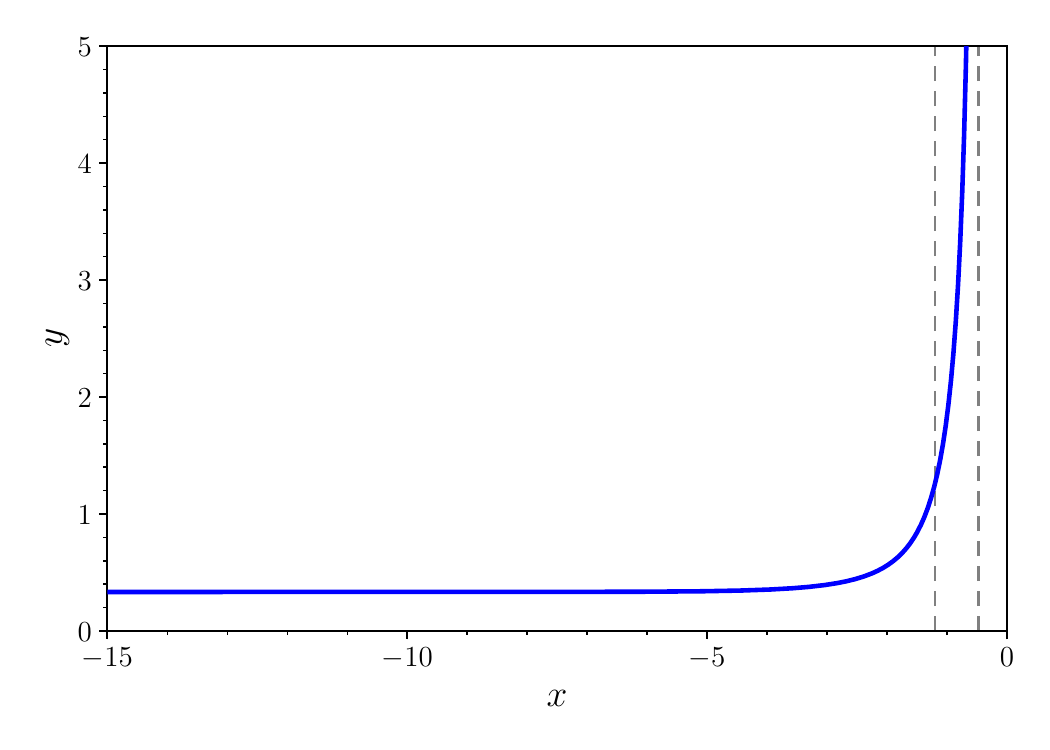}
    \end{subfigure}\hfill
    \begin{subfigure}[t]{0.48\textwidth}
        \includegraphics[width=\linewidth]{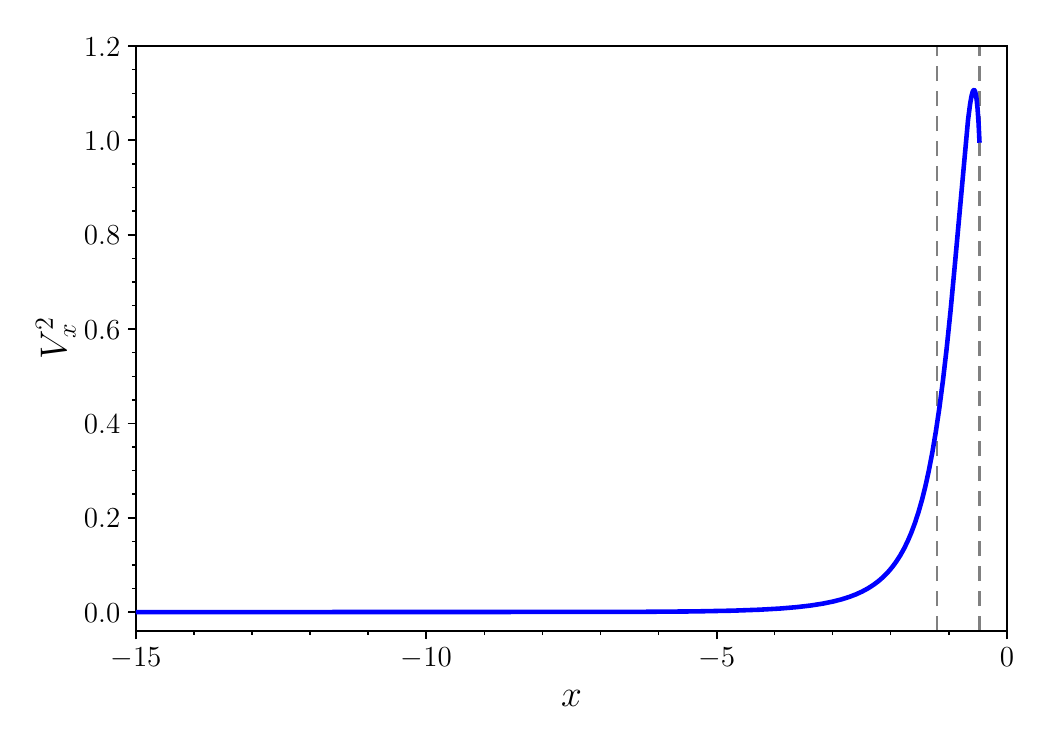}
    \end{subfigure}

    \medskip

    \begin{subfigure}[t]{0.48\textwidth}
        \includegraphics[width=\linewidth]{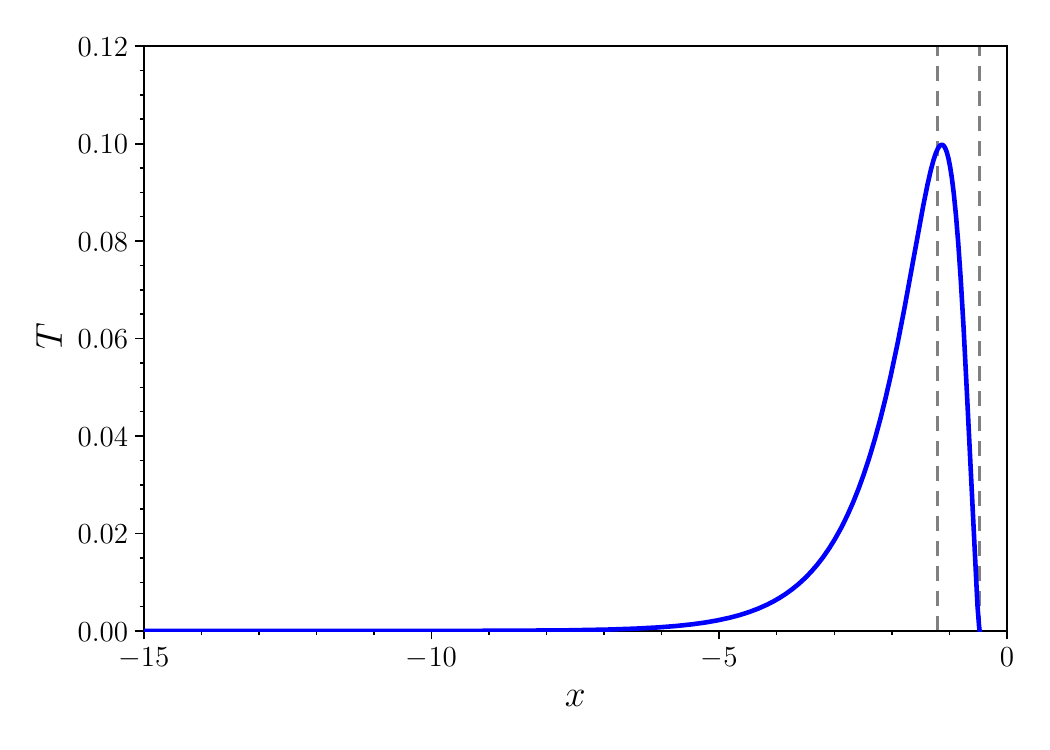}
    \end{subfigure}\hfill
    \begin{subfigure}[t]{0.48\textwidth}
        \includegraphics[width=\linewidth]{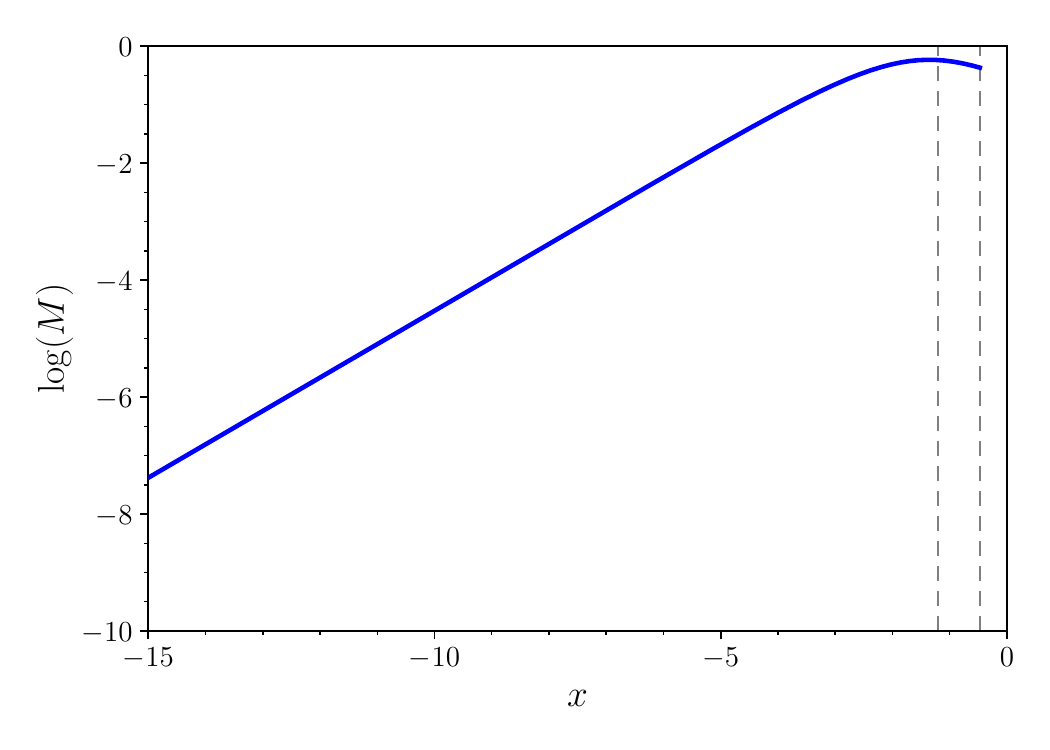}
    \end{subfigure}
    \caption{The $D=4$ GRHA solution for $w=0.4$, for which the future is asymptotically Minkowski. The vertical dashed lines mark the sonic point and the finite coordinate value $x_{0}$ at which the patch ends respectively. The solution is characterised by $y\to\infty$ as $x\to x_{0}$. In this limit, the density tends to zero, while the Misner--Sharp mass approaches a finite nonzero limit.}
    \label{fig:GRHAMinkPlots}
\end{figure}

For the quasi-static solution in Figure \ref{fig:GRHAqsplots}, the condition $V_{x}^{2}=1$ is satisfied only once before $V_{x}^{2}$ diverges. The coordinate patch therefore contains only one self-similarity horizon. The solution has the first type of causal structure described in Section \ref{sec:3.5}, and a second coordinate patch would be required to extend the solution out to the Cauchy horizon.

The quasi-static solution is characterised by $y\to1$ and therefore resembles the exact static solution discussed in Appendix \ref{app:PowerLaw}. However, the solution is only \textit{quasi}-static because the shell velocity $V_{R}$ approaches a nonzero negative value, indicating that the fluid shells continue to move outwards rather than becoming static. The behaviour of the remaining variables gives the following dynamical picture. As $x$ increases, the dimensionless density and Misner--Sharp mass initially grow as the solution collapses. Once $y$ crosses unity and the spacetime begins to expand, the density and mass decrease towards constant asymptotic values.

The asymptotically Minkowski solution shown in Figure \ref{fig:GRHAMinkPlots} instead satisfies the condition $V_{x}^{2}=1$ twice, so that this coordinate patch contains two self-similarity horizons. It therefore has the second type of causal structure described in Section \ref{sec:3.5}, with the patch extending to the Cauchy horizon. This asymptotic regime is characterised by $y\to\infty$ as $x\to x_{0}$. The two possible locations of $x_{0}$ give the two asymptotically Minkowski classes identified by Carr and collaborators \cite{Carr:1999rv,Carr_2000}:
\begin{itemize}
    \item \textit{Class A}: $x_{0}$ is finite;
    \item \textit{Class B}: $x_{0}=\infty$.
\end{itemize}
Class B occurs at the transition between the quasi-static and Class A asymptotically Minkowski solutions. It may therefore be viewed as the limiting configuration in which the finite divergence point $x_{0}$ of the Class A solution is pushed to infinity. 

As $x\to x_{0}$, the shell velocity approaches $V_{R}\to-1$, so the fluid shells approach outward null motion towards future null infinity, $\mathscr{I}^{+}$. At the same time, the density vanishes, whereas the Misner--Sharp mass approaches a finite nonzero value \footnote{The Asymptotically Minkowski Class B solutions have a vanishing mass.}. The limiting region is therefore asymptotically, but not exactly, Minkowski. This gives the global interpretation shown in Figure \ref{fig:GRHAexplodeconf}. 

As $w$ is varied, the $D=4$ GRHA branch undergoes four distinct changes of character, exactly as summarised in Table \ref{tab:GRHAtrans}:
\begin{itemize}
    \item at $w=0.272$, the future changes from asymptotically quasi-static to asymptotically Minkowski;
    \item at $w=0.421$, the sonic transition changes from a saddle to the secondary direction of a node;
    \item at $w=0.615$, the collapse--expansion boundary moves from the subsonic to the supersonic region;
    \item at $w=0.890$, the nodal crossing changes from the secondary to the primary direction.
\end{itemize}

Although these transitions alter the sonic point geometry or the future asymptotics, the shooting parameter and the solution profiles vary smoothly across all four of them. For reference, the values of the shooting parameter are tabulated in Appendix \ref{app:GRHATable}. Over the full range of the $D=4$ scan, however, they are accurately represented by the empirical form
\begin{equation}
    \eta_{*}^{\text{GRHA}} = c+\left(\frac{b}{w+a}\right)^{d}\,.
    \label{eqn:GRHAetafit}
\end{equation}
A least-squares fit to $\log\left(\eta_{*}^{\text{GRHA}}\right)$ gives
\begin{equation}
    a = 0.121281\,,\qquad b=0.934485\,,\qquad c=0.100115\,,\qquad d=3.99195\,.
\end{equation}
Its RMS and maximum relative errors are $0.290\%$ and $1.02\%$, respectively, demonstrating that \eqref{eqn:GRHAetafit} provides an accurate empirical representation of the numerical data despite the large variation in $\eta_{*}^{\text{GRHA}}$ across the sampled range.

\begin{figure}[H]
    \centering
    \includegraphics[width=0.9\linewidth]{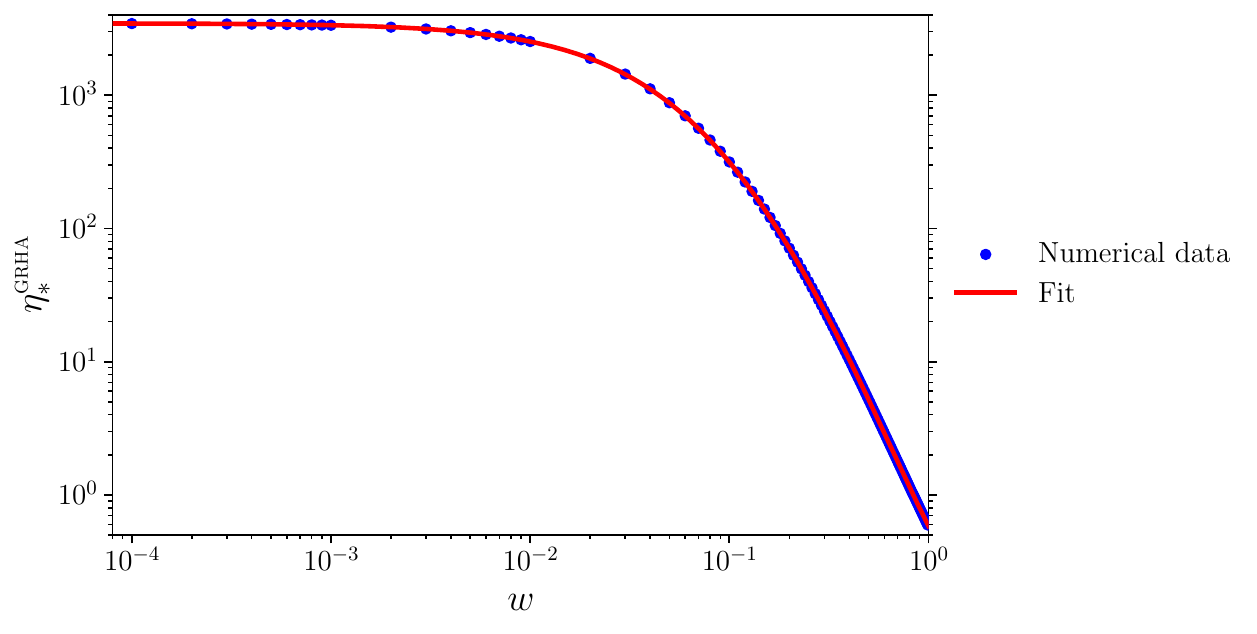}
    \caption{The numerically determined $D=4$ GRHA shooting parameter as a function of $w$, together with the empirical fit \eqref{eqn:GRHAetafit}.}
    \label{fig:D4Fiteta0}
\end{figure}

\begin{figure}
    \centering
    \includegraphics[width=0.9\linewidth]{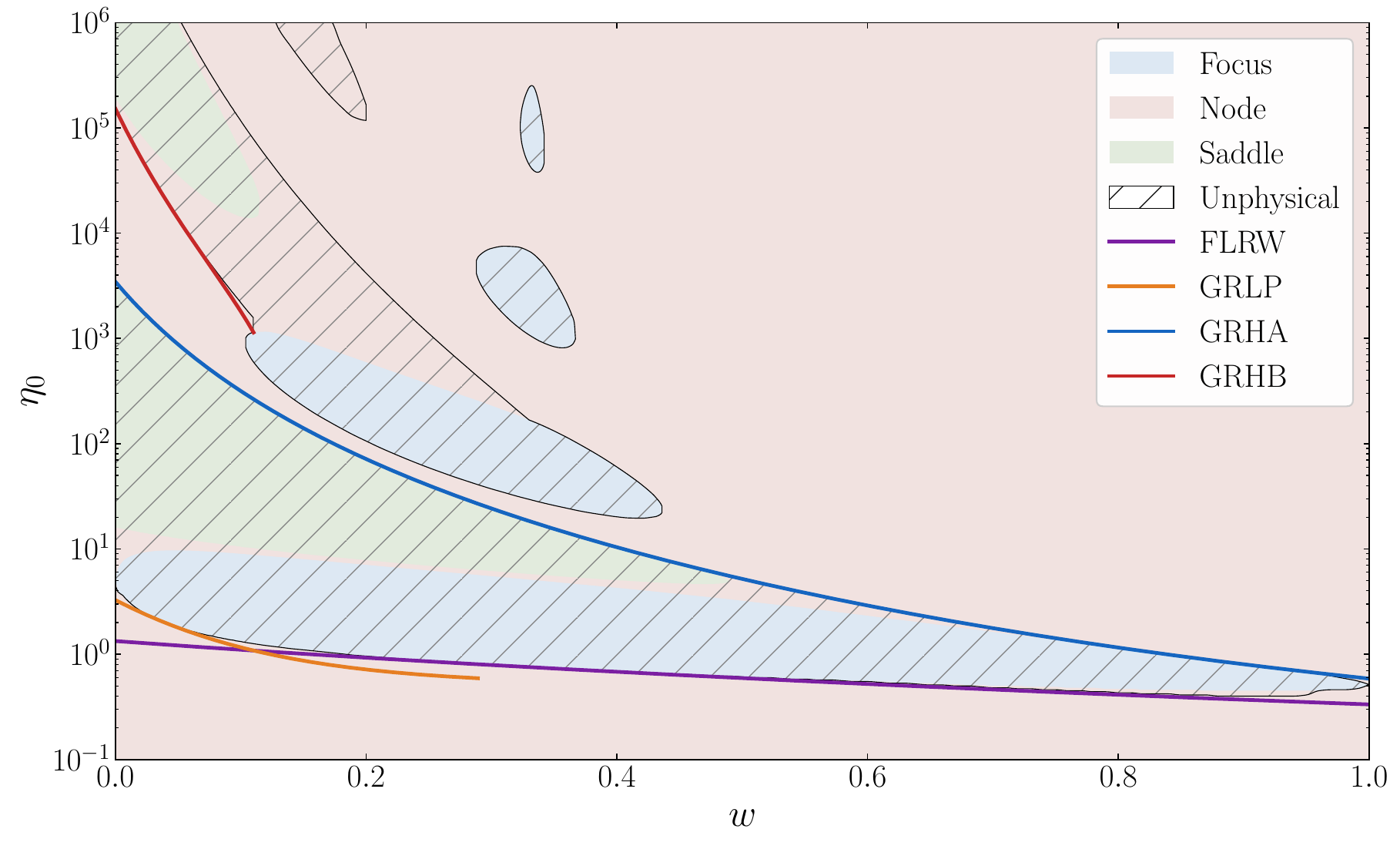}
    \caption{The Ori--Piran ``bands'' in the $(w,\eta_{0})$ plane for $D=4$ \cite{Ori:1989ps} \protect\footnotemark, extended over the full range of $w$. The shaded regions indicate the type of sonic point encountered by the regular-centre integration, while the distinguished curves mark the analytic transonic solutions. The GRLP branch becomes underdense compared to FLRW as $w$ increases and is computationally more expensive to build, so we only plot it up to where we constructed it.}
    \label{fig:weta0plot}
\end{figure}

The GRHA analytic branch can then be placed within the extended Ori--Piran diagram of ``bands'', as shown in Figure \ref{fig:weta0plot}. Regions that are labelled ``unphysical'' in this plane are those in which a regular-centre trajectory does not produce an admissible transsonic solution. The FLRW and GRHB solutions are discussed in Appendices \ref{app:PowerLaw} and \ref{app:GRHB} respectively. We did not determine the GRLP solution across the entire range of $w$, as it becomes underdense compared to FLRW and difficult to track numerically. Its detailed construction will be discussed elsewhere.

\footnotetext{The original plot in \cite{Ori:1989ps} covers a smaller parameter range in the $(w,\eta_{0})$ plane. It is their figure 25, and to convert from their notation to ours one should use $k_{\rm OP}=w$ and $2D_{0,{\rm OP}}=\eta_0$}

This diagram also makes the changes in the sonic geometry of the GRHA branch apparent. Near $w\simeq0.421$, a narrow interval of unphysical nodal solutions opens up between the saddle region and the physical nodal band. The GRHA solution continues along the boundary of the unphysical region and therefore changes from a saddle crossing to a secondary node crossing. Then, near $w\simeq0.890$, this branch meets the boundary of the focal region where the node becomes degenerate. After this, the crossing changes from the secondary to the primary nodal direction. The GRHA branch hence remains continuous through both transitions. It is the local sonic point geometry that changes rather than the global solution.

\subsubsection*{Higher Dimensions}

We have continued the GRHA branch numerically up to $D=6$. Over this range, the field profiles exhibit no new qualitative features beyond those already illustrated in Figures \ref{fig:GRHAqsplots} and \ref{fig:GRHAMinkPlots}. However, the transition points separating the different future asymptotics and sonic point geometries shift with $D$. We therefore focus on the dimensional dependence of these transitions, rather than discussing the field profiles separately at each dimension.

\begin{figure}[H]
    \centering
    \includegraphics[width=0.65\linewidth]{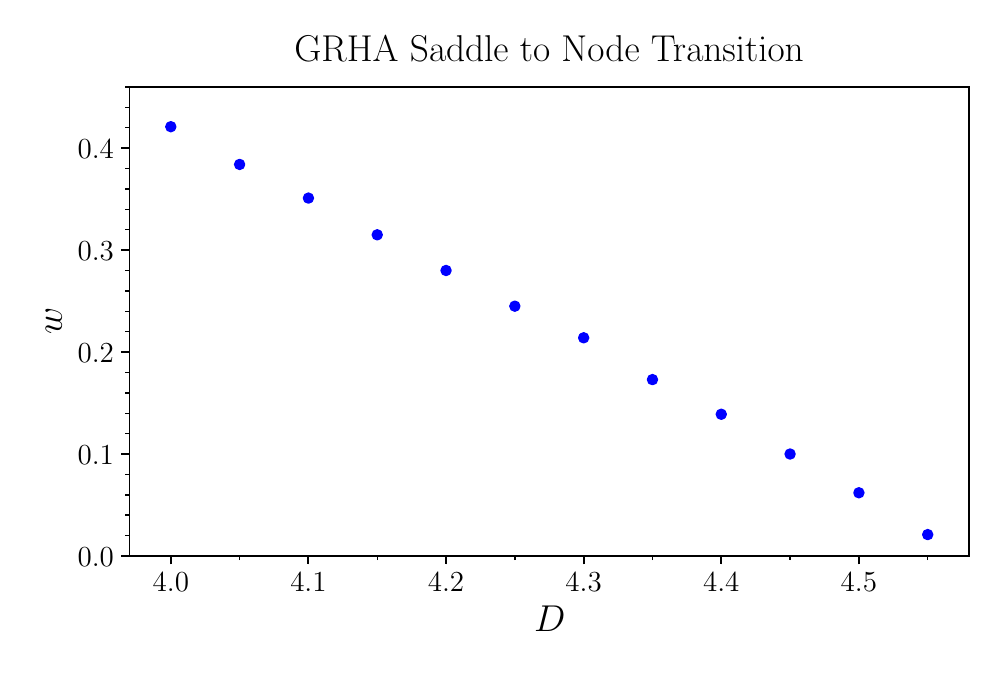}
    \caption{The equation of state parameter, $w$, at which the GRHA sonic crossing changes from a saddle to a secondary node, plotted as a function of $D$.}
    \label{fig:saddletonodeD}
\end{figure}

The clearest trend is that the transition values of $w$ in Table \ref{tab:GRHAtrans} move systematically towards smaller values as $D$ increases. First, Figure \ref{fig:saddletonodeD} shows the transition from a saddle crossing to a secondary-node crossing decreasing with the number of dimensions, reaching $w=0$ at $D\simeq4.58$. Thus, no saddle crossing occurs for physical $w>0$ beyond this point.

\begin{figure}[H]
    \centering
    \includegraphics[width=0.65\linewidth]{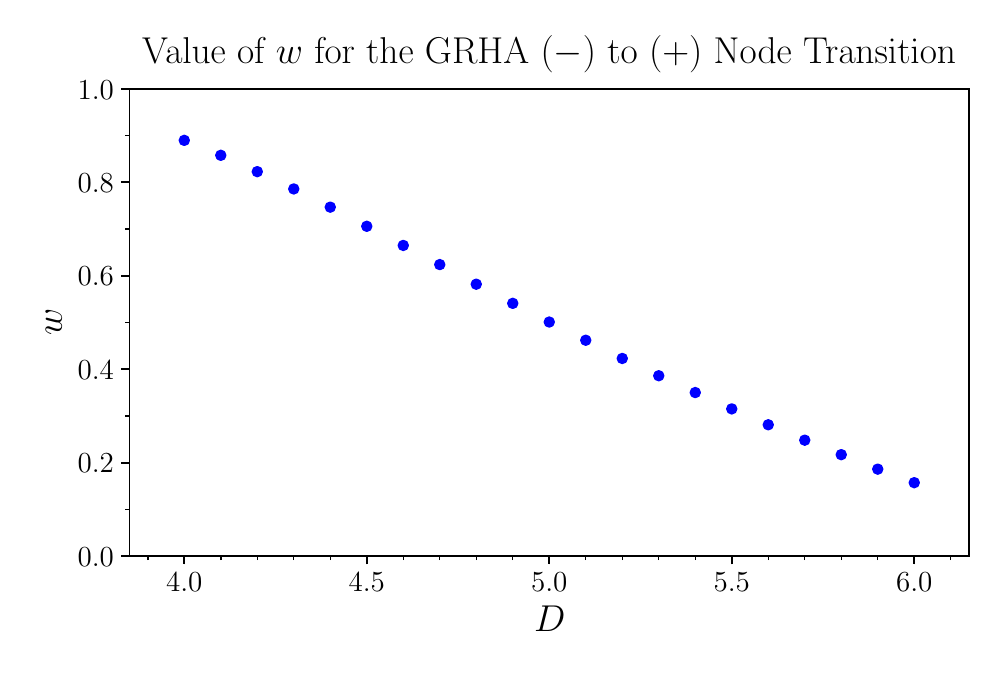}
    \caption{The equation of state parameter, $w$, at which the GRHA sonic crossing changes from the secondary to the primary nodal direction, plotted as a function of $D$.}
    \label{fig:minustoplusbranchD}
\end{figure}

The secondary-to-primary nodal transition behaves similarly. As shown in Figure \ref{fig:minustoplusbranchD}, the value of $w$ at which this transition occurs decreases rapidly with $D$. Extrapolation of the data implies the disappearance of this transition at $D\simeq6.6$. 

\begin{figure}[H]
    \centering
    \includegraphics[width=0.65\linewidth]{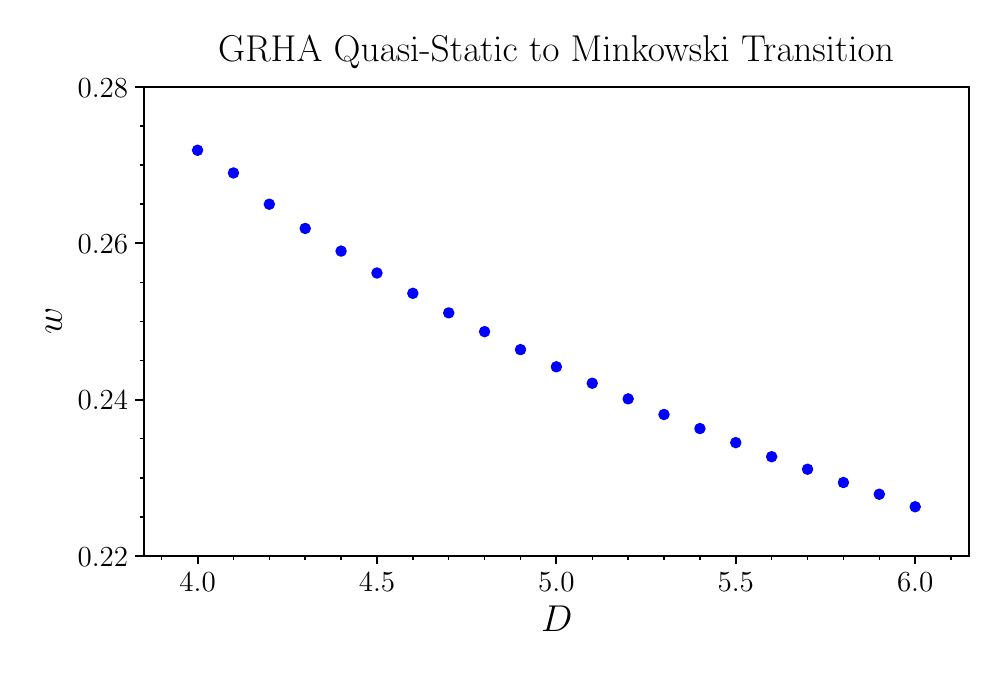}
    \caption{The equation of state parameter, $w$, at which the GRHA future changes from asymptotically quasi-static to asymptotically Minkowski, as a function of $D$.}
    \label{fig:qstoMinkD}
\end{figure}

The transition between asymptotically quasi-static and asymptotically Minkowski futures also moves to smaller $w$ as $D$ increases, but does so much more slowly, as shown in Figure \ref{fig:qstoMinkD}. This data is consistent with a transition scale of $w\sim\mathcal{O}(1/D)$, but the limited range of dimensions considered here is insufficient to distinguish this behaviour reliably from nearby alternatives.

\begin{figure}[H]
    \centering
    \includegraphics[width=0.65\linewidth]{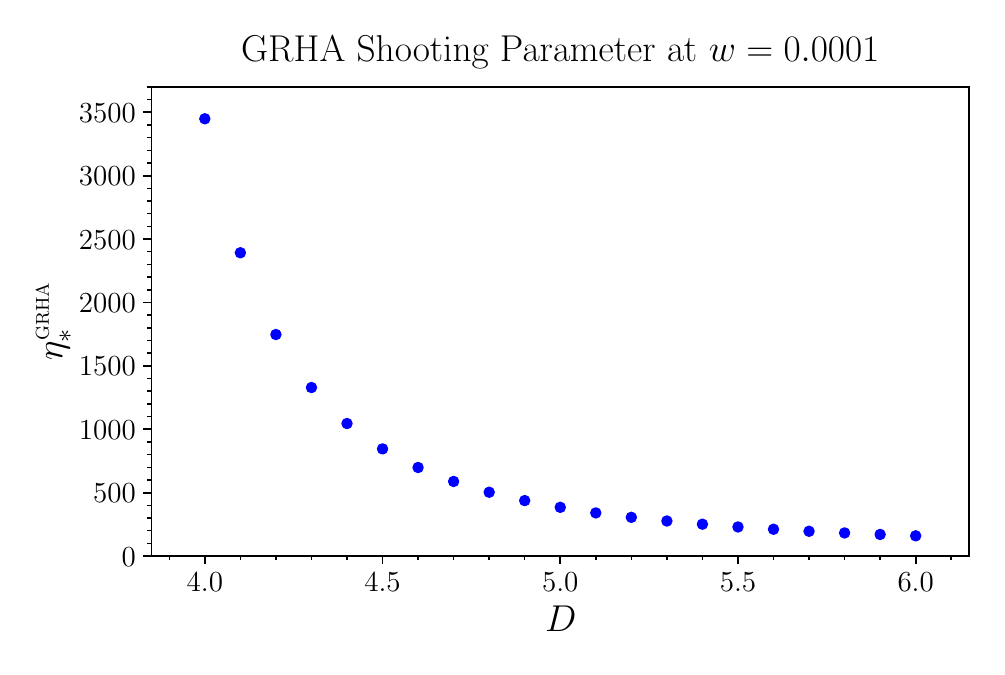}
    \caption{The GRHA shooting parameter as a function of $D$ at
    $w=10^{-4}$.}
    \label{fig:GRHAeta00001}
\end{figure}

\begin{figure}[H]
    \centering
    \includegraphics[width=0.65\linewidth]{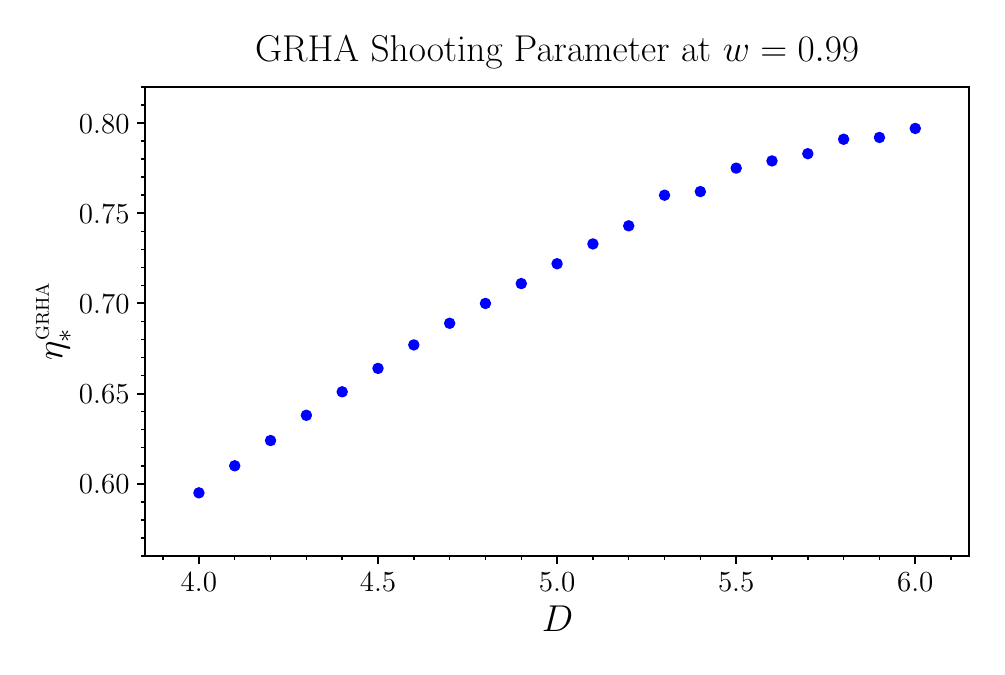}
    \caption{The GRHA shooting parameter as a function of $D$ at $w=0.99$.}
    \label{fig:GRHAeta099}
\end{figure}

The shooting parameter also varies substantially with the number of spacetime dimensions, with both the direction and rate of this change depending on $w$. Figures \ref{fig:GRHAeta00001} and \ref{fig:GRHAeta099} show representative examples at small and large $w$. Over the computed range, neither case displays evidence of divergence, and both are consistent with an approach to a finite \largeD limit. At each fixed $D$, the dependence on $w$ remains well-represented by the empirical form \eqref{eqn:GRHAetafit}, but with coefficients that change with the number of dimensions.


\begin{figure}[H]
    \centering
    \includegraphics[width=0.65\linewidth]{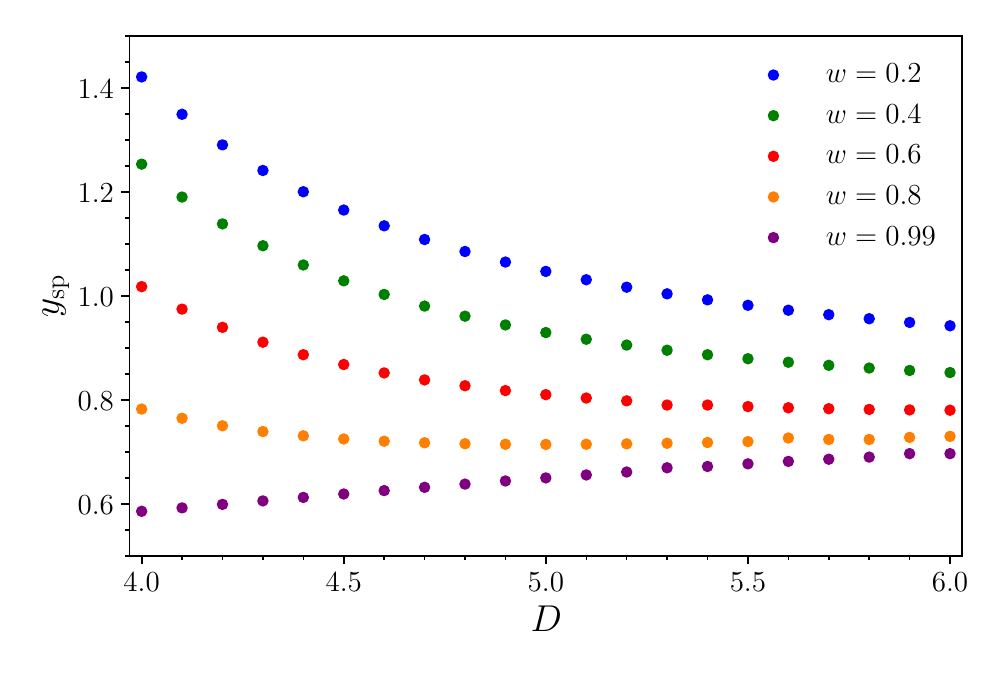}
    \caption{The GRHA sonic-point value $\ysp$ as a function of $D$ for several representative values of $w$.}
    \label{fig:yspD}
\end{figure}

Like the shooting parameter, the sonic point value $\ysp$ has a dependence on $D$ whose direction and rate vary with $w$. Nevertheless, Figure \ref{fig:yspD} shows a common overall trend. The range of values taken by $\ysp$ becomes compressed, potentially towards unity, as $D$ increases. 

Finally, using the compactness function defined as 
\begin{equation}
    \mathcal{C}(x)\equiv\frac{2M}{S^{D-3}}\,,
\end{equation} 
we determine its maximum value along each of the GRHA solutions as $w$ and $D$ are varied
\begin{equation}
    \mathcal{C_{\text{max}}}(w,D) = \max_{x}\left[\mathcal{C}(x;w,D)\right]\,.
\end{equation}
The normalisation is chosen such that $\mathcal{C}=1$ corresponds to an apparent horizon in every dimension. The maximum compactness therefore provides a dimension-independent measure of how closely the solution approaches the formation of a trapped surface.

\begin{figure}
    \centering
    \includegraphics[width=0.65\linewidth]{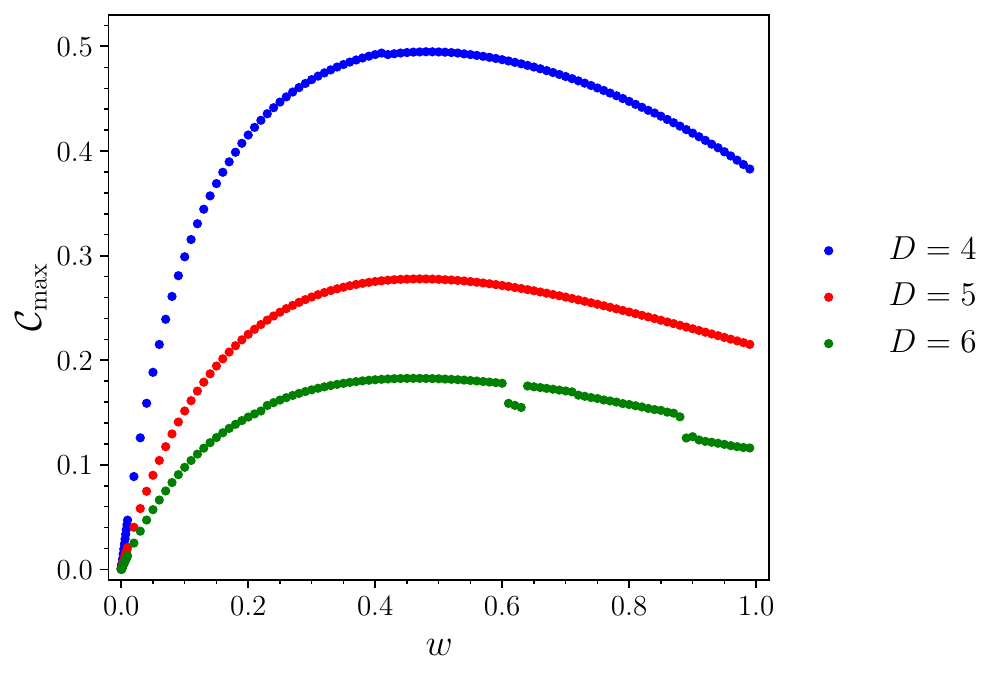}
    \caption{The maximum of the compactness function as a function of $w$ for a few representative values of $D$. The jumps in the curve for $D=6$ are due to numerical inaccuracy.}
    \label{fig:maxcompact}
\end{figure}

Figure \ref{fig:maxcompact} shows this quantity as a function of $w$ for a few values of the number of dimensions. At fixed $w$, $\mathcal{C}_{\text{max}}$ decreases as $D$ increases. The GRHA solutions therefore remain progressively further from the apparent-horizon threshold in higher dimensions.

As a final comment, we have also developed an approach based on series expansions to construct the GRHA solutions and determine the shooting parameter in arbitrary spacetime dimensions. The idea is to construct a high-order expansion about the regular centre as $x\to-\infty$. The late terms contain information about the nonanalytic sonic contribution through Darboux analysis, allowing us to impose analyticity as a selection condition for the shooting parameter $\eta_{0}$. Although we do not develop this method explicitly here, it has provided useful independent estimates against which to check the numerical solutions. We hope to present a detailed account of the method and explore it further elsewhere.

We are now ready to conclude with extrapolating these results to large-$D$, which will serve as the base of our investigation in the following papers.
\newpage
\section{Discussion on Large Dimensions}\label{sec:6}

The numerical results of the preceding section reveal several systematic changes in the GRHA branch as the number of spacetime dimensions is increased. The common feature underlying these changes is that increasing $D$ drives the solution towards the behaviour found at larger values of $w$ in four dimensions. In this section, we combine the local analytic properties of the sonic point from Section \ref{sec:4} with the numerical evidence of Section \ref{sec:5} to identify the natural scalings of the GRHA solution in the \largeD limit.

This section provides a series of conjectures about the \largeD behaviour of the critical spacetime, and serves as the starting point for the next paper in this series. It should be read as our main conclusion for this paper, and as a list of requirements to be imposed on the GRHA solution in the \largeD limit. 

\subsubsection*{Sonic Point Geometry}

The clearest dimensional trend concerns the local geometry of the sonic point. As shown in Section \ref{sec:5.2}, the value of $w$ at which the GRHA crossing changes from a saddle to a secondary node decreases as $D$ increases and reaches $w=0$ at $D\simeq4.58$. Thus for every physical $w>0$, the GRHA solution crosses through a nodal sonic point once $D$ is sufficiently large.

The transition from the secondary to the primary nodal direction also moves towards smaller $w$ as $D$ increases. Although the complete GRHA solution was only constructed reliably up to $D=6$, preventing us from seeing conclusively where this transition vanished, the local classification of the sonic equilibria provides further analytic information about this transition.

\begin{figure}[H]
    \centering
    \includegraphics[width=0.75\linewidth]{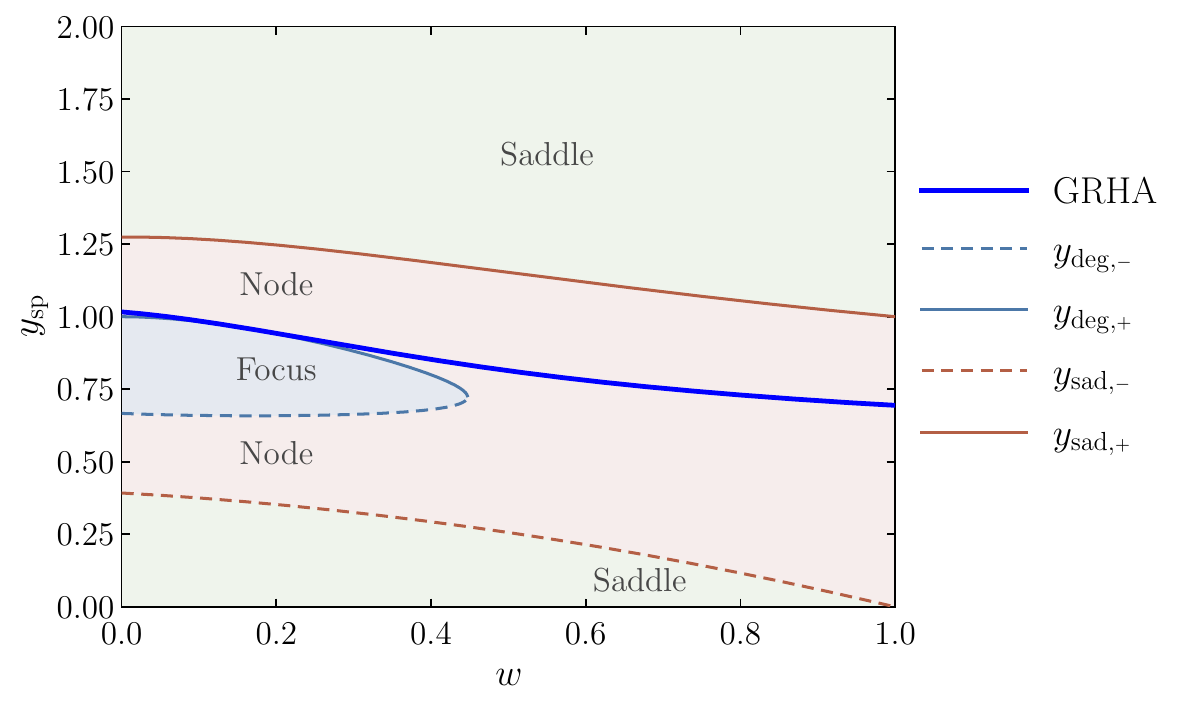}
    \caption{The local classification of the sonic equilibria in the $(w,\ysp)$ plane for $D=6$, showing the saddle, nodal and focal regions together with the numerically determined GRHA branch. Note that the focal region has decreased in size and moved to smaller $w$.}
    \label{fig:wepsD6}
\end{figure}

The condition for the existence of a degenerate node (see eq. \eqref{eqn:degencon} in Appendix \ref{app:SonicPointDetails}) shows that the interval of positive $w$ over which the focal region exists shrinks as $D$ increases. At 
\begin{equation}
    D = \frac{1}{2} \left(11+\sqrt{17}\right) \simeq 7.562\,,
\end{equation}
the degenerate-node curve leaves the physical interval $0<w<1$ entirely. Figure \ref{fig:wepsD6} illustrates the approach to this point in $D=6$, with the focal region shifting towards smaller $w$ and the point at which the GRHA branch meets the degenerate node boundary moving with it.

A continuous change between the secondary and primary nodal directions as $w$ is increased can only occur by first passing through a degenerate node. The numerical continuation that we have constructed indicates that this transition already moves below $w=0$ at $D\simeq6.6$, before the degenerate node curve disappears entirely from the physical range. Assuming that the GRHA branch continues smoothly in $D$, we consequently have the  following conjecture:
\begin{center}
    \textit{In the \largeD limit, all analytic GRHA solutions pass through the primary direction of a nodal sonic point.}
\end{center}

\subsubsection*{Future Asymptotics and the Conformal Fluid Scaling}

Increasing $D$ also shifts the transition between asymptotically quasi-static and asymptotically Minkowski futures towards smaller values of $w$. The numerical data is consistent with this transition scaling as 
\begin{equation}
    w_{\scriptscriptstyle{\text{QM}}}= \mathcal{O}(1/D)\,,
\end{equation}
with $w_{\scriptscriptstyle{\text{QM}}}$ denoting the transition value. Consequently, for any fixed $w=\mathcal{O}(1)$ as $D\to\infty$, the GRHA solution is expected to become asymptotically Minkowski. An asymptotically quasi-static future can only survive this limit in a double-scaling regime in which
\begin{equation}
    w D = \mathcal{O}(1)\,.
\end{equation}
Although the present range of dimensions accessible to our numerics is insufficient to establish this scaling precisely, this proposed behaviour is natural when compared with the conformal-fluid equation of state,
\begin{equation}
    w_{\text{rad}}=\frac{1}{D-1}=\mathcal{O}(1/D)\,.
\end{equation}
The quasi-static to Minkowski transition therefore lies in the same parametric regime as the radiation-fluid equation of state. This suggests a simple physical interpretation for this transition. A quasi-static exterior requires both pressure and gravity to remain in asymptotic balance. As the effective pressure contribution increases when $w$ increases, this balance is lost and the exterior becomes progressively more dilute, ultimately approaching the asymptotically Minkowski solutions. Intuitively, this may be thought of as analogous to the suppression of sub sound-horizon clustering by pressure in a radiation fluid, and supports the interpretation that the observed $1/D$ behaviour is physically meaningful. 

This analogy does not imply that the transition occurs exactly at the conformal value, $w_{\text{rad}}$. Its precise location is clearly different from this, and can only be determined by the complete nonlinear GRHA solution. Nevertheless, the physical interpretation together with the slow but systematic drift observed numerically, provides strong evidence that the fixed-$w$ and $w=\mathcal{O}(1/D)$ limits describe qualitatively different sectors. This leads to the following conjecture:
\begin{center}
    \textit{In the \largeD limit, the GRHA branch has an asymptotically Minkowski future when $w$ is held fixed. The double-scaling regime $wD=\mathcal{O}(1)$ defines a distinct sector, requiring a separate asymptotic analysis\footnote{In the second paper, we will see that this conjecture turns out to be false. The transition value $w_{\scriptscriptstyle{\text{QM}}}$ actually approaches a finite value as $D\to\infty$. This outcome is also consistent with the numerical data.}.}
\end{center}

\subsubsection*{Scaling of The Shooting Parameter}

Figures \ref{fig:GRHAeta00001} and \ref{fig:GRHAeta099} show that the large variation of the shooting parameter with $w$ observed in $D=4$ becomes compressed as $D$ increases. At fixed $w$, the available data are consistent with a finite \largeD limit and therefore motivate the following expansion where $\ve\to0^{+}$
\begin{equation}
    \eta_{0}(\ve;w) \sim \eta_{00}(w)+ \ve \eta_{01}(w)+\ve^{2}\eta_{02}(w)+\cdots\,.
    \label{eqn:shootingscaling}
\end{equation}

\subsubsection*{Scaling of The Sonic Point Data}

The numerical results in Figure \ref{fig:yspD} suggest that the values of $\ysp$ become increasingly compressed towards unity as $D$ grows. This suggests the expansion
\begin{equation}
    \ysp(\ve;w) \sim 1+y_{1}(w)\ve+y_{2}(w)\ve^{2}+\cdots\,.
    \label{eqn:yspscaling}
\end{equation}

This scaling is consistent with the reality condition given by our definition of $T$ and its value at the sonic point where
\begin{equation}
  \Tsp=\frac{w}{(1+w)^2\ve^2\eta_{0}}\left(\ysp-(1-2\ve)\right)>0\,.
\end{equation}
Given $\eta_{0}>0$ to ensure positive density, reality of the original functions requires
\begin{equation}
    \ysp>1-2\ve\,,
\end{equation}
giving $y_{1}\geq -2$. If $y_{1}=-2$, positivity further requires that $y_{2}>0$. It is interesting to note that, given the scaling of the shooting parameter \eqref{eqn:shootingscaling}, this limiting value of $y_{1}$ is required if $\Tsp$ is to remain finite as $\ve\to0^{+}$. The range of $D$ studied numerically is insufficient to conclusively rule in or out this possibility.

Finally, with the scaling of $\ysp$, \eqref{eqn:yspscaling}, and holding $w=\mathcal{O}(1)$ fixed, we are able to expand the eigenvalues of the sonic point in equation \eqref{eqn:Eigenvalues} in $\ve$ to find
\begin{equation}
    \lambda_{\scriptscriptstyle{-}} \sim -\frac{w}{\ve}-\frac{2 w}{1+w}\left(w(1+y_{1})-1\right)+\cdots\,,\qquad \lambda_{\scriptscriptstyle{+}} \sim \frac{2 w}{1+w}\left(w(1+y_{1})-1\right)+\cdots\,.
\end{equation}
This gives us one increasingly \textit{fast} direction associated with $v_{-}$ and one \textit{slow} direction associated with $v_{+}$. This has an important consequence for the nonanalytic sonic mode, as discussed below.

Given our conjecture that the sonic point met in \largeD is always a node, we find the further restriction that 
\begin{equation}
    -2\leq y_{1}< \frac{1-w}{w}\,.
\end{equation}

\subsubsection*{The Nonanalytic Sonic Mode}

The most important consequence of the sonic point scaling concerns the Frobenius mode at the sonic point. Taking the Frobenius expansion about the primary direction \eqref{eqn:PrimaryNodeFrob}, we find that its exponent behaves as
\begin{equation}
    p=\frac{\lambda_{\scriptscriptstyle{-}}}{\lambda_{\scriptscriptstyle{+}}} \sim \frac{1}{2\ve}\frac{1+w}{1-w(1+y_{1})}+\cdots\,,
    \label{eqn:pscaling}
\end{equation}
giving the corresponding local contribution to the nonanalytic sonic mode as
\begin{equation}
    y_{\text{na}}(x)\sim \sigma_{\scriptscriptstyle{\text{L}}}(\xsp-x)^{p} = \sigma_{\scriptscriptstyle{\text{L}}} \exp\left[\frac{1}{2\ve}\frac{1+w}{1-w(1+y_{1})}\log\abs{\xsp-x}+\mathcal{O}(1)\right]\,.
\end{equation}
As $p\to\infty$ when $\ve\to0^{+}$, the generic nonanalytic term proportional to $\abs{x-\xsp}^{p}$ is $C^{\floor{p}}$ at the sonic point, provided $p\notin\mathbb{N}$. The solution therefore becomes differentiable to progressively higher order as $D$ increases, although exact analyticity still requires the complete vanishing of this mode by $\sigma_{\scriptscriptstyle{\text{L}}}=0$.

This increased regularity implies that the nonanalytic contribution is exponentially small as $\ve\to0^{+}$. Nevertheless, this sector remains an essential ingredient for selecting a unique analytic solution as the shooting parameter $\eta_{0}$ must be tuned so that its amplitude vanishes. We therefore conjecture that:
\begin{center}
    \textit{In the \largeD limit, the sonic point nonanalyticity will be invisible at every order in a perturbative expansion. The selection of the shooting parameter $\eta_{0}$ will require the additional inclusion of non-perturbative terms.}
\end{center}

Furthermore, this scaling also explains the increasing numerical difficulty encountered in Section \ref{sec:5} as the number of dimensions was increased. We saw that if the Taylor expansion is truncated at order $N$, the induced error in the Frobenius amplitude behaved as
\begin{equation}
    \delta\sigma_{\scriptscriptstyle{\text{tr}}}=\mathcal{O}(\delta^{N+1-p})\,.
\end{equation}

The initialisation of the backwards shooting is well-conditioned when the starting point is taken towards the sonic point, $\delta\to0$, only if $N+1>p$. Our scaling of $p$ in \eqref{eqn:pscaling} therefore requires
\begin{equation}
    N\gtrsim \frac{1}{2\ve}\frac{1+w}{1-w(1+y_{1})}
\end{equation}
Taylor coefficients to be computed. Moreover, when $p$ is large, the complementary mode is suppressed by the factor $\delta^{p}$ near the sonic point, which can easily fall below the working precision. Increasing $D$ therefore requires both a higher Taylor order and correspondingly higher numerical precision, making it an increasingly difficult numerical problem.

\subsubsection*{Compactness}

As shown in Figure \ref{fig:maxcompact}, the maximum compactness also decreases with $D$ at a fixed $w$. Consequently, the GRHA solutions remain progressively further from the apparent horizon threshold as $D$ increases. 

This behaviour is particularly noteworthy when compared with the conventional use of the \largeD expansion in black hole physics \cite{Emparan:2013moa,Emparan:2014aba,Bhattacharyya:2015dva,Emparan:2020inr}. For a $D$-dimensional black hole, the radial dependence of the gravitational potential contains the factor
\begin{equation}
    \left(\frac{R_{\text{H}}}{R}\right)^{D-3}\,.
\end{equation}
At large $D$, this becomes exponentially small unless you are close to the horizon
\begin{equation}
    R-R_{\text{H}}=\mathcal{O}\left(\frac{R_{\text{H}}}{D}\right)\,,
\end{equation}
and so the gravitational field becomes localised within a thin radial layer outside the horizon. This produces a separation between the near-horizon and far zones, and is the feature underlying the simplifications utilised to produce the effective membrane description of \largeD black hole dynamics.

The GRHA solutions considered here, however, exhibit a different global trend. As $D$ is increased, their maximum compactness moves away from the dimension-independent apparent horizon value
\begin{equation}
    \mathcal{C}=\frac{2m}{R^{D-3}}=1\,.
\end{equation}
The \largeD simplification that will be utilised in the subsequent papers is therefore {\it not} driven by the formation of a black hole-like near-horizon region. This does not exclude the appearance of boundary layers in the \largeD GRHA solution, but it does indicate that any such layers cannot be organised around an approach to an apparent horizon. If they do appear, they must instead be associated with the dimensional scaling of the fluid variables and the growing hierarchy between the two sonic eigendirections, which generate steep gradients in particular regions of the phase space.

\vspace{2em}

Together, these results show that the \largeD limit simplifies the local sonic point structure. At fixed $w>0$, the GRHA solution is expected to cross the sonic point along the primary direction of a node and to possess an asymptotically Minkowski future. The nonanalytic mode becomes exponentially small in $D$, and hence nonperturbative in $1/D$, so it disappears from the perturbative \largeD expansion even though it remains essential for selecting the exact analytic solution at every finite $D$. At the same time, the decreasing maximum compactness shows that the simplification afforded by \largeD does not arise from the familiar near-horizon localisation. These conclusions provide the natural starting assumptions for the \largeD analysis developed in the subsequent papers of this series.

\vskip 10 pt
\noindent {\bf Acknowledgements} We are grateful to Luis Álvarez-Gaumé, Yilber Fabian Bautista, Diego Blas, Bruno Bucciotti, Mihalis Dafermos, Daniele Dorigoni, Will East, Florian Ecker, Roberto Emparan, Laura Engelbrecht, Miguel Escudero, Dimitrios Giataganas, Irfan Glogić, Daniel Grumiller, Carsten Gundlach, Mahir Hadžić, Tomáš Hale, David Hilditch, Diego Hofman, Shota Komatsu, Shiraz Minwalla, Donal O'Connell, Gerben Oling, Alessandro Piazza, Frans Pretorius, Tomás Reis, Jorge Miguel da Rocha, Slava Rychkov, Agustín Sabio Vera, Jorge Santos, Rajat Sharma, Pau Solé-Vilaró, Marija Tomašević, Miguel A. Vázquez-Mozo, Daniel Waldram, Tom Westerdijk, and Toby Wiseman for many useful discussions. Some  computations presented here were performed using the INFN computing cluster in Pisa. Parts of this work were presented by CC at the ``Horizons, Singularities and Censorship in Gravitational Collapse'', held at the IST in Lisbon, and in seminars at Edinburgh, Imperial College, and Vienna; and by GLP at CERN, the Amsterdam string workshop, and at the QUEST 2026 conference in Pisa. We are grateful to the participants for questions and comments. CC and GLP are supported by the ERC (NOTIMEFORCOSMO, 101126304), by Scuola Normale, and by INFN (IS GSS-Pi). GLP is also supported by the Italian Ministry of Universities and Research (MUR) under contract 20223ANFHR (PRIN2022).

\appendix
\newpage
\section{Exact Power Law Solutions}\label{app:PowerLaw}

\tikzset{
  axis/.style={->,thick},
  sketch/.style={thick},
  maincurve/.style={thick,blue!70!black},
  guide/.style={dashed,thin},
  boundary/.style={thick},
  singularity/.style={decorate,decoration={zigzag,segment length=4pt,amplitude=1.1pt},thick},
  fluidline/.style={thin,gray!55},
  ann/.style={font=\small},
  every node/.style={font=\small}
}

\newcommand{\PlotYFlat}{%
\begin{tikzpicture}[scale=0.78]
  \draw[axis] (-2.0,0) -- (2.2,0) node[right] {$x$};
  \draw[axis] (0,-0.45) -- (0,1.9) node[above] {$y$};
  \draw[sketch] (-2.0,0.78) -- (2.0,0.78);
  \node[ann,anchor=west] at (0.25,1.02) {$\displaystyle \frac{1-\ve}{1+\ve}$};
  \draw[->,thin] (0.05,0.98) -- (-0.45,0.80);
\end{tikzpicture}}

\newcommand{\PlotYStatic}{%
\begin{tikzpicture}[scale=0.78]
  \draw[axis] (-2.0,0) -- (2.2,0) node[right] {$x$};
  \draw[axis] (0,-0.45) -- (0,1.9) node[above] {$y$};
  \draw[sketch] (-2.0,1.0) -- (2.0,1.0);
  \node[ann,anchor=west] at (0.22,1.23) {$1$};
  \draw[->,thin] (0.15,1.20) -- (-0.35,1.02);
\end{tikzpicture}}

\newcommand{\PlotYKS}{%
\begin{tikzpicture}[scale=0.78]
  \draw[axis] (-2.0,0) -- (2.2,0) node[right] {$x$};
  \draw[axis] (0,-1.4) -- (0,1.4) node[above] {$y$};
  \draw[sketch] (-2.0,-0.85) -- (2.0,-0.85);
  \node[ann,anchor=west] at (0.25,-1.10) {$-w$};
  \draw[->,thin] (0.10,-1.05) -- (-0.45,-0.86);
\end{tikzpicture}}

\newcommand{\PlotVx}{%
\begin{tikzpicture}[scale=0.78]
  \draw[axis] (-2.0,0) -- (2.25,0) node[right] {$x$};
  \draw[axis] (0,0) -- (0,2.25) node[above] {$V_x^2$};
  \draw[maincurve,domain=-1.8:1.37,samples=100] plot (\x,{0.33*exp(1.15*\x)});
  \draw[guide] (0.45,0) -- (0.45,2.1);
  \draw[guide] (-0.25,0.92) -- (0.45,0.92);
  \node[ann,below] at (0.45,0) {$\xsp$};
  \node[ann,left] at (0,0.92) {$w$};
\end{tikzpicture}}

\newcommand{\PlotEtaExp}{%
\begin{tikzpicture}[scale=0.78]
  \draw[axis] (-2.0,0) -- (2.25,0) node[right] {$x$};
  \draw[axis] (0,0) -- (0,2.25) node[above] {$\eta$};
  \draw[maincurve,domain=-1.85:1.42,samples=100] plot (\x,{0.42*exp(1.0*\x)});
\end{tikzpicture}}

\newcommand{\PlotEtaStatic}{%
\begin{tikzpicture}[scale=0.78]
  \draw[axis] (-2.0,0) -- (2.25,0) node[right] {$x$};
  \draw[axis] (0,-0.35) -- (0,1.85) node[above] {$\eta$};
  \draw[sketch] (-2.0,0.85) -- (2.0,0.85);
  \node[ann,anchor=west] at (0.35,1.05) {$\displaystyle \frac{2w}{\ve}\,\frac{1-\ve}{\Dstat}$};
  \draw[->,thin] (0.35,1.02) -- (-0.10,0.86);
\end{tikzpicture}}

\newcommand{\ThreePlotsFlat}{%
\begin{center}
\begin{tabular}{ccc}
\PlotYFlat & \PlotVx & \PlotEtaExp
\end{tabular}
\end{center}}

\newcommand{\ThreePlotsStatic}{%
\begin{center}
\begin{tabular}{ccc}
\PlotYStatic & \PlotVx & \PlotEtaStatic
\end{tabular}
\end{center}}

\newcommand{\ThreePlotsKS}{%
\begin{center}
\begin{tabular}{ccc}
\PlotYKS & \PlotVx & \PlotEtaExp
\end{tabular}
\end{center}}

\newcommand{\ConformalDiagramFlat}{%
\begin{tikzpicture}[scale=0.82]
  \coordinate (BL) at (0,0);
  \coordinate (TL) at (0,8.0);
  \coordinate (TR) at (8.0,8.0);
  \coordinate (P)  at (4.0,4,0);
  \draw[boundary] (BL) -- (TL);
  \draw[singularity] (TL) -- (TR);
  \draw[boundary] (BL) -- (P) -- (TR);
  \draw[boundary] (TL) -- (P);
  \draw[fluidline] (BL) to[out=50,in=270] (5.0,8.0);
  \draw[fluidline] (BL) to[out=60,in=270] (3.5,8.0);
  \draw[fluidline] (BL) to[out=70,in=270] (2.0,8.0);
  \draw[fluidline] (BL) to[out=80,in=270] (1.0,8.0);
  \draw[maincurve] (TL) to[out=300,in=60] (BL);
  \node[ann,above] at (4.0,8.0) {$t=0,\ x=+\infty$};
  \node[ann,left] at (0,4.3) {$x=-\infty$};
  \node[ann,left] at (0,3.7) {$r=0$};
  \node[ann,below] at (BL) {$i^{-}$};
  \node[ann] at (2.05,4) {$x=\xsp$};
  \node[ann,right] at (4.0,3.75) {$V_x^2=1$};
  \node[ann] at (2.6,2.0) {$\mathcal{I}^{-}$};
  \draw[->,gray] (6.35,4) -- (4.8,6) node[pos=0,anchor=west,ann] {fluid lines};
\end{tikzpicture}}

\newcommand{\ConformalDiagramStatic}{%
\begin{tikzpicture}[scale=0.82]
  \coordinate (BL) at (0,0);
  \coordinate (TL) at (0,8.0);
  \coordinate (TR) at (8.0,8.0);
  \coordinate (P)  at (4.0,4,0);
  \draw[singularity] (BL) -- (TL);
  \draw[boundary] (TL) -- (TR);
  \draw[boundary] (BL) -- (P) -- (TR);
  \draw[boundary] (TL) -- (P);
  \draw[maincurve] (TL) to[out=300,in=60] (BL);
  \node[ann,above] at (4.0,8.0) {$t=0,\ x=+\infty$};
  \node[ann,left] at (0,4.3) {$x=-\infty$};
  \node[ann,left] at (0,3.7) {$r=0$};
  \node[ann,below] at (BL) {$i^{-}$};
  \node[ann,right] at (TR) {$i^{0}$};
  \node[ann] at (2.05,4) {$x=\xsp$};
  \node[ann,right] at (4.0,3.75) {$V_x^2=1$};
  \node[ann] at (2.6,2.0) {$\mathcal{I}^{-}$};
  \node[ann,align=left,blue!70!black] at (8.5,9) {one can extend $t>0$ with\\ another coordinate patch};
  \draw[->,blue!70!black] (7.5,8.5) -- (7,8.1);
\end{tikzpicture}}

\newcommand{\ConformalDiagramKS}{%
\begin{tikzpicture}[scale=0.82]
  \coordinate (BL) at (0,0);
  \coordinate (TL) at (0,8.0);
  \coordinate (TR) at (8.0,8.0);
  \coordinate (P)  at (4.0,4,0);
  \draw[boundary] (BL) -- (TL);
  \draw[singularity] (TL) -- (TR);
  \draw[boundary] (BL) -- (P) -- (TR);
  \draw[boundary] (TL) -- (P);
  \draw[maincurve] (TL) to[out=300,in=60] (BL);
  \node[ann,above] at (4.0,8.0) {$t=0,\ x=+\infty$};
  \node[ann,left] at (0,4.3) {$x=-\infty$};
  \node[ann,left] at (0,3.7) {$r=0$};
  \node[ann,below] at (BL) {$i^{-}$};
  \node[ann] at (2.05,4) {$x=\xsp$};
  \node[ann,right] at (4.0,3.75) {$V_x^2=1$};
  \node[ann] at (2.6,2.0) {$\mathcal{I}^{-}$};
  \node[ann,align=left,blue!70!black] at (4.25,-0.15) {areal spheres grow\\with $t$, not $r$};
\end{tikzpicture}}

In this appendix, we describe three exact power-law solutions of the perfect fluid system. Although none of them satisfy all of the boundary conditions required for critical collapse, they are useful to study in isolation because they describe important limiting regions of the numerical solutions. In particular, different regions of the critical solution approach parts of these exact spacetimes. \footnote{Of course, Minkowski spacetime is also an admissible solution of the equations of motion. Since $\rho=0$, however, the variables $y$ and $T$ are ill-defined. Inspection of the original CSS equations shows that $M=0$, $\eta=0$, $S=1$, $\alpha=1$ and $a=1$ give the corresponding flat space solution. Given its simplicity, we do not give a separate subsection on this solution.}

These solutions are distinguished by their enhanced symmetry and by the fact that $y(x)$ is a constant. The three solutions are the flat Friedmann spacetime, the static spacetime and the Kantowski--Sachs (KS) spacetime. For each solution, we first state its symmetry properties and explicit form, before discussing its physical interpretation and sonic point classification.

\subsection*{Flat Friedmann spacetime}

This is a homogeneous solution, and therefore the density only depends on time:
\begin{equation}
  \rho(t,r)=\rho(t),\qquad \eta(x)\propto e^{2x},\qquad
  y=\frac{1-\ve}{1+\ve}.
  \label{eqn:FFconditions}
\end{equation}
We fix the gauge so that the comoving radial coordinate is normalised to one, and choose $t$ to be the proper time of a comoving observer. This fixes

\begin{equation}
  c_a = \Gam_{F}\left(\frac{2}{(1+w)^{2}(1+\ve)}\right)^{\frac{1}{1+w}},
  \qquad
  c_{\alpha}
  =\left(\frac{2}{(1+w)^2(1+\ve)}\right)^{\frac{w}{1+w}} .
\end{equation}

The solution of the differential equations is
\begin{align}
  y = \frac{1-\ve}{1+\ve}\,,\qquad T = \Gam_F
       \exp\left(2\Gam_F x\right)\,,\qquad V_x^2 = \Gam_F^2
       \exp\left(2\Gam_F x\right),
\end{align}
from which the metric and all physical quantities can be read off as
\begin{align}
    S &= \exp\left[-\frac{2\ve x}{(1+w)(1+\ve)}\right],&
  \eta &= \frac{2}{(1+w)^2(1+\ve)}e^{2x}, \nonumber \\  M &= \frac{2\ve^2}{(1+w)^2(1+\ve)^2} \exp\left(\frac{2w x}{1+w}\right), &
  \alpha &= 1,\\ a &= \Gam_F \exp\left[-\frac{2\ve x}{(1+w)(1+\ve)}\right],& V_R &= \frac{2\ve}{(1+w)(1+\ve)} \exp\left(\Gam_F x\right).\nonumber
  \label{eqn:FFsolutions}
\end{align}
where, for compactness, we have defined
\begin{equation}
 \Gam_F \equiv \frac{1+w-\ve(1-w)}{(1+w)(1+\ve)}\, .
 \end{equation}


This is the spatially flat Friedmann solution for a perfect fluid with equation of state $p=w\rho$. It is regular at the centre, but has a standard spacelike Big Crunch singularity at $t=0$, where the density diverges $\rho(t)\propto t^{-2}$. The magnitude of $V_R$ is the velocity associated with the Hubble flow at an areal radius $R$. It reaches unity at the cosmological apparent horizon and exceeds unity beyond it.

The solution always passes through a nodal sonic point. Defining
  \begin{equation}
    w^{\rm F}_{\mathrm{deg}}
    \equiv\frac{1-3\ve+4\ve^2}{-1+3\ve+4\ve^2},
  \end{equation}
  the branches are:
  \begin{itemize}
    \item if $0<w<w^{\rm F}_{\mathrm{deg}}$, it passes through the $(+)$ branch in the primary direction;
    \item if $w^{\rm F}_{\mathrm{deg}}<w<1$, it passes through the $(-)$ branch in the secondary direction;
    \item if $w=w^{\rm F}_{\mathrm{deg}}$, it passes through a degenerate node.
  \end{itemize}
Notice that for $D\geq5$, no degeneracy occurs in the physical interval $0<w<1$, and by direct comparison with the sonic eigendirections, we can see that the solution crosses along the primary $(+)$ branch. Finally, introducing the FLRW radial coordinate $\chi = r^{\Gam_{F}}$ and scale factor $a_F\equiv(-t)^{\frac{2\ve}{(1+w)(1+\ve)}}$, the metric becomes
\begin{equation}
  \dd s^2 = -\dd t^2 + a_F^2\left(\dd\chi^2+\chi^2\sphere\right).
\end{equation}

\begin{figure}[H]
    \centering
    \includegraphics[width=0.5\linewidth]{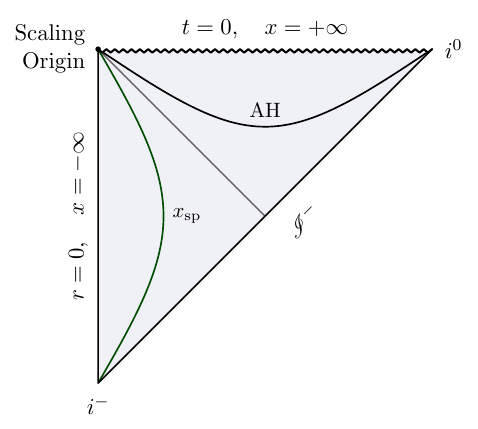}
    \caption{A causal diagram of the flat Friedmann spacetime. The black spacelike curve denotes the apparent horizon. The green curve at fixed $x=x_{\rm sp}$ shows the sonic worldline, on which the constant-$x$ similarity surfaces move at the sound speed relative to the fluid. The spacetime terminates at a big crunch singularity as $t\to 0$. In this case, the figure is sketched for a case in which the apparent horizon is spacelike.}
    \label{fig:FLRW}
\end{figure}

\subsection*{Static spacetime}

A static spacetime possesses a timelike Killing vector. This symmetry forces $y=1$.  We choose the remaining temporal gauge so that $\alpha$ is normalised to one. This gauge fixing then sets
\begin{align}
  c_a
  =\frac{1}{1+w}
    \left(\frac{2w}{\ve}\right)^{\frac{1}{1+w}}
    \left(\frac{1-\ve}{\Gam_S}\right)^{\frac{1-w}{2(1+w)}},\qquad
  c_{\alpha}
  =\left(\frac{2w(1-\ve)}{\ve\Gam_S}\right)^{\frac{w}{1+w}},
  \qquad S=1.
\end{align}

After this gauge fixing, the solution is 
\begin{align}
  y = 1\,,\quad T = \frac{1}{1+w}\left(\frac{\Gam_S}{1-\ve}\right)^{1/2}, \quad V_x^2 = \frac{\Gam_S}{(1+w)^2(1-\ve)}  \exp\left[\frac{2(1-w)}{1+w}x\right]\,,
\end{align}
from which the metric and all physical quantities can be read off,
\begin{align}
  S &= 1, &\eta& = \frac{2w}{\ve}\frac{1-\ve}{\Gam_S}, & M &= \frac{2w}{\ve}\frac{\ve^2}{\Gam_S}, \nonumber \\
  \alpha &= \exp\left(\frac{2w}{1+w}x\right), &a &= \frac{1}{1+w}\left(\frac{\Gam_S}{1-\ve}\right)^{1/2}, &V_R &= 0,
\end{align}
where, for compactness, we have defined 
\begin{equation}
 \Gam_S \equiv (1+w)^2-(1-w)^2\ve\, .
 \end{equation}


The defining property of this solution is the exact balance between pressure and gravity. Since $V_{R}=0$, the comoving fluid worldlines have zero areal radius velocity and the fluid is therefore neither collapsing nor dispersing. In other words, it forms a ``hydrostatic atmosphere''. This is the relativistic analogue of the Newtonian solution of a singular isothermal sphere with a singularity at $r=0$ where the density diverges as $\rho\sim r^{-2}$. The centre is therefore irregular and forms a timelike singularity. 

No nontrivial static solution exists at $w=0$, because the pressure required to balance gravity vanishes. At $w=1$, the solution itself remains well-defined, but since $V_{x}$ is constant there is no isolated sonic crossing.

Although the static solution exists algebraically for any choice of $\{w,\ve\}$, it is not always a real Lorentzian solution with positive density. For $-\frac{1-2\sqrt{\ve}+\ve}{1-\ve}<w<0$, the metric is Lorentzian, but the Misner--Sharp mass is negative, $M<0$. For $-1<w<-\frac{1-2\sqrt{\ve}+\ve}{1-\ve}$, the Misner--Sharp mass is positive, $M>0$, but the metric is not Lorentzian. Therefore this solution is only physical for $w>0$.

For $0<w<1$, the solution always passes through a nodal sonic point. Defining
\begin{equation}
    w_{\mathrm{deg}}^{\mathrm{st}}\equiv\frac{4\ve-1}{4\ve+1},
\end{equation}
the branches are:
\begin{itemize}
    \item if $0<w<w_{\mathrm{deg}}^{\mathrm{st}}$, it passes through the $(-)$ branch in the secondary direction;
    \item if $w_{\mathrm{deg}}^{\mathrm{st}}<w<1$, it passes through the $(+)$ branch in the primary direction;
    \item if $w=w_{\mathrm{deg}}^{\mathrm{st}}$, it passes through a degenerate node; 
\end{itemize}
For $D\geq6$, $w_{\mathrm{deg}}^{\mathrm{st}}<0$, and so throughout the physical range $0<w<1$ the solution always passes through the primary $(+)$ branch.  

Finally, introducing
\begin{equation}
  \tau=-\frac{1+w}{1-w}(-t)^{\frac{1-w}{1+w}},
\end{equation}
the metric can be written as
\begin{equation}
  \dd s^2
  = -r^{\frac{4w}{1+w}}\dd\tau^2
    +\frac{\Gamma_{S}}{(1+w)^2(1-\ve)}\dd r^2
    +r^2\sphere.
\end{equation}

\begin{figure}[H]
    \centering
    \includegraphics[width=0.5\linewidth]{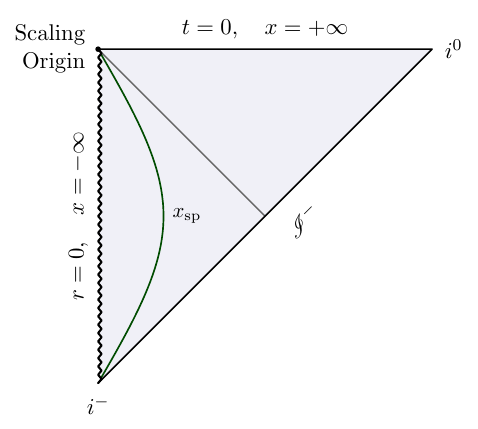}
    \caption{A causal diagram of the static spacetime solution. The density diverges as $r\to 0$, producing a timelike central singularity. The diagram shows the region covered by the present CSS coordinates. The limit $x\to\infty$ does not exhaust the spacetime, which may be extended into a second coordinate patch with $t>0$.}
    \label{fig:Staticconf}
\end{figure}

\subsection*{Kantowski--Sachs (KS) spacetime}

This spacetime is homogeneous but anisotropic, with cylindrical topology $\mathbb{R}\times S^{D-2}$. The $\mathbb{R}$ direction is homogeneous: translating along it maps one symmetry sphere to another physically equivalent symmetry sphere. Hence
\begin{equation}
  R=R(t) \Rightarrow S(x)\sim e^{-x},
  \qquad
  y=-w.
\end{equation}
We choose a gauge in which $a$ is normalised to one, and $t$ is the proper time of a comoving observer. This fixes the gauge-fixing constants as
\begin{align}
  c_a
  &=(1+w)^{\frac{1}{\ve}}
    \left(-\frac{1+w-2\ve}{\ve^2(1+w)^2}\right)^{\frac{1}{1+w}}
    \left(-\frac{(1-\ve)}{\ve(1-w^2)\Gam_{\rm KS}}\right)^{\frac{1}{2\ve}},
  \\
  c_{\alpha}
  &=\left(-\frac{1+w-2\ve}{(1+w)^2\ve^2}\right)^{\frac{w}{1+w}}.
\end{align}

With this gauge, the solution is
\begin{align}
  y = -w\,, \quad T = \left(-\frac{(1+w)(1-\ve)}{(1-w)\ve \Gam_{\rm KS}}\right)^{-\frac{1}{2\ve}}
       \exp\left(2 \Gam_{\rm KS} x\right)\,,\quad  V_x^2 = \exp\left(2\Gam_{\rm KS} x\right)\,,
\end{align}
from which the metric and all physical quantities may be read off as
\begin{align}
  S &= \sqrt{-\frac{(1-\ve)(1+w)}{\ve(1-w)\Gam_{\rm KS}}}\,e^{-x}, &\eta&= -\frac{1+w-2\ve}{(1+w)^2\ve^2}e^{2x},
  &M&=M_0
       e^{-\frac{1-\ve}{\ve}x},\nonumber\\ \alpha &= 1, &a&= \exp\left[\frac{1+w-2\ve}{(1+w)\ve}x\right], &V_R&= \infty.
\end{align}
where, for compactness, we have defined
\begin{equation}
    \Gam_{\rm KS}\equiv \frac{(1+w-\ve(1-w))}{(1+w)\ve},~~M_0\equiv \frac{w(1+w-2\ve)((1+w)^2(1-\ve))^\frac{1-\ve}{2\ve}}{(-(1-w)(1+w-\ve(1-w)))^\frac{1+\ve}{2\ve}}
\end{equation}

The formal divergence of $V_{R}$ follows from the fact that $\partial_{r}R=0$. It therefore reflects the singularity of this velocity variable for a geometry in which $R$ is independent of the radial coordinate, and should not be interpreted as a physical superluminal velocity.

Although the KS solution exists algebraically for any choice of $\{w,\ve\}$, it is not always a real Lorentzian solution with positive density. Requiring the areal radius to be real and positive gives the restriction
\begin{equation}
    -1<w<-\frac{1-\ve}{1+\ve}\,.
\end{equation}
In its physical range, it therefore describes a negative-pressure cosmology that violates the strong energy condition. As in the flat Friedmann spacetime, $t=0$ is a spacelike big-crunch singularity with $\rho\propto t^{-2}$. Because the areal radius $R(t)$ is independent of the radial coordinate, the symmetry spheres do not shrink to zero at any distinguished spatial point. Instead, they all collapse simultaneously on the singular slice $t=0$. The spacetime therefore has no regular centre at which the $S^{D-2}$ spheres close smoothly.

In the physical range, where $w<0$, the sound speed squared is negative and so there is no real sonic surface. If the solution is continued formally to $w>0$, it always crosses a saddle sonic point along the subsonic to supersonic $(-)$ branch.

Finally, introducing the coordinate 
\begin{equation}
  \chi=
  \frac{r^{\Gam_{\rm KS}}}{\Gam_{\rm KS}},
\end{equation}
we can bring the metric into a more familiar form
\begin{equation}
  \dd s^2
  = -\dd t^2
    +(-t)^{-\frac{2(1+w-2\ve)}{\ve(1+w)}}\dd\chi^2
    -\frac{(1+w)(1-\ve)}{(1-w)\ve \Gam_{\rm KS}}\,t^2\sphere.
\end{equation}

\vskip 12pt

\noindent
None of these exact solutions are by themselves the critical collapse solution. Nevertheless, each plays an important role in its construction or interpretation. The flat Friedmann and static solutions describe limiting regions of the critical spacetime, whereas the Kantowski--Sachs solution provides one of the asymptotic outcomes used to interpret the numerical phase portrait of the backwards shooting described in Section \ref{sec:5}. More precisely,

\begin{itemize}
    \item The flat Friedmann spacetime is the exact regular-centre solution and describes the leading behaviour of the critical solution near the centre as $x\to-\infty$.
    \item Depending on the equation of state, the future exterior of the critical solution approaches either a \textit{quasi}-static or asymptotically Minkowski state. In the former case, the variables approach those of the exact static solution, although exact hydrostatic equilibrium is not attained because $V_{R}$ approaches a nonzero value.
    \item Finally, for generic choices of the central shooting parameter, the backward-shot analytic trajectory may be carried into the formal KS basin, characterised by $y\to-w$, as shown in Figure \ref{fig:ShootingTrajectories}. For the physical range $w>0$ considered in the critical collapse problem, this limiting solution has negative density or a non-Lorentzian metric and as a result cannot be the physical spacetime corresponding to critical collapse. Its appearance therefore diagnoses a trajectory that has missed the regular-centre separatrix.
\end{itemize}

\newpage
\section{Additional Details on the Sonic Point}\label{app:SonicPointDetails}

In this appendix, we give some additional details on the sonic point. This includes the explicit formulae for the boundaries between the sonic point classifications in Figures \ref{fig:sonicclassD4} and \ref{fig:wepsD6}, a derivation of the primary nodal Frobenius expansion, and a discussion of the secondary nodal, saddle and degenerate nodal crossings.

\subsection{Boundaries Between Sonic Point Types}

There are two types of boundaries in the plots in Figures \ref{fig:sonicclassD4} and \ref{fig:wepsD6}. These are the node-saddle and node-focus boundaries, which also corresponds to the degenerate node. We now give the explicit formulae for each of these dividing lines, working in the range $0<w<1$ and $0<\ve\leq1/2$. 

For convenience, recall from \eqref{eqn:Eigenvalues} that the transverse eigenvalues are

\begin{equation}
    \lambda_{\pm}=-\frac{w}{\ve}\frac{1}{2(1+w)}\left(1+w \mp \sqrt{\Delta}\right)\,,
\end{equation}
where
\begin{equation}
    \begin{aligned}
        \Delta \equiv a_{\scriptscriptstyle \Delta}(\ysp-1)^{2}+b_{\scriptscriptstyle\Delta}(\ysp-1)+c_{\scriptscriptstyle\Delta}\,,
    \end{aligned}
\end{equation}
and
\begin{equation}
    \begin{aligned}
        a_{\scriptscriptstyle \Delta} &=8(1+w-(1-w)\ve)\,,\\
        b_{\scriptscriptstyle\Delta} &= 8(w(1+w)+(1-w)^{2}\ve)\,,\\ 
        c_{\scriptscriptstyle\Delta} &= (1+w-4(1-w)\ve)^{2}\,.
    \end{aligned}
\end{equation}

\subsubsection*{Node-Saddle Boundary}

The node-saddle boundaries are obtained from the limiting condition for the saddle 
\begin{equation}
    \Delta=(1+w)^{2}\,.
\end{equation}
Solving for $\ysp$, these boundaries occur at
\begin{equation}
    y_{\text{sad},\pm} = 1+\frac{-b_{\scriptscriptstyle\Delta}\pm\sqrt{b_{\scriptscriptstyle\Delta}^{2}-4 a_{\scriptscriptstyle\Delta}(c_{\scriptscriptstyle\Delta}-(1+w)^{2})}}{2a_{\scriptscriptstyle\Delta}}
\end{equation}
The saddle regions are therefore given by
\begin{equation}
    \ysp<y_{\text{sad},\scriptscriptstyle -}\,,\qquad\text{or}\qquad  \ysp>y_{\text{sad},\scriptscriptstyle +}\,.
\end{equation}

At the boundary values, $\ysp=y_{\text{sad},\pm}$, 
\begin{equation}
    \lambda_{\scriptscriptstyle+}=0\,,\qquad \lambda_{\scriptscriptstyle-}=-\frac{w}{\ve}\,,\qquad v_{\scriptscriptstyle+}^{(V)}=0\,.
\end{equation}
One transverse eigenvalue therefore vanishes, and the sonic equilibrium manifold loses normal hyperbolicity. The linearised classification no longer determines whether nearby trajectories approach or leave along this marginal mode. Its local behaviour must be determined from the quadratic and higher-order terms in the nonlinear equations. These nongeneric boundary cases will not be discussed further here.

\subsubsection*{Node-Focus Boundary}

The node-focus boundaries are given by the lower limiting condition for the node
\begin{equation}
    \Delta=0\,.
\end{equation}
Solving this condition for $\ysp$, we can find that these boundaries occur at
\begin{equation}
    y_{\text{deg},\pm} = 1+\frac{-b_{\scriptscriptstyle\Delta}\pm\sqrt{b_{\scriptscriptstyle\Delta}^{2}-4 a_{\scriptscriptstyle\Delta}c_{\scriptscriptstyle\Delta}}}{2a_{\scriptscriptstyle\Delta}}\,.
    \label{eqn:degennodecond}
\end{equation}
These boundaries are real and distinct when 
\begin{equation}
    0<w<\min\left(1,\frac{-1+3\ve+4\ve^{2}+4\ve^{\frac{3}{2}}\sqrt{1+\ve}}{1+\ve}\right)\,, \qquad \frac{1}{16}\left(7-\sqrt{17}\right)<\ve\leq\frac{1}{2}\,.
    \label{eqn:degencon}
\end{equation}
When this condition holds, the two endpoints $\ysp=y_{\text{deg},\pm}$ are degenerate nodes, while the interval between them is focal
\begin{equation}
    y_{\text{deg},\scriptscriptstyle-}<\ysp<y_{\text{deg},\scriptscriptstyle+}\,.
\end{equation}

The nondegenerate nodal regions are then given by 
\begin{equation}
    y_{\text{deg},\scriptscriptstyle+}<\ysp<y_{\text{sad},\scriptscriptstyle+}\,, \qquad \text{or}\qquad y_{\text{sad},\scriptscriptstyle-}<\ysp<y_{\text{deg},\scriptscriptstyle-}\,.
\end{equation}

The two degenerate-node boundaries coincide when
\begin{equation}
    \ysp=1-\frac{b_{\scriptscriptstyle{\Delta}}}{2a_{\scriptscriptstyle{\Delta}}}\,.
\end{equation}
In this case, there is a single degenerate node, with no open focal interval.

Then, if 
\begin{equation}
    b_{\scriptscriptstyle\Delta}^{2}-4 a_{\scriptscriptstyle\Delta}c_{\scriptscriptstyle\Delta}<0\,,
\end{equation}
there are no real degenerate nodal boundaries and the entire interval
\begin{equation}
    y_{\text{sad},\scriptscriptstyle-}<\ysp<y_{\text{sad},\scriptscriptstyle+}
\end{equation}
is nondegenerate nodal. In particular, there are no degenerate nodes or focal intervals when
\begin{equation}
    0<\ve\leq\frac{1}{16}\left(7-\sqrt{17}\right)\,.
\end{equation}
This translates to when $D\gtrsim7.56$.

\subsection{Frobenius Expansion} \label{app:SonicPointDetails2}

We now give a derivation of the Frobenius expansion used in Section \ref{sec:4.3}, before discussing the other physical crossing types. The perturbation vector $\delta\vec{q}$ and the eigenvectors are expressed in the normalised variables of Section \ref{sec:4.2}.

\subsubsection*{Nondegenerate Node}

As discussed previously, the more slowly-decaying mode, associated with $\lambda_{\scriptscriptstyle+}$, is the primary direction, whereas the faster-decaying mode, associated with $\lambda_{\scriptscriptstyle-}$, is the secondary direction.

We first consider the nonresonant, primary case
\begin{equation}
    p\equiv \frac{\lambda_{\scriptscriptstyle{-}}}{\lambda_{\scriptscriptstyle{+}}}>1\,, \qquad p\notin\mathbb{N}\,.
\end{equation}

To identify the leading nonanalytic contribution, we begin with the linearised flow
\begin{equation}
    \delta\vec{q}(\xi) = c_{\scriptscriptstyle +}\,\vec{v}_{\scriptscriptstyle+}\,e^{\lambda_{\scriptscriptstyle +}\xi}+c_{\scriptscriptstyle -}\,\vec{v}_{\scriptscriptstyle-}\,e^{\lambda_{\scriptscriptstyle -}\xi}\,.
\end{equation}
Since the two eigenvectors have been normalised so that they have unit $x$ component,
\begin{equation}
    x-\xsp \sim c_{\scriptscriptstyle +}\,e^{\lambda_{\scriptscriptstyle +}\xi}+c_{\scriptscriptstyle -}\,e^{\lambda_{\scriptscriptstyle -}\xi}\,.
\end{equation}
For a generic orbit with $c_{\scriptscriptstyle+}\neq0$, let us define for convenience
\begin{equation}
    \phi \equiv c_{\scriptscriptstyle +}\,e^{\lambda_{\scriptscriptstyle +}\xi}\,,\quad p\equiv \frac{\lambda_{\scriptscriptstyle-}}{\lambda_{\scriptscriptstyle+}}>1\,,
\end{equation}
and, separately on either side of the sonic point
\begin{equation}
    \widetilde{\sigma}_{\scriptscriptstyle{\text{L/R}}} \equiv c_{\scriptscriptstyle-}\abs{c_{\scriptscriptstyle+}}^{-p}\,.
\end{equation}
The secondary mode may then be written in the manifestly real form
\begin{equation}
    c_{\scriptscriptstyle -}\,e^{\lambda_{\scriptscriptstyle -}\xi}\sim \widetilde{\sigma}_{\scriptscriptstyle{\text{L/R}}}\,\abs{\phi}^{p}\,,
\end{equation}
where L and R subscripts refer to the subsonic and supersonic sides respectively.

The linearised solution for $x$,
\begin{equation}
    x-\xsp \sim \phi +\widetilde{\sigma}_{\scriptscriptstyle{\text{L/R}}} \abs{\phi}^{p}\,,
\end{equation}
can be inverted asymptotically using the fact that $p>1$ to find 
\begin{equation}
    \phi = (x-\xsp)-\widetilde{\sigma}_{\scriptscriptstyle{\text{L/R}}}\abs{x-\xsp}^{p}+\cdots\,.
\end{equation}
The normalised perturbation vector is therefore
\begin{equation}
    \begin{aligned}
        \delta\vec{q} &= \phi \,\vec{v}_{\scriptscriptstyle+}+\widetilde{\sigma}_{\scriptscriptstyle{\text{L/R}}}\,\abs{\phi}^{p}\,\vec{v}_{\scriptscriptstyle-}\\
        &\sim (x-\xsp)\vec{v}_{+}+\sigma_{\scriptscriptstyle{\text{L/R}}}\frac{\vec{v}_{\scriptscriptstyle-}-\vec{v}_{\scriptscriptstyle+}}{v_{\scriptscriptstyle-}^{(y)}-v_{\scriptscriptstyle+}^{(y)}}\abs{x-\xsp}^{p}+\cdots\,,
    \end{aligned}
\end{equation}
where $\sigma$ is the $y$-normalised amplitude of the non-analytic sector,
\begin{equation}
    \sigma_{\scriptscriptstyle{\text{L/R}}}\equiv \widetilde{\sigma}_{\scriptscriptstyle{\text{L/R}}}\left(v_{\scriptscriptstyle-}^{(y)}-v_{\scriptscriptstyle+}^{(y)}\right)\,.
\end{equation}

Using the eigenvectors \eqref{eqn:eigenvectors},
\begin{equation}
    \frac{\vec{v}_{\scriptscriptstyle-}-\vec{v}_{\scriptscriptstyle+}}{v_{\scriptscriptstyle-}^{(y)}-v_{\scriptscriptstyle+}^{(y)}} = \left(1,\frac{1-w}{\ysp(1+w)},\frac{2(1-w)}{\ysp(1+w)},0\right)^{T}\,.
\end{equation}
Returning to the physical variables, the Frobenius expansions consequently take the form
\begin{equation}
    \begin{aligned}
        y_{\scriptscriptstyle+}(x) &\sim \ysp +v_{\scriptscriptstyle+}^{(y)}(x-\xsp)+\cdots+\sigma_{\scriptscriptstyle{\text{L/R}}} \abs{x-\xsp}^{p}(1+\cdots)\\
        T_{\scriptscriptstyle+}(x) &\sim \Tsp\left(1 +v_{\scriptscriptstyle+}^{(T)}(x-\xsp)+\cdots\right)+\sigma_{\scriptscriptstyle{\text{L/R}}} \abs{x-\xsp}^{p}\left(\frac{\Tsp(1-w)}{\ysp(1+w)}+\cdots\right)\\
        V_{x,\scriptscriptstyle+}^{2}(x) &\sim w\left(1 +v_{\scriptscriptstyle+}^{(V)}(x-\xsp)+\cdots\right)+\sigma_{\scriptscriptstyle{\text{L/R}}} \abs{x-\xsp}^{p}\left(\frac{2w(1-w)}{\ysp(1+w)}+\cdots\right)\,.
    \end{aligned}
    \label{eqn:PrimaryNodeFrob}
\end{equation}
In vector notation this reproduces \eqref{eqn:primarynodefrob}, including the physical Frobenius vector \eqref{eqn:frobeniusvec}.

The secondary eigendirection behaves differently. To approach the sonic equilibrium tangent to $\vec{v}_{\scriptscriptstyle-}$, the more slowly decaying primary mode must vanish exactly
\begin{equation}
    c_{\scriptscriptstyle+}=0\,.
\end{equation}
If the primary mode were to be formally treated as a correction to the secondary solution then its exponent would be
\begin{equation}
    0<\frac{\lambda_{\scriptscriptstyle+}}{\lambda_{\scriptscriptstyle-}}=\frac{1}{p}<1\,.
\end{equation}
It therefore cannot remain a subleading regular correction as the sonic point is approached. With a nonzero primary amplitude, the trajectory must always approach along the primary direction as it is the mode that decays the most slowly. Therefore the analytic branch associated with the secondary mode is isolated.

Although forming special cases, it should be noted that integer values 
\begin{equation}
    p\in\mathbb{N}\,,\qquad p\geq2\,,
\end{equation}
are resonant and therefore require special treatment. An integer power implies that the Frobenius contribution is analytic on each side, but in going beyond the linearisation, a logarithmic term of the form
\begin{equation}
   \abs{x-\xsp}^{p}\log\abs{x-\xsp}
\end{equation}
may be generated. Analyticity at integer $p>1$ therefore cannot be inferred from the linear analysis alone.

\subsubsection*{Saddle}

One may also formally go through a similar exercise here to find the non-analytic forms of the saddle sonic points, but it does not produce a regular one-parameter Frobenius family. To see this, let us consider the relevant branch tangent to $\vec{v}_{\scriptscriptstyle-}$, which approaches the sonic equilibrium as $\xi\to+\infty$. Treating the other mode as a correction gives the exponent
\begin{equation}
    \frac{\lambda_{\scriptscriptstyle+}}{\lambda_{\scriptscriptstyle-}}<0\,.
\end{equation}
This correction diverges as $x\to\xsp$ unless its coefficient vanishes and so regularity itself requires 
\begin{equation}
    c_{\scriptscriptstyle+}=0\,.
\end{equation}
The same argument applied to the branch tangent to $\vec{v}_{\scriptscriptstyle+}$, approached as $\xi\to-\infty$ would require 
\begin{equation}
    c_{\scriptscriptstyle-}=0\,.
\end{equation}

Thus both saddle branches are isolated and regular solutions are also analytic. The compatibility condition must still be supplemented by the appropriate saddle limiting gradient, but once the relevant eigendirection is selected there is no regular nonanalytic family. The minus branch gives the isolated subsonic-to-supersonic solution, while the plus branch gives the opposite orientation.

\subsubsection*{Degenerate Node}

At a degenerate node, the two transverse eigenvalues coincide and the eigenvectors coalesce. When this happens, the repeated transverse eigenvalue has geometric multiplicity one, so the transverse sector of $J_{\text{sp}}$ is not diagonalisable. The transverse linearised flow consequently takes the form
\begin{equation}
    \delta \vec{q}(\xi)\sim c_{1}\vec{v} e^{\lambda\xi}+ c_{2}\left(\xi\vec{v}+\vec{g}\right)e^{\lambda\xi}.
\end{equation}
where 
\begin{equation}
    \vec{v}=\vec{v}_{\scriptscriptstyle+}=\vec{v}_{\scriptscriptstyle-}\,, \qquad \lambda=\lambda_{\scriptscriptstyle+}=\lambda_{\scriptscriptstyle-}=-\frac{w}{2\ve}\,,
\end{equation}
and $\vec{g}$ is a generalised eigenvector satisfying
\begin{equation}
    \left(J_{\text{sp}}-\lambda I\right)\vec{g} = \vec{v}\,.
\end{equation}

Since $\lambda<0$, both terms decay as $\xi\to+\infty$. For $c_{2}\neq0$, the term $\xi\,\vec{v}\,e^{\lambda\xi}$ will dominate asymptotically, so all such trajectories approach the sonic equilibrium tangent to the common eigendirection $\vec{v}$. They form a one-parameter family of regular local trajectories.

Let us first consider the generic case where $c_{2}\neq0$. With $g^{(x)}$ denoting the fourth component of $\vec{g}$, the linearised solution for $x$ is
\begin{equation}
    \begin{aligned}
        x-\xsp &\sim \left(c_{1}+c_{2}(\xi+g^{(x)})\right)e^{\lambda\xi}\\
        &\sim \kappa_{\scriptscriptstyle{\text{L/R}}} s e^{\lambda s}\,,
    \end{aligned}
    \label{eqn:degenxrel}
\end{equation}
where 
\begin{equation}
    \kappa_{\scriptscriptstyle{\text{L/R}}} \equiv c_{2}e^{-\lambda\left(\frac{c_{1}}{c_{2}}+g^{(x)}\right)}\,, \qquad s \equiv \xi +\frac{c_{1}}{c_{2}}+g^{(x)}\,.
\end{equation}
The constant $\kappa_{\scriptscriptstyle{\text{L/R}}}$ labels the physical orbit on each side of the sonic point. Unlike $\sigma_{\scriptscriptstyle{\text{L/R}}}$, however, its sign is fixed relative to $x-\xsp$
\begin{equation}
    \kappa_{\scriptscriptstyle{\text{L/R}}} = \begin{cases}
        \kappa_{\scriptscriptstyle{\text{L}}}<0\,, & x<\xsp\,,\\
        \kappa_{\scriptscriptstyle{\text{R}}}>0\,, & x>\xsp\,.
    \end{cases}
\end{equation}
The relation for $x-\xsp$, \eqref{eqn:degenxrel}, can be inverted using the Lambert-W function, 
\begin{equation}
    \lambda s = \text{W}_{-1}\left(\frac{\lambda(x-\xsp)}{\kappa_{\scriptscriptstyle{\text{L/R}}}}\right)\,,
\end{equation}
where the $-1$ branch is chosen because the sonic equilibrium is approached as $\lambda s\to -\infty$. \footnote{The Lambert function is defined implicitly by $\text{W}(x) e^{\text{W}(x)}=x$.}

This then allows us to express a general perturbation around the sonic point as
\begin{equation}
    \begin{aligned}
        \delta\vec{q} &\sim \vec{v}(x-\xsp)+ \lambda(\vec{g}-g^{(x)}\vec{v})\frac{x-\xsp}{\operatorname{W}_{-1}\left(\frac{\lambda(x-\xsp)}{\kappa_{\scriptscriptstyle{\text{L/R}}}}\right)}+\cdots\\
        &\sim \vec{v}(x-\xsp)+ \lambda(\vec{g}-g^{(x)}\vec{v})(x-\xsp)\left[\frac{1}{\log\abs{x-\xsp}}+\right.\\
        &\qquad\qquad\qquad\qquad\qquad\qquad\left.+\frac{\log(-\log\abs{x-\xsp})+\log(\abs{\kappa_{\scriptscriptstyle{\text{L/R}}}/\lambda})}{(\log\abs{x-\xsp})^{2}}+\cdots\right]+\cdots\,,
    \end{aligned}
\end{equation}
where in the last line we have used the expansion of the Lambert-$\text{W}$ function as $x\to\xsp$.

Each generic one-sided trajectory is $C^{1}$, but since the second derivative generally diverges, it is not $C^{2}$ and remains non-analytic. The local linearised analysis therefore gives a one-parameter family of trajectories approaching the sonic equilibrium from either side. Since both families have the same limiting tangent, $\vec{v}$, a formal two-sided gluing of such one-sided asymptotic solutions is $C^{1}$ at the sonic point and labelled by
\begin{equation}
    (\kappa_{\scriptscriptstyle \text{L}},\kappa_{\scriptscriptstyle \text{R}})\,.
\end{equation}
If an analytic continuation is desired, a separate analysis must be done. This is because the coefficient of the leading inverse-logarithmic term is the same for every member of the generic nonanalytic family. The freedom labelled by $\kappa_{\scriptscriptstyle \text{L/R}}$ only appears at subleading order and so fixing it to take a specific value in a similar way as in the nondegenerate node does not recover the analytic solution. The analytic case instead corresponds to
\begin{equation}
    c_{2}=0\,,
\end{equation}
and must be treated separately.
\newpage
\section{Plots and Data For GRHA} \label{app:GRHA}

Here we present the numerical values of the shooting parameter $\eta_{*}^{\text{GRHA}}$ for the $D=4$ GRHA solution, together with additional profiles of the fluid and metric variables found from the numerical analysis in Section \ref{sec:5}.

\subsection{Table of Values}\label{app:GRHATable}

\vspace{0.5em}

\begin{table}[htbp]
\centering

\small
\setlength{\tabcolsep}{4pt}
\renewcommand{\arraystretch}{1.05}

\noindent
\begin{minipage}[t]{0.23\linewidth}
\vspace{0pt}
\centering
\begin{tabular}{@{}rr@{}}
\toprule
$w$ & $\eta_{*}^{\text{GRHA}}$ \\
\midrule
0.0001 & 3449 \\
0.0002 & 3438 \\
0.0003 & 3427 \\
0.0004 & 3415 \\
0.0005 & 3404 \\
0.0006 & 3393 \\
0.0007 & 3382 \\
0.0008 & 3371 \\
0.0009 & 3360 \\
0.001 & 3350 \\
0.002 & 3244 \\
0.003 & 3142 \\
0.004 & 3044 \\
0.005 & 2950 \\
0.006 & 2859 \\
0.007 & 2772 \\
0.008 & 2688 \\
0.009 & 2607 \\
0.01 & 2529 \\
0.02 & 1891 \\
0.03 & 1440 \\
0.04 & 1116 \\
0.05 & 878.2 \\
0.06 & 700.2 \\
0.07 & 565.1 \\
0.08 & 461.0 \\
0.09 & 379.7 \\
0.1 & 315.6 \\
0.11 & 264.5 \\
0.12 & 223.3 \\
\bottomrule
\end{tabular}
\end{minipage}\hfill
\begin{minipage}[t]{0.23\linewidth}
\vspace{0pt}
\centering
\begin{tabular}{@{}rr@{}}
\toprule
$w$ & $\eta_{*}^{\text{GRHA}}$ \\
\midrule
0.13 & 189.8 \\
0.14 & 162.4 \\
0.15 & 139.8 \\
0.16 & 120.9 \\
0.17 & 105.2 \\
0.18 & 91.89 \\
0.19 & 80.64 \\
0.2 & 71.07 \\
0.21 & 62.88 \\
0.22 & 55.84 \\
0.23 & 49.75 \\
0.24 & 44.48 \\
0.25 & 39.89 \\
0.26 & 35.87 \\
0.27 & 32.35 \\
0.28 & 29.26 \\
0.29 & 26.52 \\
0.3 & 24.10 \\
0.31 & 21.95 \\
0.32 & 20.04 \\
0.33 & 18.33 \\
0.34 & 16.80 \\
0.35 & 15.43 \\
0.36 & 14.19 \\
0.37 & 13.08 \\
0.38 & 12.08 \\
0.39 & 11.17 \\
0.4 & 10.34 \\
0.41 & 9.596 \\
& \\
\bottomrule
\end{tabular}
\end{minipage}\hfill
\begin{minipage}[t]{0.23\linewidth}
\vspace{0pt}
\centering
\begin{tabular}{@{}rr@{}}
\toprule
$w$ & $\eta_{*}^{\text{GRHA}}$ \\
\midrule
0.42 & 8.915 \\
0.43 & 8.294 \\
0.44 & 7.727 \\
0.45 & 7.209 \\
0.46 & 6.734 \\
0.47 & 6.298 \\
0.48 & 5.897 \\
0.49 & 5.529 \\
0.5 & 5.189 \\
0.51 & 4.876 \\
0.52 & 4.587 \\
0.53 & 4.319 \\
0.54 & 4.072 \\
0.55 & 3.842 \\
0.56 & 3.628 \\
0.57 & 3.430 \\
0.58 & 3.245 \\
0.59 & 3.073 \\
0.6 & 2.913 \\
0.61 & 2.764 \\
0.62 & 2.624 \\
0.63 & 2.493 \\
0.64 & 2.371 \\
0.65 & 2.256 \\
0.66 & 2.149 \\
0.67 & 2.048 \\
0.68 & 1.953 \\
0.69 & 1.864 \\
0.7 & 1.781 \\
& \\
\bottomrule
\end{tabular}
\end{minipage}\hfill
\begin{minipage}[t]{0.23\linewidth}
\vspace{0pt}
\centering
\begin{tabular}{@{}rr@{}}
\toprule
$w$ & $\eta_{*}^{\text{GRHA}}$ \\
\midrule
0.71 & 1.702 \\
0.72 & 1.628 \\
0.73 & 1.557 \\
0.74 & 1.491 \\
0.75 & 1.429 \\
0.76 & 1.369 \\
0.77 & 1.313 \\
0.78 & 1.260 \\
0.79 & 1.210 \\
0.8 & 1.162 \\
0.81 & 1.116 \\
0.82 & 1.072 \\
0.83 & 1.031 \\
0.84 & 0.9979 \\
0.85 & 0.9613 \\
0.86 & 0.9265 \\
0.87 & 0.8934 \\
0.88 & 0.8618 \\
0.89 & 0.8317 \\
0.9 & 0.8030 \\
0.91 & 0.7755 \\
0.92 & 0.7493 \\
0.93 & 0.7243 \\
0.94 & 0.7003 \\
0.95 & 0.6774 \\
0.96 & 0.6555 \\
0.97 & 0.6344 \\
0.98 & 0.6142 \\
0.99 & 0.5948 \\
& \\
\bottomrule
\end{tabular}
\end{minipage}
\caption{Numerical values of the shooting parameter
$\eta_{*}^{\text{GRHA}}$ for the four-dimensional GRHA
solution at selected equation of state parameters $w$.
Values are displayed to four significant figures.}
\label{tab:GRHAshooting}
\par
\end{table}

\newpage
\subsection{Other Plots}\label{app:GRHAPlots}

Here we present additional profiles of the original metric and matter variables, together with selected diagnostic quantities, for two representative GRHA solutions.

\begin{figure}[H]
    \centering
    \begin{subfigure}[t]{0.48\textwidth}
        \includegraphics[width=\linewidth]{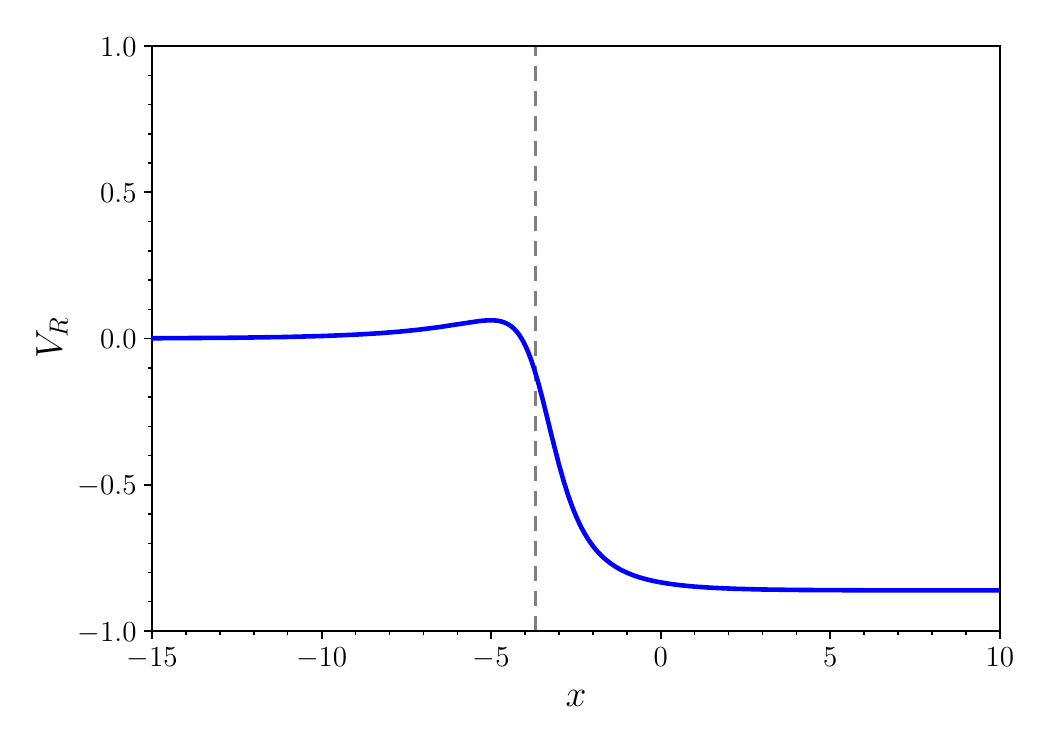}
    \end{subfigure}\hfill
    \begin{subfigure}[t]{0.48\textwidth}
        \includegraphics[width=\linewidth]{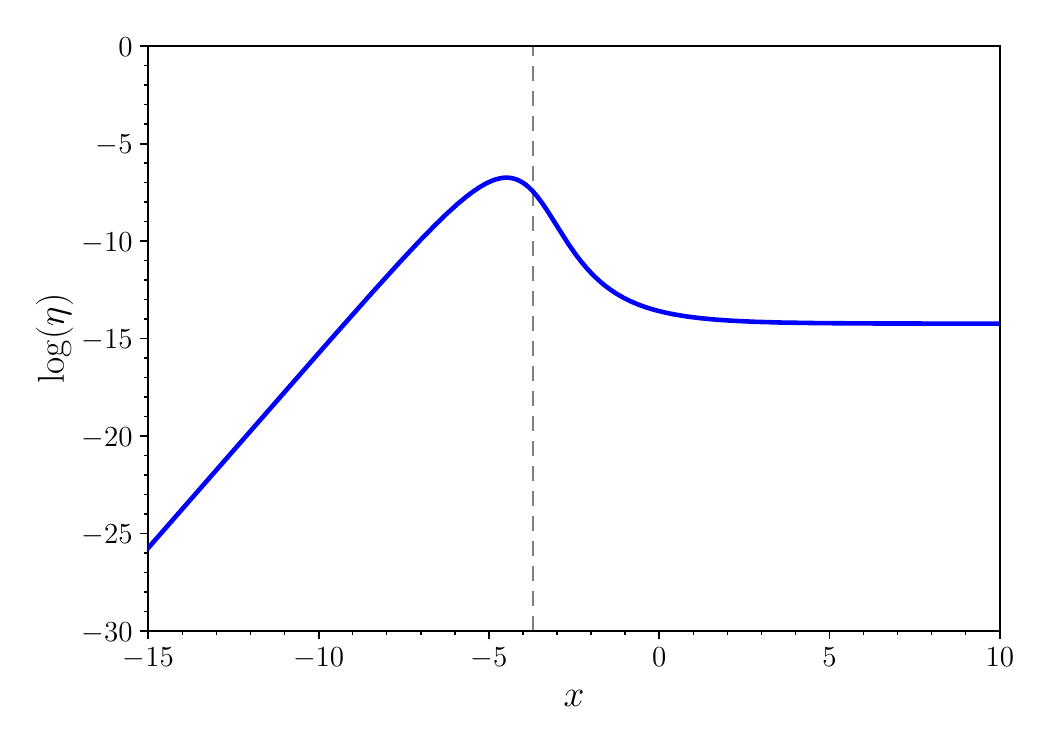}
    \end{subfigure}

    \medskip

    \begin{subfigure}[t]{0.48\textwidth}
        \includegraphics[width=\linewidth]{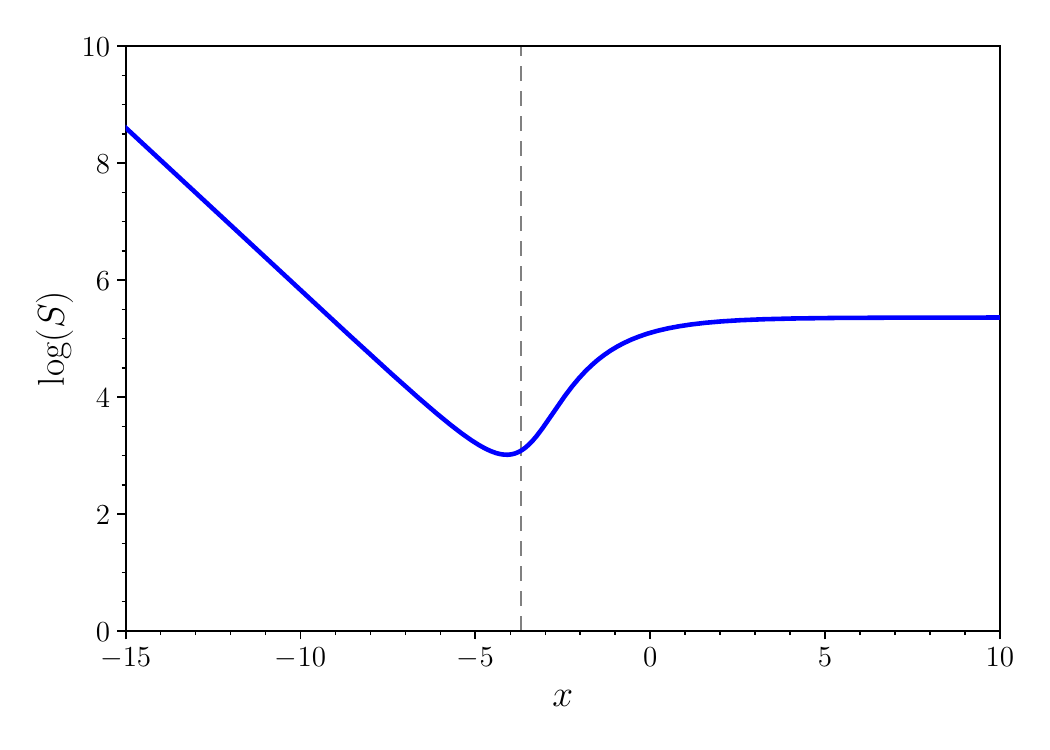}
    \end{subfigure}\hfill
    \begin{subfigure}[t]{0.48\textwidth}
        \includegraphics[width=\linewidth]{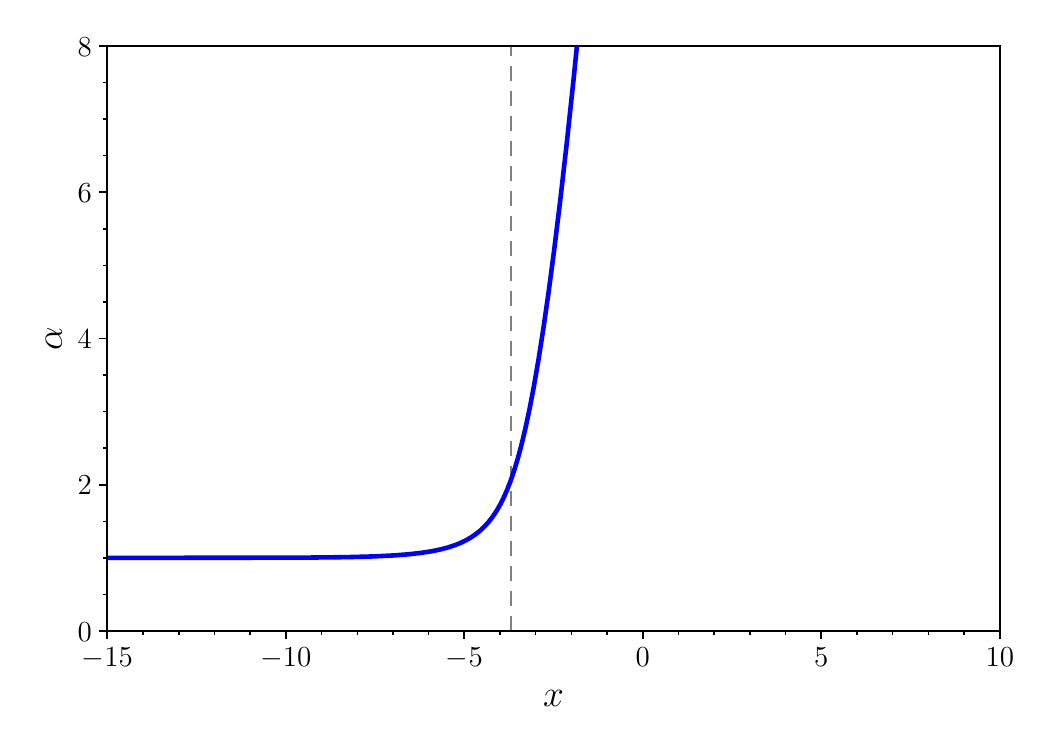}
    \end{subfigure}
    \medskip

    \begin{subfigure}[t]{0.48\textwidth}
        \includegraphics[width=\linewidth]{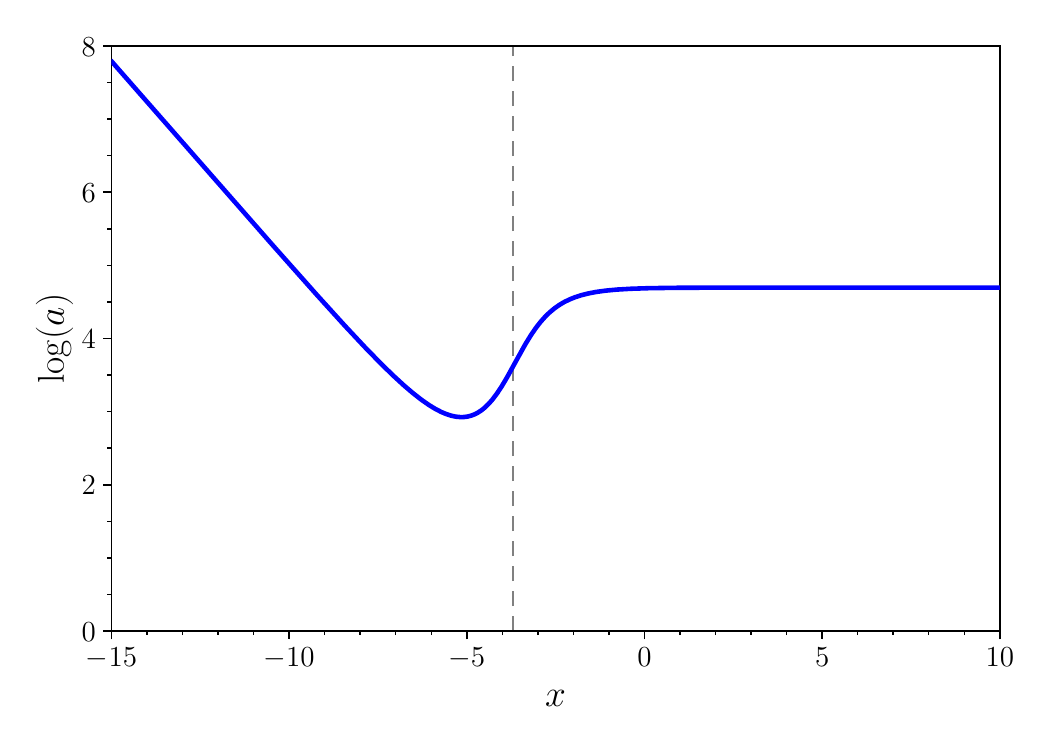}
    \end{subfigure}\hfill
    \begin{subfigure}[t]{0.48\textwidth}
        \includegraphics[width=\linewidth]{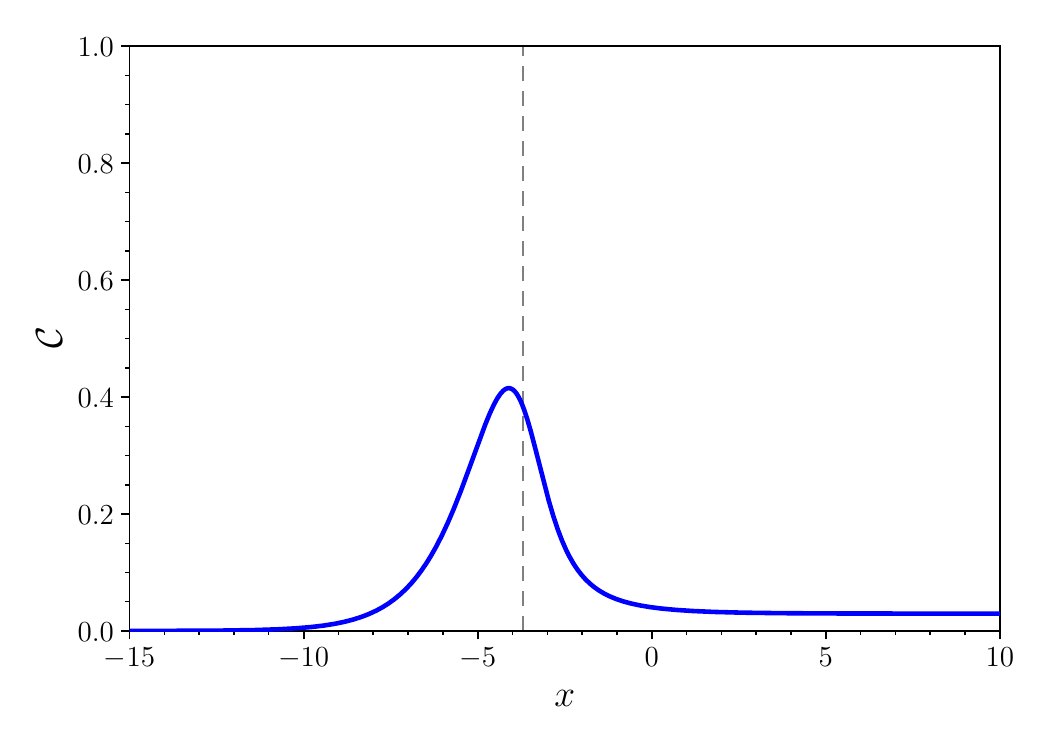}
    \end{subfigure}
    \caption{Plots of the other functions for the $D=4$ GRHA solution with $w=0.2$, for which the future is asymptotically quasi-static. The vertical dashed line marks the sonic point.}
    \label{fig:GRHAqsplotsother}
\end{figure}

\begin{figure}[H]
    \centering
    \begin{subfigure}[t]{0.48\textwidth}
        \includegraphics[width=\linewidth]{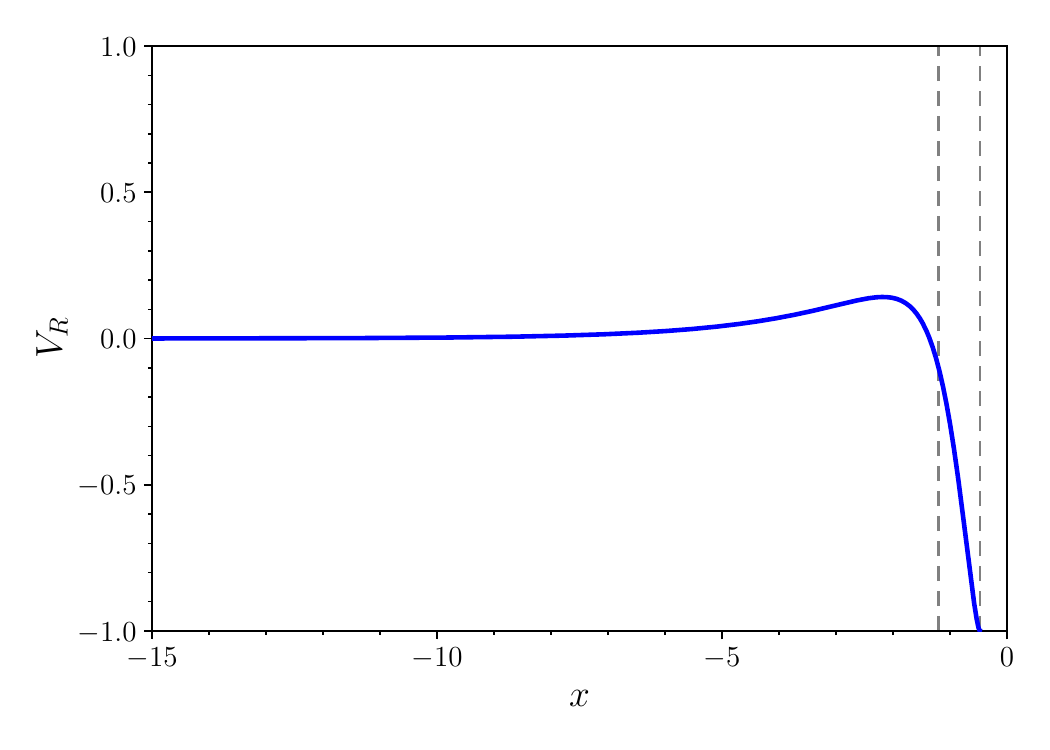}
    \end{subfigure}\hfill
    \begin{subfigure}[t]{0.48\textwidth}
        \includegraphics[width=\linewidth]{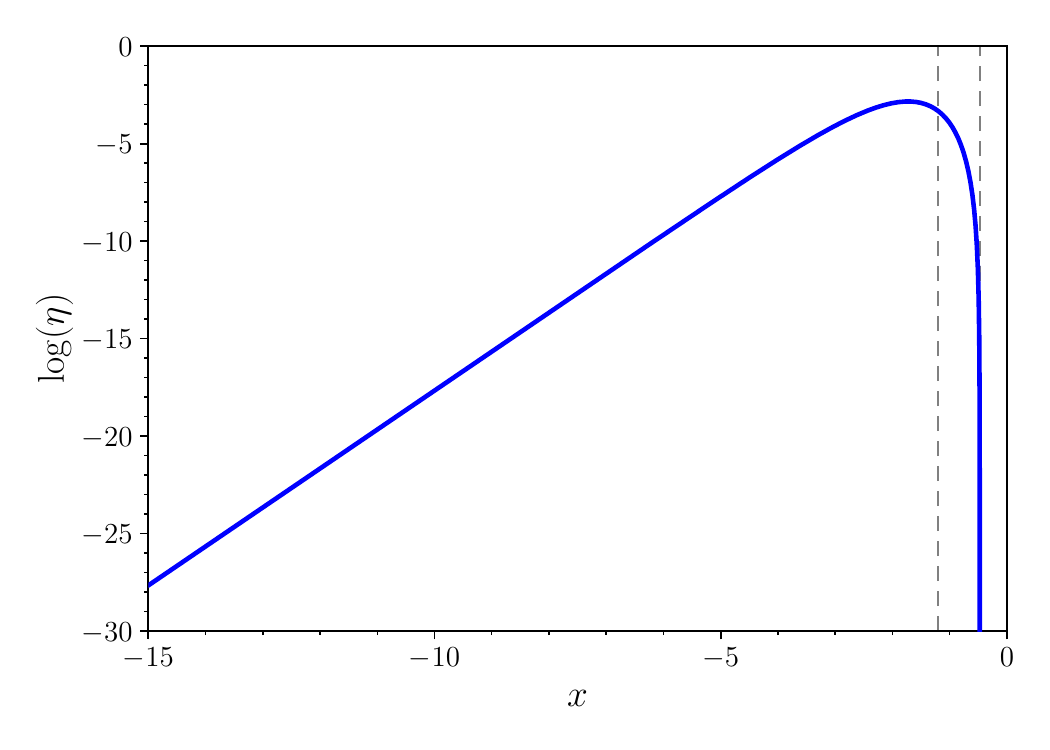}
    \end{subfigure}

    \medskip

    \begin{subfigure}[t]{0.48\textwidth}
        \includegraphics[width=\linewidth]{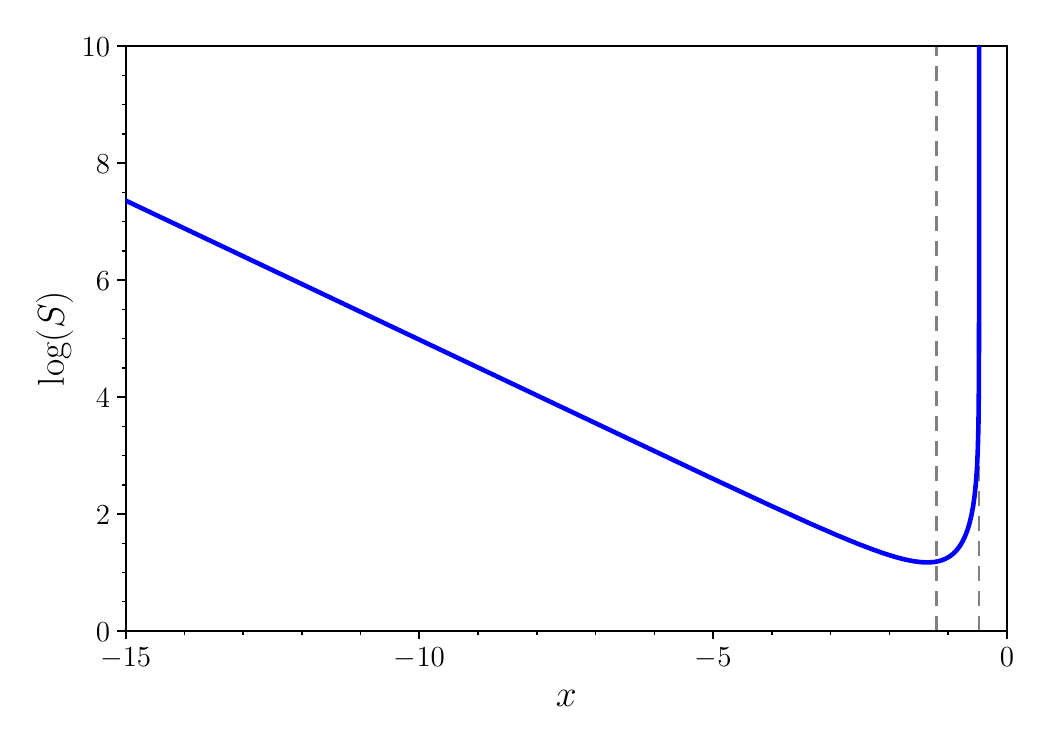}
    \end{subfigure}\hfill
    \begin{subfigure}[t]{0.48\textwidth}
        \includegraphics[width=\linewidth]{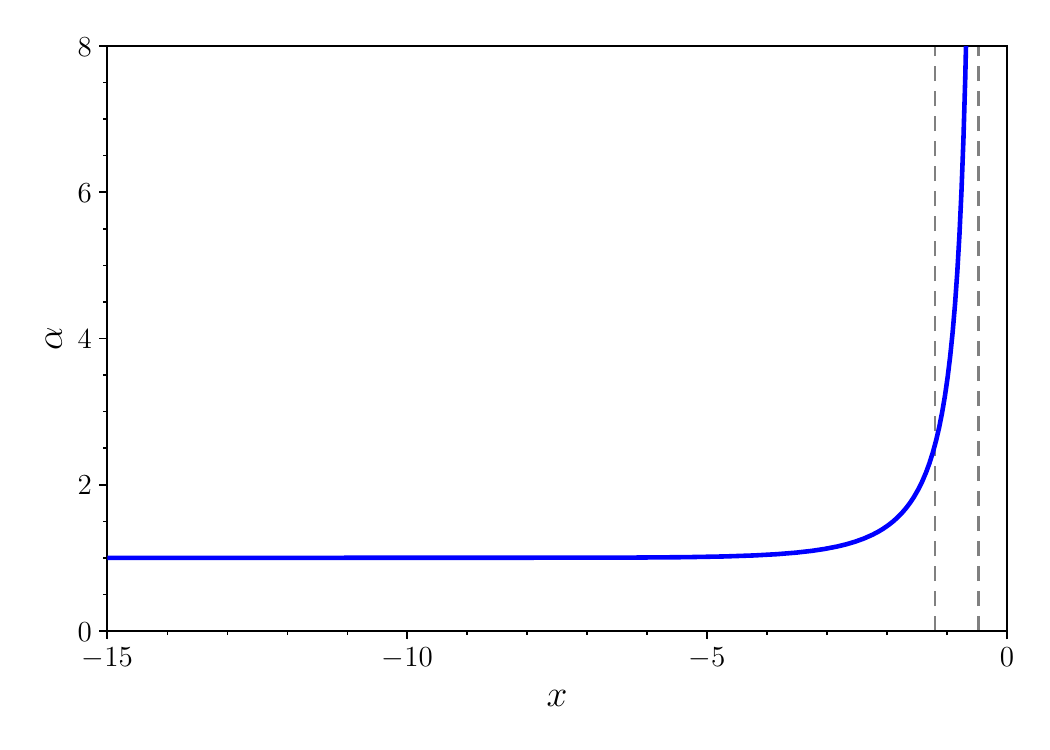}
    \end{subfigure}
    \medskip

    \begin{subfigure}[t]{0.48\textwidth}
        \includegraphics[width=\linewidth]{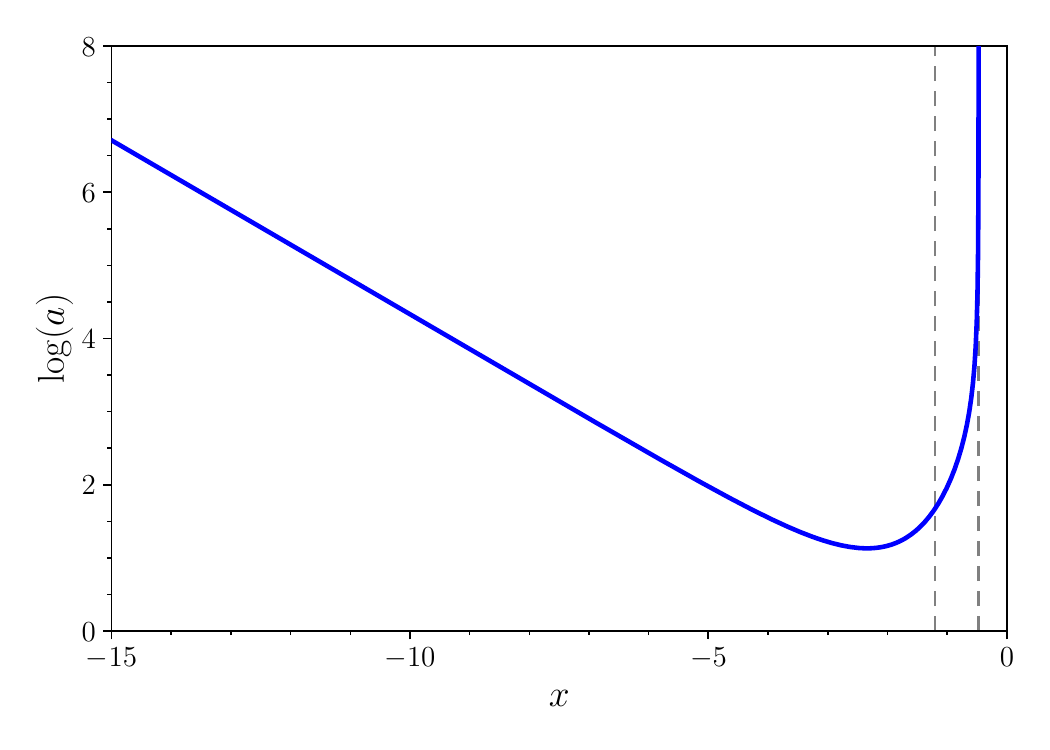}
    \end{subfigure}\hfill
    \begin{subfigure}[t]{0.48\textwidth}
        \includegraphics[width=\linewidth]{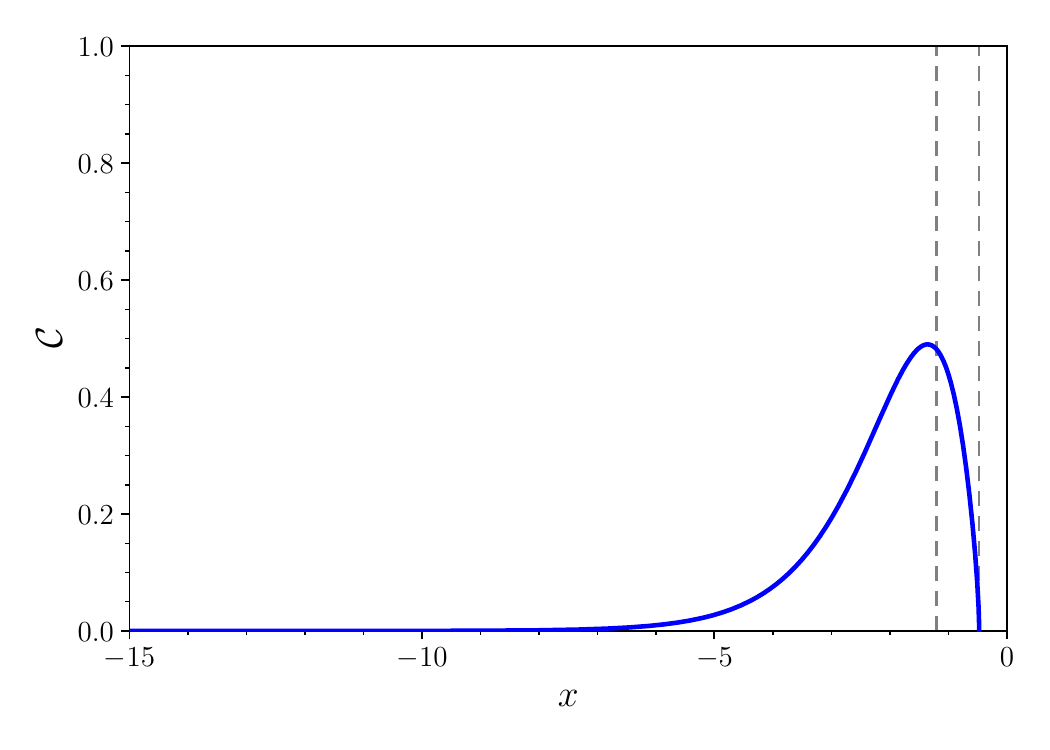}
    \end{subfigure}
    \caption{Plots of the other functions for the $D=4$ GRHA solution with $w=0.4$, for which the future is asymptotically Minkowski. The vertical dashed lines mark the sonic point and the finite coordinate value $x_{0}$ at which the patch ends respectively.}
    \label{fig:GRHAMinkPlotsother}
\end{figure}
\newpage
\section{GRHB}\label{app:GRHB}

\begin{figure}[H]
    \centering
    \includegraphics[width=0.65\linewidth]{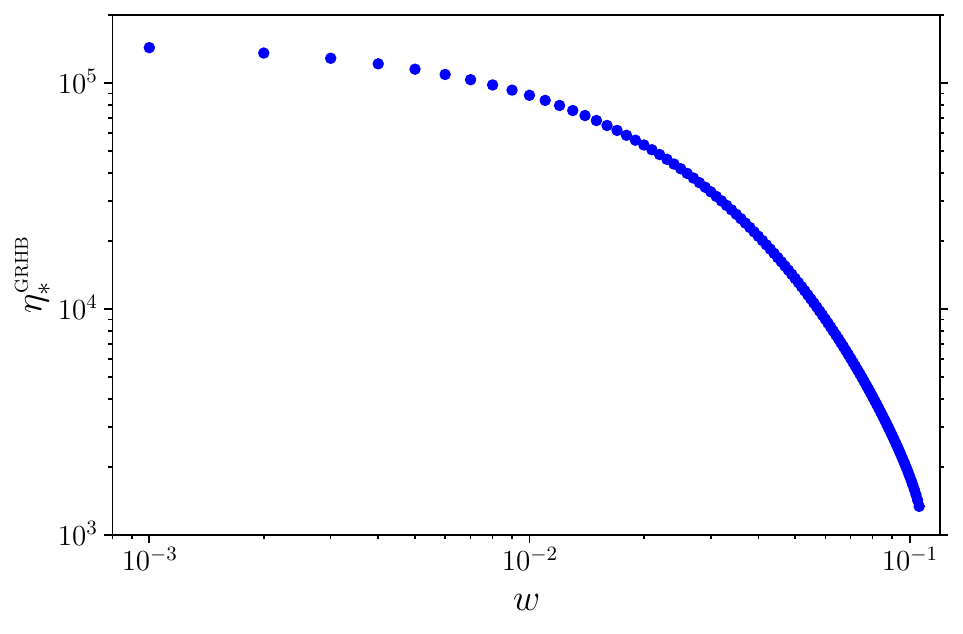}
    \caption{The numerically determined $D=4$ GRHB shooting parameter as a function of $w$.}
    \label{fig:GRHBvals}
\end{figure}

The numerical procedure described in Section \ref{sec:5.1} may also be used to construct the GRHB solution. Applying the same forward and backward shooting method as for GRHA, we have followed the $D=4$ GRHB branch over the interval
\begin{equation}
    0.001\leq w\leq 0.1071\,,
\end{equation}
with the resulting shooting parameters shown in Table \ref{tab:GRHBshoot} and Figure \ref{fig:GRHBvals}. After accounting for the factor of two difference between our shooting parameter and the one used by Harada and Maeda, the values agree with the few previously reported in Ref. \cite{Harada:2001nh}.

\begin{figure}[H]
    \centering
    \begin{subfigure}[t]{0.48\textwidth}
        \includegraphics[width=\linewidth]{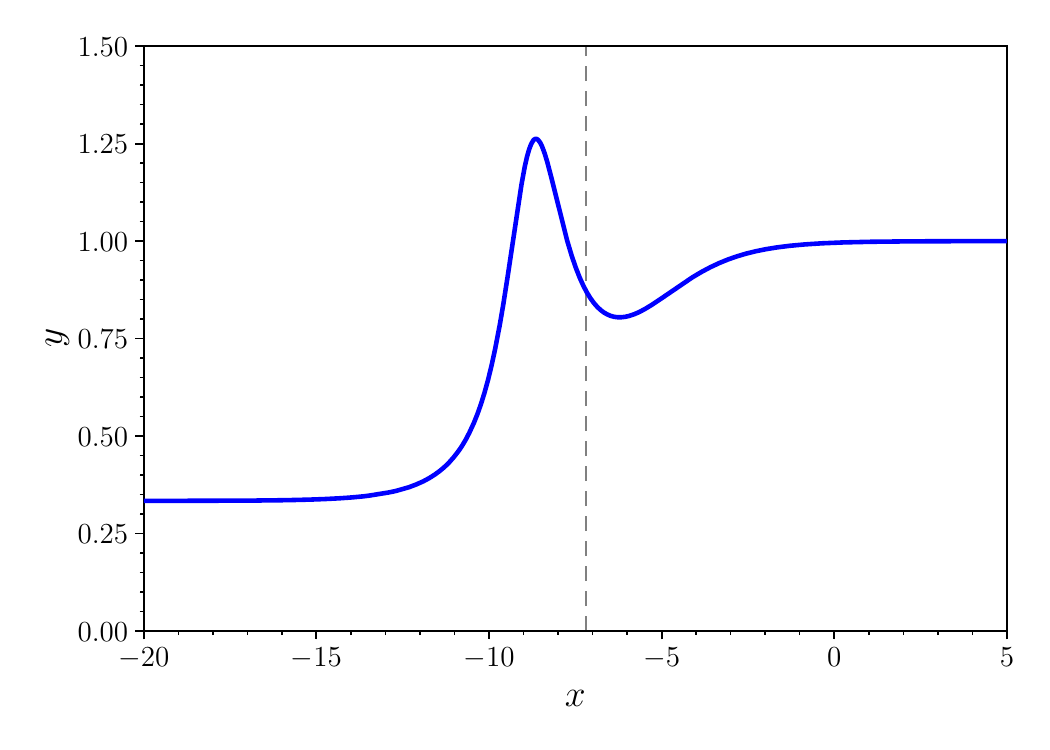}
    \end{subfigure}\hfill
    \begin{subfigure}[t]{0.48\textwidth}
        \includegraphics[width=\linewidth]{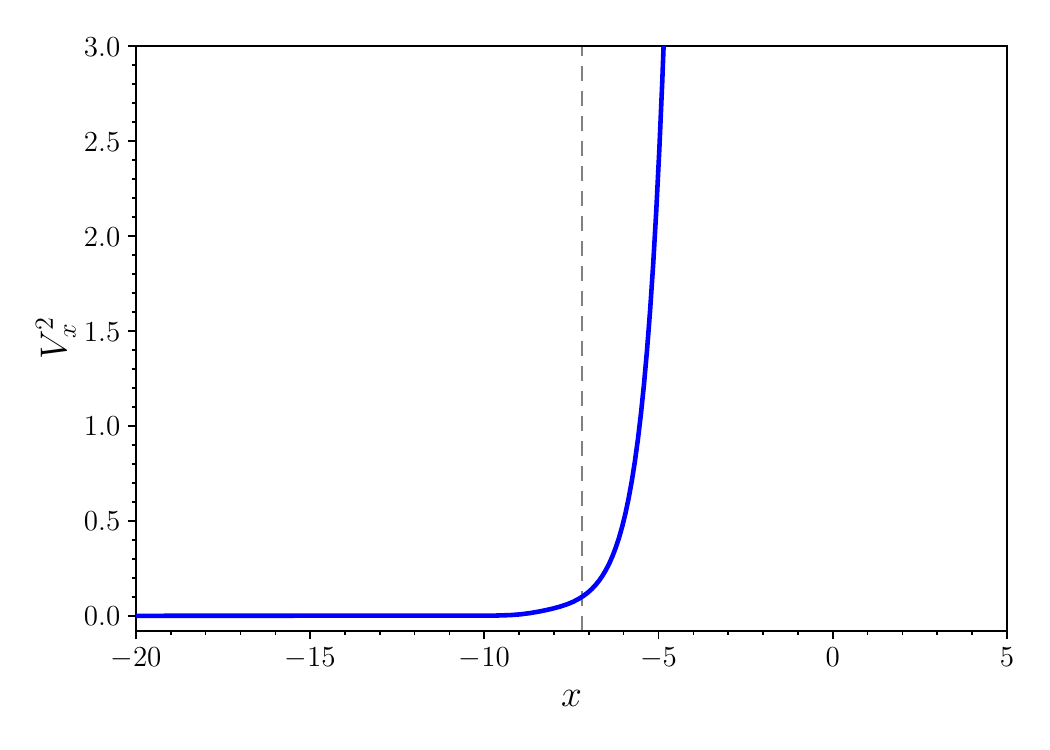}
    \end{subfigure}

    \medskip

    \begin{subfigure}[t]{0.48\textwidth}
        \includegraphics[width=\linewidth]{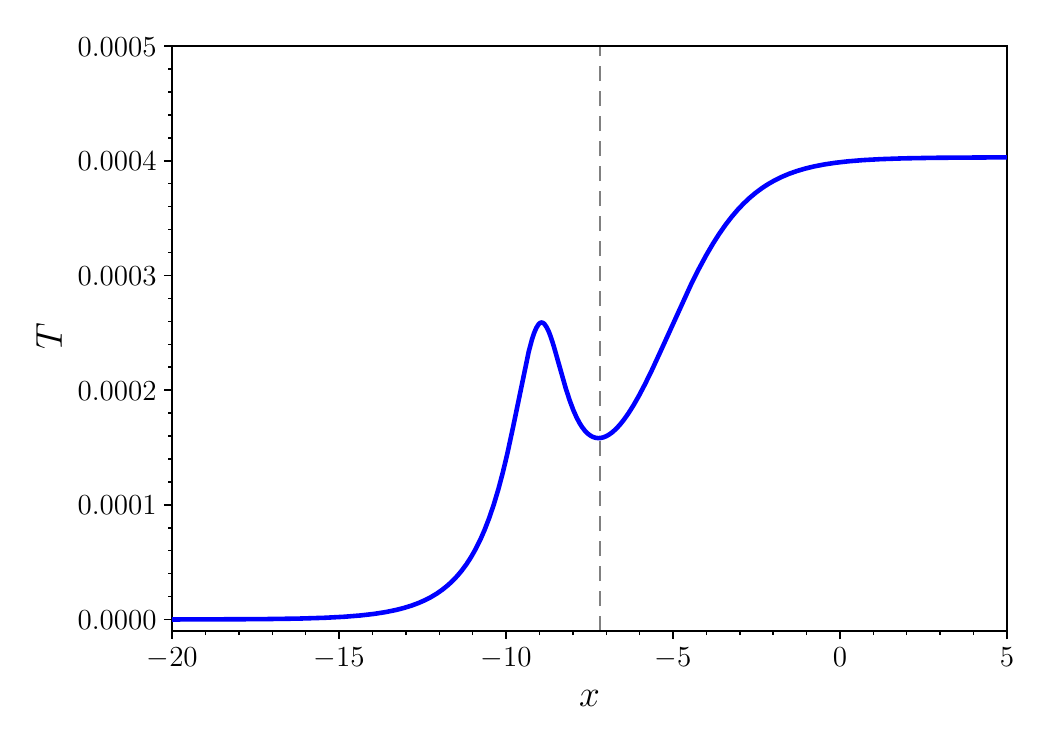}
    \end{subfigure}\hfill
    \begin{subfigure}[t]{0.48\textwidth}
        \includegraphics[width=\linewidth]{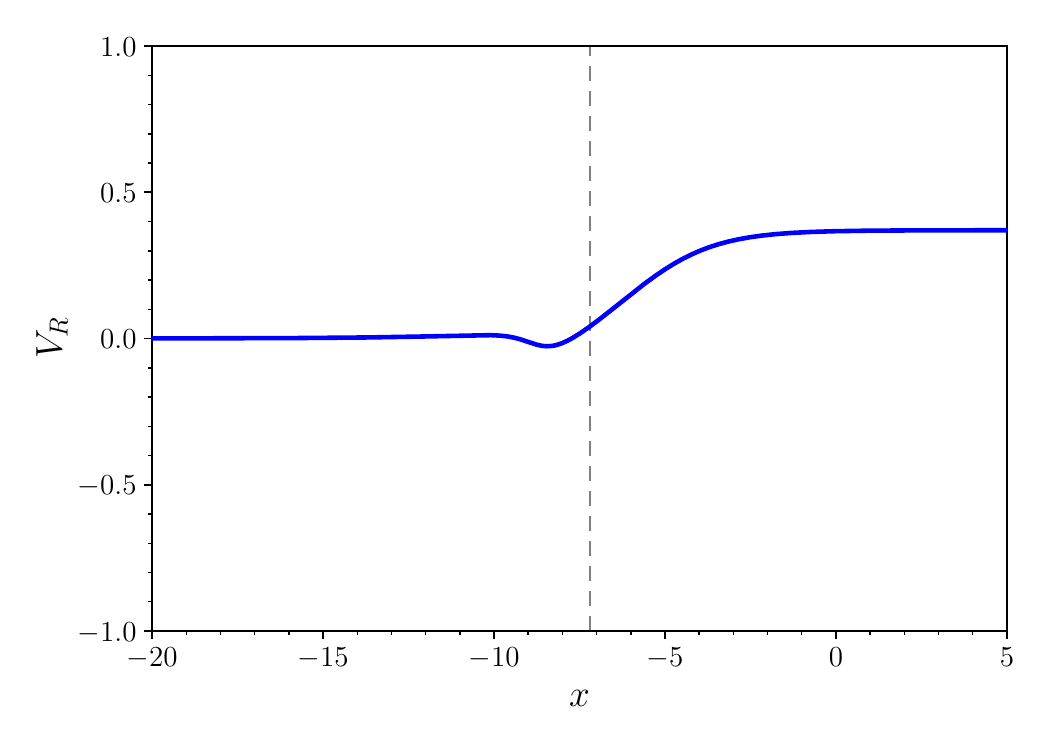}
    \end{subfigure}
    \caption{The $D=4$ GRHB solution for $w=0.1$, for which the future is asymptotically quasi-static. The vertical dashed line marks the sonic point. The solution approaches $y\to1$ from below at large $x$, while $V_{R}$ asymptotes to a finite positive value, corresponding to a collapsing fluid exterior.}
    \label{fig:GRHBplots}
\end{figure}

Figure \ref{fig:GRHBplots} shows a representative solution at $w=0.1$. Its future is asymptotically quasi-static and characterised by $y\to1$, while the velocity of the constant areal-radius surfaces relative to the fluid, $V_{R}$ approaches a finite positive value. The fluid exterior therefore remains collapsing in the asymptotic future, in contrast to the expanding quasi-static exterior of the GRHA solution.

The function $y$ crosses unity twice, and $V_{R}$ correspondingly changes sign twice. The spacetime may therefore be interpreted as an inhomogeneous perfect fluid flow containing a collapsing central core, surrounded by an expanding intermediate region and then by a collapsing exterior. This additional collapse--expansion boundary compared with GRHA is what identifies this solution as the relativistic counterpart of the Newtonian Hunter (b) solution.

The function $V_{x}^{2}$ crosses unity only once before diverging within the coordinates that we are using. The patch consequently has the first type of causal structure described in Section \ref{sec:3.5}, and a second patch is required to extend the spacetime up to the Cauchy horizon. The resulting extension with the central naked singularity has the global structure illustrated in conformal diagram of Figure \ref{fig:GRHBconf}.

Throughout the interval over which we have constructed this branch, the sonic point is a node and the analytic solution crosses it along the secondary $(-)$ direction. Both collapse--expansion boundaries also remain in the subsonic region and the solution is always asymptotically quasi-static. We therefore observe none of the changes in sonic branch or future asymptotics found along GRHA.

\begin{figure}[H]
    \centering
    \includegraphics[width=0.75\linewidth]{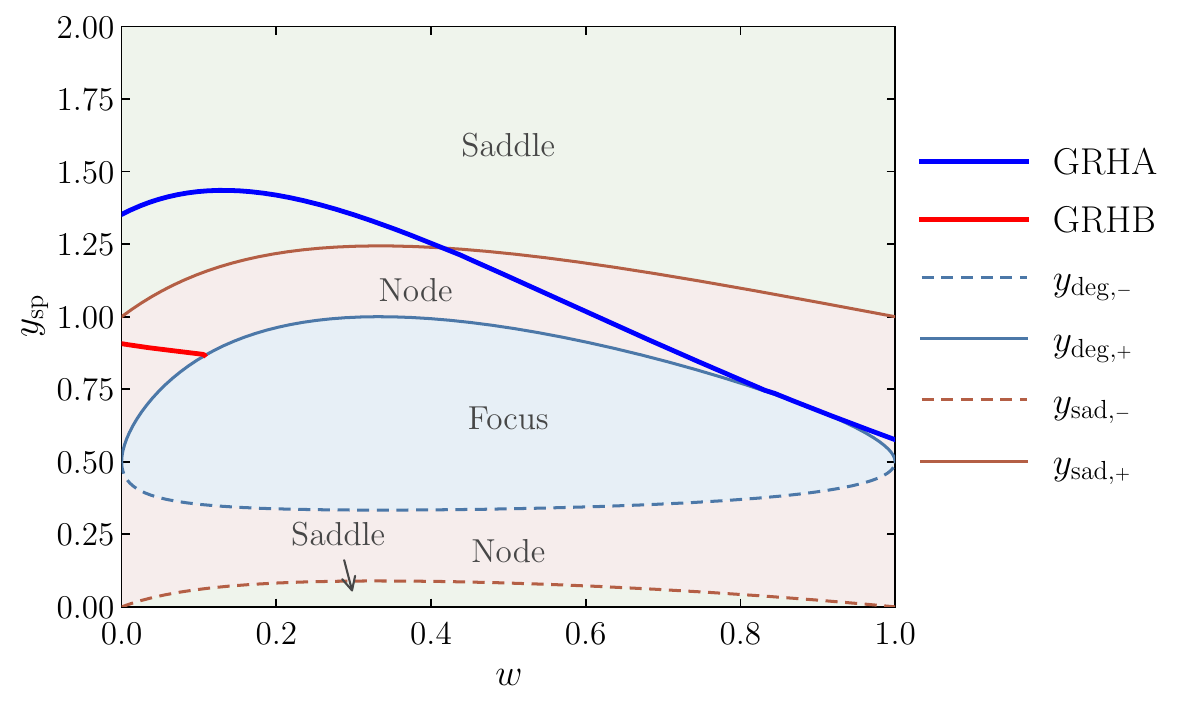}
    \caption{The local classification of the sonic equilibria in the $(w,\ysp)$ plane for $D=4$, showing the saddle, nodal and focal regions together with the numerically determined GRHA and GRHB branches.}
    \label{fig:GRHByspplot}
\end{figure}

The GRHB branch does, however, exhibit one distinct new feature for this solution, as we were unable to continue the real analytic solution beyond the final computed point at $w=0.1071$. As the apparent endpoint is approached, the sonic point tends towards the degenerate node boundary separating the nodal and focal regions, as can be seen in Figures \ref{fig:weta0plot} and \ref{fig:GRHByspplot}. In contrast to the GRHA branch, which reaches the focal boundary tangentially and continues after changing from the secondary to the primary nodal direction, the GRHB curve appears to meet the boundary transversely and attempt to enter the focal region. Since no analytic transsonic solution can cross through a focal sonic point, this suggests that the loss of the numerical solution is a genuine termination of the branch rather than merely a failure of the shooting algorithm.

Further evidence for a branch endpoint, together with an indication of the possible termination mechanism, is provided by the asymptotic relative areal-radius velocity 
\begin{equation}
    V_{R,\infty}(w,\ve) \equiv \lim_{x\to\infty}V_{R}(x;w,\ve)\,.
\end{equation}
As for GRHA, the magnitude of $V_{R,\infty}$ increases with $w$, although its sign is opposite. For GRHA, the asymptotic velocity eventually becomes null and the future changes from asymptotically quasi-static to asymptotically Minkowski. Along GRHB, however, the derivative of $V_{R,\infty}$ with respect to $w$ appears to diverge at a finite value of $w$ while $V_{R,\infty}$ remains subluminal. No corresponding change of future asymptotics is therefore observed.

Near the final numerically accessible points in Table \ref{tab:GRHBshoot}, the data is well described by 
\begin{equation}
    V_{R,\infty}(w)\to V_{*}-A\sqrt{w_{*}-w}\,,
    \label{eqn:endpointfit}
\end{equation}
with approximate limiting values 
\begin{equation}
    w_{*}\simeq 0.1072\,, \qquad V_{*}\simeq 0.55\,.
\end{equation}
These estimates are stable under changes to the fitting interval among the final data points. The square root scaling that we see here is characteristic of a generic fold, at which two real solution branches coalesce and cease to exist as real solutions beyond the endpoint $w=w_{*}$.

Together with the approach to a degenerate node, this behaviour suggests that the second branch involved in this fold may pass through the sonic point along the primary nodal direction. We have not constructed this second branch, so the proposed mechanism cannot yet be regarded as conclusive. Nevertheless, the observed scaling and sonic point geometry provide strong numerical evidence in its favour.

\begin{figure}[H]
    \centering
    \includegraphics[width=0.65\linewidth]{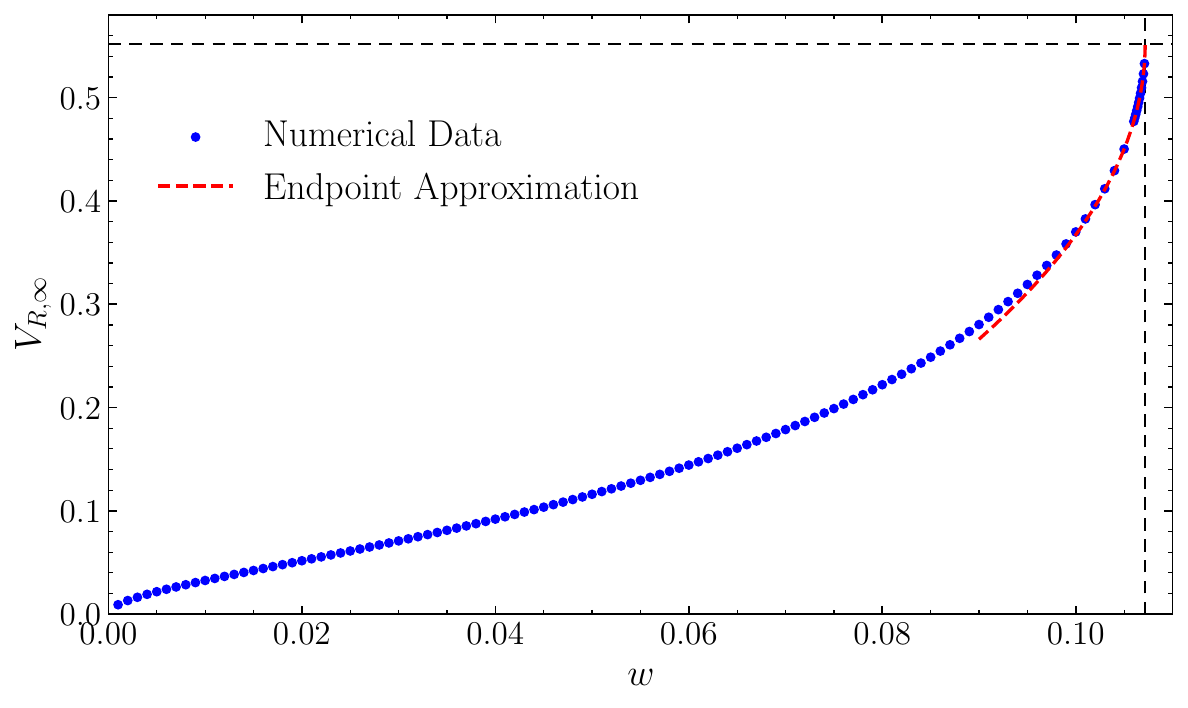}
    \caption{The asymptotic relative areal-radius velocity, $V_{R,\infty}$ along the $D=4$ GRHB branch as a function of $w$. The dashed curve shows the near endpoint fit \eqref{eqn:endpointfit} with $w_{*}=0.1072$ and $V_{*}= 0.55$.}
    \label{fig:GRHBVinf}
\end{figure}

The numerical evidence therefore indicates that the GRHB branch cannot be continued as a real analytic solution beyond $w_{*}$. This conclusion is also consistent with the absence of a reported GRHB solution at $w=1/3$ in the study of Koike, Hara and Adachi \cite{Koike:1999eg}.

It would be useful to determine whether the higher relativistic Hunter solutions exhibit analogous endpoints as $w$ is increased. As discussed in Section \ref{sec:2.3}, this behaviour may depend systematically on the number of collapse--expansion oscillations, with the even members absent from the study by Koike, Hara and Adachi. Extending this analysis to $D>4$ would likewise show whether the endpoint persists and whether the GRHB branch itself disappears above some finite dimension. Such behaviour would be consistent with the tendency observed for GRHA, of its transition values to move towards smaller $w$ and eventually vanish as $D$ increases.

\begingroup
\small
\setlength{\tabcolsep}{4pt}
\renewcommand{\arraystretch}{1.05}
\noindent
\begin{minipage}[t]{0.30\linewidth}
\centering
\begin{tabular}{@{}rr@{}}
\toprule
$w$ & $\eta_{*}^{\mathrm{GRHB}}$ \\
\midrule
0.001 & $1.434\times10^{5}$ \\
0.002 & $1.357\times10^{5}$ \\
0.003 & $1.287\times10^{5}$ \\
0.004 & $1.216\times10^{5}$ \\
0.005 & $1.152\times10^{5}$ \\
0.006 & $1.091\times10^{5}$ \\
0.007 & $1.034\times10^{5}$ \\
0.008 & $9.807\times10^{4}$ \\
0.009 & $9.303\times10^{4}$ \\
0.010 & $8.827\times10^{4}$ \\
0.011 & $8.379\times10^{4}$ \\
0.012 & $7.956\times10^{4}$ \\
0.013 & $7.557\times10^{4}$ \\
0.014 & $7.180\times10^{4}$ \\
0.015 & $6.825\times10^{4}$ \\
0.016 & $6.489\times10^{4}$ \\
0.017 & $6.171\times10^{4}$ \\
0.018 & $5.871\times10^{4}$ \\
0.019 & $5.587\times10^{4}$ \\
0.020 & $5.319\times10^{4}$ \\
0.021 & $5.064\times10^{4}$ \\
0.022 & $4.824\times10^{4}$ \\
0.023 & $4.596\times10^{4}$ \\
0.024 & $4.380\times10^{4}$ \\
0.025 & $4.175\times10^{4}$ \\
0.026 & $3.981\times10^{4}$ \\
0.027 & $3.798\times10^{4}$ \\
0.028 & $3.623\times10^{4}$ \\
0.029 & $3.457\times10^{4}$ \\
0.030 & $3.300\times10^{4}$ \\
0.031 & $3.151\times10^{4}$ \\
0.032 & $3.009\times10^{4}$ \\
0.033 & $2.875\times10^{4}$ \\
0.034 & $2.747\times10^{4}$ \\
0.035 & $2.625\times10^{4}$ \\
0.036 & $2.509\times10^{4}$ \\
0.037 & $2.399\times10^{4}$ \\
0.038 & $2.294\times10^{4}$ \\
0.039 & $2.195\times10^{4}$ \\
\bottomrule
\end{tabular}
\end{minipage}%
\hfill
\begin{minipage}[t]{0.30\linewidth}
\centering
\begin{tabular}{@{}rr@{}}
\toprule
$w$ & $\eta_{*}^{\mathrm{GRHB}}$ \\
\midrule
0.040 & $2.100\times10^{4}$ \\
0.041 & $2.009\times10^{4}$ \\
0.042 & $1.923\times10^{4}$ \\
0.043 & $1.841\times10^{4}$ \\
0.044 & $1.763\times10^{4}$ \\
0.045 & $1.689\times10^{4}$ \\
0.046 & $1.618\times10^{4}$ \\
0.047 & $1.550\times10^{4}$ \\
0.048 & $1.485\times10^{4}$ \\
0.049 & $1.424\times10^{4}$ \\
0.050 & $1.365\times10^{4}$ \\
0.051 & $1.308\times10^{4}$ \\
0.052 & $1.255\times10^{4}$ \\
0.053 & $1.203\times10^{4}$ \\
0.054 & $1.154\times10^{4}$ \\
0.055 & $1.107\times10^{4}$ \\
0.056 & $1.063\times10^{4}$ \\
0.057 & $1.020\times10^{4}$ \\
0.058 & 9789 \\
0.059 & 9398 \\
0.060 & 9023 \\
0.061 & 8664 \\
0.062 & 8321 \\
0.063 & 7992 \\
0.064 & 7677 \\
0.065 & 7376 \\
0.066 & 7086 \\
0.067 & 6810 \\
0.068 & 6544 \\
0.069 & 6290 \\
0.070 & 6046 \\
0.071 & 5811 \\
0.072 & 5587 \\
0.073 & 5371 \\
0.074 & 5164 \\
0.075 & 4966 \\
0.076 & 4775 \\
0.077 & 4592 \\
0.078 & 4416 \\
\bottomrule
\end{tabular}
\end{minipage}%
\hfill
\begin{minipage}[t]{0.30\linewidth}
\centering
\begin{tabular}{@{}rr@{}}
\toprule
$w$ & $\eta_{*}^{\mathrm{GRHB}}$ \\
\midrule
0.079  & 4247 \\
0.080  & 4084 \\
0.081  & 3928 \\
0.082  & 3777 \\
0.083  & 3632 \\
0.084  & 3493 \\
0.085  & 3359 \\
0.086  & 3230 \\
0.087  & 3105 \\
0.088  & 2985 \\
0.089  & 2870 \\
0.090  & 2758 \\
0.091  & 2651 \\
0.092  & 2547 \\
0.093  & 2446 \\
0.094  & 2349 \\
0.095  & 2255 \\
0.096  & 2164 \\
0.097  & 2075 \\
0.098  & 1989 \\
0.099  & 1905 \\
0.100  & 1823 \\
0.101  & 1743 \\
0.102  & 1664 \\
0.103  & 1586 \\
0.104  & 1507 \\
0.105  & 1426 \\
0.106  & 1339 \\
0.1061 & 1329 \\
0.1062 & 1320 \\
0.1063 & 1310 \\
0.1064 & 1300 \\
0.1065 & 1289 \\
0.1066 & 1278 \\
0.1067 & 1266 \\
0.1068 & 1254 \\
0.1069 & 1240 \\
0.1070 & 1225 \\
0.1071 & 1205 \\
\bottomrule
\end{tabular}
\end{minipage}%
\par
\endgroup

\captionof{table}{Numerically determined values of the shooting parameter for the analytic $D=4$ GRHB solution over $0.001\leq w\leq0.1071$.}
\label{tab:GRHBshoot}

\clearpage
\phantomsection
\enlargethispage{\baselineskip}
\addtocontents{toc}{\protect\enlargethispage{\baselineskip}}
\addcontentsline{toc}{section}{References}
\bibliographystyle{utphys}
{\linespread{1.075}
\bibliography{Refs}

@article{Carr_2000,
   title={Complete classification of spherically symmetric self-similar perfect fluid solutions},
   volume={62},
   ISSN={1089-4918},
   url={http://dx.doi.org/10.1103/PhysRevD.62.044023},
   DOI={10.1103/physrevd.62.044023},
   number={4},
   journal={Physical Review D},
   pages = "044023",
   publisher={American Physical Society (APS)},
   author={Carr, B. J. and Coley, A. A.},
   year={2000},
   month=July }

@article{Alvarez-Gaume:2008emf,
    author = "Alvarez-Gaume, Luis and Gomez, Cesar and Sabio Vera, Agustin and Tavanfar, Alireza and Vazquez-Mozo, Miguel A.",
    title = "{Critical gravitational collapse: towards a holographic understanding of the Regge region}",
    eprint = "0804.1464",
    archivePrefix = "arXiv",
    primaryClass = "hep-th",
    reportNumber = "CERN-PH-TH-2008-031, IFT-UAM-CSIC-08-20",
    doi = "10.1016/j.nuclphysb.2008.08.016",
    journal = "Nucl. Phys. B",
    volume = "806",
    pages = "327--385",
    year = "2009"
}

@article{Cahill:1970ew,
    author = "Cahill, M. E. and Taub, A. H.",
    title = "{Spherically symmetric similarity solutions of the Einstein field equations for a perfect fluid}",
    doi = "10.1007/BF01646482",
    journal = "Commun. Math. Phys.",
    volume = "21",
    pages = "1--40",
    year = "1971"
}

@article{Carr:1998at,
    author = "Carr, Bernard J. and Coley, A. A.",
    title = "{Selfsimilarity in general relativity}",
    eprint = "gr-qc/9806048",
    archivePrefix = "arXiv",
    reportNumber = "QMW-MATHS-32",
    doi = "10.1088/0264-9381/16/7/201",
    journal = "Class. Quant. Grav.",
    volume = "16",
    pages = "R31--R71",
    year = "1999"
}

@article{Clark:2025tqi,
    author = "Clark, Craig R. and Pimentel, Guilherme L.",
    title = "{Black hole critical collapse in infinite dimensions: continuous self-similar solutions}",
    eprint = "2504.10590",
    archivePrefix = "arXiv",
    primaryClass = "hep-th",
    doi = "10.1007/JHEP11(2025)017",
    journal = "JHEP",
    volume = "11",
    pages = "017",
    year = "2025"
}

@article{Oppenheimer:1939ue,
    author = "Oppenheimer, J. R. and Snyder, H.",
    title = "{On Continued gravitational contraction}",
    doi = "10.1103/PhysRev.56.455",
    journal = "Phys. Rev.",
    volume = "56",
    pages = "455--459",
    year = "1939"
}

@article{Penrose:1969pc,
    author = "Penrose, R.",
    title = "{Gravitational collapse: The role of general relativity}",
    doi = "10.1023/A:1016578408204",
    journal = "Riv. Nuovo Cim.",
    volume = "1",
    pages = "252--276",
    year = "1969"
}

@article{Gundlach:2025yje,
    author = "Gundlach, Carsten and Hilditch, David and Mart{\'\i}n-Garc{\'\i}a, Jos{\'e} M.",
    title = "{Critical Phenomena in Gravitational Collapse}",
    eprint = "2507.07636",
    archivePrefix = "arXiv",
    primaryClass = "gr-qc",
    month = "7",
    year = "2025"
}

@article{Choptuik:1992jv,
    author = "Choptuik, Matthew W.",
    title = "{Universality and scaling in gravitational collapse of a massless scalar field}",
    reportNumber = "FPRINT-92-33",
    doi = "10.1103/PhysRevLett.70.9",
    journal = "Phys. Rev. Lett.",
    volume = "70",
    pages = "9--12",
    year = "1993"
}

@article{Larson:1969mx,
    author = "Larson, Richard B.",
    title = "{Numerical calculations of the dynamics of collapsing proto-star}",
    journal = "Mon. Not. Roy. Astron. Soc.",
    volume = "145",
    pages = "271",
    year = "1969"
}

@article{Penrose:1964wq,
    author = "Penrose, Roger",
    title = "{Gravitational collapse and space-time singularities}",
    doi = "10.1103/PhysRevLett.14.57",
    journal = "Phys. Rev. Lett.",
    volume = "14",
    pages = "57--59",
    year = "1965"
}

@article{Finkelstein:1958zz,
    author = "Finkelstein, David",
    title = "{Past-Future Asymmetry of the Gravitational Field of a Point Particle}",
    doi = "10.1103/PhysRev.110.965",
    journal = "Phys. Rev.",
    volume = "110",
    pages = "965--967",
    year = "1958"
}

@article{Misner:1964je,
    author = "Misner, Charles W. and Sharp, David H.",
    title = "{Relativistic equations for adiabatic, spherically symmetric gravitational collapse}",
    doi = "10.1103/PhysRev.136.B571",
    journal = "Phys. Rev.",
    volume = "136",
    pages = "B571--B576",
    year = "1964"
}

@article{May:1966zz,
    author = "May, Michael M. and White, Richard H.",
    title = "{Hydrodynamic Calculations of General-Relativistic Collapse}",
    doi = "10.1103/PhysRev.141.1232",
    journal = "Phys. Rev.",
    volume = "141",
    pages = "1232--1241",
    year = "1966"
}

@INPROCEEDINGS{1979grec.conf..581P,
       author = {{Penrose}, R.},
        title = "{Singularities and time-asymmetry.}",
    booktitle = {General Relativity: An Einstein centenary survey},
         year = 1979,
       editor = {{Hawking}, S.~W. and {Israel}, W.},
        month = jan,
        pages = {581-638},
       adsurl = {https://ui.adsabs.harvard.edu/abs/1979grec.conf..581P}
}

@inproceedings{Wald:1997wa,
    author = "Wald, Robert M.",
    title = "{Gravitational collapse and cosmic censorship}",
    eprint = "gr-qc/9710068",
    archivePrefix = "arXiv",
    reportNumber = "EFI-97-43",
    doi = "10.1007/978-94-017-0934-7_5",
    pages = "69--85",
    month = "10",
    year = "1997"
}

@ARTICLE{1977ApJ...218..834H,
       author = {{Hunter}, C.},
        title = "{The collapse of unstable isothermal spheres.}",
      journal = {The Astrophysical Journal},
         year = 1977,
        month = dec,
       volume = {218},
        pages = {834-845},
          doi = {10.1086/155739},
       adsurl = {https://ui.adsabs.harvard.edu/abs/1977ApJ...218..834H}
}

@article{Ori:1987hg,
    author = "Ori, Amos and Piran, Tsvi",
    title = "{Naked Singularities in Selfsimilar Spherical Gravitational Collapse}",
    reportNumber = "PRINT-87-0482 (HEBREW)",
    doi = "10.1103/PhysRevLett.59.2137",
    journal = "Phys. Rev. Lett.",
    volume = "59",
    pages = "2137",
    year = "1987"
}

@article{Ori:1989ps,
    author = "Ori, Amos and Piran, Tsvi",
    title = "{Naked Singularities and Other Features of Selfsimilar General Relativistic Gravitational Collapse}",
    reportNumber = "HEBREW-5",
    doi = "10.1103/PhysRevD.42.1068",
    journal = "Phys. Rev. D",
    volume = "42",
    pages = "1068--1090",
    year = "1990"
}

@article{Maeda:2001jh,
    author = "Maeda, Hideki and Harada, Tomohiro",
    title = "{Critical phenomena in Newtonian gravity}",
    eprint = "gr-qc/0109095",
    archivePrefix = "arXiv",
    reportNumber = "WU-AP-133-01",
    doi = "10.1103/PhysRevD.64.124024",
    journal = "Phys. Rev. D",
    volume = "64",
    pages = "124024",
    year = "2001"
}

@article{Evans:1994pj,
    author = "Evans, Charles R. and Coleman, Jason S.",
    title = "{Observation of critical phenomena and selfsimilarity in the gravitational collapse of radiation fluid}",
    eprint = "gr-qc/9402041",
    archivePrefix = "arXiv",
    reportNumber = "TAR-039-UNC",
    doi = "10.1103/PhysRevLett.72.1782",
    journal = "Phys. Rev. Lett.",
    volume = "72",
    pages = "1782--1785",
    year = "1994"
}

@article{Penston:1969yy,
    author = "Penston, M. V.",
    title = "{Dynamics of self-gravitating gaseous spheres-III. Analytical results in the free-fall of isothermal cases}",
    journal = "Mon. Not. Roy. Astron. Soc.",
    volume = "144",
    pages = "425",
    year = "1969"
}

@article{Harada:2001nh,
    author = "Harada, Tomohiro and Maeda, Hideki",
    title = "{Convergence to a selfsimilar solution in general relativistic gravitational collapse}",
    eprint = "gr-qc/0101064",
    archivePrefix = "arXiv",
    reportNumber = "WU-AP-117-00",
    doi = "10.1103/PhysRevD.63.084022",
    journal = "Phys. Rev. D",
    volume = "63",
    pages = "084022",
    year = "2001"
}

@article{Neilsen:1998qc,
    author = "Neilsen, David W. and Choptuik, Matthew W.",
    title = "{Critical phenomena in perfect fluids}",
    eprint = "gr-qc/9812053",
    archivePrefix = "arXiv",
    doi = "10.1088/0264-9381/17/4/303",
    journal = "Class. Quant. Grav.",
    volume = "17",
    pages = "761--782",
    year = "2000"
}

@article{Maison:1995cc,
    author = "Maison, Dieter",
    title = "{Nonuniversality of critical behavior in spherically symmetric gravitational collapse}",
    eprint = "gr-qc/9504008",
    archivePrefix = "arXiv",
    reportNumber = "MPI-PHT-95-28",
    doi = "10.1016/0370-2693(95)01381-4",
    journal = "Phys. Lett. B",
    volume = "366",
    pages = "82--84",
    year = "1996"
}

@article{Koike:1999eg,
    author = "Koike, Tatsuhiko and Hara, Takashi and Adachi, Satoshi",
    title = "{Critical behavior in gravitational collapse of a perfect fluid}",
    doi = "10.1103/PhysRevD.59.104008",
    journal = "Phys. Rev. D",
    volume = "59",
    pages = "104008",
    year = "1999"
}

@article{Carr:2005uf,
    author = "Carr, Bernard J. and Coley, A. A.",
    title = "{The Similarity hypothesis in general relativity}",
    eprint = "gr-qc/0508039",
    archivePrefix = "arXiv",
    doi = "10.1007/s10714-005-0196-7",
    journal = "Gen. Rel. Grav.",
    volume = "37",
    pages = "2165--2188",
    year = "2005"
}

@article{BarenblattZeldovich1972,
  author  = {Barenblatt, G. I. and Zel'dovich, Ya. B.},
  title   = {Self-Similar Solutions as Intermediate Asymptotics},
  journal = {Annual Review of Fluid Mechanics},
  volume  = {4},
  pages   = {285--312},
  year    = {1972},
  doi     = {10.1146/annurev.fl.04.010172.001441}
}

@ARTICLE{1997ApJ...484..238H,
       author = {{Hanawa}, Tomoyuki and {Nakayama}, Kunji},
        title = "{Stability of Similarity Solutions for a Gravitationally Contracting Isothermal Sphere: Convergence to the Larson-Penston Solution}",
      journal = {The Astrophysical Journal},
         year = 1997,
        month = jul,
       volume = {484},
       number = {1},
        pages = {238-244},
          doi = {10.1086/304315},
       adsurl = {https://ui.adsabs.harvard.edu/abs/1997ApJ...484..238H}
}

@ARTICLE{Shu1977,
       author = {{Shu}, F.~H.},
        title = "{Self-similar collapse of isothermal spheres and star formation.}",
      journal = {The Astrophysical Journal},
         year = 1977,
        month = jun,
       volume = {214},
        pages = {488-497},
          doi = {10.1086/155274},
       adsurl = {https://ui.adsabs.harvard.edu/abs/1977ApJ...214..488S}
}

@ARTICLE{Whitworth1985,
       author = {{Whitworth}, A. and {Summers}, D.},
        title = "{Self-similar condensation of spherically symmetric self-gravitating isothermal gas clouds}",
      journal = {Monthly Notices of the Royal Astronomical Society},
         year = 1985,
        month = may,
       volume = {214},
        pages = {1-25},
          doi = {10.1093/mnras/214.1.1},
       adsurl = {https://ui.adsabs.harvard.edu/abs/1985MNRAS.214....1W}
}

@article{Waugh:1988ud,
    author = "Waugh, B. and Lake, K.",
    title = "{Strengths of Shell Focusing Singularities in Marginally Bound Collapsing Selfsimilar Tolman Space-times}",
    doi = "10.1103/PhysRevD.38.1315",
    journal = "Phys. Rev. D",
    volume = "38",
    pages = "1315--1316",
    year = "1988"
}

@article{Roberts:1989sk,
    author = "Roberts, Mark D.",
    title = "{Scalar Field Counterexamples to the Cosmic Censorship Hypothesis}",
    doi = "10.1007/BF00769864",
    journal = "Gen. Rel. Grav.",
    volume = "21",
    pages = "907--939",
    year = "1989"
}

@ARTICLE{Kuroda1984,
       author = {{Kuroda}, Y.},
        title = "{Naked Singularities in the Vaidya Spacetime}",
      journal = {Progress of Theoretical Physics},
         year = 1984,
        month = jul,
       volume = {72},
       number = {1},
        pages = {63-72},
          doi = {10.1143/PTP.72.63},
       adsurl = {https://ui.adsabs.harvard.edu/abs/1984PThPh..72...63K}
}

@article{Foglizzo1993,
  title = {General relativistic collapse of homothetic ideal gas spheres and planes},
  author = {Foglizzo, T. and Henriksen, R. N.},
  journal = {Phys. Rev. D},
  volume = {48},
  issue = {10},
  pages = {4645--4657},
  numpages = {0},
  year = {1993},
  month = {Nov},
  publisher = {American Physical Society},
  doi = {10.1103/PhysRevD.48.4645},
  url = {https://link.aps.org/doi/10.1103/PhysRevD.48.4645}
}

@article{Carr:1999rv,
    author = "Carr, Bernard J. and Coley, A. A. and Goliath, M. and Nilsson, U. S. and Uggla, C.",
    title = "{Physical interpretation of selfsimilar spherically symmetric perfect fluid models: Combining the comoving and homothetic approach}",
    eprint = "gr-qc/9902070",
    archivePrefix = "arXiv",
    doi = "10.1088/0264-9381/18/2/309",
    journal = "Class. Quant. Grav.",
    volume = "18",
    pages = "303--324",
    year = "2001"
}

@article{Carr:1999xs,
    author = "Carr, Bernard J. and Coley, A. A. and Goliath, M. and Nilsson, U. S. and Uggla, C.",
    title = "{Critical phenomena and a new class of selfsimilar spherically symmetric perfect fluid solutions}",
    eprint = "gr-qc/9901031",
    archivePrefix = "arXiv",
    doi = "10.1103/PhysRevD.61.081502",
    journal = "Phys. Rev. D",
    volume = "61",
    pages = "081502",
    year = "2000"
}

@article{Brady:2002iz,
    author = "Brady, Patrick R. and Choptuik, Matthew W. and Gundlach, Carsten and Neilsen, David W.",
    title = "{Black hole threshold solutions in stiff fluid collapse}",
    eprint = "gr-qc/0207096",
    archivePrefix = "arXiv",
    doi = "10.1088/0264-9381/19/24/306",
    journal = "Class. Quant. Grav.",
    volume = "19",
    pages = "6359--6376",
    year = "2002"
}

@article{Harada:2001hk,
    author = "Harada, Tomohiro",
    title = "{Stability criterion for selfsimilar solutions with perfect fluids in general relativity}",
    eprint = "gr-qc/0109042",
    archivePrefix = "arXiv",
    reportNumber = "WU-AP-137-01",
    doi = "10.1088/0264-9381/18/21/311",
    journal = "Class. Quant. Grav.",
    volume = "18",
    pages = "4549--4568",
    year = "2001"
}

@inproceedings{Harada:2003wd,
    author = "Harada, Tomohiro",
    title = "{Selfsimilar solutions, critical behavior and convergence to attractor in gravitational collapse}",
    booktitle = "{12th Workshop on General Relativity and Gravitation}",
    eprint = "gr-qc/0302004",
    archivePrefix = "arXiv",
    reportNumber = "WU-AP-156-03",
    month = "2",
    year = "2003"
}

@article{Koike:1995jm,
    author = "Koike, Tatsuhiko and Hara, Takashi and Adachi, Satoshi",
    title = "{Critical behavior in gravitational collapse of radiation fluid: A Renormalization group (linear perturbation) analysis}",
    eprint = "gr-qc/9503007",
    archivePrefix = "arXiv",
    reportNumber = "TIT-HEP-284, COSMO-53, TIT-HEP-284-COSMO-53",
    doi = "10.1103/PhysRevLett.74.5170",
    journal = "Phys. Rev. Lett.",
    volume = "74",
    pages = "5170--5173",
    year = "1995"
}

@article{Harada:2003jg,
    author = "Harada, Tomohiro and Maeda, Hideki",
    title = "{Stability criterion for selfsimilar solutions with a scalar field and those with a stiff fluid in general relativity}",
    eprint = "gr-qc/0311014",
    archivePrefix = "arXiv",
    doi = "10.1088/0264-9381/21/2/003",
    journal = "Class. Quant. Grav.",
    volume = "21",
    pages = "371--390",
    year = "2004"
}

@article{Carr:2002me,
    author = "Carr, Bernard J. and Gundlach, Carsten",
    title = "{Space-time structure of selfsimilar spherically symmetric perfect fluid solutions}",
    eprint = "gr-qc/0209092",
    archivePrefix = "arXiv",
    doi = "10.1103/PhysRevD.67.024035",
    journal = "Phys. Rev. D",
    volume = "67",
    pages = "024035",
    year = "2003"
}

@article{Snajdr:2005pr,
    author = "Snajdr, Martin",
    title = "{Critical collapse of an ultrarelativistic fluid in the $\Gamma\to 1$ limit}",
    eprint = "gr-qc/0508062",
    archivePrefix = "arXiv",
    doi = "10.1088/0264-9381/23/10/006",
    journal = "Class. Quant. Grav.",
    volume = "23",
    pages = "3333--3352",
    year = "2006"
}

@article{Guo:2021cst,
    author = "Guo, Yan and Hadzic, Mahir and Jang, Juhi",
    title = "{Naked Singularities in the Einstein-Euler System}",
    eprint = "2112.10826",
    archivePrefix = "arXiv",
    primaryClass = "math.AP",
    doi = "10.1007/s40818-022-00144-3",
    journal = "Ann. PDE",
    volume = "9",
    number = "1",
    pages = "4",
    year = "2023"
}

@misc{Guo:2025,
      title={Nonlinear stability of the {Larson-Penston} collapse}, 
      author={Yan Guo and Mahir Hadzic and Juhi Jang and Matthew Schrecker},
      year={2025},
      eprint={2509.12435},
      archivePrefix={arXiv},
      primaryClass={math.AP},
      url={https://arxiv.org/abs/2509.12435}, 
}

@article{Guo:2021LP,
   title={{Larson–Penston} Self-similar Gravitational Collapse},
   volume={386},
   ISSN={1432-0916},
   url={http://dx.doi.org/10.1007/s00220-021-04175-y},
   DOI={10.1007/s00220-021-04175-y},
   number={3},
   journal={Communications in Mathematical Physics},
   publisher={Springer Science and Business Media LLC},
   author={Guo, Yan and Hadžić, Mahir and Jang, Juhi},
   year={2021},
   month=Aug, pages={1551–1601} }

@article{Christodoulou:1994hg,
    author = "Christodoulou, Demetrios",
    title = "{Examples of naked singularity formation in the gravitational collapse of a scalar field}",
    doi = "10.2307/2118619",
    journal = "Annals Math.",
    volume = "140",
    pages = "607--653",
    year = "1994"
}

@article{Gundlach:1999cw,
    author = "Gundlach, Carsten",
    title = "{Critical gravitational collapse of a perfect fluid: Nonspherical perturbations}",
    eprint = "gr-qc/9906124",
    archivePrefix = "arXiv",
    doi = "10.1103/PhysRevD.65.084021",
    journal = "Phys. Rev. D",
    volume = "65",
    pages = "084021",
    year = "2002"
}

@article{Baumgarte:2016xjw,
    author = "Baumgarte, Thomas W. and Gundlach, Carsten",
    title = "{Critical collapse of rotating radiation fluids}",
    eprint = "1603.04373",
    archivePrefix = "arXiv",
    primaryClass = "gr-qc",
    doi = "10.1103/PhysRevLett.116.221103",
    journal = "Phys. Rev. Lett.",
    volume = "116",
    number = "22",
    pages = "221103",
    year = "2016"
}

@article{Gundlach:2016jzm,
    author = "Gundlach, Carsten and Baumgarte, Thomas W.",
    title = "{Critical gravitational collapse with angular momentum}",
    eprint = "1608.00491",
    archivePrefix = "arXiv",
    primaryClass = "gr-qc",
    doi = "10.1103/PhysRevD.94.084012",
    journal = "Phys. Rev. D",
    volume = "94",
    number = "8",
    pages = "084012",
    year = "2016"
}

@article{Gundlach:2017tqq,
    author = "Gundlach, Carsten and Baumgarte, Thomas W.",
    title = "{Critical gravitational collapse with angular momentum II: soft equations of state}",
    eprint = "1712.05741",
    archivePrefix = "arXiv",
    primaryClass = "gr-qc",
    doi = "10.1103/PhysRevD.97.064006",
    journal = "Phys. Rev. D",
    volume = "97",
    number = "6",
    pages = "064006",
    year = "2018"
}

@article{Wang:2005pna,
    author = "Wang, Anzhong and Wu, Yu-Mei",
    title = "{Kink stability of isothermal spherical self-similar flow revisited}",
    eprint = "astro-ph/0504451",
    archivePrefix = "arXiv",
    doi = "10.1007/s10714-006-0343-9",
    journal = "Gen. Rel. Grav.",
    volume = "38",
    pages = "1623--1643",
    year = "2006"
}

@article{Ori:1988,
    author = {Ori, Amos and Piran, Tsvi},
    title = {A simple stability criterion for isothermal spherical self-similar flow},
    journal = {Monthly Notices of the Royal Astronomical Society},
    volume = {234},
    number = {4},
    pages = {821-829},
    year = {1988},
    month = {10},
    issn = {0035-8711},
    doi = {10.1093/mnras/234.4.821},
    url = {https://doi.org/10.1093/mnras/234.4.821},
    eprint = {https://academic.oup.com/mnras/article-pdf/234/4/821/3850343/mnras234-0821.pdf},
}

@article{Gundlach:2007gc,
    author = "Gundlach, Carsten and Martin-Garcia, Jose M.",
    title = "{Critical phenomena in gravitational collapse}",
    eprint = "0711.4620",
    archivePrefix = "arXiv",
    primaryClass = "gr-qc",
    doi = "10.12942/lrr-2007-5",
    journal = "Living Rev. Rel.",
    volume = "10",
    pages = "5",
    year = "2007"
}

@article{Christodoulou:1986zr,
    author = "Christodoulou, D.",
    title = "{The Problem of a Selfgravitating Scalar Field}",
    doi = "10.1007/BF01205930",
    journal = "Commun. Math. Phys.",
    volume = "105",
    pages = "337--361",
    year = "1986"
}

@article{Goldwirth:1987nu,
    author = "Goldwirth, Dalia S. and Piran, Tsvi",
    title = "{Gravitational Collapse of Massless Scalar Field and Cosmic Censorship}",
    reportNumber = "Print-87-0239 (IAS,PRINCETON)",
    doi = "10.1103/PhysRevD.36.3575",
    journal = "Phys. Rev. D",
    volume = "36",
    pages = "3575",
    year = "1987"
}

@article{Choptuik1992ADC,
  title={A direct comparison of two codes in numerical relativity},
  author={Matthew W. Choptuik and D. S. Goldwirth and Tsvi Piran},
  journal={Classical and Quantum Gravity},
  year={1992},
  volume={9},
  pages={721 - 750}
}

@article{Arnowitt:1962hi,
    author = "Arnowitt, Richard L. and Deser, Stanley and Misner, Charles W.",
    title = "{The Dynamics of general relativity}",
    eprint = "gr-qc/0405109",
    archivePrefix = "arXiv",
    doi = "10.1007/s10714-008-0661-1",
    journal = "Gen. Rel. Grav.",
    volume = "40",
    pages = "1997--2027",
    year = "2008"
}

@phdthesis{Choptuik:1986thesis,
    author  = {Choptuik, Matthew W.},
    title   = {A Study of Numerical Techniques for Radiative Problems
               in General Relativity},
    school  = {University of British Columbia},
    address = {Vancouver, Canada},
    year    = {1986},
    url     = {https://open.library.ubc.ca/collections/ubctheses/831/items/1.0085044}
}

@article{Gundlach:2002sx,
    author = "Gundlach, Carsten",
    title = "{Critical phenomena in gravitational collapse}",
    eprint = "gr-qc/0210101",
    archivePrefix = "arXiv",
    doi = "10.1016/S0370-1573(02)00560-4",
    journal = "Phys. Rept.",
    volume = "376",
    pages = "339--405",
    year = "2003"
}

@article{Reiterer:2012hnr,
  author = {Reiterer, Michael and Trubowitz, Eugene},
  title = {{Choptuik's critical spacetime exists}},
  eprint = {1203.3766},
  archiveprefix = {arXiv},
  primaryclass = {gr-qc},
  doi = {10.1007/s00220-019-03413-8},
  journal = {Commun. Math. Phys.},
  volume = {368},
  number = {1},
  pages = {143--186},
  year = {2019},
}

@article{Garfinkle:1998va,
  author = {Garfinkle, David and Duncan, G. Comer},
  title = {{Scaling of curvature in subcritical gravitational collapse}},
  eprint = {gr-qc/9802061},
  archiveprefix = {arXiv},
  doi = {10.1103/PhysRevD.58.064024},
  journal = {Phys. Rev. D},
  volume = {58},
  pages = {064024},
  year = {1998},
}

@article{Gundlach:1996eg,
  author = {Gundlach, Carsten},
  title = {{Understanding critical collapse of a scalar field}},
  eprint = {gr-qc/9604019},
  archiveprefix = {arXiv},
  reportnumber = {LAEFF-96-07},
  doi = {10.1103/PhysRevD.55.695},
  journal = {Phys. Rev. D},
  volume = {55},
  pages = {695--713},
  year = {1997},
}

@article{Hod:1996az,
  author = {Hod, Shahar and Piran, Tsvi},
  title = {{Fine structure of Choptuik's mass scaling relation}},
  eprint = {gr-qc/9606087},
  archiveprefix = {arXiv},
  doi = {10.1103/PhysRevD.55.R440},
  journal = {Phys. Rev. D},
  volume = {55},
  pages = {440--442},
  year = {1997},
}

@article{Brady:1997fj,
  author = {Brady, Patrick R. and Chambers, Chris M. and Goncalves, Sergio M. C. V.},
  title = {{Phases of massive scalar field collapse}},
  eprint = {gr-qc/9709014},
  archiveprefix = {arXiv},
  reportnumber = {GRP-475},
  doi = {10.1103/PhysRevD.56.R6057},
  journal = {Phys. Rev. D},
  volume = {56},
  pages = {R6057--R6061},
  year = {1997},
}

@article{Choptuik:1996yg,
  author = {Choptuik, Matthew W. and Chmaj, Tadeusz and Bizon, Piotr},
  title = {{Critical behavior in gravitational collapse of a Yang-Mills field}},
  eprint = {gr-qc/9603051},
  archiveprefix = {arXiv},
  doi = {10.1103/PhysRevLett.77.424},
  journal = {Phys. Rev. Lett.},
  volume = {77},
  pages = {424--427},
  year = {1996},
}

@article{Hamade:1995jx,
  author = {Hamade, Rufus S. and Horne, James H. and Stewart, John M.},
  title = {{Continuous selfsimilarity and S duality}},
  eprint = {gr-qc/9511024},
  archiveprefix = {arXiv},
  reportnumber = {DAMTP-R-95-54},
  doi = {10.1088/0264-9381/13/8/017},
  journal = {Class. Quant. Grav.},
  volume = {13},
  pages = {2241--2254},
  year = {1996},
}

@article{Husa:2000kr,
  author = {Husa, Sascha and Lechner, Christiane and Purrer, Michael and Thornburg, Jonathan and Aichelburg, Peter C.},
  title = {{Type II critical collapse of a selfgravitating nonlinear sigma model}},
  eprint = {gr-qc/0002067},
  archiveprefix = {arXiv},
  reportnumber = {UWTHPH-2000-12},
  doi = {10.1103/PhysRevD.62.104007},
  journal = {Phys. Rev. D},
  volume = {62},
  pages = {104007},
  year = {2000},
}

@article{Garfinkle:2003jf,
  author = {Garfinkle, David and Mann, Robert B. and Vuille, Chris},
  title = {{Critical collapse of a massive vector field}},
  eprint = {gr-qc/0305014},
  archiveprefix = {arXiv},
  doi = {10.1103/PhysRevD.68.064015},
  journal = {Phys. Rev. D},
  volume = {68},
  pages = {064015},
  year = {2003},
}

@article{Ventrella:2003fu,
  author = {Ventrella, Jason F. and Choptuik, Matthew W.},
  title = {{Critical phenomena in the Einstein massless Dirac system}},
  eprint = {gr-qc/0304007},
  archiveprefix = {arXiv},
  doi = {10.1103/PhysRevD.68.044020},
  journal = {Phys. Rev. D},
  volume = {68},
  pages = {044020},
  year = {2003},
}

@article{Hara:1996mc,
  author = {Hara, Takashi and Koike, Tatsuhiko and Adachi, Satoshi},
  title = {{Renormalization group and critical behavior in gravitational collapse}},
  eprint = {gr-qc/9607010},
  archiveprefix = {arXiv},
  month = {7},
  year = {1996},
}

@article{Emparan:2013moa,
  author = {Emparan, Roberto and Suzuki, Ryotaku and Tanabe, Kentaro},
  title = {{The large D limit of General Relativity}},
  eprint = {1302.6382},
  archiveprefix = {arXiv},
  primaryclass = {hep-th},
  doi = {10.1007/JHEP06(2013)009},
  journal = {JHEP},
  volume = {06},
  pages = {009},
  year = {2013},
}

@article{Emparan:2020inr,
  archiveprefix = {arXiv},
  author = {Emparan, Roberto and Herzog, Christopher P.},
  doi = {10.1103/RevModPhys.92.045005},
  eprint = {2003.11394},
  journal = {Rev. Mod. Phys.},
  number = {4},
  pages = {045005},
  primaryclass = {hep-th},
  title = {{Large D limit of Einstein\textquoteright{}s equations}},
  volume = {92},
  year = {2020},
}

@article{Emparan:2014aba,
  author = {Emparan, Roberto and Suzuki, Ryotaku and Tanabe, Kentaro},
  title = {{Decoupling and non-decoupling dynamics of large D black holes}},
  eprint = {1406.1258},
  archiveprefix = {arXiv},
  primaryclass = {hep-th},
  reportnumber = {YITP-14-45, KEK-TH-1741, YITP-14-45, KEK-TH-1741},
  doi = {10.1007/JHEP07(2014)113},
  journal = {JHEP},
  volume = {07},
  pages = {113},
  year = {2014},
}

@article{Bhattacharyya:2015dva,
    author = "Bhattacharyya, Sayantani and De, Anandita and Minwalla, Shiraz and Mohan, Ravi and Saha, Arunabha",
    title = "{A membrane paradigm at large D}",
    eprint = "1504.06613",
    archivePrefix = "arXiv",
    primaryClass = "hep-th",
    reportNumber = "TIFR-TH-15-11",
    doi = "10.1007/JHEP04(2016)076",
    journal = "JHEP",
    volume = "04",
    pages = "076",
    year = "2016"
}

@article{Strominger:1993tt,
    author = "Strominger, Andrew and Thorlacius, Larus",
    title = "{Universality and scaling at the onset of quantum black hole formation}",
    eprint = "hep-th/9312017",
    archivePrefix = "arXiv",
    reportNumber = "NSF-ITP-93-144",
    doi = "10.1103/PhysRevLett.72.1584",
    journal = "Phys. Rev. Lett.",
    volume = "72",
    pages = "1584--1587",
    year = "1994"
}

@article{Peleg:1996ce,
    author = "Peleg, Yoav and Bose, Sukanta and Parker, Leonard",
    title = "{Choptuik scaling and quantum effects in 2-d dilaton gravity}",
    eprint = "gr-qc/9608040",
    archivePrefix = "arXiv",
    reportNumber = "WISC-MILW-96-TH-22A",
    doi = "10.1103/PhysRevD.55.R4525",
    journal = "Phys. Rev. D",
    volume = "55",
    pages = "4525--4528",
    year = "1997"
}

@article{Ayal:1997ab,
    author = "Ayal, Shai and Piran, Tsvi",
    title = "{Spherical collapse of a massless scalar field with semiclassical corrections}",
    eprint = "gr-qc/9704027",
    archivePrefix = "arXiv",
    doi = "10.1103/PhysRevD.56.4768",
    journal = "Phys. Rev. D",
    volume = "56",
    pages = "4768--4774",
    year = "1997"
}

@article{Brady:1998fh,
    author = "Brady, Patrick R. and Ottewill, Adrian C.",
    title = "{Quantum corrections to critical phenomena in gravitational collapse}",
    eprint = "gr-qc/9804058",
    archivePrefix = "arXiv",
    reportNumber = "GRP-492",
    doi = "10.1103/PhysRevD.58.024006",
    journal = "Phys. Rev. D",
    volume = "58",
    pages = "024006",
    year = "1998"
}

@article{Kreienbuehl:2011rv,
    author = "Kreienbuehl, Andreas and Husain, Viqar and Seahra, Sanjeev S.",
    title = "{Model for gravitational collapse in effective quantum gravity}",
    eprint = "1109.3158",
    archivePrefix = "arXiv",
    primaryClass = "gr-qc",
    month = "9",
    year = "2011"
}

@article{Benitez:2020szx,
    author = "Benitez, Florencia and Gambini, Rodolfo and Lehner, Luis and Liebling, Steve and Pullin, Jorge",
    title = "{Critical collapse of a scalar field in semiclassical loop quantum gravity}",
    eprint = "2002.04044",
    archivePrefix = "arXiv",
    primaryClass = "gr-qc",
    reportNumber = "LSU-REL-021020",
    doi = "10.1103/PhysRevLett.124.071301",
    journal = "Phys. Rev. Lett.",
    volume = "124",
    number = "7",
    pages = "071301",
    year = "2020"
}

@article{Benitez:2021zjs,
    author = "Ben{\'\i}tez, Florencia and Gambini, Rodolfo and Liebling, Steven L. and Pullin, Jorge",
    title = "{Criticality in the collapse of spherically symmetric massless scalar fields in semiclassical loop quantum gravity}",
    eprint = "2106.00674",
    archivePrefix = "arXiv",
    primaryClass = "gr-qc",
    reportNumber = "LSU-REL-060121",
    doi = "10.1103/PhysRevD.104.024008",
    journal = "Phys. Rev. D",
    volume = "104",
    number = "2",
    pages = "024008",
    year = "2021"
}

@article{Berczi:2021hdh,
    author = "Berczi, Benjamin and Saffin, Paul M. and Zhou, Shuang-Yong",
    title = "{Gravitational collapse of quantum fields and Choptuik scaling}",
    eprint = "2111.11400",
    archivePrefix = "arXiv",
    primaryClass = "hep-th",
    reportNumber = "USTC-ICTS/PCFT-21-44",
    doi = "10.1007/JHEP02(2022)183",
    journal = "JHEP",
    volume = "02",
    pages = "183",
    year = "2022"
}

@article{Zahn:2025tnh,
    author = "Zahn, Jochen",
    title = "{Quantum fields on self-similar spacetimes}",
    eprint = "2509.10360",
    archivePrefix = "arXiv",
    primaryClass = "gr-qc",
    doi = "10.1088/1361-6382/ae3879",
    journal = "Class. Quant. Grav.",
    volume = "43",
    number = "2",
    pages = "025011",
    year = "2026"
}

@article{Tomasevic:2025clf,
    author = "Toma{\v{s}}evi{\'c}, Marija and Wu, Chih-Hung",
    title = "{Unveiling horizons in quantum critical collapse}",
    eprint = "2509.03584",
    archivePrefix = "arXiv",
    primaryClass = "gr-qc",
    doi = "10.1007/JHEP04(2026)151",
    journal = "JHEP",
    volume = "04",
    pages = "151",
    year = "2026"
}

@article{Tomasevic:2025kqy,
    author = "Toma{\v{s}}evi{\'c}, Marija and Wu, Chih-Hung",
    title = "{Quantum critical collapse abhors a naked singularity}",
    eprint = "2509.03587",
    archivePrefix = "arXiv",
    primaryClass = "gr-qc",
    doi = "10.1103/7rkc-hmxd",
    journal = "Phys. Rev. D",
    volume = "113",
    number = "10",
    pages = "104029",
    year = "2026"
}

@article{Wu:2026twk,
    author = "Wu, Chih-Hung",
    title = "{Quantum critical collapse in the large $D$ limit}",
    eprint = "2610.20705",
    archivePrefix = "arXiv",
    primaryClass = "gr-qc",
    month = "10",
    year = "2026"
}
}

\end{document}